\RequirePackage{fix-cm}                                                                 % Defines a specific font class to use. Fixes bf sc T1 class issue.

\documentclass[11pt]{article}

 \usepackage{subfigure}
\usepackage{helvet}
\usepackage{amsmath}
\usepackage{amssymb}
\usepackage{setspace}
\usepackage{empheq}
\usepackage{soul}
\usepackage{tabularx}
\usepackage{array}
\usepackage{float}
\usepackage{braket}
\usepackage[utf8]{inputenc}
\usepackage{url}
\usepackage{hyperref}
\usepackage[font=footnotesize,labelfont=bf]{caption}
\usepackage{color}
\usepackage[dvipsnames]{xcolor}

\def\be{\begin{equation}}
\def\ee{\end{equation}}

\usepackage[a4paper,top=3cm,bottom=3cm,left=2.5cm,right=2.5cm,bindingoffset=0mm]{geometry}

\usepackage{slashed}
\usepackage{lastpage}                                                                   % Has a macro that defines the total number of pages.
\usepackage[english]{babel}                                                             % Selects the language rules.
\usepackage[T1]{fontenc}                                                                % Selects font encoding.
\usepackage{textcomp}                                                                   % Supports companion fonts.
\usepackage{pdflscape}                                                                  % Arranges PDF landscapely.
\usepackage{afterpage}                                                                  % Deals with pdflscape package issues.
\usepackage{lmodern}                                                                    % Fixes the bf sc T1 class issue.
\usepackage[
    backend=biber,
    style=numeric,
    sorting=none,
    doi=true,
    url=true,
    eprint=true
]{biblatex}
\usepackage{mathtools}

\usepackage{graphicx}                                                                   % Enhanced graphics support.
\usepackage{caption}                                                                    % Custom captions (orientations mainly).
\usepackage{csquotes}                                                                   % Advanced inline and display quotations.
\usepackage{subcaption}                                                                 % Applies for subfigures.
\usepackage{rotating}                                                                   % Allows figures to be rotated.
\usepackage[export]{adjustbox}

\graphicspath{{Figures/}}                                                               % Sets the directory of the images so document structure is tidier.

\usepackage[compat=1.1.0]{tikz-feynman}                                                 % Can define and use Feynman diagrams. Note - if this is not compiling well using pdfLaTeX use LuaLaTeX.

\usepackage{multicol}                                                                   % Allows multiple columns to be used.
\usepackage{gensymb}                                                                    % Provides generic commands for both text and math modes, like celsius, degree etc.
\usepackage{listings}                                                                   % Provides source code in LaTeX, which is not processed. 

\usepackage{ltablex}                                                                    % Combines longtable (multi-page tables with varying geometric properties) into tabularx environments.
\usepackage{makecell}                                                                   % Allows splitting a single cell over many rows using \makecell.
\usepackage{multirow}                                                                   % Allows multiple rows to be combined in a table.
\usepackage{tabularx}                                                                   % Creates tables that can use the alignment as is needed.
\usepackage{booktabs}                                                                   % Creates better quality tables.

\usepackage[colorinlistoftodos]{todonotes}                                              % used to annotate the documents and make notes about what needs doing and what doesn't.

\usepackage{amsmath}
\usepackage{titlesec}
\usepackage{titletoc}
\usepackage{hyperref}
\usepackage{etoolbox}

\titleclass{\subsubsubsection}{straight}[\subsubsection]

\newcounter{subsubsubsection}[subsubsection]

\renewcommand{\thesubsubsubsection}
{\thesubsubsection.\arabic{subsubsubsection}}

\makeatletter

\def\toclevel@subsubsubsection{4}

\makeatother

\titleformat{\subsubsubsection}
{\normalfont\normalsize\bfseries}
{\thesubsubsubsection}{1em}{}

\titlespacing*{\subsubsubsection}
{0pt}{3.25ex plus 1ex minus .2ex}{1.5ex plus .2ex}

\titlecontents{subsubsubsection}
[7.5em]
{\small}
{\contentslabel{3.5em}}
{}
{\titlerule*[0.5pc]{.}\contentspage}

\makeatletter

\patchcmd{\contentsline}
  {\csname l@#1\endcsname{#2}{#3}}
  {\csname l@#1\endcsname{\hyperlink{#4}{#2}}{#3}}
  {}{}

\makeatother

\begin{document}
\pagenumbering{arabic}

\begin{center}

%{\Large \bf A Study Of Parton Distribution Function Uncertainties}
%{\Large \bf Analysis of the Impact of the Distribution and Correlation of Uncertainties on Parton Distribution Functions}
{\Large \bf Understanding Uncertainties in Global PDF Fits: \vspace{0.2cm}\\ Beyond Conventional Error Treatments}

\vspace*{1cm}
M. Reader$^a$, T. Cridge$^b$, L. A. Harland-Lang$^{a}$
and R.S. Thorne$^a$\\                                               
\vspace*{0.5cm}                                                    
$^a$ Department of Physics and Astronomy, University College London, London, WC1E 6BT, UK \\   
$^b$ Department of Physics and Astronomy, University of Manchester, Manchester, M13 9PL,
UK

\end{center}
\begin{abstract}

Experimental data are becoming extremely precise, with the uncertainties in the data now dominated by systematic errors, which in turn play an increasing role in the uncertainties of extracted Parton Distribution Functions (PDFs). However, there is often uncertainty in the magnitude of these errors, the distribution ascribed to these uncertainties and the exact correlation structure. In this work we examine and develop a new framework for incorporating these uncertainties in the errors into our global PDF fits. We do this by introducing and extending a model that can incorporate these ``error on errors'', and also by proposing a new correlation model that enables a more controlled and intuitive approach to the decorrelation of some of these systematic errors. We examine, within the MSHT20 PDF regime, the impact of these new frameworks on data currently included in the global fit that have larger than expected $\chi^2$. We consider the ATLAS 7~TeV $W$, $Z$ data, NuSea and Seaquest fixed target Drell-Yan data, and ATLAS 7~TeV inclusive jet data as examples. We then study data not yet included into the PDFs, focusing on the 13~TeV inclusive jet and dijet data from ATLAS and CMS. We incorporate both errors on errors and a new approach to decorrelating two-point systematic uncertainties and examine the impacts on the output PDFs. Overall we find that the presence of uncertainties in the magnitude of the systematic errors naturally result in fit qualities, $\chi^2/N_{\rm dat} > 1$, even if the error on the error is accounted for. This also results in a standard deviation on the $\chi^2$ greater than the typically applied $\Delta\chi^2 = 1$, this therefore contributes to and motivates the need for a tolerance in determining PDF uncertainties. At the same time, these data can be particularly sensitive to the precise decorrelation approach utilised, which we examine in more detail.
    
\end{abstract}

% Reduce whitespace around figures and tables
\setlength{\textfloatsep}{15pt plus 2pt minus 2pt}
\setlength{\intextsep}{15pt plus 2pt minus 2pt}
\setlength{\floatsep}{15pt plus 2pt minus 2pt}

% Reduce caption spacing
\setlength{\abovecaptionskip}{10pt}
\setlength{\belowcaptionskip}{10pt}

% Improve float placement
\renewcommand{\topfraction}{0.9}
\renewcommand{\bottomfraction}{0.8}
\renewcommand{\textfraction}{0.07}
\renewcommand{\floatpagefraction}{0.8}

\newpage
%\clearpage
%{
%  \pagestyle{toc}
  \tableofcontents{}
%  \thispagestyle{toc}
%}
%\newpage{} 
%\clearpage
%{
%  \pagestyle{glossary}
%  \printunsrtglossary[type=main, title={Table of Acronyms}]{}
%  \thispagestyle{glossary}
%}
%\newpage{} 
%\clearpage
%{
 % \pagestyle{lof}
%  \addcontentsline{toc}{chapter}{List of Figures}   
 % \listoffigures{}
 % \thispagestyle{lof}
%}
%\newpage{} 
%\clearpage
%{
%  \pagestyle{lot}
%  \addcontentsline{toc}{chapter}{List of Tables}
%  \listoftables{}
%  \thispagestyle{lot}
%}

%\newpage{} 
%\clearpage
%{
%  \pagestyle{loa}
%  \addcontentsline{toc}{chapter}{List of Algorithms}
%  \listofalgorithms{}
%  \thispagestyle{loa} 
%}

\newpage{}
\section{Introduction}

The search for new, or beyond-the-Standard-Model, physics is at the forefront of experimental physics today. However, to enable these discoveries, in the absence of a ``smoking gun'' signal, experimental data must be incredibly precise, and the theoretical predictions against which this data is compared must be at least as precise, so that any new physics can be clearly identified.

The precision of experimental results around the globe is becoming ever higher, with ever greater statistics and an increasingly thorough understanding of the errors within these experiments. 
The forthcoming High-Luminosity LHC upgrade is expected to deliver an annual integrated luminosity of approximately $250\mathrm{fb}^{-1}$. As a result, experimental measurements will reach an unprecedented level of precision, with statistical uncertainties being reduced even further toward zero.
However, with any experiment there are also systematic errors, which consequently are increasingly dominant. For example, the systematic errors for the ATLAS jet data~\cite{ATLAS2018} are of order $5\%$ when added in quadrature, dominating the relatively tiny statistical errors, which are of order $0.65\%$. Understanding the nature of the systematic errors is therefore becoming a focus of attention in this new high precision environment.

The errors in any PDF fit of data for a large experiment correspondingly fall into the following different categories. Firstly, there are the statistical errors 
that result from the distribution of the observed results. Secondly, there are the experimental systematic errors that may skew all of our results in a known way, e.g. the measurement of the luminosity of an experiment, which is a direct multiplicative factor in the theoretical calculation of the number of expected events. Lastly, there are the theoretical errors such as not knowing the next terms in a perturbation series giving the calculation a sensitivity to an input parameter. Some of these errors maybe completely uncorrelated such as the statistical errors, whilst some may affect all the results in a very correlated way, such as the error in the luminosity.

This article will investigate the systematic errors further and study the impact of being more precise about the treatment of these errors.\footnote{A preliminary outline of some of this work appeared in \cite{Reader:2024cbb}.} This begins in Section~\ref{Error on Error Chapter}, which will investigate a model initially proposed by Glen Cowan~\cite{Cowan:2018lhq}, and recently also applied in xFitter in \cite{Canonero:2026dsc}, that provides a new framework for modeling the systematic errors, enabling us to capture the uncertainty in their construction. We will then extend this model further, examining its behaviour as we study various types of data to see what this new model can tell us. In particular, we will focus largely on uncertainties accompanying the experimental data (some of which are still theoretical in origin), though such models can also be applied to purely theoretical uncertainties~\cite{Canonero:2026ndq}.  We find that the presence of errors on errors, i.e. uncertainties in the magnitude of some of the errors, naturally result in fit qualities, $\chi^2/N_{\rm dat} > 1$, even if the exact error on the error is known and accounted for. In addition, the errors on the errors impact also the standard deviation, with the typically applied $\Delta\chi^2 = 1$ criterion demonstrably underestimating the uncertainty. At the same time, treating such uncertainties in this way increases the robustness of the PDF fit to the possibility of non-Gaussian distributions of uncertainties.

In addition to the possibility of an error on the size of the uncertainty, one may question the precise degree of correlation assigned, whilst we do not directly treat such ``covariance'' in the error-on-error model, we do consider further decorrelation models applied in these cases.  
For so-called ``two point errors'', determined by comparing two models and typically taking the difference as a fully correlated uncertainty across phase space, the assumed strong correlation can be too simplistic and so there is a strong argument that there should be some relaxation of this assumption~\cite{Bailey:2020ooq,ATLAS:2017kux,Bailey:2019yze, Harland-Lang:2017ytb,Kassabov:2022pps}. However, relaxing this assumption can have a dramatic effect on the resulting fit and as such a thorough understanding, in a physical way, is required.  
In Section~\ref{De-Correlation Chapter}, we address this. By utilising our understanding of Brownian motion, we will introduce a new framework that can help us to better model, in an intuitive way, the correlations hidden within some of the systematic errors.

Finally, in Section~\ref{sec:results} we shall use the techniques discussed in the earlier sections to examine some of the data sets that can be incorporated into a global PDF fit. We begin by demonstrating the errors-on-errors model in the context of data already included into the PDFs, using as examples the ATLAS 7~TeV $W$, $Z$ data~\cite{ATLAS:2016nqi}, the NuSea~\cite{NuSea:2001idv} and Seaquest~\cite{SeaQuest:2021zxb,FNALE906:2022xdu} data (which are known to be in tension~\cite{harlandlang2025reassessmentrolehighx}), and the ATLAS 7~TeV inclusive jet data~\cite{ATLAS:2014riz}. We also note that the error-on-error approach has recently been studied in the context of the HERA data in \cite{Canonero:2026dsc}. We then consider in finer detail how one can apply the model for 13~TeV inclusive jet and dijet data from ATLAS and CMS \cite{ATLAS2018} \cite{CMS:2021yzl} \cite{CMS2025}, which are not yet included into the PDFs and where we focus the application of the error-on-error and the decorrelation on the two-point systematic uncertainties. We further investigate how the inclusion of this data in our current PDF fits can help to refine the shape of our PDFs and their errors. We will highlight the implications for current global PDF fits by profiling in the presence of a tolerance. We consider also % and This will deal particularly with 
the issue of the inflated $\Delta\chi^2$ often applied in determining errors on PDFs, i.e. the tolerance, and how at least part of this may be due to the overly simplistic treatment of systematic uncertainties usually applied. We then summarise our findings and conclude in Section~\ref{sec:Conclusion}.

\section{Error on Errors}

As discussed in the introduction, experimental errors are becoming extremely precise and are now dominated by systematic uncertainties. However, there can in many cases be a non--negligible uncertainty in the determination of these that is not accounted for in current analyses. Therefore, it is becoming increasingly important that these `errors on errors' are incorporated into the PDF fitting framework, such that the extracted errors incorporate this extra layer of uncertainty. We describe how this can be done in general in this section, which develops the formalism of \cite{Cowan:2018lhq}, which has been extended and applied in extended in \cite{Reader:2024cbb,Canonero:2026dsc,Canonero:2024kzk}. More details of our approach and more complete derivations can be found in the upcoming work~\cite{MattThesis}.

\label{Error on Error Chapter}

\vspace{-0.3cm}
\subsection{Derivation Of the Model}

\subsubsection{Setting The Stage}

To achieve this, let us consider a set of data represented by the vector, $\textbf{d}$. The probability of $\textbf{d}$ can be written $P(\textbf{d} | \mathbf{\mu},\mathbf{\theta})$, where $\mathbf{\mu}$ are parameters of interest and $\mathbf{\theta}$ are nuisance parameters, which commonly parameterise the systematic uncertainties in the model.

A simple and often used approach is to treat the nuisance parameters $\mathbf{\theta} = (\theta_1,...,\theta_N)$ as independent Gaussian distributed values $\textbf{u} = (u_1,...,u_N)$, with  standard deviations $\mathbf{\sigma_u} = (\sigma_{u_1}...,\sigma_{u_N})$. The full likelihood then becomes: 

\vspace{-0.5cm}
\begin{align}
L(\mu,\theta)
&\equiv P(\textbf{d},\textbf{u} \mid \mu,\theta) = P(\textbf{d} \mid \mu,\theta) P(\textbf{u} \mid \theta) \notag \\
&= P(\textbf{d} \mid \mu,\theta)
\prod_{i=1}^N \frac{1}{\sqrt{2\pi}\sigma_{u_i}}
e^{-(u_i-\theta_i)^2/(2\sigma_{u_i}^2)} \;.
\label{StartEqn}
\end{align}

In many situations, and for certain classes of systematic errors (e.g. so--called `two--point' uncertainties derived from Monte Carlo generator modelling) the values of $\sigma_{u_i}$ may in fact be uncertain, with only a best estimate being available that may not be statistically well defined. It can therefore be well motivated to account for the uncertainty on these, as we will now discuss.

\subsubsection{Modeling The Errors on Errors}
In order to incorporate the uncertainty in the systematic errors, we can extend the framework, described by equation (\ref{StartEqn}), by modeling the variance, $\sigma^2_{u_i}$, stochastically. Given that we require a resulting probability distribution that is always positive,  we are restricted to choosing models that guarantee  $\sigma^2_{u_i}$ is always positive. Two well known distributions that exhibit this positivity feature are the Gamma distribution and the Log Normal distribution.

Here, we will follow the approach proposed in \cite{Cowan:2018lhq}, where the estimated variances, $v_i$, of $\sigma^2_{u_i}$, are modeled as Gamma distributed. As we shall see, the benefit of this choice is that the resulting distribution is easily identified as following a known Student's $t$-distribution, which allows a resulting analytic model to be  applied. Choosing other distributions, such as the LogNormal distribution, while in principle possible, would result in a model that would require numerical solutions, which would be less amenable for inclusion in PDF fits. In Appendix \ref{lognormal section} we briefly describe how this would be done and investigate the impact of doing so.

If we utilise the Gamma distribution to model the estimated variances, $v_i$, of $\sigma^2_{u_i}$, then we obtain the likelihood function:

\begin{equation}
    L(\mu,\theta,\sigma_{u_i}^2) = P(\textbf{d}|\mu,\theta) \prod^N_{i=1} \frac{1}{\sqrt{2\pi}\sigma_{u_i}}e^{-(u_i-\theta_i)^2/2\sigma_{u_i}^2} \frac{\beta_i^{\alpha_i}}{\Gamma(\alpha_i)}v_i^{\alpha_i-1}e^{-\beta_i v_i}
    \label{gamma model}
\end{equation}
\noindent
with $\alpha_i$, known as the shape parameter, and $\beta_i$, known as the rate parameter, parameterising the Gamma distribution.

We have defined the variance $v_i$ to represent the width of the distribution or uncertainty in the estimate of the error $\sigma_{u_i}^2$. To be more precise we have assumed that $v_i$, the estimate of a variance $\sigma_{u_i}^2$, follows a Gamma distribution with expectation value $E[v_i]=\sigma_{u_i}^2$. However, in general, we are provided with standard deviations to represent uncertainties, i.e. with $s_i=\sqrt{v_i}$. From error propagation we have that the standard deviation of $s_i$ is:
\begin{equation}
    \sigma_{s_i} \approx \sigma_{v_i} \Bigg{|}\frac{ds_i}{dv_i}\Bigg{|}_{v_i=\sigma_{u_i}^2} = \sigma_{v_i}\frac{1}{2}\frac{1}{\sqrt{v_i}}\Bigg{|}_{v_i=\sigma_{u_i}^2} = \hspace{0.3cm}\frac{1}{2}\frac{\sigma_{v_i}}{\sigma_{u_i}}
\end{equation}
If we make the approximation that $E[s_i] \approx \sqrt{E(v_i)} = \sigma_{u_i}$, then the relative uncertainty on the standard deviation is:
\begin{equation}
    \frac{\sigma_{s_i}}{E[s_i]}\approx \frac{1}{2}\frac{\sigma_{v_i}}{\sigma_{u_i}^2}=\frac{1}{2}\frac{\sigma_{v_i}}{E[v_i]}
    \label{error propagation}
\end{equation}
To characterise the width of the Gamma distribution we define:
\begin{equation}
    r_i \equiv \frac{1}{2}\frac{\sigma_{v_i}}{E[v_i]}=\frac{1}{2}\frac{\sigma_{v_i}}{\sigma_{u_i}^2}
    \label{r_i def}
\end{equation}
From equation (\ref{error propagation}) we can see that to first approximation $r_i \approx \sigma_{s_i}/E[s_i]$ and so we can think of these factors as representing the relative uncertainty in the estimate of the systematic error, or just the ``error on error''. However, this is based on linear error propagation, and so can only hold if the non-linearity of $v=s^2$ is not very large over the range $v=E[v]\pm\sigma_v$. For $r<1$, this linearity holds fairly well \cite{Cowan:2018lhq}, and so in this region $r$ can be interpreted as a relative error on the error.

As in equation (\ref{gamma model}), the Gamma distribution representing the distribution of the variance of the errors $v$ can be written in terms of the parameters $\alpha$ and $\beta$ in the following way: 
\begin{equation}
    f(v_i;\alpha_i,\beta_i) = \frac{\beta_i^{\alpha_i}}{\Gamma(\alpha_i)}v_i^{\alpha_i-1}e^{-\beta_i v_i}, \hspace{1cm} v_i\ge 0,
\end{equation} 
For such a distribution, $v_i$ has an expectation and variance given by:
\begin{equation}
    E[v_i]=\frac{\alpha_i}{\beta_i}\hspace{1cm}V[v_i]=\frac{\alpha_i}{\beta_i^2}
\end{equation}
Using the definition of $r_i$ in equation (\ref{r_i def}), we can deduce that $E[v_i]=\sigma_{v_i}/(2r_i)$ and $V[v]= \sigma_{v_i}^2 = 4 \sigma_{u_i}^4 r_i^2$. Therefore, since $E[v_i]= \beta_i V[v_i]$ we can conclude that:
\begin{equation}
    \alpha_i = \frac{1}{4r_i^2} \hspace{1cm} \beta_i = \frac{1}{4r_i^2\sigma_{u_i}^2}
\end{equation}

\subsubsection{Alternative Formulation}
The systematic adjustments, $u_i$, are Gaussian distributed with means of $E[u_i]=\theta_i$, and standard deviations $\sigma_{u_i}$. The variances, $v_i$, are Gamma distributed with mean $\sigma_{u_i}^2$ and standard deviation $\sigma_{v_i} = 2 r_i \sigma_{u_i}^2$. Given this, if we define:
%We shall firstly define:
\begin{equation}
    z_i \equiv \frac{u_i - \theta_i}{\sqrt{v_i}},
\end{equation}
then it can be shown (see Appendix \ref{Kendall proof}) that $z_i$ follows a Student's $t$-distribution:
\begin{equation}
    f(z_i|\nu_i) = \frac{\Gamma \left( \frac{\nu_i+1}{2} \right)}{\sqrt{\nu_i \pi}\Gamma(\nu_i/2)}\left( 1+\frac{z_i^2}{\nu_i}\right)^{-\frac{\nu_i+1}{2}}
\end{equation}
with a number of degrees of freedom:
\begin{equation}
    \nu_i = \frac{1}{2 r_i^2}\;.
\end{equation}
By constructing the likelihood $L(\mu,\theta)$ as the product of $P(y|\mu,\theta)$ and Student's $t$-distributions we obtain: 
%This model can be identically reinterpreted as a Student's t-distribution (see for example reference \cite{Stuart&Ord})
\begin{equation}
L(\mu,\theta,\sigma_{u_i}^2) = P(\textbf{d}|\mu,\theta) \prod^N_{i=1} \frac{\Gamma(\frac{\nu_i+1}{2})}{\sqrt{\nu_i\pi} \Gamma(\nu_i /2)}\left(1+\frac{z_i^2}{\nu_i}\right)^{-\frac{\nu_i+1}{2}}
\end{equation}
\noindent
Therefore, in this framework we can treat our systematic adjustment parameters, $u_i$, as t-distributed. One feature of the Student's t-distribution is that it gives less weight to outliers, this therefore also serves to increase the robustness of the fit to outliers arising from non-Gaussian distributions more generally.

\subsection{Application of the Model} %{Nuisance parameters and fit quality: general results}
\subsubsection{Obtaining the best fit nuisance parameters}

An important application of this model is the least squares fit.
Suppose that the data consist of $N$ independent Gaussian distributed values, $d_i$, with mean and variance given by:
\begin{equation}
    E[d_i] = \varphi(\mu)+\theta_i, \hspace{1cm} V[d_i] = \sigma^2_{d_i}
\end{equation}
In this case the nuisance parameters, $\theta_i$, represent a potential bias or offset. The function 
$\varphi(\mu)$ plus the bias $\theta_i$ gives the mean of $d_i$, 
and it depends on a set of $M$ parameters of interest $\mu = (\mu_1...,\mu_M)$. Therefore, the probability $P(\textbf{d}|\mu,\theta)$ becomes:
\begin{equation}
P(\textbf{d} | \mu,\theta) = \prod_{i=1}^N \frac{1}{\sqrt{2 \pi} \sigma_{d_i}} e^{-(d_i-\varphi(\mu)-\theta_i)^2/2\sigma_{d_i}^2}
\end{equation}
Profiling with respect to $\sigma^2_{u_i}$ we obtain the following\footnote{Formally, this is not a true $\chi^2$ as it does not follow the $\chi^2$-distribution. One can factor in this larger expected $\chi^2$ approximately by rescaling according to the so-called ``Bartlett Correction''~\cite{Cowan:2018lhq,Canonero:2026dsc,10.1098/rspa.1937.0109,CordeiroCribari}. We do not discuss this here, but the impact on our fits of having larger expected $\chi^2$ and larger standard deviation remains.}
\begin{equation}
\chi^2=\sum_{i=1}^{N} \bigg[\frac{(d_i-\varphi(\mu)-\theta_i)^2}{\sigma_{d_i}^2} 
+\bigg(1+\frac{1}{2r_i^2}\bigg)\log\left(1+2r_i^2\frac{(u_i-\theta_i)^2}{\upsilon_i}\right)\bigg]
\label{logL}
\end{equation}
Then, minimising with respect to the $\theta_i$, one obtains \cite{Cowan:2018lhq} the following cubic equations:
\begin{equation*}
\theta_i^3 + [-2u_i-d_i+\varphi_i]\theta_i^2
+\bigg[\frac{\upsilon_i+(1+2r_i^2)\sigma_{d_i}^2}{2r_i^2}
+2u_i(d_i-\varphi_i)+u_i^2\bigg]\theta_i
\end{equation*}
\begin{equation}
+[(\varphi_i-d_i)\left(\frac{v_i}{2r_i^2}+u_i^2\right)
-\frac{(1+2r_i^2)\sigma_{d_i}^2 u_i}{2r_i^2} = 0
\hspace{2.5cm}
\label{theta_glen}
\end{equation}
\noindent
In order to obtain the best fitted mean we need to minimise equation (\ref{logL}) with respect to, 
$\varphi(\mu)$, whilst simultaneously solving the cubic equation for $\theta_i$. This can be done analytically, and hence can be directly applied in PDF fits in a manner that is comparable in computational time to the standard approach.

\subsubsection{The Expectation of the $\chi^2$}

In this section we evaluate what the expectation of the $\chi^2$ is in our approach. As is well known, for purely Gaussian distribution uncertainties, the expected $\chi^2$ per degree of freedom is 1. However, as we will show this is no longer the case in the error on error model.

We can calculate the expectation of $\chi^2$ by numerically evaluating the following bivariate integral:
\begin{equation}
    E[f] = \int_{-\infty}^{\infty}\int_{-\infty}^{\infty} \mathcal{P}(z,t) f(z,t) dzdt
\end{equation}
where $\mathcal{P}$ is the probability distribution describing a normally distributed $z$ and a t-distributed $t$, and $f(z,t)$ is the function we require the expectation of. In order to calculate the expectation of the $\chi^2$ described by equation (\ref{logL}) we shall use the standardised probability distribution:
\begin{equation}
    \mathcal{P} = \frac{1}{\sqrt{2\pi}}e^{-\frac{1}{2}z^2} \frac{\Gamma(\frac{\tilde{\nu}+1}{2})}{\sqrt{\tilde{\nu} \pi}\Gamma(\tilde{\nu}/2)} \left( 1 + \frac{t^2}{\tilde{\nu}}\right)^{-\frac{\tilde{\nu}+1}{2}}
\end{equation}
where $\nu$ is the degree of freedom defining the distribution we are integrating over, with $\tilde{\nu}= 1/2r_{\rm Dist}^2$\footnote{We now will distinguish $r_{\rm Dist}$, the error on the error inherent to the distribution, i.e. the ``true'' error on the error, from $r_{\rm \chi^2}$, which is that utilised in the evaluation of the $\chi^2$. These can in principle be different and typically will be when the precise error on the error is not known.}.  Since our equation for $\chi^2$ is a function of both $d$ and $u$ we must relate them to our standardised variables $z$ and $t$. To do this, analagously to our setup in~\cite{Reader:2024cbb}, we write the simulated variables:
\begin{equation}
   \tilde{d} = \sigma_d z + \varphi + \theta_0(d,u) \hspace{0.2cm}\text{and } \tilde{u} = \sqrt{v}t+\theta_0(d,u)
    \label{simul D and u}
\end{equation}
and so $\tilde{d}$ is a normally distributed variable with an expectation of $\varphi + \theta_0(d,u)$ and $\tilde{u}$ is a t-distributed variable with an expectation of $\theta_0(d,u)$, with $\theta_0(d,u)$ given by equation (\ref{theta_glen}). We can choose any values for $d$ and $u$ to calculate $\theta_0$, but if we  choose $d=\varphi$ and $u=0$ then $\theta_0(d,u)=0$, and so $E[\tilde{d}]=\varphi$ and $E[\tilde{u}]=0$. Using this choice, we then simply evaluate the following integral to calculate $E[\chi^2]$:
\begin{equation*}
    E[\chi^2] = \int_{-\infty}^{\infty}\int_{-\infty}^{\infty}\frac{1}{\sqrt{2\pi}}e^{-\frac{1}{2}z^2} \frac{\Gamma(\frac{\tilde{\nu}+1}{2})}{\sqrt{\tilde{\nu} \pi}\Gamma(\tilde{\nu}/2)} \left( 1 + \frac{t^2}{\tilde{\nu}}\right)^{-\frac{\tilde{\nu}+1}{2}} 
\end{equation*}
\begin{equation}
    \times \Bigg{[}\frac{(\tilde{d}-\varphi-\theta(\tilde{d},\tilde{u}))^2}{\sigma_{d_i}^2}+\left(1+\frac{1}{2r_{\chi^2}^2} \right) ln\left(1+2r_{\chi^2}^2\frac{(\tilde{u}-\theta(\tilde{d},\tilde{u}))^2}{v}  \right) \Bigg{]}dzdt
    \label{expect num}
\end{equation}
with $\theta(\tilde{d},\tilde{u})$ given by equation (\ref{theta_glen}) using the value of $\tilde{d}$ and $\tilde{u}$ obtained using equation (\ref{simul D and u}) at each point on the integral surface, and we introduce\footnotemark[2] the variable $r_{\rm \chi^2}$, which is the error on the error used in evaluating the $\chi^2$.

\begin{figure}
\centering
\includegraphics[scale=0.45]{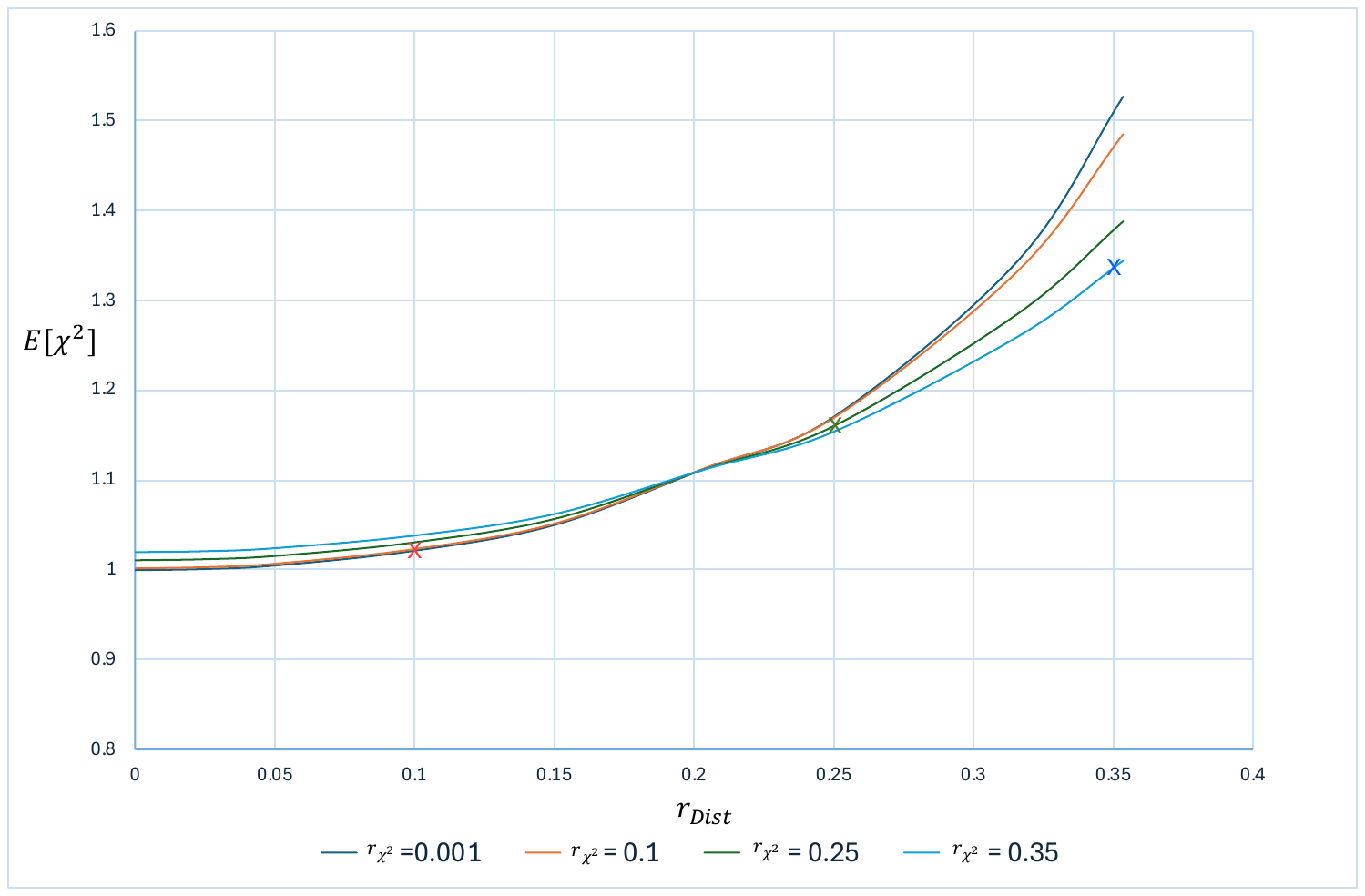}
\vspace{0cm}
\caption{$E[\chi^2]$ as a function of $r_{\rm Dist}$ for 4 different $r_{\chi^2}$ ($\sigma_{i}=\sigma_{u_i} = 1 $). The crosses represent the points where $r_{\rm Dist}=r_{\chi^2}$.}
\label{Expectation Fig2 }
\end{figure}

In Figure~\ref{Expectation Fig2 } we show the expectation of the $\chi^2$ as a function of the $r_{\rm Dist}$ with which the underlying $u$'s are distributed for different  $r_{\chi^2}$ with which the $\chi^2$ calculated (i.e. the $r$ in the function $f(z,t)$). If we have correctly accounted for the error on the error in our evaluation of the $\chi^2$ then we should take $r_{\chi^2}=r_{\rm Dist}$ case, however we also show results with  $r_{\chi^2}\neq r_{\rm Dist}$ to demonstrate what we expect if the error--on--the--error is not correctly accounted for.

From this, a few important observations can be made. Most significantly, as soon as we depart from the $r_{\rm Dist}=0$ limit, the expectation value becomes larger than the purely Gaussian result of unity, and increases with $r_{\rm Dist}$. This is in particular true even when we have correctly accounted for the $r_{\chi^2}=r_{\rm Dist}$  in our evaluation of the $\chi^2$ itself. This result is on the face of it somewhat counterintuitive, but reflects the fact that the expectation for the $\chi^2$ per degree of freedom to be unity is specific to the standard Gaussian case, rather than being universal to all statistical scenarios. In terms of the trend with the input value of $r_{\rm \chi^2}$, we can see that the expectation of the $\chi^2$ can also increase with this for small $r_{\chi^2}$, albeit rather more mildly than the trend with $r_{\rm Dist}$. However there are two further points to note, firstly at large $r_{\rm Dist}$ we find that larger $r_{\chi^2}$ result in smaller $E[\chi^2]$. One can understand this intuitively as the effect that for larger $r_{\chi^2}$ the outliers that appear with larger $r_{\rm Dist}$ are given less weight and so the expectation value of the $\chi^2$ decreases here with larger $r_{\chi^2}$. Secondly, as $r_{\rm Dist} \rightarrow 0$ we find that for $r_{\chi^2} \neq 0$ then $E[\chi^2]>1$ remains (albeit only slightly). This is less obvious, but essentially for smaller $r_{\rm Dist}$ there are fewer outliers so the former explanation that these are given less weight by larger $r_{\chi^2}$ is no longer relevant. Instead with larger $r_{\chi^2}$ the distribution for calculating the $\chi^2$ must have slightly less central results (to accommodate the wider tails) and this results therefore in a slightly larger expectation of the $\chi^2$.  

In order to understand these results, 
it is useful to derive a simplified analytic expression for the expectation of the $\chi^2$ that is valid for small $r_{\chi^2}$ and then also small $r_{\rm Dist}$. To do so, we can expand our expression for the $\chi^2$ in $r_{\chi^2}$, make use of known results for the expectations of powers of Gaussian and $t$--distributed variables, as well as 
\begin{equation}
    E[u^4] \approx E[u]^4 + 3 (v\frac{\tilde{\nu}}{\tilde{\nu}-2})^2,
    \label{u4approx}
\end{equation} 
and that for small $r_{\chi^2}$ we can approximate the solution of the cubic equation in equation~\ref{theta_glen} linearly. We then arrive, after some work, at the expression:
\begin{equation}
 E[\chi^2] \approx \frac{\sigma_d^2+v \frac{\tilde{\nu}}{\tilde{\nu}-2}}{(v+\sigma^2_d)^2}\left[\sigma_d^2+(1+2 r_{\chi^2}^2) v -3 r_{\chi^2}^2 v^2\left( \frac{\sigma_d^2+v \frac{\tilde{\nu}}{\tilde{\nu}-2}}{(v+\sigma^2_d)^2}\right)\right]+ \mathcal{O}({r_{\chi^2}^4})
      \label{E_chi2}
\end{equation}

Next we can expand also in small $r_{\rm Dist}$, this appears through $\tilde{\nu} = \frac{1}{2r_{\rm Dist}^2}$ in the combination $\frac{\tilde{\nu}}{\tilde{\nu}-2}$ which we can expand as 
\begin{equation}\label{eq:nuovernm2_exp}
    \frac{\tilde{\nu}}{\tilde{\nu}-2} = (1-4r_{\rm Dist}^2)^{-1} \approx 1 + 4r_{\rm Dist}^2 + \mathcal{O}({r_{\rm Dist}^4}),
\end{equation}
From this it is clear that the analytic variance of the t-distribution, $\tilde{\nu}/(\tilde{\nu}-2)$, is only valid for $r_{\rm Dist} < 0.5$, and so in much of the following analysis in this paper we shall only consider scenarios where the relative error is less than or equal to $0.5$. For values higher than this, the tails of the distribution are extremely large and describe very poorly determined errors.
We can therefore write:
\begin{equation}
\frac{\sigma_d^2+v \frac{\tilde{\nu}}{\tilde{\nu}-2}}{(v+\sigma^2_d)^2} \approx \frac{1}{(v+\sigma^2_d)} + \frac{4vr_{\rm Dist}^2}{(v+\sigma^2_d)^2} + \mathcal{O}({r_{\rm Dist}^4})
\end{equation}
Therefore our expectation of the $\chi^2$ expanded in $r_{\chi^2}$ and $r_{\rm Dist}$ up to quadratic powers is:
\begin{equation}
E[\chi^2] \approx 1 + \frac{2r_{\chi^2}^2v}{v+\sigma_d^2}-\frac{3r_{\chi^2}^2v^2}{(v+\sigma_d^2)^2} + 4vr_{\rm Dist}^2[\frac{1}{(v+\sigma_d^2)}+\frac{2r_{\chi^2}^2v}{(v+\sigma_d^2)^2}-\frac{6r_{\chi^2}^2v^2}{(v+\sigma_d^2)^3}] + \mathcal{O}({r_{\rm Dist}^4,r_{\chi^2}^4}) \label{exp_chi2_tom_crossterms}  
\end{equation}
Strictly, we can also drop crossed powers as they are of the same order as quartic powers in either $r_{\chi^2}$ or $r_{\rm Dist}$ individually, leaving:
\begin{equation}
E[\chi^2] \approx 1 + \frac{2r_{\chi^2}^2v}{v+\sigma_d^2}-\frac{3r_{\chi^2}^2v^2}{(v+\sigma_d^2)^2} + \frac{4vr_{\rm Dist}^2}{(v+\sigma_d^2)} +  O[r_{\chi^2}^4, r_{\rm Dist}^4, r_{\rm Dist}^2r_{\chi^2}^2] \label{exp_chi2_tom_nocrossterms}
\end{equation}

This then enables us to help explain the features in Figure~\ref{Expectation Fig2 }. Firstly, if we set $r=r_{\chi^2}=r_{\rm Dist}$ we obtain:
\begin{equation}
E[\chi^2] \approx 1 + \frac{6r^2v}{v+\sigma_d^2}-\frac{3r^2v^2}{(v+\sigma_d^2)^2} + \mathcal{O}(r^4)\label{exp_chi2_tom_nocrossterms_rsequal}
\end{equation}
This is greater than 1 as $\frac{v}{v+\sigma_d^2} < 1$. So as observed, the expectation value of the $\chi^2$ is larger than 1 once the errors are not Gaussian, even if you use the correct $r_{\chi^2}=r_{\rm Dist}$. Secondly, for small $r_{\rm Dist}$ we can observe that we can have $E[\chi^2]$ larger for larger $r_{\chi^2}$ due to the second term in equation~\ref{exp_chi2_tom_nocrossterms}, this is however a feature of the specific values of $v$ and $\sigma_d$ chosen as it could also be reduced due to the third term. 
Thirdly, as $r_{\rm Dist}$ increases we can have smaller expectation values when $r_{\chi^2}$ is larger due to negative $r_{\rm Dist}^2 r_{\chi^2}$ term in equation~\ref{exp_chi2_tom_crossterms} (again depending on the values of $v$ and $\sigma_d$ chosen). 
The precise behaviour though depends on the balance of various effects and terms, illustrating the complexity of the errors on errors model behaviour.

We have investigated these approximations in equation~(\ref{E_chi2}) and find that it is in good agreement with numerical results out to $r_{\chi^2}=0.4$ and $r_{\rm Dist}=0.4$. 
We also observe that 
the sensitivity of the $\chi^2$ to $r_{\rm Dist}$ is much larger than the sensitivity to the $r_{\chi^2}$ used to calculate the $\chi^2$, whilst this depends on the values of $v$ and $\sigma_d$ we generally except the statistical uncertainty given by $\sigma_d$ to be comparatively small.

To further isolate the dependence on $r_{\chi^2}$ and $r_{\rm Dist}$ we can for simplicity use $v=\sigma_d^2 = 1$, then our expression in equation~(\ref{exp_chi2_tom_nocrossterms_rsequal}) becomes:  
\begin{equation}
    E[\chi^2] = 1 + 3r^2 -\frac{3}{4}r^2 + O[r^4] = 1 + \frac{9}{4} r^2 + O[r^4]
    \label{E_chi^2_power_expansion}
\end{equation}
i.e. an increasing and positively convex function of $r$, consistent with our results above.

\subsubsection{The Variance of $\chi^2$}

Having considered the expectation value of the $\chi^2$, we now move on to consider its variance. This is calculated in the usual way:
\begin{equation}
    {\rm Var}[\chi^2] = E[(\chi^2)^2] - (E[\chi^2])^2\;,
\end{equation} 
where the right hand said is evaluated using \eqref{expect num} and a suitable extension of it.

\begin{figure}
\begin{center}

\includegraphics[scale=0.45,clip=true]{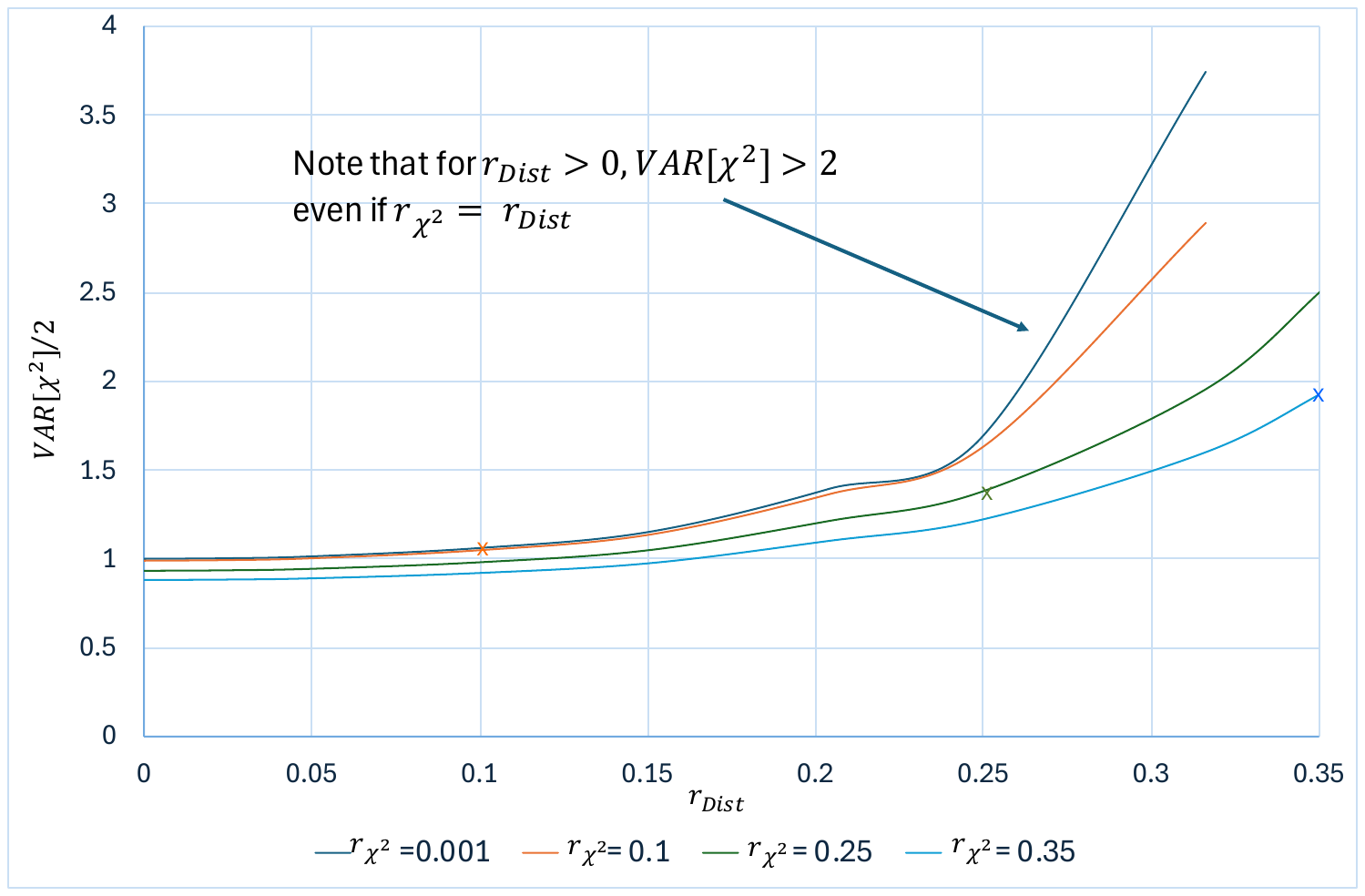}
\vspace{0cm}
\caption{Graph of $Var[\chi^2]$ as a function of $r_{\rm Dist}$ for $4$ different $r_{\chi^2}$ ($\sigma_{i}=\sigma_{u_i} = 1 $). The crosses represent the points where $r_{\rm Dist}=r$.}
\label{Variance Fig }
\end{center}
\end{figure}

In Figure~\ref{Variance Fig } we show how $Var[\chi^2]/2$ behaves as we increase the relative error $r_{\rm Dist}$ of the underlying pseudo-data, for $4$ different values of $r_{\chi^2}$ at which the $\chi^2$ is calculated. As can be seen in all cases, the variance increases as we increase $r_{\rm Dist}$, and even if $r_{\chi^2}=r_{\rm Dist}$ the $Var[\chi^2]/2$ is greater than $1$ (which is the Gaussian expectation for one degree of freedom) for $r_{\rm Dist}>0$.  This is very similar to the behaviour we saw for the expectation earlier. 

Alternatively, we can follow a similar procedure to that used in the previous section, but  to now  obtain a analytic expression for the variance for small $r$. We find:
   \begin{equation}
    Var[(\chi^2)] = 2-2r_{\chi^2}^2 + 8r_{\rm Dist}^2  +  O[r_{\chi^2}^4, r_{\rm Dist}^4, r_{\rm Dist}^2r_{\chi^2}^2]
    \label{simple_approx_Var_chi2}
\end{equation}
Again it shows that as the underlying distributional $r_{\rm Dist}$ grows our variance will increase, even if we increase the $r_{\chi^2}$ at which we calculate the $\chi^2$.  However, this approximation is only valid for small $r_{\chi^2}$ and $r_{\rm Dist}$. For instance, if $r_{\chi^2}=r_{\rm Dist}=0.1$ then the approximation gives $\chi^2/2 \approx 2.06$ agreeing reasonably closely to the value obtained using the full numerical integration of $\chi^2=2.097$, whereas if $r_{\chi^2}=r_{\rm Dist}=0.25$ then the approximation gives $\chi^2/2=2.375$ differing significantly to $\chi^2 = 2.76$ obtained using the full numerical integration approach. Again, you can interpret equation~(\ref{simple_approx_Var_chi2}) intuitively as saying that larger $r_{\rm Dist}$ results in larger variance due to the t-distributions larger tails, on the other hand larger $r_{\chi^2}$ weights these tails less so the variance drops. The balance of these effects depends on the details of the uncertainties.

\subsection{Impact on Fit: General Results}

In this section, we begin to consider the impact of including errors--on--errors on parameters we are fitting to the data and their uncertainties. For clarity, we will take the simplest case where we are fitting just one parameter to the data, i.e. effectively fitting to the mean of the data, in which case the uncertainty on this parameter will simply correspond to the standard deviation of the mean. We can then compare the standard deviation of the mean (referred to here as the ``simple mean'') with that obtained by fitting for it through the $\chi^2$, in both the cases of utilising or not ($r_{\rm Dist} \rightarrow 0$) errors-on-errors.

\subsubsection{The standard deviation on the simple mean}
 
Taking the same setup as before with $N$ datapoints, $d_i$, normally distributed with nuisance parameters, $u_i$, for the systematic uncertainties which are t-distributed, then the variance of the mean of the set of datapoints is given as usual by
\begin{equation}
    Var \left[  \frac{\sum_i^N (d_i - u_i)}{N} \right] = E \left[ \left( \frac{\sum_i^N (d_i - u_i)}{N} \right)^2\right] - \left ( E \left[  \frac{\sum_i^N (d_i - u_i)}{N} \right]\right)^2\;.
\end{equation}
Making use of
\begin{align}
E[d_i^2]&=\bar{d}_i^2 + \sigma_d^2\;,\\
E[u_i^2]&=\bar{u}_i^2 + v (\tilde{\nu}-2)/\tilde{\nu}\;,
\end{align}
where $\bar{d_i}$ and $\bar{u_i}$ are the means of the data points, $d_i$, and the systematic adjustment parameters, $u_i$, respectively, with $d_i$ again normally distributed and $u_i$ t-distributed, and the independence of $d_i$ and $u_i$, we find
\begin{equation}
    \sigma_{mean} = \frac{\sqrt{\sum_i^N \sigma_{d_i}^2 + v_i \tilde{\nu}/(\tilde{\nu}-2)}}{N}
\label{sigma_phi_1}
\end{equation}
where $\tilde{\nu}=1/2r_{\rm Dist}^2$. We provide in Table~\ref{table_1} the standard deviation on the mean for different numbers of observables with different underlying $r_{\rm Dist}$. It is clear that the standard deviation rises with $r_{\rm Dist}$ and, as expected, reduces with the number of datapoints as $1/\sqrt{N}$ as usual as outliers have less weight. Nonetheless the standard deviation is increased by around 40\% for all $N$ (as the ratio is $N$ independent) by $r=0.408$.

 \subsubsection{The Standard Deviation Of The Fitted Mean}

Now, let's explicitly calculate the expected $\chi^2$ for a given mean, $\varphi$, using the traditional Gaussian formulation of $\chi^2$, i.e. the ``fitted mean'', when the underlying data has t-distributed uncorrelated errors. 
We have as usual
\begin{equation}
    \chi^2 = \sum_i\frac{(d_i-u_i-\varphi)^2}{\sigma_{d_i}^2+v_i}.
    \label{chi2 Blue}
\end{equation}
Expanding out and making use of $\varphi_i = (E[d_i]-E[u_i])$ we find:
\begin{equation}
    E \left[\chi^2\right] = E\left[\sum_i\frac{(d_i-u_i-\varphi)^2}{\sigma_{d_i}^2+v_i} \right] = \sum_i\frac{(\sigma_{d_i}^2+v_i \frac{\tilde{\nu}}{\tilde{\nu}-2})}{\sigma_{d_i}^2+v_i} 
    \label{E_chi2_blue2}
\end{equation}
 If we compare equation (\ref{sigma_phi_1}) with (\ref{E_chi2_blue2}), and note that $E[\chi^2]=\sum_{i}^N E[\chi^2_{i}]$ we can write that the standard deviation of the mean of our data points as (using that $\sigma_{d_i}$ and $v_i$ are constant):
  \begin{equation}
     \sigma_{mean} = \frac{\sqrt{\sum_i^N E[\chi^2_{i}](\sigma^2_{d_i}+v_i)}}{N}
     \label{sigma_mean_blue}
 \end{equation}

 By construction this standard deviation of the fitted mean obtained using the %$\chi^2_{BLUE}$ 
 $\chi^2$ as defined in equation (\ref{chi2 Blue})(i.e. the $\chi^2$ obtained in the Gaussian limit, $r_{\chi^2} \rightarrow 0$) is identical to the standard deviation of the simple mean we evaluated in the last section even in the presence of t-distributed systematics (i.e. $r_{\rm Dist} \neq 0$ or equivalently $\frac{\tilde{\nu}}{\tilde{\nu}-2} \neq 1$). 
 However, we will not expect this to necessarily be true if we change both the relative uncertainty on the systematic error with which the $\chi^2$ is calculated,  $r_{\chi^2}$, and the corresponding true values, $r_{\rm Dist}$, with which the systematic errors are simulated.

 To investigate this, we simulate $n=10 000$ pseudodata samples for different numbers of $N$ datapoints, and in each case calculate the corresponding fitted mean with $r_{\rm Dist} = r_{\chi^2}$ and its standard deviation.
 The results of this analysis are shown in Table~\ref{table_2}.  First we note that the first row of Table~\ref{table_2} is the same as the first row of Table~\ref{table_1}, reflecting that the fitted mean is equivalent to the simple mean in the Gaussian limit ($r_{\chi^2} \rightarrow 0$). Secondly, one of the features of Student's $t$-distributions is that it gives less weight to outliers, and so we would expect the standard deviation of the fitted mean to be lower than the standard deviation of the simple mean as we increase $r_{\chi^2} = r_{\rm Dist}$ for a given $N$, and indeed we observe this comparing Tables~\ref{table_1} and \ref{table_2}. We would expect this difference to grow as $N$ increases, because the sensitivity to outliers reduces.
 This is indeed what we observe, as can be seen by comparing the standard deviations of the fitted means in Table~\ref{table_2} to the standard deviation of the simple mean shown in Table~\ref{table_1}. %, where we show the outcome for the case where $r_{\rm Dist}=r_{\chi^2}$.
 Finally, whilst the final column of Table~\ref{table_1} demonstrates that a non-zero $r_{\rm Dist}$ increases the standard deviation when computed with $r_{\chi^2} = 0$, an interesting question is what happens if you take the correct $r_{\chi^2} = r_{\rm Dist}$ reflecting the error-on-the-error in the data.

 From this analysis, it can be shown empirically that if the underlying uncorrelated systematic errors are distributed with a degree of freedom $\nu=1/2r_{\rm Dist}^2$ and the $\chi^2$ is modeled with a $r_{\chi^2}=r_{\rm Dist}$ then the standard deviation of the fitted mean  is given by: 
 \begin{equation}
     \sigma_{Fit} \approx \frac{\sqrt{\sum_i^N E[\chi^2({r_{\chi^2}={r_{\rm Dist}}})_i](\sigma_i^2+v_i)}}{N}
     \label{sigma_Fit}
 \end{equation}
 where the approximation becomes more precise as $N$ increases.
 This expression tells us that the standard deviation of our fitted mean is a function of the expectation of the $\chi^2$. Therefore, since we know that $E[\chi^2({r_{\chi^2}={r_{\rm Dist}}})_i]$ is an increasing function of $r_{\rm Dist}$ we can say that $\sigma_{Fit}$ will be larger than the Gaussian standard deviation $\sigma_{Gaussian} = \sigma_{r_{\chi^2 \rightarrow 0}} =\sqrt{\sum_i (\sigma_i^2+v_i) }/N$ if $r_{\rm Dist}>0$. Hence, we can say that the error of our fitted mean should be larger than that expected using the Gaussian method of calculation, as shown by the ratio in the final column of Table~\ref{table_2}. This implies the expected value for the tolerance in a PDF fit will be higher than $1$ if the underlying data is not Gaussian in nature, whether one utilises the Gaussian case of $r_{\chi^2 \rightarrow 0}$ \footnote{Note hereafter we always utilise $r=0.001$ or $0.0001$ as a proxy for the Gaussian limit as equation~\ref{logL} becomes ill-defined.}
(Table~\ref{table_1}) as is usual in a PDF fit, or even if one takes a $r_{\chi^2}$ used in the $\chi^2$ calculation that accurately reflects the $r_{\rm Dist}$ of the data (as we saw demonstrated by the ratio in the final column of Table~\ref{table_2}).
 
  \begin{table}%[]
     \begin{center}
         \small
   \begin{tabular}{|c|c|c|c|c|c|c|c|}
    \hline

$r_{\rm Dist}$	&N=2&	N=3&	N=5&	N=10&	N=100&	N=500 & $\frac{\sigma_{r_{\rm Dist}}}{\sigma_{(r_{\rm Dist}=0.001)}}$\\
& & & & & & & N=500\\
\hline
0.001& 0.995 &	 0.819& 	 0.630& 	 0.449& 	 0.142& 	 0.064 & 1.000\\
 0.100&0.991 	& 0.814 &	 0.641 &	 0.452 &	 0.143 &	 0.064 & 1.005 \\
 0.250&1.092 &	 0.884 	& 0.679 	& 0.481 &	 0.152 &	 0.069&1.077 \\ 
 0.300&1.122 &	 0.926 &	 0.705 	& 0.504 &	 0.161 	& 0.071 & 1.108\\
 0.408& 1.417 &	 1.148 &	 0.901 &	 0.637 	& 0.197 &	 0.089&  1.393\\

\hline
    \end{tabular}
     \normalsize
     \caption{Table showing the standard deviation, $\sigma_{mean}$, of the simple mean  as a function of the number of observables, $N$ and the $r_{\rm Dist}$ at which the underlying $u$'s are modeled with. In this example, for each $N$ the value $d_i=20$, and the variances $\sigma_{d_i}^2=v_i=1$. These numbers agree precisely with equation (\ref{sigma_mean_blue}) and hence with the fitted mean case in the Gaussian limit, i.e. $r_{\chi^2} \rightarrow 0$.}%(\ref{sigma_phi}).}
     \label{table_1}
    \end{center}
 \end{table}

  \begin{table}%[]
     \begin{center}
     \small
   \begin{tabular}{|c|c|c|c|c|c|c|c|}
    \hline
$r_{\rm Dist}$	&N=2&	N=3&	N=5&	N=10&	N=100&	N=500 & $\frac{\sigma_{Fit}}{\sigma_{(r_{\rm Dist}=r_{\chi^2}=0.001)}}$\\
& & & & & & & N=500\\
\hline
0.001&0.995&0.819&0.63&0.449&0.142&0.064&1\\
0.1&0.991&0.814&0.641&0.452&0.143&0.064&1.004\\
0.25&1.092&0.883&0.675&0.479&0.15&0.068&1.069\\
0.3&1.122&0.916&0.697&0.493&0.157&0.069&1.087\\
0.408&1.417&1.162&0.809&0.547&0.169&0.076&1.186\\
\hline
    \end{tabular}
    \normalsize
     \caption{Table showing the standard deviation, $\sigma_{Fit}$, of the fitted mean (i.e. with $r_{\rm Dist}=r_{\chi^2}$) as a function of the number of observables, $N$ and the $r_{\rm Dist}$ at which the underlying $u$'s are modeled. The $\chi^2$ used to minimise with respect to the fitted mean is also calculated using a $r_{\chi^2} = r_{\rm Dist}$. In this example, for each $N$ the value $d_i=20$, and the variances $\sigma_{d_i}^2=v_i=1$. These numbers agree closely with equation (\ref{sigma_Fit}).}
     \label{table_2}
    \end{center}
 \end{table}

\subsubsection{Evaluating the $\Delta \chi^2$ variation for a 1$\sigma$ uncertainty} 
\label{section chi^2(varphi + sigma) - chi^2(varphi)}

To evaluate the uncertainty on a given set of parameters of interest, we will typically examine the change in these parameters, after suitable diagonalisation, with a given  $\Delta \chi^2$, i.e. of 1 in the standard Gaussian approach. This may well change now that we have introduced errors--on--errors. 

We will now investigate this, again in the simplified scenario where we are fitting a single parameter, $\varphi$, that corresponds to the mean of our datapoints. We will in particular assess what the variation in the fit quality $\chi^2$ is, when we shift $\varphi$ by the corresponding standard deviation $\sigma_{\rm mean}$.
We start by considering the case where we include no errors--on--errors in our evaluation of the $\chi^2$, i.e. $r_{\chi^2} = 0$ (but $r_{\rm Dist} \geq 0$): 
\begin{equation}\nonumber
    E\left[ \chi^2_{r_{\chi^2}=0}(\varphi + \sigma_{mean}) - \chi^2_{r_{\chi^2}=0}(\varphi)\right] = E\left[ \sum_i\frac{(d_i-u_i-(\varphi +\sigma_{mean}))^2}{\sigma_{d_i}^2+v_i} - \sum_i\frac{(d_i-u_i-\varphi)^2}{\sigma_{d_i}^2+v_i} \right]
\end{equation}
If we assume for simplicity that $\sigma_{d_i} = \sigma_d$ and $v_i=v$ for all $i$, then it can readily be shown that this is equal to
\begin{equation}
E\left[ \chi^2_{r_{\chi^2}=0}(\varphi + \sigma_{mean}) - \chi^2_{r_{\chi^2}=0}(\varphi)\right] =E\left[\chi^2_{r_{\chi^2}=0}(\varphi)\right] = \sum_{i=1}^N \frac{\sigma_{d}^2 + v \frac{\tilde{\nu}}{\tilde{\nu}-2}}{\sigma_{d}^2+v} \;.
\end{equation}
Given we have $\tilde{\nu}=1/2r_{\rm Dist}^2$, we can see that this indeed approaches unity as $r_{\rm Dist} \rightarrow 0$, i.e. as we approach the Gaussian limit, with no errors--on--errors, but is otherwise larger than 1.

We next consider the case where we allow for a non--zero $r_{\chi^2}$, i.e. for  errors--on--errors, in the evaluation of our $\chi^2$. For simplicity, we now assume that $N=1$, i.e. we have one observable and one systematic error. After a little work, and for small $r_{\chi^2}$ we find that:
\begin{equation}
       E \left[ \chi^2_{r_\chi^2}(\varphi+\sigma_{mean})-\chi^2_{r_\chi^2}(\varphi)\right] = E[\chi^2_{r_\chi^2}(\varphi)] - 6 r^2_{\chi^2}\frac{v^2\sigma_{mean}^4}{(v+\sigma_d^2)^4}
       \label{chi2_mean+sigma-chi2_mean}
\end{equation}
 
\begin{center}
\begin{figure}
\hspace{0cm}
\vspace{0cm}

\includegraphics[scale=0.8 ]{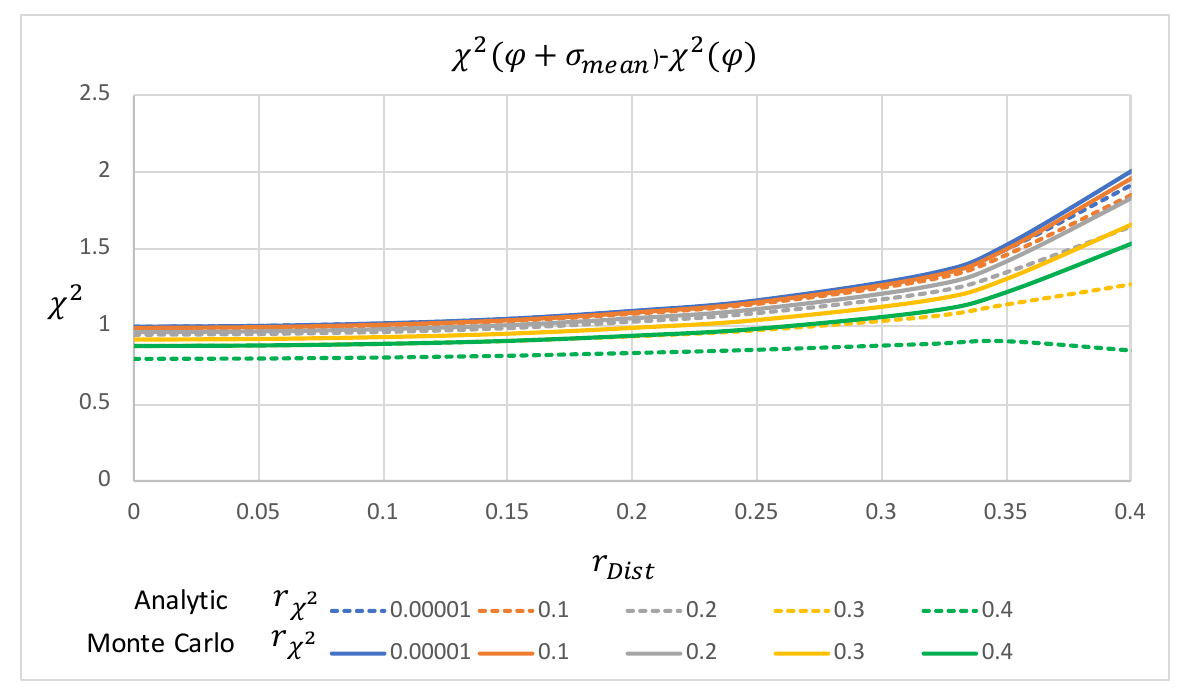}
\vspace{0cm}
\caption{In this figure we show the results for $E[\chi^2(\varphi+\sigma_{mean})]-E[\chi^2(\varphi)]$ using both the analytic approximation in equation (\ref{chi2_mean+sigma-chi2_mean}) and the Monte Carlo for $d$ and $u$ using the full $\chi^2$ calculated using equation (\ref{logL}). In this data we assume that we have one data point (i.e. $N=1$) and $E[d]=20$, $E[u]=0$, $\sigma_D=0.6$ and $v=0.36$.}
\label{Chi2(phi_sigma) minus chi2(phi) Demo}
\end{figure}
\end{center}

In Figure~\ref{Chi2(phi_sigma) minus chi2(phi) Demo} we show how the analytic result for  $E \left[ \chi^2(\varphi+\sigma_{mean})-\chi^2(\varphi)\right]$, given by equation (\ref{chi2_mean+sigma-chi2_mean}), behaves as function of $r_{\chi^2}$ and $r_{\rm Dist}$ and compare it with the numerically calculated Monte Carlo result. In the Monte Carlo the variable $d$ is sampled from a Gaussian distribution and the variable $u$ is sampled from a Student's $t$-distribution with a degree of freedom given by $1/2r^2_{\rm Dist}$. The Monte Carlo then calculates the $\chi^2$ given by equation (\ref{logL}), using equation (\ref{theta_glen}), for each simulated $d$ and $u$ to exactly solve for $\theta(\varphi)$ (with $\varphi = E[d]-E[u]$). In this data we assume that we have one data point (i.e. $N=1$) and $E[d]=20$, $E[u]=0$ (and so $\varphi=20$), $\sigma_d=0.6$ and $v=0.36$.

As you can see the Analytic and full Monte Carlo give similar results in this example for small values of $r_{\chi^2}$ and $r_{\rm Dist}$. Focusing on the full Monte Carlo results, the most noticeable observation is that if $r_{\rm Dist} \ge r_{\chi^2}$, then $E \left[ \chi^2(\varphi+\sigma_{mean})-\chi^2(\varphi)\right] \ge 1$.
 Most PDF analysis is carried out assuming a Gaussian derived $\chi^2$, where $ r_{\chi^2}\rightarrow 0$, and so it is very probable that  $r_{\rm Dist}$ will be greater than $r_{\chi^2}$. Therefore, we need to be careful when describing our errors by defining them as the change in $\varphi$ that causes a change in $\chi^2$ equal to $1$, since this is only applicable in certain scenarios. So, given that it is common practice to extract the error by looking at the scenario where the change in $\chi^2$ is 1, this would mean that the error is potentially being understated. Instead we should be utilising a change in $\chi^2$ greater than 1 to extract the realistic error if the underlying distribution is not Gaussian. This again provides evidence that the tolerances in any PDF fit should be larger than 1 if the underlying data is not distributed in a perfectly Gaussian manner. 
 
 Given non-zero $r_{\rm Dist}$ corresponds to the presence of a specific form of non-Gaussianities in the distribution of the systematic errors, one may wonder how this impacts a Monte Carlo replica approach to PDF fitting, rather than a Hessian one, given these are more able to reflect non-Gaussianities in the PDF parameter space (which is not the same as the data error space). In general the data replicas are still generated by assuming a Gaussian distribution, i.e. $r_{\rm Dist} = 0$, so in this case the Monte Carlo replica approach suffers exactly the same issues as the Hessian. Therefore this generation of the replicas would need to be modified to reflect the underlying non-Gaussian distribution. With this modified in the generation of the replicas, the output uncertainties may increase to account for the larger spread (analogously to the $r_{\rm Dist}>0$, $r_{\chi^2} = 0$ case we investigated in the Hessian approach, e.g. in Table~\ref{table_1}). However, even then the key issue remains that each of the Monte Carlo replicas are themselves fit assuming a Gaussian expression for the $\chi^2$, i.e. with $r_{\chi^2}=0$, therefore the weights assigned to the data distribution remain incorrect and mis-estimation of the uncertainties also remains. Therefore the issues we describe apply in the Monte Carlo replica approach as well as the Hessian case we consider by default throughout our work.

\subsection{Correlated Systematic Errors}\label{corr sys}

Thus far the model that we have been discussing has only described statistical and uncorrelated systematic errors. Therefore, in this section we will investigate how we can extend our model to incorporate %such $100\%$ 
correlated systematic errors~\cite{Reader:2024cbb}.\footnote{Throughout this work where there are more than one t-distributed variable we utilise a product of single variable distributions, one could instead utilise a multivariate t-distribution. Unlike for the Gaussian case, these are not identical. More details are found in \cite{MattThesis}.} In the cases we will ultimately consider in global PDF fits these are frequently more prone to uncertainty in their size and distribution.

\subsubsection{Incorporating t-Distributed Correlated Systematic Errors}\label{model 1}

The treatment of correlated systematic errors in the standard Gaussian framework is now well-established~\cite{Stump:2001gu,Pumplin_2002,Martin_2009}. Let $d_i$ be a set of measurements, where $i=1,2,3,....N$. Let $t_i$ be the true, i.e. theoretical, value of the $i^{th}$ measured quantity. 
In addition to the previous uncorrelated errors (whether statistical or systematic in nature or a combination thereof) $\sigma_i$, there are often also correlated errors, $M$ in number, denoted by $\beta_{i1}, \beta_{i2},........,\beta_{iM}$. Thus the $i^{th}$ measurement can be written as 
\begin{equation}
    d_i = t_i + \sigma_i z_i + \sum_{j=1}^{M} \beta_{ij}r'_{j}
\end{equation}
where $z_i$ and $r'_j$ are independently fluctuating variables. If we assume that each of these fluctuations has a Gaussian distribution $N(0,1)$, 
the probability distribution of the measurement can be written as:
\begin{equation}
    dP = \int \prod_{i=1}^N \frac{e^{-z_i^2/2}}{\sqrt{2 \pi}}dz_i \prod_{j=1}^M\frac{e^{-{r'_j}^2/2}}{\sqrt{2 \pi}}dr'_j \prod_{i=1}^N \delta \left( d_i - t_i - \sigma_i z_i - \sum_{j=1}^{M} \beta_{ij}r'_j\right) d^N d
\end{equation}

Note that $r'_j$ are independent of $i$, and so the errors $\beta_{1j}, \beta_{2j},....,\beta_{Nj}$ are $100\%$ correlated for $N$ data points.
We can then use the $\delta$ function to perform the integral over the $z_i$ and write:
\begin{equation}
    dP = C_1 \int \prod_{i=1}^N e^{-\frac{1}{2}\left(\frac{d_i - t_i  - \sum_{j=1}^{M} \beta_{ij}r'_j}{\sigma_i}\right)^2}dz_i \prod_{j=1}^M e^{-{r'}_j^2/2}dr'_j   d^N d = \int \prod_{j=1}^N dr'_j C_1 e^{-\chi^2_1 / 2} d^N d
    \label{Gaussian Likelihood}
\end{equation}
with 
\begin{equation}
    \chi_1^2 = \sum_{i=1}^N \left( \frac{d_i-t_i-\sum_j \beta_{ij}r'_j}{\sigma_i}\right)^2 + \sum_{j=1}^M {r'}_j^{2} = \sum_{i=1}^N \frac{(d_i-t_i)^2}{\sigma_i^2} - \sum_{j=1}^M 2 B_jr'_j + \sum_{j,j'=1}^M A_{ij} r'_j r'_{j'}
    \label{chi2_1_Matrix}
\end{equation}
where $B_j$ is a vector with $M$ components:
\begin{equation}
    B_j = \sum_{i=1}^N \beta_{ij} (d_i - t_i)/\sigma_i^2,
\end{equation}
and $A_{jj'}$ is a $M \times M$ matrix:
\begin{equation}
    A_{jj'} = \delta_{jj'} + \sum^{N}_{i=1} \beta_{ij}\beta_{ij'}/\sigma_i^2.
\end{equation}

If we now either integrate over $d^Mr'$ in Gaussian integration, or minimise $\chi_1^2$ with respect to $r_i'$ (i.e. profile over them) analytically to obtain the $r'_j = A_{jj'}^{-1} B_j'$ and substitute back into the $\chi^2$ expression\footnote{This latter method is usually easier for a PDF fit as it only requires solving $M$ linear simultaneous equations.}, we obtain:

\begin{equation}
\begin{aligned}
\chi^2 & 
= \sum_{i=1}^N \frac{(d_i-t_i)^2}{\sigma_i^2} - \sum_{j=1}^M \sum_{j'=1}^M B_j(A^{-1})_{j'j} B_{j'}
\end{aligned}
\end{equation}

Now we can generalise this to the case of t-distributed correlated systematic errors, in the manner we have previously outlined in \cite{Reader:2024cbb}~\footnote{One can see also the discussion of systematic uncertainties and errors on errors in \cite{Canonero:2024kzk} and in the recent application~\cite{Canonero:2026dsc}.}. As before, the $i^{th}$ measurement can now be written as:

\begin{equation}\label{eq:tdist_corr_meas}
    d_i = t_i + \sigma_i z_i + \sigma_{u_i} r_{u_i} + u_i + \sum_{j=1}^M (\beta_{ij} r'_{uj} +u'_{ij})
\end{equation}
where the $z_i$ are the Gaussian fluctuations generating the statistical errors, $r_{u_i}$ are our uncorrelated t-distributed fluctuations of the uncorrelated systematic errors, and now $r'_{u_i}$ are the fluctuations driving the $100\%$ correlated t-distributed systematic errors. We have also introduced $u_i$ and $u'_{ij}$, which are the expected systematic offsets associated with each systematic error. Note that in this model $\sigma_{u_i} r_i$ is equal to $\theta_i$ in the model of reference \cite{Cowan:2018lhq}. 

The probability distribution can be written as:
\begin{equation}
\begin{aligned}
    dP = \int \bigg{[} \prod_{i=1}^N \frac{e^{-z_i^2/2}}{\sqrt{2 \pi} }dz_i p_t(r_{u_i}) dr_{u_i} \prod_{i=1}^M \beta_{ij} p_t(r'_{uj}) dr'_{uj}   \\&   
    \hspace{-6cm}\times \delta \left(d_i-t_i- \sigma_i z_i - (\sigma_{u_i} r_{u_i}+u_i) - \sum_{j=1}^M (\beta_{ij} r'_{uj}+u'_{ij})\right) \bigg{]}d^Nd
\end{aligned}
\end{equation}
where now $p_t(r_{u_j})$ and $p_t(r'_{u_j})$ are the standard Student's $t$ probability function:
\begin{equation}
    p_t(x_i) = \frac{\Gamma \left( \frac{\nu_i + 1}{2}\right)}{\sqrt{\nu_i \pi}\Gamma(\nu/2)} \left( 1 + \frac{x_i^2}{\nu_i}\right)^{-\frac{\nu_i+1}{2}}
\end{equation}
where $\nu_i = 1/2r_i^2$ and $r_i$ is the relative error in the $i^{th}$ systematic error.

Proceeding as before for the Gaussian case, we use the delta function to remove the integral with respect to $z_i$:
\begin{equation}
    dP = \int \prod_{j=1}^M dr_{u_j} dr'_{j} C e^{-\chi_1^2 /2} d^N d
\end{equation}
where C is a normalisation constant and $\chi_1^2$ is given by:
\begin{equation}
\begin{aligned}
    \chi_1^2 = & \sum_{i=1}^N \left(\frac{d_i-t_i-(\sigma_{u_i}r_{u_i}-u_i)-\sum_j (\beta_{ij}r'_j-u'_{ij})}{\sigma_i}\right)^2 \\ & - \sum_{i=1}^N 2\log\left[ C_{1_i} \left(1+\frac{r_{u_i}^2}{\nu_i} \right)^{-\frac{\nu_i+1}{2}}\right] 
    -2\sum_j^M  \log \left[ C_{1_j} \left(1+\frac{{r'}_{j}^2}{\nu_j} \right)^{-\frac{\nu_j+1}{2}}\right]
    \label{chi2_1 ru and rj t-Dist 1}    
\end{aligned}
\end{equation}

where $C_1$ is given by 
\begin{equation}
    C_{1_i} = \frac{\Gamma \left( \frac{v_i+1}{2} \right)}{\sqrt{\nu_i \pi} \Gamma(\nu_i/2)}
\end{equation}
We can now drop the $C_1$ parts of the logarithms as these are additive constants to the $\chi^2$, even though they are dependent on the relative error $r$, as was done in \cite{Cowan:2018lhq}, and we obtain:
\begin{equation*}
    \chi_1^2 =  \sum_{i=1}^N \left(\frac{d_i-t_i-(\sigma_{u_i}r_{u_i}+u_i)-\sum_j (\beta_{ij}r'_j+u'_{ij})}{\sigma_i}\right)^2 + \sum_{i=1}^N (\nu_i+1)\log \left(1+\frac{r_{u_i}^2}{\nu_i} \right) 
\end{equation*}
\begin{equation}
    +\sum_j^M  (\nu_j+1)\log   \left(1+\frac{{r'}_{j}^2}{\nu_j} \right)
    \label{chi2_1 ru and rj t-Dist no constant}
\end{equation}
Now if we make the assumption that each variate $r'_j$ has one associated systematic offset, $\tilde{u}'_j$, such that $u'_{ij} = \beta_{ij}\tilde{u}_j$, and we make the change of variables:
\begin{align}
    \tilde{r}_{u_i} = r_{u_i} + \tilde{u}_i \hspace{0.5cm} \tilde{u}_i=\frac{u_i}{\sigma_{u_i}}  \\
    \tilde{r}'_{j} = r'_{j} + \tilde{u}'_j \hspace{0.5cm} \tilde{u}'_j=\frac{u'_{ij}}{\beta_{ij}} 
\end{align}
then we can simply rewrite equation (\ref{chi2_1 ru and rj t-Dist no constant}) as:
\begin{equation}
\begin{aligned}
    \chi_1^2 = & \sum_{i=1}^N \left(\frac{d_i-t_i-\sigma_{u_i}\tilde{r}_{u_i}-\sum_j \beta_{ij}\tilde{r}'_j}{\sigma_i}\right)^2 \\ &
   + \sum_{i=1}^N (\nu_i+1)\log \left(1+\frac{(\tilde{r}_{u_i}-\tilde{u}_i)^2}{\nu_i} \right) +\sum_j^M  (\nu_j+1)\log   \left(1+\frac{{(\tilde{r}'}_{j}-\tilde{u}_j)^2}{\nu_j} \right)
    \label{chi2_1 ru and rj t-Dist 1}    
\end{aligned}
\end{equation}
Note if we set $\beta_{ij} = 0$ we recover the case of no correlated systematic errors, similarly taking the limit where the relative error on the error goes to zero, 
we recover the standard Gaussian case.

We now minimise the $\chi_1^2$ in equation (\ref{chi2_1 ru and rj t-Dist no constant}) with respect to $r_{u_i}$ (i.e. profile over it)
and we obtain $N$ cubic equations, one for each of the $r_{u_i}$:
\begin{equation}
\begin{split}
    r_{u_i}^3 \frac{\sigma_{u_i}^2}{\sigma_i^2}\frac{1}{\nu_i}& -\frac{r_{u_i}^2}{\nu_i}(d_i-t_i-u_i-\sum_j \beta_j (r'_{j}+u'_{ij}))\frac{\sigma_{u_i}}{\sigma_i^2} + r_u \left(\frac{\sigma_{u_i}^2}{\sigma_i^2} + \frac{\nu_i+1}{\nu_i}\right) 
\\ & - \frac{(d_i-t_i-u_i-\sum_j \beta_j (r'_{j}+u'_{ij}))\sigma_{u_i}}{\sigma_i^2}=0
    \label{cubic solution for r_u_i_a}
\end{split}
\end{equation}
This equation can be solved analytically, once $r'_j$ are known.

Finally, in order to obtain the $r'_j$, we need to profile with respect to $r'_j$. This will itself result in a further $M$ cubic equations.
If we take the derivative of equation (\ref{chi2_1 ru and rj t-Dist 1}) we obtain the following
cubic form for each $r'{_j}$: 
\begin{equation}
    \sum_{i=1}^N \frac{\beta_{ij}^2}{\nu_j\sigma_i^2} (r'{_j})^3 + \frac{\alpha}{\nu_j} (r'{_j})^2 + \left(\left(\sum_{i=1}^N \frac{\beta_{ij}^2}{\sigma_i^2}\right)+ \frac{\nu_j+1}{\nu_j}\right) r'{_j} + \alpha = 0
    \label{profiled r' cubic}
\end{equation}
where $\alpha(r'_j)$ is given by:
\begin{equation}
    \alpha(r'_j) = -\sum_{i=1}^N \frac{(d_i-t_i-(\sigma_{u_i}r_{u_i}+u_i)-(\sum_{j \neq j'}^M \beta_{ij}r'_j + \sum_{j}^M u_{ij}))\beta_{ij'}}{\sigma_i^2}.
\end{equation}

So, now we have $M$ simultaneous equations for $r'_j$ and $N$ simultaneous equations for $r_{u_i}$. In particular we note that each $r'_j$ is dependent on all the other $r'_k$. Unfortunately, this series of simultaneous equations can not be solved analytically and requires numerical solution, which can be a relatively slow process, especially if the relative error, $r_i=1/\sqrt{2\nu_i}$, deviates above $0.1$.

However, let's take another look at equation (\ref{profiled r' cubic}).
If we now let $\Delta_j^2 = \frac{1}{\nu_j} {r'_j}^2 $, then we obtain the following $M$ linear simultaneous equations:
\begin{equation}
     \left(\left(\sum_{i=1}^N \frac{\beta_{ij}^2}{\sigma_i^2}\right)+ \frac{\nu_j+1}{\nu_j}\frac{1}{1+\Delta_j^2}\right) r'{_j} =-\alpha(r'_j)
     \label{r' linear equation}
\end{equation}

This allows an approximate iterative solution\footnote{Some applications of this have been performed in \cite{Reader:2024cbb,Canonero:2024kzk,Canonero:2026ndq}}; we solve for $r'_j$ using the linear equation approximation \footnote{For convenience our initial guess can be zero for all $r_j'$, however if we are carrying out multiple calculations of $\chi^2$ for various values of the relative error, $r_i$ we may in fact use the $r'_j$ obtained using a lower relative error to improve the performance of the iterative method for a higher $r_i$.}, then use the cubic equation to exactly solve for the $r_u$ and recalculate the $\Delta_i^2$ using the new $r'_j$. We then re-solve the linear equations with our latest values of $\Delta_j^2$ to obtain our latest value of $r'_j$ and continue to repeat the process. 

This iterative procedure generally exhibits % seems to exhibit 
extremely fast convergence (within 20 iterations for the scenarios where all the relative errors for both the correlated and uncorrelated systematic errors are set to be $r = 0.4$). This approach to solving the cubic equations is therefore important for global PDF fit applications, where these must be solved repeatedly at each stage of the fit.

\subsubsection{How Does This Model Behave?}\label{model 1 behave}

We shall now consider the case of only statistical and correlated systematic errors for simplicity. That is, let's consider the case of $N$ observables each with a Gaussian statistical error and $M$ t-distributed correlated systematic errors, we exclude the uncorrelated t-distributed errors for simplicity, i.e. we drop the $\sigma_{u_i}r_{u_i}$ term from equation~\ref{eq:tdist_corr_meas} and all subsequent expressions.

In the case where the $r_{\chi^2}$ used to calculate the $\chi^2$ is equal to the $r_{\rm Dist}$ used to create the underlying systematic error distributions (i.e $r_{\chi^2}=r_{\rm Dist}$), and $\sigma_i = \beta_{ij} =1 $, we obtain the data shown in Table~\ref{Corr_syst_table} where we have utilised the iterative method described in equation \ref{r' linear equation} to minimise equation \ref{chi2_1 ru and rj t-Dist 1} with respect to $r_j'$. This table shows how the expectation of the $\chi^2$, $E[\chi^2]$, 
the standard deviation of the simple mean, $\sigma_{\varphi_{Mean}}$ (which is equivalent in the Gaussian limit to the fitted mean, i.e. $\sigma_{\varphi_{Mean}} = \sigma_{\varphi_{FIT}}(r_{\chi^2} =0.001)$), and the standard deviation of the fitted mean, $\sigma_{\varphi_{FIT}}$, behave as function of $r=r_{\chi^2}=r_{\rm Dist}$, and the number of observables, $N$ (set equal to the number of correlated systematic errors, $M$ here for simplicity). For all the correlated systematic errors, we take $r = 0.001$, $0.25$ and $0.40824829$, corresponding to $\nu = 500000$, $8$ and $3$ respectively. The behaviour is very similar to what we saw for the model that only included statistical and uncorrelated systematic errors which we discussed earlier, in that the expectation and variance increase as a function of $r$, but the standard deviation of the simple mean grows more quickly than the standard deviation of the fitted mean as $r$ increases, so we observe $\dfrac{\sigma_{\phi_{\mathrm{FIT}}}}{\sigma_{\phi_{\mathrm{MEAN}}}}<1$. The ratio, $\sigma_{\varphi_{Fit}}/\sigma_{\varphi_{Fit}}(r=r_\chi^2=r_{\rm Dist}=0.0001)$, shown in the last column of Table~\ref{Corr_syst_table}, increases to about $1.5$ in all cases compared to $1.2$ in the uncorrelated systematic error case (see Table~\ref{table_2}).

\begin{table}[ht]
\centering
{\fontsize{8pt}{10pt}\selectfont
\begin{tabular}{c c c c c }
\hline
$N=M$ & $r$ & $E[\chi^2]$ 
& $\dfrac{\sigma_{\phi_{\mathrm{FIT}}}}{\sigma_{\phi_{\mathrm{MEAN}}}}$
& $\dfrac{\sigma_{\phi_{\mathrm{FIT}}}}
{\sigma_{\phi_{\mathrm{FIT}}}(r_{\mathrm{dst}}=r_{\chi^2}=0.001)}$ \\
\hline
2  & 0.001      & 1.999  & 1.000 & 1.000 \\
2  & 0.25       & 2.288  & 1.005 & 1.132 \\
2  & 0.408      & 2.876  & 0.925 & 1.472 \\
\hline
5  & 0.001      & 4.999  & 1.000 & 1.000 \\
5  & 0.25       & 5.427  & 1.000 & 1.150 \\
5  & 0.408      & 6.536  & 0.922 & 1.541 \\
\hline
10 & 0.001      & 9.997  & 1.000 & 1.000 \\
10 & 0.25       & 10.378 & 0.991 & 1.146 \\
10 & 0.408      & 11.912 & 0.874 & 1.488 \\
\hline
\end{tabular}}
    \caption{Table showing how the expectation of the $\chi^2$, the standard deviation of the simple mean and the standard deviation of the fitted mean behave as function of $r=r_{\rm Dist} = r_{\chi^2}$ and the number of observables, $N$ (set equal for simplicity here to the number of correlated systematic errors, $M$).}
    \label{Corr_syst_table}
\end{table}

In Table~\ref{Corr_syst_table chi2+sigma} we show the behaviour of $E[\chi^2(\varphi_{FIT}+\sigma_{\varphi_{FIT}})-\chi^2(\varphi_{FIT})]$ where again we have used the same assumptions as were used to generate Table~\ref{Corr_syst_table}, including setting $r=r_{\chi^2}=r_{\rm Dist}$. As can be seen the only time that $E[\chi^2(\varphi_{FIT}+\sigma_{\varphi_{FIT}})-\chi^2(\varphi_{FIT})]=1$, within Monte Carlo noise (10,000 paths were run), is in the case where we are in the Gaussian limit for the calculation of $\chi^2$ and when the underlying distribution is exactly Gaussian. In all other cases we see a significant increase in the value above $1$. This again demonstrates that assuming $E[\chi^2(\varphi_{FIT}+\sigma_{\varphi_{FIT}})-\chi^2(\varphi_{FIT})]=1$ when calculating the errors in PDFs is potentially too aggressive, and in fact a larger tolerance should be used.  Moreover this effect is larger for greater numbers of datapoints and greater numbers of correlated systematics, which are increasingly the case for PDF fits to experimental data.

We note also here that in principle, an insufficiently flexible parameterisation could contribute to poor fit qualities, and either underestimated or overestimated uncertainties. However this has been extensively studied in MSHT~\cite{Bailey:2020ooq, Thorne:2019mpt, Harland-Lang:2024khm, Harland-Lang:2024ymv, Martin:2012bt, Thorne:2022abv}, including via closure testing to demonstrate this is not the case.

\begin{table}[ht]
\centering
{\fontsize{8pt}{10pt}\selectfont
\begin{tabular}{crrrr}
\hline
$N=M$ & $r$ &
$E[\chi^2_{\rm fitted\ mean}]$ &
$E[\chi^2_{\rm fitted\ mean}+\sigma_{\rm fitted}]$ &
\makecell{$E[\chi^2_{\rm fitted\ mean}+\sigma_{\rm fitted}]$ \\ -
$E[\chi^2_{\rm fitted\ mean}]$} \\
 \\
\hline
2  & 0.001      & 2.049 & 3.082 & 1.032 \\
2  & 0.25       & 2.290 & 3.395 & 1.106 \\
2  & 0.408      & 2.944 & 4.625 & 1.681 \\
5  & 0.001      & 4.991 & 5.980 & 0.990 \\
5  & 0.25       & 5.400 & 6.718 & 1.318 \\
5  & 0.408      & 6.590 & 8.626 & 2.036 \\
10 & 0.001      & 10.037 & 11.028 & 0.991 \\
10 & 0.25       & 10.421 & 11.793 & 1.373 \\
10 & 0.408      & 12.047 & 14.224 & 2.177 \\
\hline
\end{tabular}}
    \caption{Table showing how $E[\chi^2(\varphi_{FIT}+\sigma_{\varphi_{FIT}})-\chi^2(\varphi_{FIT})]$ behaves as function of $r=r_{\rm Dist} = r_{\chi^2}$ and the number of observables, $N$ (set equal for simplicity here to the number of correlated systematic errors, $M$). Also note that the Monte Carlo used to generate these simulations used $10,000$ paths, which gave sufficient noise such that the cases of $r=0.0001$ were not exactly $1$. If more runs are carried out these values converge to $1$.} 
    \label{Corr_syst_table chi2+sigma}
\end{table}

\vspace{0.5cm}

We will now consider the expectation and variance of this model for (a) 2 variables each with 1 correlated systematic error, and (b) 5 variables each with 5 correlated systematic errors to demonstrate the computation and implications of this model. 
We therefore will want to calculate the following expectation of the $\chi^2$, as well as its variance:
\begin{equation}
    E[\chi^2] = E\left[\sum_{i=1}^N \frac{(d_i-t_i-\sum^M \beta_{ij} r'_j)^2}{\sigma_{i}^2}\right] + E\left[\sum_{j=1}^M (\nu+1)\log\left[ 1+\frac{1}{\nu} {(r'_j-u_j)}^2\right]\right]
    \label{Exp_chi2}
\end{equation}

\noindent
\underline{(a) 2 Variables Each With 1 Correlated Systematic Error}

\vspace{0.25cm}
Let's begin by considering the case of $2$ observables $d_1$ and $d_2$, with expected values $\phi_1$ and $\phi_2$. Both observables have one correlated systematic error $\beta_{11}$ and $\beta_{12}$. Therefore, we only have 1 $r'$ and associated $u$, so the expressions are sufficiently short that we can present them analytically using equation~\ref{r' linear equation}:

\begin{equation}
\begin{aligned}
    r' = - \frac{\frac{(d_1-\phi_1)\beta_{11}}{\sigma_{d_1}^2} + \frac{(d_2 -\phi_2)\beta_{21}}{\sigma_{d_2}^2} + u}{\frac{\beta_{11}^2}{\sigma_{d_1}^2}+\frac{\beta_{21}^2}{\sigma_{d_2}^2} + 1} 
    = - \frac{(d_1-\phi_1)\beta_{11}\sigma_{d_2}^2 + (d_2 -\phi_2)\beta_{21}\sigma_{d_1}^2 + u\sigma_{d_1}^2\sigma_{d_2}^2}{\beta_{11}^2+\beta_{21}^2 + \sigma_{d_1}^2\sigma_{d_2}^2}
\end{aligned}
\label{r' linear 2var 1sys}
\end{equation}

So let's calculate the $E[\chi^2]$. Using $\log(1+x) = x - \frac{x^2}{2} + \frac{x^3}{3} - \frac{x^4}{4}+.....$, we can write that:
\begin{equation*}
    E[\chi^2] =  E\left[\frac{(d_1-\phi_1- \beta_{11} r')^2 }{\sigma_{d_1}^2} \right] 
     + E\left[\frac{(d_2-\phi_2- \beta_{21} r')^2 }{\sigma_{d_2}^2} \right]
     \end{equation*}
     \begin{equation}
     +E\left[(\nu_{\chi^2}+1)\left[ \frac{{(r'-u)}^2}{\nu_{\chi^2}} - \frac{{(r'-u)}^4}{2\nu_{\chi^2}^2} + ...\right]\right]
\end{equation}
where we have defined $\nu_{\chi^2}=1/2r_{\chi^2}^2$ to be the degree of freedom that we calculate the $\chi^2$ with, and define the $\nu=1/2r^2_{\rm Dist}$ to be the degree of freedom of the t-distributed $u$'s.

Given that $E[d_1-\phi_1] = 0$, $E[d_2-\phi_2] = 0$, $E[u]=0$, and since $d_i$ is Gaussian, $E[d_i^2] = E[d_i]^2+\sigma_{d_i}^2$, and using the fact that the variance of a standard Student-$t$ random variable $u$ with $\nu$ degrees of freedom is $E[u^2]=\frac{\nu}{\nu-2}$, we can write: 

\begin{equation}
\begin{aligned}
    E[\chi^2] \approx & \frac{\sigma_{d_1}^2 + \beta_{11}^2\frac{\frac{\beta_{11}^2}{\sigma_{d_1}^2}  + \frac{\beta_{21}^2} {\sigma_{d_2}^2}+ \frac{\nu}{\nu-2}}{\left( \frac{\beta_{11}^2}{\sigma_{d_1}^2}+\frac{\beta_{21}^2}{\sigma_{d_2}^2} + 1\right)^2} -2\frac{\beta_{11}^2}{\frac{\beta_{11}^2}{\sigma_{d_1}^2}+\frac{\beta_{21}^2}{\sigma_{d_2}^2} + 1}}{\sigma_{d_1}^2}+
    \frac{\sigma_{d_2}^2 + \beta_{21}^2\frac{\frac{\beta_{11}^2}{\sigma_{d_1}^2}  + \frac{\beta_{21}^2} {\sigma_{d_2}^2}+ \frac{\nu}{\nu-2}}{\left( \frac{\beta_{21}^2}{\sigma_{d_1}^2}+\frac{\beta_{21}^2}{\sigma_{d_2}^2} + 1\right)^2} -2\frac{\beta_{21}^2}{\frac{\beta_{11}^2}{\sigma_{d_1}^2}+\frac{\beta_{21}^2}{\sigma_{d_2}^2} + 1}}{\sigma_{d_2}^2} \\
    & + \frac{\nu_{\chi^2}+1}{\nu_{\chi^2}} \left(\frac{\frac{\beta_{11}^2}{\sigma_{d_1}^2}  + \frac{\beta_{21}^2} {\sigma_{d_2}^2}+ \frac{\nu}{\nu-2}}{\left( \frac{\beta_{11}^2}{\sigma_{d_1}^2}+\frac{\beta_{21}^2}{\sigma_{d_2}^2} + 1\right)^2} -2\frac{\frac{\nu}{\nu-2}}{\frac{\beta_{11}^2}{\sigma_{d_1}^2}+\frac{\beta_{21}^2}{\sigma_{d_2}^2} + 1} + \frac{\nu}{\nu-2}  \right) \\
    & - \frac{3(\nu_{\chi^2}+1)}{2\nu_{\chi^2}^2} \left(\frac{\frac{\beta_{11}^2}{\sigma_{d_1}^2}  + \frac{\beta_{21}^2} {\sigma_{d_2}^2}+ \frac{\nu}{\nu-2}}{\left( \frac{\beta_{11}^2}{\sigma_{d_1}^2}+\frac{\beta_{21}^2}{\sigma_{d_2}^2} + 1\right)^2} -2\frac{\frac{\nu}{\nu-2}}{\frac{\beta_{11}^2}{\sigma_{d_1}^2}+\frac{\beta_{21}^2}{\sigma_{d_2}^2} + 1} + \frac{\nu}{\nu-2}  \right)^2
    \label{Approx_1}
\end{aligned}
\end{equation}
Note that if $d_2 = \sigma_{d_2}=\beta_{21}=0$, then this reduces to the same equation we had for $E[\chi^2]$ that we had before in equation (\ref{E_chi2}).

If on the other hand we consider our current setup and let $\beta_{11} = \beta_{21} = \sigma_{d_1} = \sigma_{d_2}=1$ and $r_\chi^2=r_{\rm Dist}=r$, inferring $\nu=\nu_{\chi^2}=1/2r^2$, and note to first order that $\nu/(\nu-2)\approx 1 + 4r^2$ (as in equation~\ref{eq:nuovernm2_exp}), we can write this as: 
\begin{equation}
    E[\chi^2] = 2+ \frac{8}{3}r^2 + O[r^4]
    \label{Approx_2}
\end{equation}

We can now compare the expectation of equation~\ref{Approx_1} with the expectation of $\chi^2$ obtained using Monte Carlo simulation. This is shown in Table~\ref{Expected chi^2 }, where `A' is the approximation of $E[\chi^2]$ given by equation~\ref{Approx_1}, and `B' is the $E[\chi^2]$ calculated using Monte Carlo Simulation, where the $\chi^2$ is defined by equation ~\ref{chi2_1 ru and rj t-Dist 1} 
and is minimised with respect to $r'_1$ using an analytic solution for equation~\ref{profiled r' cubic}, since we only have one correlated systematic error and so only one $r'_1$. 
In Table~\ref{Expected chi^2 } we show how the $E[\chi^2]$ varies as a function of both the $r$ used to calculate the $\chi^2$, $r_{\chi^2}$, and that used to determine the degree of freedom of the Student's $t$-distribution, $r_{\rm Dist}$, used to determine the distribution of the systematic errors. 
We find the expected result of a $E[\chi^2]=2$ for 2 datapoints in the Gaussian ($r_{\rm Dist} = r_{\chi^2} = 0.00001$) case, this then increases with $r_{\rm Dist}$ at fixed $r_{\chi^2}$ as outliers are more likely for the t-distribution. Then as $r_{\chi^2}$ increases these outliers are weighted less and the expectation reduces, though remains notably larger than 2 when $r_{\rm Dist}$ is larger. Furthermore, we find that the linear iterative approximate solution works well when $r_{\chi^2}$ and $r_{\rm Dist}$ are small.

In Table~\ref{Expected std} we investigate the expected standard deviation of the $\chi^2$, again as a function of $r_{\rm Dist}$ of the distribution and the $r_{\chi^2}$ used to calculate the $\chi^2$. To calculate this we have used the 
%\RST{sentence not finished - added what I think is correct.} 
Monte Carlo to simulate equation ~\ref{chi2_1 ru and rj t-Dist 1}.   
whilst solving for the $r'_1$ analytically.
We observe that for the case with $r_{\rm Dist}=r_{\chi^2}=0.0001$, where both the underlying distribution is Gaussian and the $\chi^2$ is calculated using the Gaussian limit, we find the standard deviation of $\chi^2$ to be approximately $2$ as expected for 2 data points ($\sqrt{2N}$).  
As we saw for the uncorrelated case, as we increase the relative error of the underlying distribution ($r_{\rm Dist}$) the standard deviation of the $\chi^2$ increases in all cases. Again in a similar manner to the uncorrelated error scenario, as we increase the relative error, $r_{\chi^2}$, used to calculate the $\chi^2$,the standard deviation drops, but not fast enough to compensate the effects of increasing $r_{\rm Dist}$, so that when $r_{\rm Dist}=r_\chi^2=r$ the standard deviation remains a growing function of $r$. %for this particular setup. 

\begin{table}[ht]
\centering
\renewcommand{\arraystretch}{1.25}
\begin{tabular}{cc|ccccc}
\hline
\multirow{2}{*}{$r_{\chi^2}$}
& \multirow{2}{*}{Table}
& \multicolumn{5}{c}{$r_{\rm Dist}$} \\
\cline{3-7}
& & $0.00001$ & $0.1$ & $0.2$ & $0.3$ & $0.4$ \\
\hline

\multirow{2}{*}{$0.00001$}
& A (\ref{Approx_1}) & 2.0000 & 2.0278 & 2.1270 & 2.3750 & 3.1852 \\
& B (\ref{Exp_chi2}) & 1.9995 & 2.0295 & 2.1212 & 2.3671 & 3.1033 \\

\hline

\multirow{2}{*}{$0.2$}
& A (\ref{Approx_1}) & 1.9957 & 2.0217 & 2.1139 & 2.3394 & 3.0267 \\
& B (\ref{Exp_chi2}) & 2.0038 & 2.0229 & 2.1172 & 2.3133 & 2.7205 \\
\hline

\multirow{2}{*}{$0.4$}
& A (\ref{Approx_1}) & 1.9317 & 1.9496 & 2.0097 & 2.1359 & 2.3067 \\
& B (\ref{Exp_chi2}) & 2.0356 & 2.0392 & 2.1034 & 2.2493 & 2.5057 \\
\hline

\end{tabular}
\caption{The Expected $\chi^2$ as a function of the distribution $r$, $r_{\rm Dist}$, and the $r$ used to calculate the $\chi^2$, $r_{\chi^2}$. In rows A we show the expectation as obtained using equation (\ref{Approx_1}).
 For rows labelled B, the Expected $\chi^2$ has been calculated using Monte Carlo, where the $r'$ have been calculated analytically using equation (\ref{profiled r' cubic}). 
In both cases we assume that we have two observables each with a statistical error equal to 1 and a correlated systematic error equal to 1.}
\label{Expected chi^2 }
\end{table}

\begin{table}[ht]
\centering
\begin{tabular}{cc|ccccc}
\hline
$r_{\chi^2}$ & & 
\multicolumn{5}{c}{$r_{\rm Dist}$} \\
\cline{3-7}
& & 0.00001 & 0.1 & 0.2 & 0.3 & 0.4 \\
\hline
\multirow{1}{*}{0.00001}
& & 1.9934 & 2.0381 & 2.2345 & 3.0001 & 12.3349 \\

\hline
\multirow{1}{*}{0.2}
&   & 1.9547 & 1.9921 & 2.1210 & 2.5280 & 3.5843 \\

\hline
\multirow{1}{*}{0.4}
&  & 1.8691 & 1.8942 & 1.9712 & 2.1584 & 2.5578 \\

\hline
\end{tabular}
\caption{The Standard Deviation of the $\chi^2$ as a function of the distribution $r$, $r_{\rm Dist}$, and the $r$ used to calculate the $\chi^2$, $r_{\chi^2}$. This standard deviation has been calculated using a Monte Carlo to simulate equation \ref{Exp_chi2}, whilst solving minimising the $r'_1$ analytically.}
\label{Expected std}
\end{table}

\vspace{0.5cm}

\noindent
\underline{(b) 5 Variables and 5 Correlated Systematic Errors}
\label{2variables2sys}

\vspace{0.25cm}

We can extend this analysis not only to more variables, but also to multiple correlated systematic errors per variable. So let's consider the case case of 5 observables each with 1 statistical error and 5 perfectly correlated systematic errors.
The first complexity we face compared to the previous example, is that we now profile over 5 $r'_j$ and so we will need to solve 5 simultaneous cubic equations. However, we can efficiently solve for $r'_j$ ($j=1,..., 5$) using the iterative method described by equation (\ref{r' linear equation}).

We therefore use the Monte Carlo approach to calculate the Expectation of $\chi^2$ using equation (\ref{Exp_chi2}), whilst minimising with respect to $r'_j$ using equation (\ref{r' linear equation}). To do this for each path $m$ we sample $d_{1m}$, ...,  $d_{5m}$ from uncorrelated Gaussian distributions with mean $\phi_1$, ..., $\phi_5$ and standard deviations $\sigma_{d_1}$, ..., $\sigma_{d_5}$, and we sample each $u_{1m}$, ..., $u_{5m}$ from five independent Student's $t$-distributions with degree of freedom $\nu$, whilst simultaneously solving for $r'_{1m}$, ..., $r'_{5m}$. We show the expectation and standard deviation of the $\chi^2$, as before as a function of the $r_{\rm Dist}$ and $r_{\chi^2}$, in Table~\ref{Expectation and Variance_MonteCarlo_solver}. Note that in this analysis we have used $\beta_{ij} = \sigma_{d_i} = 1$. Note also that we have sampled the $u_i$ from $5$ independent Student's $t$-distributions in the Monte Carlo, not from a multivariate Student's $t$-distribution with zero correlation between the $u_i$, which is consistent with how the $\chi^2$ has been calculated\footnote{This means we construct our multivariate distribution via the product of uni-variate distributions rather than from one true multivariate distribution. In the Gaussian framework these two approaches yield the same result, however this is not true for Student's $t$-distributions.} 

 We observe a very similar functionality to both $r_{\rm Dist}$ and $r_{\chi^2}$
as we have seen in the earlier examples, namely that the $E[\chi^2]$ and $\sqrt{VAR[\chi^2]}$ increase strongly with respect to $r_{\rm Dist}$, and less so as a function of $r_{\chi^2}$, with the rate of increase decreasing if $r_{\rm Dist}$ and $r_{\chi^2}$ are raised simultaneously. 

\begin{table}[htbp]
\centering
\renewcommand{\arraystretch}{1.25}
\begin{tabular}{cc|ccccc}
\hline
$r_{\chi^2}$ & & \multicolumn{5}{c}{$r_{\rm Dist}$} \\
\cline{3-7}
& & $0.00001$ & $0.1$ & $0.20412$ & $0.31613$ & $0.40815$ \\
\hline

\multirow{2}{*}{$0.00001$}
& Expectation
& 5.004 & 5.037 & 5.120 & 5.654 & 6.754 \\
& Standard Deviation
& 3.165 & 3.214 & 3.316 & 3.985 & 8.146 \\
\hline

\multirow{2}{*}{$0.20412$}
& Expectation
& 5.073 & 5.093 & 5.253 & 5.697 & 6.669 \\
& Standard Deviation
& 3.197 & 3.211 & 3.344 & 3.889 & 6.280 \\
\hline

\multirow{2}{*}{$0.40815$}
& Expectation
& 5.230 & 5.243 & 5.425 & 5.866 & 6.749 \\
& Standard Deviation
& 3.253 & 3.258 & 3.406 & 3.899 & 5.275 \\
\hline

\end{tabular}
\caption{The expectation and standard deviation of $\chi^2$ for the case of 5 observables each with a statistical error and 5 correlated systematic errors, as a function of the distribution $r$, $r_{\rm Dist}$, and the $r$ used to calculate the $\chi^2$, $r_{\chi^2}$, computed using the iterative method to solve the full simultaneous cubic equations. We take the statistical and correlated systematic errors to all be equal to 1.}
\label{Expectation and Variance_MonteCarlo_solver}
\end{table}

As discussed in section \ref{section chi^2(varphi + sigma) - chi^2(varphi)}, it is useful to understand how the $\chi^2$ changes as one goes away from the fitted mean by one standard deviation, as this difference is a key component in constructing the errors in PDFs. In Table~\ref{E[chi^2(mean+sigma)-chi^2(mean)]_MonteCarlo_solver} we have investigated this for our example of 5 observables each with 5 correlated systematic errors. We show how $E[\chi^2(\varphi_{Fit}+\sigma_{Fit})]-E[\chi^2(\varphi_{Fit})]$ behaves as a function of the relative error, $r_{\rm Dist}$, used to create the distribution for $u_i$ and as a function of the value of the relative error, $r_{\chi^2}$, used to calculate the $\chi^2$. As can be seen $E[\chi^2(\varphi_{Fit}+\sigma_{Fit})]-E[\chi^2(\varphi_{Fit})]$ is only 1 within Monte Carlo Noise for the case where $r_{\rm Dist}=r_{\chi^2}=0.0001$, and is larger in all the other scenarios tested. This would clearly suggest again that using  $E[\chi^2(\varphi_{Fit}+\sigma_{Fit})]-E[\chi^2(\varphi_{Fit})]=1$ to generate the errors is only valid in the Gaussian world, and any deviation from this requires tolerances larger than $1$.

\begin{table}[htbp]
\centering
\renewcommand{\arraystretch}{1.25}
\begin{tabular}{cc|ccccc}
\hline
$r_{\chi^2}$ & & \multicolumn{5}{c}{$r_{\rm Dist}$} \\
\cline{3-7}
& & $0.0001$ & $0.1$ & $0.2$ & $0.3$ & $0.4$ \\
\hline

\multirow{1}{*}{$0.0001$}
& Expectation
& 1.0195 & 1.0532 & 1.2418 & 1.4806 & 2.2487 \\
\hline

\multirow{1}{*}{$0.2$}
& Expectation
& 1.0410 & 1.0778 & 1.1903 & 1.5673 & 2.2420 \\
\hline

\multirow{1}{*}{$0.4$}
& Expectation
& 1.1108 & 1.1248 & 1.2354 & 1.5142 & 2.0357 \\
\hline

\end{tabular}
\caption{The change in the expected $\chi^2$ as one moves one standard deviation from the fitted mean, i.e. $E[\chi^2(\varphi_{Fit}+\sigma_{Fit})]-E[\chi^2(\varphi_{Fit})]$, where $\varphi_{Fit}$ is the fitted mean and $\sigma_{Fit}$ is the standard deviation of the fitted mean. This is shown as a function of the distribution $r$, $r_{\rm Dist}$, and the $r$ used to calculate the $\chi^2$, $r_{\chi^2}$, for the case of 5 observables each with a statistical error and 5 correlated systematic errors. Exactly the same assumptions have been used to generate this table as have been used to generate Table~\ref{Expectation and Variance_MonteCarlo_solver}. All of the statistical and correlated systematic errors have been taken to be equal to 1.}
\label{E[chi^2(mean+sigma)-chi^2(mean)]_MonteCarlo_solver}
\end{table}

\subsection{Asymmetric Errors}

\subsubsection{Introduction}
In much of the experimental data included in a global PDF fit, including that which we examine in Section~\ref{sec:results}, some of the systematic errors are presented in an asymmetric format. That is, the ``up'' error may have a different magnitude to the ``down'' error. The standard approach is to symmetrise the errors. However, this is ambiguous as it could imply using the size of the largest/smallest ``up'' or ``down'' error and using this as the magnitude of the symmetric error, or taking the average of the ``up'' and ``down'' error, and using this as the symmetrised error. In some, but not all analyses, the experimental data is also adjusted to account for this asymmetry by shifting its central value. Therefore, at this juncture we shall explore briefly whether a more sophisticated and consistent approach can be used to account for these asymmetric errors.

In this section we shall, firstly, investigate the simplest case of error symmetrisation, which is commonly used in PDF fitting processes. Once we have explored this simple case, we shall then explore using the simple case of a shifted Gaussian, and then very briefly mention some more elaborate 
approaches, the details of which will be deferred to the Appendix and further information can be found in~\cite{MattThesis}. In order to assess the impact of our choices, we will consider the $t \bar{t}$ data produced by the ATLAS collaboration \cite{ATLASttbar}, which contains significantly asymmetric errors, and investigate the behaviour of the $\chi^2$ for each of these different models.

. 

\subsubsection{Simplest Case - Symmetrisation}
\label{MSHT20 symmetrization section}
Let's assume that we have a data point $d_i$ that has skewed error bars, such that it has an up error bar of $\sigma_{+}$ and a down error bar of $\sigma_{-}$. If we were to do a fit of this data point we would expect that if the fitted value was equal to $d_i+\sigma_+$ then the $\chi^2$ should equal $1$ and similarly if the fitted value was $d_i-\sigma_-$ then we would also effect the $\chi^2$ to equal $1$ since in both cases the fitted mean is exactly 1 standard deviation away from the data point. We can simply represent this asymmetric error as a Gaussian distribution of mean $d_i + (\sigma_+ - \sigma_-)/2$ and a standard deviation of $(\sigma_+ + \sigma_-)/2$, since the mean minus 1 standard deviation is equal to $\varphi_- = d_i-\sigma_-$ and the mean plus 1 standard deviation is equal to $\varphi_+ = d_i+\sigma_+$. In this regime if we were to do a $\chi^2$ with the fitted value at $\varphi_+=d_i+\sigma_+$ we would obtain:
\begin{equation}
    \chi^2 = \frac{(d_i - \varphi_+)^2}{\sigma_+^2} = \frac{(d_i - (d_i+\sigma_+)+adj)^2}{\left(\frac{\sigma_+\sigma_-}{2}\right)^2}=1
\end{equation}
This implies that $adj = (\sigma_+ - \sigma_-)/2$, and similarly if we obtained a fitted mean of $\varphi_- = d_i-\sigma_-$:
\begin{equation}
    \chi^2 = \frac{(d_i - \varphi_-)^2}{\sigma_-^2} = \frac{(d_i - (d_i-\sigma_-)+adj)^2}{\left(\frac{\sigma_+\sigma_-}{2}\right)^2}=1
\end{equation}
which implies that $adj = (\sigma_+ - \sigma_-)/2$. 
Therefore, to account for the skew in this manner we would need to adjust our data points to $\tilde{D}_i$ by:
\begin{equation}
    \tilde{d}_i = d_i + \frac{\sigma_+ - \sigma_-}{2}
\end{equation}
This is the method that is used in the MSHT20 \cite{Bailey:2020ooq} fitting process, i.e.
\begin{equation}
    \chi^2 = \sum_{i}^N \frac{\left( d_i - t_i + \sum_{j=1}^M \frac{\beta_{ij+}-\beta_{ij-}}{2}-\sum_{j=1}^M \frac{(\beta_{ij+}+\beta_{ij-})}{2} r_j'\right)^2} {\sigma_i^2} + \sum_{j=1}^M {r'_j}^2
    \label{Asym MSHT20 chi^2}
\end{equation}
where there are $N$ data points each with $M$ positive and negative systematic errors $\beta_{ij\pm}$ and 1 symmetric statistical error.

\subsubsection{Extension to the General Case}
\begin{figure}
    \centering
    \includegraphics[width=0.9\linewidth]{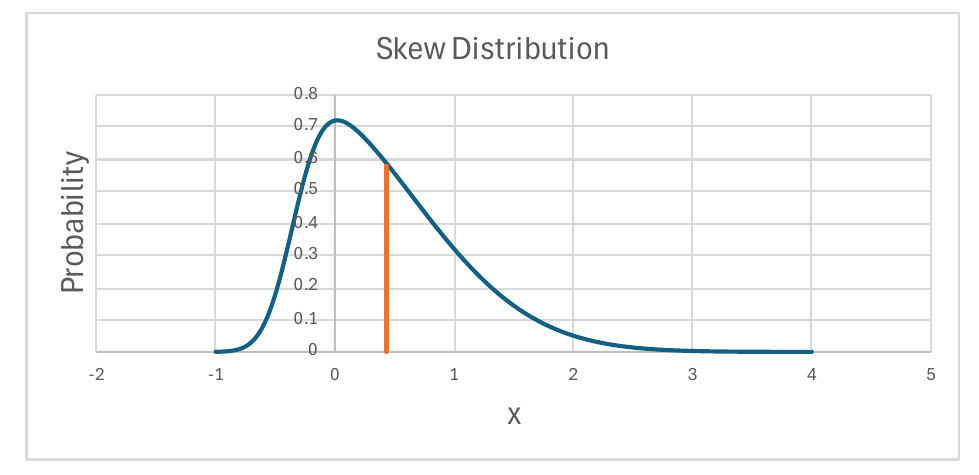}
    \caption{A positively Skewed Distribution, showing the mean (red line) is higher than the mode which is at $x=0$.}
    \label{skew dist}
\end{figure}

In any fitting procedure, we are extracting a theoretical number, $t_i$, via a fit of the Parton Distribution Functions to our data set, $d_i$. So, let's consider the simple case of the mean of a set of data that has a positive skew (i.e. the errors above the data point are larger than those below it). In such an example, since we are assuming that the data point is defined to be the mode of the distribution, the positive skew determines that the mean we extract from this data will be higher than the simple unadjusted average of the data points - see Figure~\ref{skew dist}.

So let's now look at what this means for our $\chi^2$. Consider, a simple equation for $d_i$:
\begin{equation}
    d_i = t_i + \sigma_i z_i + \sum_{j=1}^M \beta_{ij} r'_j
\end{equation}
where the statistical errors, $\sigma_i$, are described by normal fluctuations $z_i$ and the $M$ $100\%$ correlated systematic errors, $\beta_{ij}$, are governed by $r'_j$ which are sampled from a skewed distribution with mean $\sum_j \beta_{ij} E[r'_j]$. Since we are fitting the theory to the data distribution, we require that $E[d_i] = t_i$, and so we have:
\begin{equation}
    d_i = t_i + \sigma_i z_i + \sum_{j=1}^M \beta_{ij} r'_j - \sum_{j=1}^M \beta_{ij} E[r'_j]
\end{equation}
Therefore,  we can write our $\chi^2$ in the following form, using the same methodology in section \ref{model 1} and \cite{Stump:2001gu}:
\begin{equation}
    \chi^2 = \frac{(d_i + \sum_{j=1}^M \beta_{ij} E[r'_j] - t_i - \sum_{j=1}^M \beta_{ij} r'_j)^2}{\sigma_i^2} -2ln{PDF(r'_j)}
\label{general case}
\end{equation}
where $PDF(r'_j)$ is the probability distribution of $r'_j$, adjusted so that the distribution of $r'_j$ has a mean of zero.

One possibility is to interpret a skewed distribution as approximately a standard Gaussian but with a mean that is not the data point, but is in fact shifted to account for the skewness in the errors. In this case:
\begin{equation}
    d_i = t_i  + \sigma_i z_i + \sum_{j=1}^N \beta_{ij}r'_j
\end{equation}
where $r'_j$ is normally distributed with a mean of $\delta_{j}$, i.e.:
\begin{equation}
    PDF(r'_j) = \frac{1}{\sqrt{2 \pi}} e^{(r'_j-\delta_j)^2/2}
\end{equation}
such that $E[d_i] = t_i + \sum_{j=1}^M \delta_j \beta_{ij}$. The $\chi^2$ can be written as:
\begin{equation}
    \chi^2 = \frac{(d_i-t_i - \sum_{j=1}^M\beta_{ij}r'_j)^2}{\sigma_i^2} + \sum_{j=1}^M(r_j-\delta_j)^2
\end{equation}
Now if we let $\tilde{r}'_j = r'_j - \delta_j$ then our $\chi^2$ becomes:
\begin{equation}
    \chi^2 = \frac{(d_i-t_i + \sum_{j=1}^M\beta_{ij}\delta_j- \sum_{j=1}^M\beta_{ij}\tilde{r}'_j)^2}{\sigma_i^2} + \sum_{j=1}^M(\tilde{r}_j)^2
\end{equation}
So we have added the mean adjustment to the data $d_i$ as in the standard MSHT assumption. However, there are alternative possibilities, such as the 
two gaussian distribution, and a skew normal distribution, and the details of these are considered in  Appendices \ref{Two Gaussian Appendix} and \ref{Skew Normal Appendix}.

To determine the effect of different approaches we take the ATLAS $t\bar{t}$ data \cite{ATLASttbar} as an example.
This data was chosen because it is relatively small, comprising of 25 data points each with 56 systematic errors that are particularly asymmetric relative to other data we have observed. We find that we obtain a $\chi^2$ using the MSHT20 methodology in equation (\ref{Asym MSHT20 chi^2}) of 65.21, where as using the two Gaussian approach $\chi^2$ reduced to $63.74$. These numbers should be compared to a $\chi^2$ of $57.90$ when only the symmetrised errors were used without adjustment to the mean. Using the skewed Gaussian distribution we obtain a $\chi^2 = 57.54$ once we minimise with respect to $\tilde{r}'_j$, though there is some choice in exactly how we do this in detail. Therefore, the effect of treating the systematic errors using alternatives compared to using the MSHT20 method does appear to be quite significant in this example. Nonetheless, given this was chosen for the high degree of asymmetry of errors, we note that even in this extreme case it is not dramatic. 
We should also note that the $t\bar{t}$ data used in this study is in tension with other data in the global fit, so it is not correct to interpret an improved $\chi^2$ as a fundamentally better approach to dealing with the asymmetric errors, but simply one that happens to reduce the tension in this case. Further information on the treatment of asymmetric errors can be found in \cite{MattThesis}.

\section{De-Correlation}
\label{De-Correlation Chapter}
\subsection{Correlation}

In the previous section we considered the scenario where uncertainties, in particular often correlated systematic uncertainties, have an uncertainty on the size of their variance, or ``error on the error''. In addition however there can be cases where the assumption of 100\% correlation across phase space of a correlated systematic source may be overly aggressive. As a result, increasingly there have been efforts to consider the decorrelation of
certain systematic errors, this therefore also affects their shape over phase space. Such considerations have been seen to be relevant 
especially when considering jet data~\cite{Bailey:2020ooq,ATLAS:2017kux,Hou_2021,Amoroso:2022eow, Khalek_2020} or multi-differential top data~\cite{Bailey:2020ooq,Bailey:2019yze,Cridge:2023ztj}. One such error type that is often considered for de-correlation is the so called ``two point systematic'' error. A good example, described in \cite{ATLAS:2017kux}, is where the difference in the values obtained using the different models Pythia \cite{Sj_strand_2008} and Herwig++ \cite{bellm2013herwig27releasenote} is used to calculate the error. This difference arises from the different fragmentation models used in each model, and so is not well defined and therefore different levels of correlations can in principle be used. 
This difference is clearly a function of the kinematics and so using a simple $100\%$ correlation for these systematics may be too simplistic. Therefore, alternative approaches have been taken to perform the de-correlation for such errors. Examples of different approaches can be found in \cite{Bailey:2020ooq,ATLAS:2017kux,Bailey:2019yze,Hou_2021,Amoroso:2022eow, Khalek_2020,keshavarzi2026muong2correlationinduceduncertainties}.
\subsection{MSHT20 Approach}\label{sec:DecorrMSHT}
Let's firstly discuss the MSHT20 approach of de-correlation, that is described in Equations 17-23 of \cite{Bailey:2020ooq}. In this methodology a $100\%$ correlated systematic error, $\beta^{tot}$, is resolved into $4$ new $100\%$ correlated systematic errors $\beta^{(1)}$, $\beta^{(2)}$, $\beta^{(3)}$ and $\beta^{(4)}$, such that $(\beta^{tot})^2 = (\beta^{(1)})^2+(\beta^{(2)})^2+(\beta^{(3)})^2+(\beta^{(4)})^2$ in a way that allows for a smooth de-correlation in the kinematic variables of the data. This proceeds in MSHT20 as follows and we will consider the example of inclusive jet data here.
The jet data is provided to us in bins as a function of rapidity, $y$, and transverse momentum, $p_{\perp}$,  
allowing us to define the following two variables for each data bin:
\begin{equation}
    x_{p_{\perp}} = \frac{\log(p_{\perp}^j)-\log(p_{\perp,min}^j)}{\log(p_{\perp,max}^j)-\log(p_{\perp,min}^j)}
\hspace{1cm}
    x_y = \frac{y_j-y_{j,min}}{y_{j,max}-y_{j,min}}
    \label{MSHTdecorra}
\end{equation}
Using these variables we then define:
\begin{equation}
    r = \frac{1}{\sqrt{2}}\sqrt{x_{\perp}^2+x_y^2)} \hspace{1cm} \phi = \arctan \left(\frac{x_y}{x_{p_{\perp}}} \right)
    \label{MSHTdecorrb}
\end{equation}
For ease of notation we can define:
\begin{equation}
    L_{trig}(z,z_{min},z_{max}) = \cos\left[\pi \left(\frac{z-z_{min}}{z_{max}-z_{min}} \right) \right]
    \label{MSHTdecorrc}
\end{equation}
which enables us to define the 4 new correlated systematic errors as:
\begin{equation}
\begin{aligned}
\beta_i^{(1)} & = L_{trig}(r,0,1).L_{trig}\left(\phi,0,\frac{\pi}{2}\right)\beta_i^{tot} \\
\beta_i^{(2)} & = \sqrt{1-L_{trig}(r,0,1)^2}.L_{trig}\left(\phi,0,\frac{\pi}{2}\right)\beta_i^{tot} \\
\beta_i^{(3)} & = L_{trig}(r,0,1).\sqrt{1-L_{trig}\left(\phi,0,\frac{\pi}{2}\right)^2}\beta_i^{tot} \\
\beta_i^{(4)} & = \sqrt{1-L_{trig}(r,0,1)^2}.\sqrt{L_{trig}\left(\phi,0,\frac{\pi}{2}\right)^2}\beta_i^{tot}.
\end{aligned}
\label{MSHT20decorr equn}
\end{equation}
Note that for a fixed value of one variable, i.e. either rapidity or transverse momentum, this reduces to only two independent sources of correlated systematic error. 

For the ATLAS 7 TeV (R=0.6) data \cite{ATLAS:2014riz} described later in section 
\ref{ATLAS 7TeV Jet Data} this takes the fit quality from $\chi^2 = 277.11$ for 140 data points to $\chi^2 = 233.89$ once we have de-correlated the 3 two point errors and the hadronic correction. However, there is some arbitrariness in this paramaterisation. For instance, if we changed the rate of de-correlation from $\pi/2$, in equations~(\ref{MSHT20decorr equn}), to $\pi/4$ we could further reduce this to $\chi^2 = 189.65$. Therefore, this methodology is very sensitive to this parameter. We can analyse the correlation matrix produced by this decorrelation to see if it seems physically reasonable. For one correlated systematic error, $\beta^{tot}_{i}$ decomposed into $K$ de-correlated systematic errors $\beta_{i,1}$, $\beta_{i,2}$.....$\beta_{i,K}$, the components of the correlation matrix are: % given by:
\begin{equation}
    \rho_{ij} = \frac{\sum_{k=1}^K \beta_{i,k} \beta_{j,k}}{\beta^{tot}_{i}\beta^{tot}_{j}}
    \label{analytic corr}
\end{equation}

\begin{center}
\begin{figure}
\centering
\hspace{-0.25cm}
\vspace{0cm}
\includegraphics[scale=0.5]{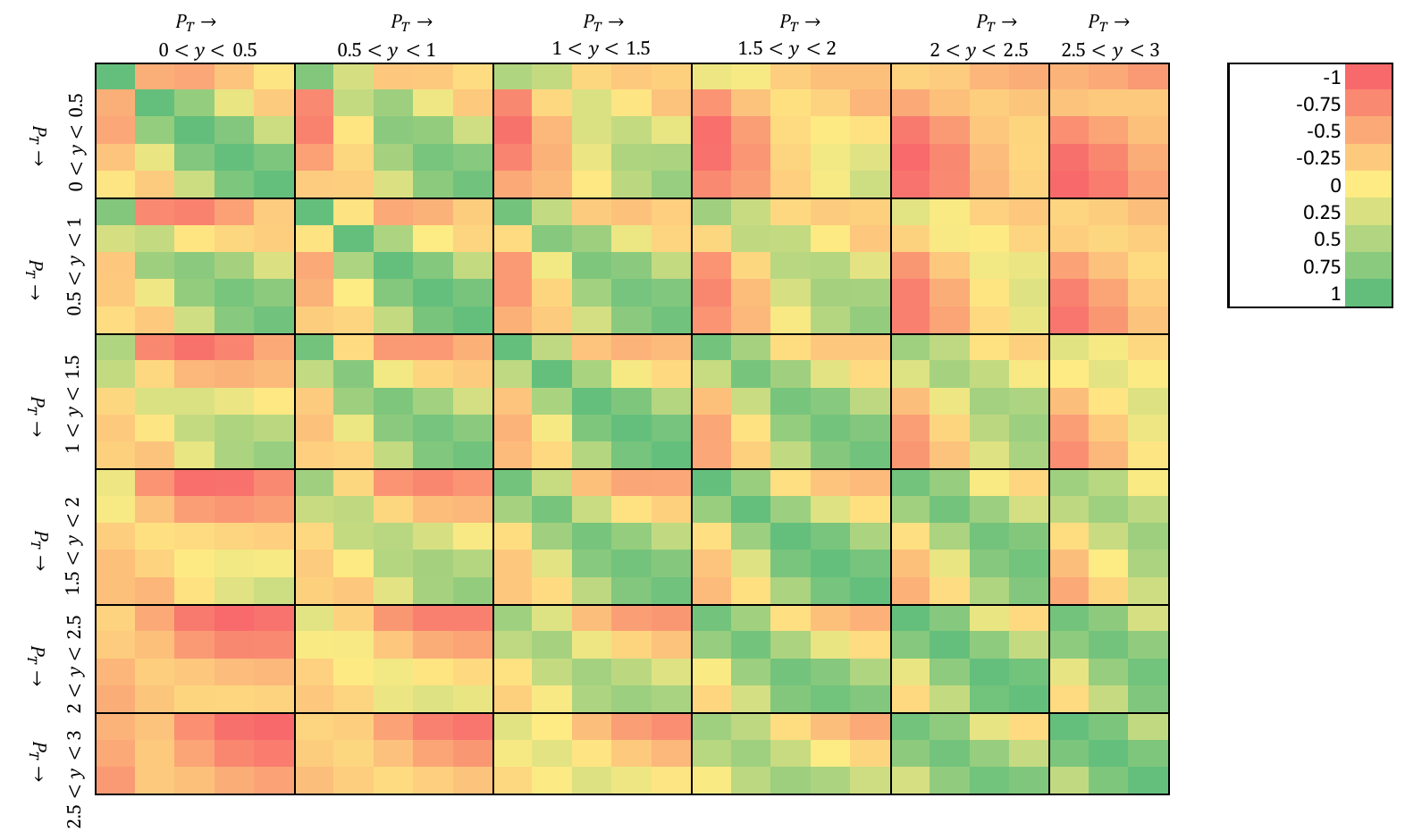}
\vspace{0cm}
\caption{The Correlation Matrix given by the de-correlation parameterisation of the MSHT20 paper~\cite{Bailey:2020ooq}.}
\label{Corr_Matrix_MSHT}
\end{figure}
\end{center}

\begin{center}
\begin{figure}
\centering
\hspace{0cm}
\vspace{0cm}
\includegraphics[scale=0.75]{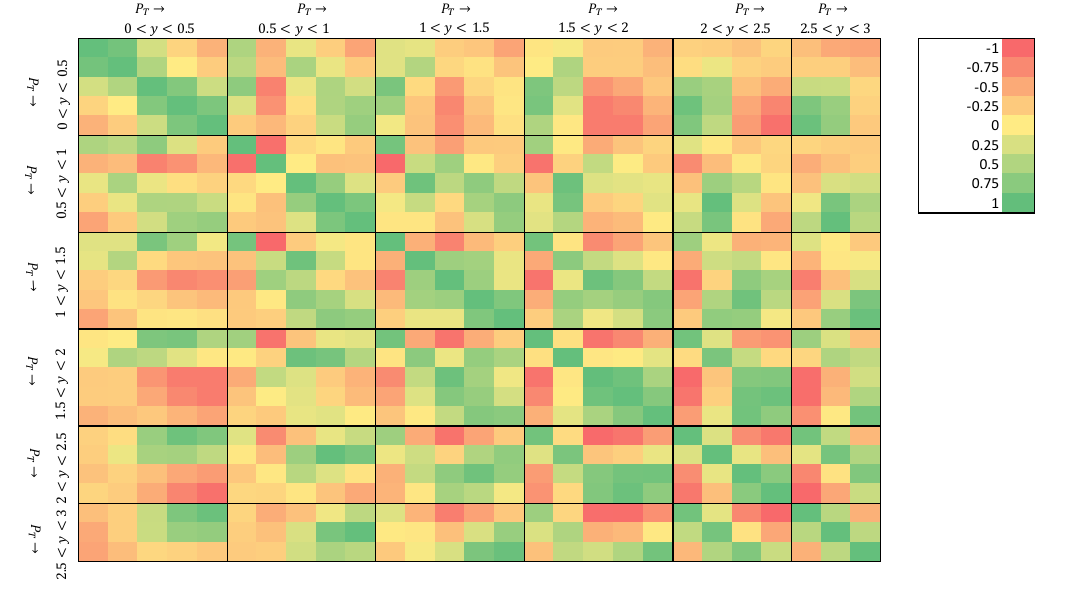}
\vspace{0cm}
\caption{The Correlation Matrix generated by de-correlating the systematic errors using the MSHT20 methodology, but using $\pi/4$ instead of $\pi/2$ in equations \ref{MSHT20decorr equn}.}
\label{Corr_param}
\end{figure}
\end{center}

When we do this we obtain the correlation matrix shown in Figure~\ref{Corr_Matrix_MSHT}. The main feature we are hoping for in the correlation matrix is that neighbouring data points should be very highly correlated, and data points that are further away in kinematic space would have a lower correlation, but likely not negative (at least for absolute distributions). 
We would also like that this decrease in correlation is predictable, and doesn't change suddenly. The matrix in Figure~\ref{Corr_Matrix_MSHT} seems to exhibit some of these features, such as neighbouring points are highly correlated, but as we go away from these neighbouring points the correlation drops dramatically, even going negative, before increasing again (the latter depending on the period used for the decorrelation). 
If we now look at the matrix generated by the small adjustment of changing $\pi/2$ into $\pi/4$, we obtain the matrix in Figure~\ref{Corr_param}. As can be seen there is a substantial dependence on the angle chosen and neither of the examples seem completely representative or intuitive. 

\subsection{A Different Approach}
In \cite{ATLAS:2017kux} the ATLAS 8 TeV inclusive jet data is analysed using $18$ different de-correlation models. We will take a look at how these different de-correlation proposals compare to the MSHT20 de-correlation model for the $R=0.6$ dataset. The de-correlation models are described in the Appendix of \cite{ATLAS:2017kux}, but essentially split each 2 point systematic error into either 2 or 3 nuisance parameters.
In Table~\ref{Table:decors} we show how each of these different de-correlation models, once applied to the four 2 point systematic errors JES Flavour response, JES Fragmentation, Pile-up Rho topology and the hadronic corrections, impact the $\chi^2$. We show this both in the standard case of no errors on errors (first column, $r=0.00001$) and then incorporating also errors on errors for each correlated systematic as a function of $r$. We define the $\chi^2$ as:
\begin{equation}
\begin{aligned}
    \chi^2 = \sum_{i=1}^N & \left(\frac{d_i-t_i-\sigma_{u_i}r_{u_i}-\sum_j \beta_{ij}r'_j}{\sigma_i}\right)^2 + (\nu+1)\sum_{i=1}^N Ln  \left(1+\frac{r_{u_i}^2}{\nu} \right)    +(\nu+1)\sum_j^M  Ln  \left(1+\frac{{r'}_{j}^2}{\nu} \right)
    \label{chi2_1 ru and rj t-dist}
\end{aligned}
\end{equation}
where $\nu = 1/2r^2$. 

Instead of using one de-correlation option for all of the systematic errors that we want to de-correlate, we have also investigated using different de-correlation procedures for the systematic errors following the ATLAS recommendation~\cite{ATLAS:2017kux}, shown in the last row of Table~\ref{Table:decors}. Namely we have used Option 14 for JES Flavour response, Option 17 for JES Multijet Balance Fragmentation, Option 16 for the JES Pile-Up Rho Toplology and Option 18 for the Hadronic corrections. When we do this, we obtain a Gaussian limit (i.e. $r_{\chi^2} \rightarrow 0$) $\chi^2 = 332.61$ for 171 data points. 

\begin{table}[ht]
\centering
\renewcommand{\arraystretch}{1.15}
\begin{tabular}{c|cccc}
\hline
& \multicolumn{4}{c}{$r$} \\
\cline{2-5}
& $0.00001$ & $0.2$ & $0.4$ & $0.6$ \\
\hline
1  & 391.24 & 381.42 & 336.21 & 295.49 \\
2  & 397.66 & 392.21 & 345.11 & 314.50 \\
3  & 398.94 & 393.76 & 373.27 & 349.10 \\
4  & 400.21 & 394.76 & 373.32 & 348.36 \\
5  & 383.21 & 375.55 & 363.50 & 332.12 \\
6  & 392.39 & 385.45 & 364.05 & 333.27 \\
7  & 390.45 & 385.02 & 374.03 & 362.11 \\
8  & 398.23 & 393.18 & 375.72 & 359.21 \\
9  & 395.46 & 387.17 & 361.46 & 329.03 \\
10 & 392.49 & 385.45 & 333.28 & 281.08 \\
11 & 398.86 & 392.43 & 369.81 & 341.59 \\
12 & 397.99 & 392.92 & 347.67 & 308.26 \\
13 & 387.73 & 386.27 & 369.02 & 345.22 \\
14 & 384.07 & 382.01 & 353.47 & 332.68 \\
15 & 391.90 & 388.54 & 364.49 & 324.46 \\
16 & 349.33 & 345.49 & 339.29 & 311.64 \\
17 & 346.33 & 337.91 & 312.46 & 298.76 \\
18 & 358.35 & 355.03 & 349.59 & 340.36 \\
\hline
MSHT20
   & 344.66 & 335.61 & 306.77 & 291.65 \\
ATLAS Rec.
   & 332.61 & 326.10 & 302.17 & 277.41 \\
\hline
\end{tabular}
\caption{$\chi^2$ as a function of the relative error, $r$, for the 18 different de-correlation models described in \cite{ATLAS:2017kux}. We also show the $\chi^2$ for the MSHT20 de-correlation framework and the ATLAS Recommendation. Note that if there is no de-correlation employed then the $\chi^2 = 400.58$ with $r_{\chi^2} \rightarrow 0$.}
\label{Table:decors}
\end{table}

\begin{center}
\begin{figure}
\centering

\hspace{0cm}
\small
Splitting Opt 5 $\chi^2=383$ ($1 \rightarrow 2$) \hspace{0.5cm} Splitting Opt 16 $\chi^2= 349$ ($1 \rightarrow 3$)

\includegraphics[scale=0.45]{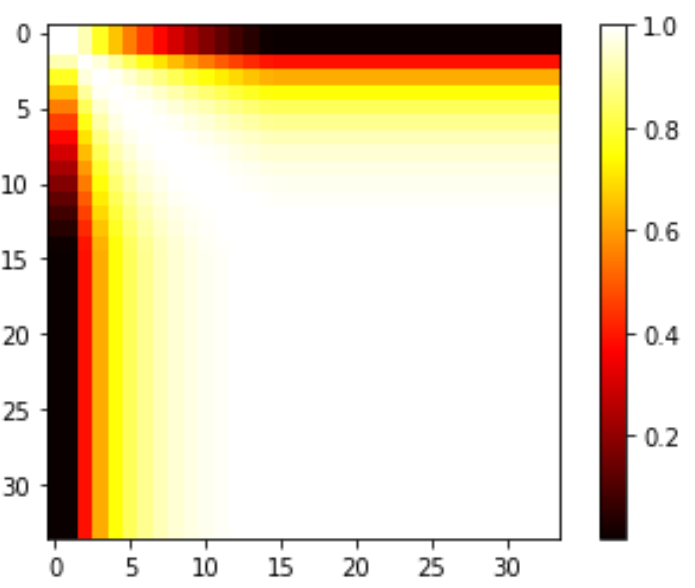} \hspace{1cm} \includegraphics[scale=0.4]{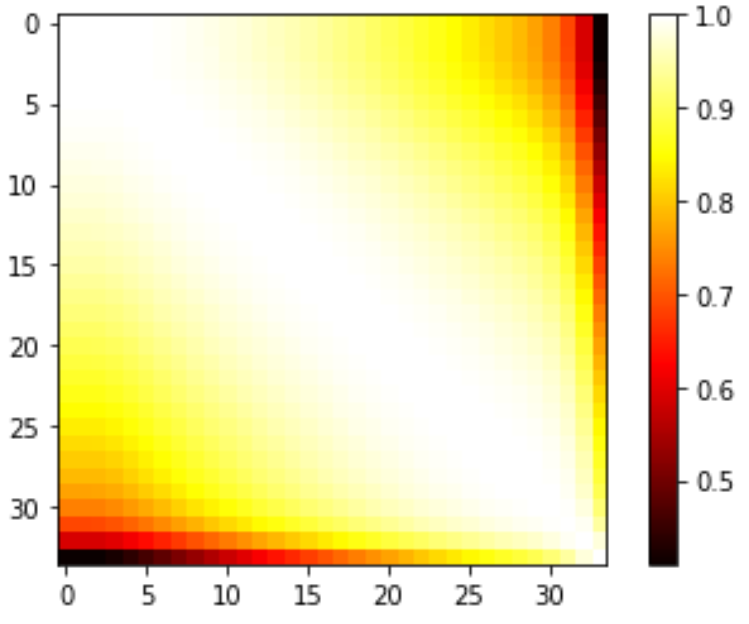}
\vspace{0.5cm}

\small
Splitting Opt 17 $\chi^2=346$ ($1 \rightarrow 3$) \hspace{0.5cm} Splitting Opt 18 $\chi^2= 358$ ($1 \rightarrow 3$)

\includegraphics[scale=0.4]{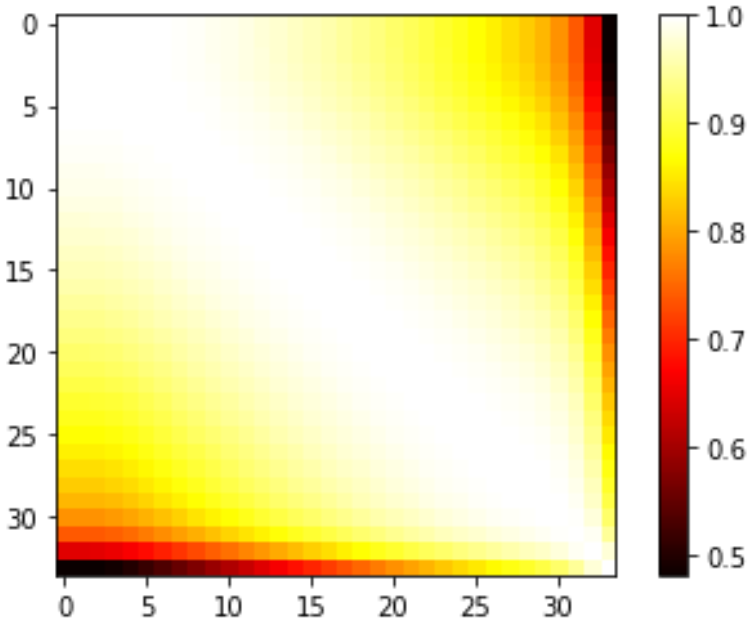} \hspace{1cm}\includegraphics[scale=0.4]{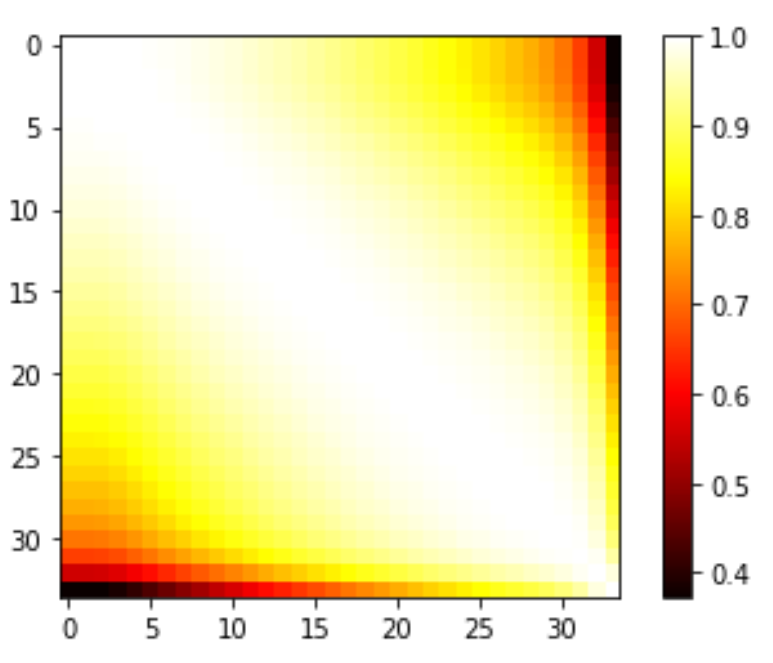}
\vspace{0.5cm}

\small MSHT20 $\chi^2 = 345$ $(1\rightarrow 4)$

\includegraphics[scale=0.4]{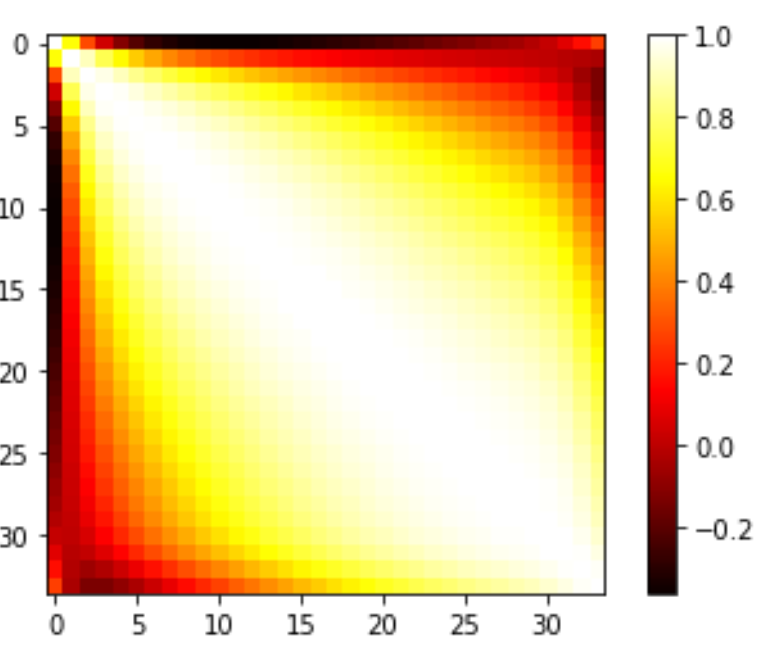}
\caption{Heatmaps showing the correlation structure for the data in the first rapidity bin of the ATLAS 8 TeV $R=0.6$ data \cite{ATLAS:2017kux} for the de-correlation splitting options 5, 16, 17 and 18. We have included the MSHT20 matrix for comparison. The $(1\rightarrow i)$ means that 1 nuisance parameter is split into $i$ nuisance parameters. Note the different scales in each graph.}
\label{ATLAS decorr}
\end{figure}
\end{center}

 In Figure~\ref{ATLAS decorr} we show the correlation matrices for decorrelation options 5, 16, 17 and 18, which are those having the largest impact on the $\chi^2$ in the Gaussian ($r_{\chi^2} \rightarrow 0)$ limit. For ease of pictorial demonstration we have shown the correlation matrices for the data points only for the first rapidity bin ($0<y<0.5$) and so only show the de-correlation impact for $p_\perp$. The correlation matrices for the other options exhibited even less deviation from a flat correlation close to 1 throughout the range presented here. In the same figure, we have also included the matrix for the MSHT20 methodology.

As can be seen, all the heatmaps have very similar shapes - they are all very flat and close to $1$ for the majority of the matrix and then fall off rapidly at the wings. It can be shown that this is a feature of a nuisance parameter approach to de-correlation, where the number of nuisance parameters is much smaller than the number of observables. We would prefer a behaviour where as the kinematic variables become more dis-similar the correlation decreases in a smooth and predictable fashion.

\subsection{Serial Correlation}
\label{sec:serialcorr}
Let's now look at a methodology for creating a correlation matrix that is intuitive, and exhibits many of the attributes we are looking for when we decorrelate. This ``serial correlation'' approach can be generated and understood by different approaches. One way of doing so, is by analogy with Brownian motion\footnote{An alternative way to visualise this type of correlation construction is by building a basket of variates by only correlating neighbouring variables.}.  We detail the derivations for this in this section, however more information can be found in the upcoming work~\cite{MattThesis}.

\subsubsection{Brownian Motion}
In standard Brownnian motion we have that the observed motion behaves over a time step $t_1$:
\begin{equation}
    y_1 = \sigma_1 \sqrt{t_1} z_1
    \label{y_1}
\end{equation}
where $z_1 \sim N(0,1)$ and $\sigma_1$ is the standard deviation. Now we can construct the observable at time step $t_2$ as another Brownian step from $y_1$. That is:
\begin{equation}
    y_2 = y_1 + \sigma_{1,2 }\sqrt{t_2-t_1} z_2
    \label{y_2}
\end{equation}
where $z_2 \sim N(0,1)$, and $\sigma_{1,2}$ is the standard deviation of our variate from time step $t_1$ to $t_2$. Since we are discussing Brownian motion we know that the correlation between $z_1$ and $z_2$ is zero. As such, we could equally have constructed this random walk as:
\begin{equation}
    y_1 = \sigma_1 \sqrt{t_1} z_1, \hspace{0.5cm} y_2 = \sigma_{2}\sqrt{t_2}z_2 
\end{equation}
Therefore we have that:
\begin{equation}
    \sigma_2 \sqrt{t_2} = \sqrt{\sigma_1^2 t_1 + \sigma_{1,2}^2(t_2-t_1)}
\end{equation}
We wish to know the correlation between $y_1$ and $y_2$.
This can be computed as:
\begin{equation}
    Corr(y_1,y_2) = \frac{COV(y_1,y_2)}{\sigma_{y_1} \sigma_{y_2}} = \frac{E[y_1 y_2] - E[y_1]E[y_2]}{\sigma_1 \sqrt{t_1}\sigma_2\sqrt{t_2}}
    \label{corr}
\end{equation}
We can write $E[y_1 y_2]$ as follows, using that the correlation between $z_1$ and $z_2$ is zero:
\begin{equation}
    E[y_1 y_2] = E[\sigma_1 \sqrt{t_1} z_1 (\sigma_1 \sqrt{t_1} z_1+\sigma_{1,2 }\sqrt{t_2-t_1} z_2)] = \sigma_1^2 t_1
\end{equation}
and since $E[y_1]=E[y_2]=0$:
\begin{equation}
    Cov(y_1,y_2) = \sigma_1^2 t_1
\end{equation}
Therefore:
\begin{equation}
    Corr(y_1,y_2) = \frac{\sigma_1 \sqrt{t_1}}{\sigma_2 \sqrt{t_2}}
\end{equation}
If we were to extend this to a third variable $y_3$:
\begin{equation}
    y_3 = y_2 + \sigma_{2,3 }\sqrt{t_3-t_2} z_3
    \label{y_3}
\end{equation}
with 
\begin{equation}
    \sigma_{2,3}\sqrt{t_3-t_2} = \sqrt{\sigma_3^2 t_3 - \sigma_2^2 t_2}
\end{equation}
We can determine similarly that
\begin{equation}
    Corr(y_1,y_3) = \frac{\sigma_1 \sqrt{t_1}}{\sigma_3 \sqrt{t_3}} = \frac{\sigma_1 \sqrt{t_1}}{\sigma_2 \sqrt{t_2}} \frac{\sigma_2\sqrt{t_2}}{\sigma_3 \sqrt{t_3}} = Corr(y_1,y_2) \times Corr(y_2,y_3)
\end{equation}

So far, by the nature of simple Browninan motion $y_1$, $y_2$ and $y_3$ are all perfectly correlated over the initial timestep, $t_1$. So can we now decorrelate this? For simplicity, but with no loss of generality, let's now incorporate the $\sqrt{t}$ into it's respective $\sigma$. So now lets write down our variables:
\begin{equation*}
    y_1 = \sigma_1 z_1
\end{equation*}
\begin{equation*}
    y_2 = \sigma_1 z_2 + \sigma_{2}z_3
\end{equation*}
\begin{equation}
    y_3 = \sigma_1 z_4 + \sigma_{2}z_5 + \sigma_{3}z_6
\end{equation}
where $z_i \sim N(0,1)$. We will assume that $z_1$, $z_2$, $z_4$ operate over step 1, $z_3$ and $z_5$ operate over the next step, $z_6$ operates over the next time step and that there are no correlations between different time steps.  We define the correlation between $y_1$ and $y_2$ over the the first step to be $Corr(y_1,y_2)|_{Step 1} = \rho_{1,2}$, and the correlation between $y_2$ and $y_3$ over the first 2 steps to be $Corr(y_2,y_3)|_{Step1 + Step 2}=\rho_{2,3}$. This implies that $Corr(z_1,z_2)=\rho_{1,2}$,  $Corr(z_2,z_4)=Corr(z_3,z_5)=\rho_{2,3}$. 
Given $z_1$ is correlated to $z_2$ and $z_2$ is correlated to $z_4$, there is an implicit correlation between $z_1$ and $z_4$ equal to $Corr(z_1,z_4) =Corr(z_1,z_2) \times  Corr(z_2,z_4)$. The standard deviations of $y_1$, $y_2$ and $y_3$ are then given by:
\begin{equation}
    \sigma_{y_1} = \sigma_1 \hspace{0.5cm} \sigma_{y_2}= \sqrt{\sigma_1^2+\sigma_{2}^2} \hspace{0.5cm} \sigma_{y_3} = \sqrt{\sigma_{1}^2 + \sigma_{2}^2+\sigma_{3}^2 }
\end{equation}

One can then determine the correlations as before:
\begin{equation*}
    Corr(y_1,y_2) = \rho_{1,2} \frac{\sigma_{y_1}}{\sigma_{y_2}} 
\end{equation*}
\begin{equation*}
    Corr(y_2,y_3) = \rho_{2,3} \frac{\sigma_{y_2}}{\sigma_{y_3}} 
\end{equation*}
\begin{equation*}
    Corr(y_1,y_3) = \rho_{1,2}\rho_{2,3} \frac{\sigma_{y_1}}{\sigma_{y_3}} = Corr(y_1,y_2) \times Corr(y_2,y_3) 
\end{equation*}

Therefore the correlation between variables is simply the product of neighbouring point correlations. 
This means that we can construct the correlation matrix using this methodology for $N$ variables, just by knowing the off-diagonal, or neighbouring point, correlations, in the following way: 
\begin{equation*}
\begin{pmatrix}
    1 & \rho_{1,2} & \rho_{1,2}\rho_{2,3} & \rho_{1,2}\rho_{2,3}\rho_{3,4} & \rho_{1,2}\rho_{2,3}\rho_{3,4},\rho_{4,5} &...... \\
    \rho_{1,2} & 1 &  \rho_{2,3} & \rho_{2,3}\rho_{3,4} & \rho_{2,3}\rho_{3,4}\rho_{4,5} &...... \\
    \rho_{1,2}\rho_{2,3} & \rho_{2,3} & 1&  \rho_{3,4} &  \rho_{3,4} \rho_{4,5}&...... & \\
     \rho_{1,2}\rho_{2,3}\rho_{3,4} &  \rho_{2,3}\rho_{3,4} & \rho_{3,4} & 1 & \rho_{4,5}&......  \\
    
. &  . & . & . & .&...... & \\    
. &  . & . & . & .&...... & \\ 
\end{pmatrix}
\end{equation*}
where we define $\rho_{1,2}$, $\rho_{2,3}$, ..... $\rho_{N-1,N}$. This matrix, by construction, has the desired features of being symmetric and invertible. The matrix also has the desired feature that as the points become further apart, the correlation between them becomes lower.

\subsubsection{Generalization}
\label{Generalization}

We can further generalise this neighbouring correlation model. In particular, it could be argued that the correlation matrix generated from this approach falls away too quickly in some circumstances. To prevent this we can add another correlation for the non-overlapping random variables. 

Let's assume that we have 2 observables $y_1(F(P_{T_1}))$ and $y_2(F(P_{t_2}))$ such that:
\begin{equation}
    y_2(F(P_{T_2})) = y_2(F(P_{T_1})) + y_2(F(P_{T_2})-F(P_{T_1}))
\end{equation}
where $F$ is some function of our kinematic variable $P$ acting over period $T_i$.
We will also assume that over period $P_{T_1}$ we have two correlations:
\begin{equation*}
    \rho_1 = Corr[y_1(F(P_{T_1})), y_2(F(P_{T_1}))] \hspace{1cm} \rho_2 = Corr[y_2(F(P_{T_1})), y_2(F(P_{T_2})-F(P_{T_1}))]
\end{equation*}
$\rho_1$ therefore represents the correlation of the first steps of each of $y_1$ and $y_2$ over period $P_{T_1}$, whilst $\rho_2$ represents the correlation of the first and second steps of $y_2$ over the same period $P_{T_1}$.
This is equivalent to saying that $y_2$ is created via a Brownian motion over two steps where the two random variables that gives us our final state are correlated. That is:
\begin{equation}
    z_{2_{total}} = z_2 \sqrt{F(P_{T_1})} + z_3 \sqrt{F({P_{T_2}})-F(P_{T_1})}
\end{equation}
where $z_2$ and $z_3$ are normal variates correlated by $\rho_2$. Note that if $\rho_2=0$ this would be standard Brownian motion. We have also defined the scenario such that 
\begin{equation}
    z_{1_{total}} = z_1 \sqrt{F(P_{T_1})} 
\end{equation}
and $z_1$ and $z_2$ are correlated via $\rho_1$.

We shall now assume that our standard deviations of $y_i$ go as $\sigma_i \sqrt{F(P_T)}$, then:
\begin{equation}
\begin{aligned}
   VAR[y_2(F(P_{T_2}))] = & VAR[y_2(F(P_{T_1}))] + VAR[y_2(F(P_{T_2})-F(P_{T_1}))] \\ & + 2 \rho_2 \sqrt{VAR[y_2(F(P_{T_1}))]}\sqrt{VAR[y_2(F(P_{T_2})-F(P_{T_1}))]} \\ = & \sigma_2^2 F(P_{T_1}) + \sigma_2^2 (F(P_{T_2})-F(P_{T_1})) + 2 \rho_2 \sigma_2^2 \sqrt{F(P_{T_1})} \sqrt{F(P_{T_2})-F(P_{T_1})}
\end{aligned}
\end{equation}
since the standard deviation of $y_2(P_{T_2}-P_{T_1})$ is $\sigma_2 \sqrt{P_{T_1}}$ for the period when $y_2(P_{T_1})$ and  $y_2(P_{T_2}-P_{T_1})$ are correlated. Notice that if $\rho_2=0$ then:
\begin{equation}
     VAR[y_2(F(P_{T_2}))]  = \sigma_2^2 F(P_{T_1}) + \sigma_2^2 (F(P_{T_2})-F(P_{T_1})) = \sigma_2^2 F(P_{T_2})
\end{equation}
as hoped. From now on we will assume $\sigma_i = 1$, so 
\begin{equation*}
   VAR[y_1(F(P_{T_1}))] = F(P_{T_1}); \qquad VAR[y_2(F(P_{T_2}))]  =  F(P_{T_2}) + 2 \rho_2  \sqrt{F(P_{T_1})} \sqrt{F(P_{T_2})-F(P_{T_1})}.
\end{equation*}

Now we want to obtain the correlation, $\rho_{1,2}$ between $y_1(F(P_{T_1}))$ and $y_2(F(P_{T_2}))$. To do this we need to evaluate $VAR[y_1(F(P_{T_1})) +y_2(F(P_{T_2}))]$, and we split $y_2(F(P_{T_2}))$ into two steps as before:
\begin{equation}
        VAR[y_1(F(P_{T_1})) +y_2(F(P_{T_2}))] =  VAR[y_1(F(P_{T_1})) +y_2(F(P_{T_1})) +y_2(F(P_{T_2}) - F(P_{T_1}))] 
\end{equation}
To progress we will draw on the following identity with $A = y_1(F(P_{T_1}))$, $B=y_2(F(P_{T_1}))$, $C=y_2(F(P_{T_2}) - F(P_{T_1}))$:
\begin{equation}
\begin{aligned}
    VAR[A+B+C] = & VAR[A] + VAR[B] + VAR[C] + 2\rho_{A,B} \sqrt{VAR[A] VAR [B] } \\ &
    +2\rho_{A,C} \sqrt{VAR[A] VAR [C]} + 2\rho_{B,C} \sqrt{VAR[B] VAR [C]}
\end{aligned}
\end{equation}
So we can simply write the following (with $\rho_{A,B}=\rho_1$ and $\rho_{B,C} = \rho_2$):
\begin{equation*}
\begin{aligned}
VAR[y_1(F(P_{T_1})) +y_2(F(P_{T_2}))] = & VAR[y_1(F(P_{T_1}))] + VAR[y_2(F(P_{T_1}))] + VAR[y_2(F(P_{T_2}) - F(P_{T_1}))]  \\ & + 2\rho_{1} \sqrt{VAR[y_1(F(P_{T_1}))]VAR[y_2(F(P_{T_1}))] }  \\ & + 2\rho_{2} \sqrt{VAR[y_2(F(P_{T_1}))]VAR[y_2(F(P_{T_2}) - F(P_{T_1}))] }  \\ & + 2\rho_{1}\rho_{2}\sqrt{VAR[y_1(F(P_{T_1}))]VAR[y_2(F(P_{T_2}) - F(P_{T_1}))] }
\end{aligned}
\end{equation*}
So, remembering that each variance is determined by its $P_{T_i}$:
\begin{equation}
\begin{aligned}
VAR[y_1(F(P_{T_1})) +y_2(F(P_{T_2}))] = & F(P_{T_1}) + F(P_{T_1})  +  (F(P_{T_2}) - F(P_{T_1})) + 2 \rho_{1} F(P_{T_1}) \\ & + 2\rho_{2} \sqrt{F(P_{T_1})}\sqrt{F(P_{T_2})-F(P_{T_1})} + 2\rho_1 \rho_2 \sqrt{F(P_{T_1})}\sqrt{F(P_{T_2})-F(P_{T_1})}    
    \label{VAR_tot}
\end{aligned}
\end{equation}

Then we can use the expression for $VAR(A+B)$ to write down the correlation $\rho_{1,2}$ as:
\begin{equation}
    \rho_{1,2} =  \frac{VAR[y_1(P_{T_1}) +y_2(P_{T_1}) +y_2(P_{T_2} - P_{T_1})] - VAR[y_1(P_{T_1})] - VAR[y_2(P_{T_2})]}{2\sqrt{VAR[y_1(P_{T_1})] VAR[y_2(P_{T_2})]}}
\end{equation}
Plugging equation \ref{VAR_tot} into this equation we obtain:
\begin{equation}
\begin{aligned}
    \rho_{1,2} & = \frac{2 \rho_{1} F(P_{T_1}) + 2\rho_1 \rho_2 \sqrt{F(P_{T_1})}\sqrt{F(P_{T_2})-F(P_{T_1})}}{2\sqrt{F(P_{T_1})}\sqrt{   F(P_{T_2}) + 2 \rho_2  \sqrt{F(P_{T_1})} \sqrt{F(P_{T_2})-F(P_{T_1})})}} \\ & = \frac{ \rho_1 (\sqrt{F(P_{T_1})}+ \rho_2\sqrt{F(P_{T_2})-F(P_{T_1})})}{\sqrt{   F(P_{T_2}) + 2 \rho_2  \sqrt{F(P_{T_1})} \sqrt{F(P_{T_2})-F(P_{T_1})})}} 
   \label{Final}
\end{aligned}
\end{equation}
Notice that if $\rho_2=0$ we obtain:
\begin{equation}
    \rho_{1,2} = \frac{ \rho_1 \sqrt{F(P_{T_1})}}{\sqrt{   F(P_{T_2})}}     
\end{equation}
which is the standard serial correlation if $F(P_{T_i})=t_i$.

\subsection{Applying Serial Correlation to the 8 TeV Jet Data}
Now to generalise this for all the elements of our matrix we shall define the correlation between overlapping periods as $\rho_{overlap}=\rho_1$ and the correlation for non-overlapping periods to be $\rho_{non-overlap}=\rho_2$. By doing this we can then generalise equation (\ref{Final}) so that can then be used to generate our full correlation matrix, $\rho_{ij}$, using:
\begin{equation}
   \rho_{i,j} = \frac{ \rho_{overlap} (\sqrt{F(P_{T_i})}+ \rho_{non-overlap}\sqrt{F(P_{T_j})-F(P_{T_i})})}{\sqrt{   F(P_{T_j}) + 2 \rho_{overlap}  \sqrt{F(P_{T_i})} \sqrt{F(P_{T_j})-F(P_{T_i})})}} 
   \label{8Tev Decorr}
\end{equation}
where $F(P_{T_j})>F(P_{T_i})$. This matrix is symmetric and invertible by construction.

\begin{figure}
    \centering
    \hspace{-0cm} $\rho_{non-overlap}=0.90$ \hspace{3.5cm} $\rho_{non-overlap}=0$
    
        \includegraphics[scale=1]{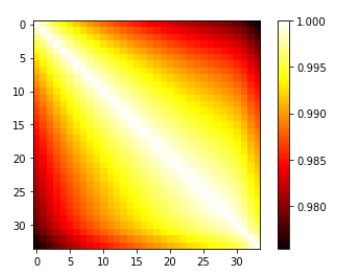} \hspace{1cm} \includegraphics[scale=0.5]{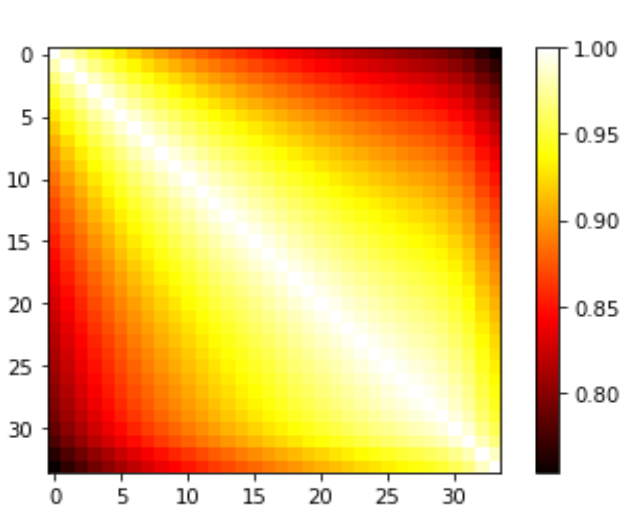}
    
    \hspace{-1cm} $\chi^2 = 329$ \hspace{5cm}  $\chi^2 = 233$

     \caption{Heatmap of the Correlation Matrix generated by equation (\ref{8Tev Decorr}) for the first $y$ bin for the ATLAS 8 TeV inclusive jet data. We show the case for both $\rho_{non-overlap}=0.9$ and $\rho_{non-overlap} = 0$. In both cases $\rho_{overlap}=1$. Note the significant difference in the scales of each axis on the two plots.}
     \label{Serial Corr Matrix}
\end{figure}

We begin considering just the first 34 data points of \cite{ATLAS:2017kux} corresponding to $0<y<0.5$ for simplicity. If we calculate the correlation matrix for $F(P_T)=ln(P_T)$ in the above way we obtain the correlation matrices shown in Figure~\ref{Serial Corr Matrix}, for two correlation scenarios. 
In the first scenario we assume $\rho_{overlap} = 1$ and $\rho_{non-overlap} = 0.9$, and in the second scenario we take $\rho_{overlap} = 1$ and $\rho_{non-overlap} = 0.0$. As you can see, noting the large difference in scales on the two graphs, the effect on the correlation structure is much more dramatic when using $\rho_{non-overlap} = 0.0$ compared to using the $\rho_{non-overlap} = 0.9$ scenario, as one might anticipate. 

We can easily use the same method to define a correlation matrix for the rapidity, $y$. If we want to define a correlation matrix that takes into account both $y$ and $ln(P_T)$ we can multiply the correlation elements derived in this way together. We can generalise this to $F(y) = y^N$ and $F(P_T) = (Ln(P_T))^M$. If we do this then we can write the general correlation matrix in the following form:
\begin{equation}
\begin{aligned}
    \rho_{ij} = & \frac{\rho_{overlap} \left(\sqrt{F(P_{T_1})} + (\sqrt{F(P_{T_2})-F(P_{T_1})}) \rho_{non-overlap}\right)}{\sqrt{   F(P_{T_2}) + 2 \rho_2  \sqrt{F(P_{T_1})} \sqrt{F(P_{T_2})-F(P_{T_1})})}}  \\& \times  \frac{\rho_{overlap} \left(\sqrt{F(y_1)} + (\sqrt{F(y_2)-F(y_1)}) \rho_{non-overlap}\right)}{\sqrt{   F(y_2) + 2 \rho_2  \sqrt{F(y_1)} \sqrt{F(y_2)-F(y_1)})}} 
   \label{Decorr}
\end{aligned}
\end{equation}

where:
\begin{align}
    F(y_2) = max(y_1^N,y_2^N), & \hspace{1cm} F(y_1) = min(y_1^N,y_2^N) \notag \\
    F(P_{T_2}) = max((ln[P_{T_1}])^M,(Ln[P_{T_2}])^M, & \hspace{1cm} F(P_{T_1}) = min((ln[P_{T_1}])^M,(Ln[P_{T_2}])^M \label{Decorr_varpowers}
\end{align}
If we assume that for all $\rho_{overlap} = 1$ (i.e if the kinematics are overlapping then the correlation is 1), and we vary the non-overlapping correlation, $\rho_{non-overlap}$, as well as the powers of the variables utilised in equations~(\ref{Decorr}) and (\ref{Decorr_varpowers}), we obtain the results in Table~\ref{Table 1 De-corr}. In this table $\chi^2$ has been calculated in the Gaussian limit (i.e. with $r \rightarrow 0$).

\begin{table}
\scriptsize
\centering

    \begin{tabular}{|c|c|c|c|c|c|c|}
    \hline
$\rho_{non-overlap}$	&$y$, $(ln(P_T))$ &	$y$, $(ln(P_T))^2$ &$y$, $(ln(P_T))^3$&$y$, $(ln(P_T))^4$ &$y^2$, $(ln(P_T))$ &$y$, $(ln(P_T))^2$ \\
\hline
0 & 232.54&210.96&197.42&187.73&224.18&200.3\\

0.2 & 242.68&223.05&210.48&201.33&233.45&211.7\\

0.4 & 255.28&238.03&226.74&218.41&245.28&226.26\\

0.6 & 272.35&258.02&248.43&241.26&261.11&245.63\\

0.8 & 300.82&290.63&283.39&277.87&286.68&276.05\\

1 & 402.29&402.29&402.29&402.29&402.29&402.29\\
\hline
    \end{tabular} 
    \caption{Table showing how the Gaussian $\chi^2$ for 171 data points (i.e. with $r \rightarrow 0$) for the entire data set is impacted by constructing the Correlation matrix for the 3 systematic errors and the Hadronic correction using the formula described in equation (\ref{Decorr}).}
       \label{Table 1 De-corr}
      
\end{table}

In the MSHT20 decorrelation process, the nuisance parameter structure is built using $y$ and $ln(P_\perp)$. Therefore, if we focus on the first column of Table~\ref{Table 1 De-corr}, we observe that for the two scenarios $\rho_{overlap} = 1$, $\rho_{non-overlap} = 0.0$ and $\rho_{overlap} = 1$, $\rho_{non-overlap} = 0.8$ we obtain values of $\chi^2=233$ and $\chi^2=301$ respectively, demonstrating the strong sensitivity that $\chi^2$ has to $\rho_{non-overlap}$. Similarly, it can be seen that if we wanted to reproduce the MSHT20 value of $\chi^2=345$, we would require $\rho_{overlap} = 1$ and $\rho_{non-overlap} = 0.94$.

\subsection{Extending To Encompass Error on Errors.}
The matrix generated using the method of serial correlation generates a $N \times N$ correlation matrix. In order to build this into the Error on Error model that we described in Section \ref{Error on Error Chapter} we need to reinterpret this correlation matrix as $N$ $100\%$ correlated systematic errors. This can  be done by the method of matrix diagonalisation. We calculate the $N$ eigenvalues, $\lambda_i$, and  associated eigenvectors, $e_i$,  for the covariance matrix or the correlation matrix. $e_i$ are column matrices of length $N$, so we denote the $j^{th}$ element of the $i^{th}$ eigenvector by $e_{ij}$. 

Once we have obtained the matrix $O$ (of the eigenvectors) and the $\lambda$ eigenvalues, we can then calculate the correlated systematic errors representing the covariance matrix to be:
\begin{equation}
    \beta_{ij} = \sqrt{\lambda_j} O_{ji} =\sqrt{\lambda_j} O^T_{ij} 
\end{equation}
where we have defined $\beta_{ij}$ such that for each observable $y_i$, we have $N$ correlated systematic errors $\beta_{i1}$, $\beta_{i2}$.....$\beta_{iN}$.
If, instead, we had calculated the eigenvalues and the eigenvectors of the correlation matrix then we obtain:
\begin{equation}
    \beta_{ij} = \sqrt{\lambda_j} O_{ji} \beta_{j Total}
\end{equation}
where in both cases:
\begin{equation}
    \beta^2_{i Total} = \sum_{\alpha}^N \beta^2_{i \alpha}
\end{equation}

So let's now investigate what happens to $\chi^2$ when $r>0$ in the case of the ATLAS 8 TeV inclusive jet data when we apply this serial correlation technique. We therefore take the 331 systematic errors (including the Hadronic correction) for the 171 datapoints  and decorrelate the 4 systematic errors considered previously using the matrix generated using equation (\ref{Decorr}) with  $M=2$ and $N=1$ (see equation~\ref{Decorr_varpowers}). Therefore, we have $331+171 \times 4 - 4 = 1011$ correlated systematic errors in this approach. We note however, that the creation of $171 \times 4 - 4 = 680$ correlated systematic errors  \footnote{ It should be noted that since the serial decorrelation procedure produces a correlation matrix, we can easily incorporate the experimental errors plus all the decorrelation information into a single $N\times N$ covariance matrix. This means that we could always reduce the total number of nuisance parameters to $N$. However, here we have chosen not to as we want to maintain the correct error structure, as defined by the experimentalists,  so that we can apply the error on error model. This is the reason why we have $1011$, not $171$, nuisance parameters here.} is simply a feature of converting the serial decorrelation covariance matrix into a nuisance parameter representation for each of the four decorrelated errors, rather than a measure of the true effective number of degrees of freedom, and in practice the vast majority of these additional correlated systematics have a very small effect. 

We then use the same $r = 1/\sqrt{2\nu} = 0.00001,0.2,0.4,0.6,0.8$ for all of the correlated systematic errors to calculate a $\chi^2$, as an example of this approach\footnote{Later in Sections~\ref{sec:ATLASJetData}-\ref{CMSDijet} we consider applying the errors on errors only to a subset of the correlated systematic errors.}. We have done the analysis for $\rho_{overlap}=1,0.9$ and $\rho_{non-overlap}=0,0.25,0.5.0.75.1$. The results are shown in Table~\ref{tab:atlas_data_func_nu}. As can be seen, if we use a value of $\rho_{overlap}=0.9$ the $\chi^2$ seems to be an increasing function of $r$, whilst if we use $\rho_{overlap}=1$ then the $\chi^2$ tends to be a decreasing function of $r$, with this sensitivity to $r$ increasing as $\rho_{non-overlap}$ increases.

\begin{table}[ht]
\centering
{\fontsize{8}{10}\selectfont
\begin{tabular}{c|c|ccccccccc}
\hline
\multicolumn{2}{c|}{$\rho_{\rm overlap}$}
& 0.9 & 1 & 0.9 & 1 & 0.9 & 1 & 0.9 & 1 & 1 \\
\multicolumn{2}{c|}{$\rho_{\rm non-overlap}$}
& 0 & 0 & 0.25 & 0.25 & 0.5 & 0.5 & 0.75 & 0.75 & 1 \\
\hline
 & 0.00001
& 131.53 & 210.01 & 137.17 & 225.63 & 145.09 & 246.47 & 158.74 & 279.70 & 400.58 \\
   & 0.2
& 134.38 & 212.53 & 139.80 & 227.59 & 147.55 & 247.64 & 160.63 & 279.49 & 395.02 \\
$r$   & 0.4
& 141.60 & 217.12 & 146.48 & 230.49 & 153.84 & 248.98 & 165.39 & 278.36 & 366.87 \\
   & 0.6
& 151.15 & 209.86 & 148.43 & 221.26 & 155.51 & 237.94 & 171.84 & 260.10 & 332.07 \\
   & 0.8
& 159.33 & 211.79 & 154.44 & 222.42 & 161.92 & 228.49 & 171.77 & 256.51 & 321.40 \\
\hline
\end{tabular}}
\caption{Table showing how the $\chi^2$ varies with the relative error $r$ as we change $\rho_{\rm overlap}$ and $\rho_{\rm non-overlap}$.}
\label{tab:atlas_data_func_nu}
\end{table}

Clearly, $1011$ nuisance parameters is a significant number , and given the iterative nature of the calculation for $\chi^2$ is going to be slower than for the MSHT20 case. Therefore, can we do anything about this large number of nuisance parameters?

\subsection{Reducing The number of Nuisance Parameters.}
\label{sec:reduceNPs}
When we study the eigenvectors produced via the full matrix decomposition it can be seen that in many cases there are often only a few dominant eigenvectors. However, if we just exclude a portion of the eigenvectors that have close to zero eigenvalues we discover that the $\chi^2$ is materially impacted, and so this naive approach won't work. Instead what we need to do is to adjust the remaining matrix such that it gives a $\chi^2$ very close to the $\chi^2$ with the full matrix.

Here we utilise a method used by the CT collaboration~\cite{Hou_2021}, where 
one iteratively reconstructs the approximate uncorrelated systematic and correlated systematic contributions, $s_{k,uncor sys}$ and $\beta_{k \alpha}$, from the provided covariance matrix $cov \equiv K_0$, which has $N_\lambda=N$ eigenvectors, by assuming that the systematic shifts are dominated by a certain number $M_{\lambda}$, with $M_{\lambda} \leq N_{\lambda}$, of fully correlated linear combinations. The approximation makes use of the positive-definiteness of the covariance matrix and its diagonal elements. It represents the original covariance matrix by a numerically close matrix given by the sum of a diagonal matrix $\Sigma$, interpreted as consisting of totally uncorrelated errors, and a non-diagonal square matrix $K$, interpreted as a product of the correlation matrix $\beta$ and its transpose.
In particular, suppose we find the eigenvalues $x^2_k$ of $K_0$ and sort them in the descending order: 
\begin{equation}
    K_0 =O^TxO, \hspace{1cm} x= diag\{x^2_1,x^2_2,...,x^2_{N_{pt}}\},
    \label{eqn 1}
\end{equation}
\begin{equation}
    x_1^2 \geq x_2^2 \geq .... \geq x^2_{N_{pt}}.
\end{equation}
Here $O$ is an orthogonal matrix. We partition $x$ into a matrix $y$ containing the largest $M_{\lambda}$ eigenvalues and a matrix $z$ with the smallest $(N_{pt}-M_{\lambda})$ ones:
\begin{equation}
    y \equiv diag \{x_1^2,x_2^2,...,x^2_{M_\lambda},0,...,0    \}
\end{equation}
\begin{equation}
    z \equiv diag \{0,...,x^2_{M_{\lambda+1}},...,x^2_{N_{pt}}   \}
    \label{eqn 4}
\end{equation}
Recalling that the diagonal elements of matrices $Y = O^T y O$ and $Z = O^T z O$ are non-negative, we then construct a diagonal matrix $\Sigma_1 \equiv diag \{Z_{11}, ..., Z_{N_{pt}N_{pt}} \}$ with $Z_{ii} > 0$, and another positive-definite matrix, $K_1 \equiv Y + Z - \Sigma_1$. We can iterate the steps in equations (\ref{eqn 1})-(\ref{eqn 4}) by computing $\Sigma_{a+1}$ and $K_{a+1}$ at step $a$ as
\begin{equation}
    \Sigma_{a+1} \equiv \Sigma_a + diag\{Z_{11},..., Z_{N_{pt}N_{pt}}\},
\end{equation}
\begin{equation}
    K_{a+1} \equiv Y + Z - diag\{Z_{11},..., Z_{N_{pt}N_{pt}}\}.
\end{equation}
Here the matrices Y and Z are recomputed in each step using $K_a$ as the input. After a sufficient number of steps $a$, the sum
\begin{equation}
    C_a \equiv \Sigma_a + Y_a
\end{equation}
approaches an asymptotic matrix that is close to the input matrix $K_0$ in the sense of the $L_p$ norm $\sum_{i,j =1}^{N_{pt}} |(K_0 )_{ij}-(C_a )_{ij} |^p$
with $p = 2$ or $1$. If the extraction of the uncorrelated and fully correlated components is feasible, then the asymptotic $L_p$
distance can be made sufficiently small by choosing a large enough $M_\lambda$. 
We can identify
\begin{equation}
   (\Sigma_a)_{ij} \approx s^2_i \delta_{ij}
\end{equation}
\begin{equation}
    (Y_a)_{ij} \approx \sum_{\alpha=1}^{M_\lambda} \beta_{i \alpha} \beta_{j \alpha}
\end{equation}
Hence, $s_i$ is estimated from $(\Sigma_a)_{ij}$; and $\beta_{i \alpha}$ can be estimated from $(Y_a)_{ij}$. This decomposition is however just one prescription and is in general not unique as one covariance matrix can be reproduced by any different nuisance parameter representations. 
So now lets go back to our ATLAS $8~\rm{TeV}$ inclusive jet dataset and see how precise this method of nuisance parameter reduction is at reproducing the input correlation matrix. For simplicity, we shall consider the $34$ data points in the rapidity bin $0<y<0.5$, and assume that they are decorrelated using:
\begin{equation}
    Corr[P_{T_1}, P_{T_2}] = \frac{\rho_{overlap} \sqrt{P_{T_1}} + \rho_{non-overlap} \sqrt{ P_{T_2} - P_{T_1}}}{\sqrt{P_{T_2} + 2 \rho_{non-overlap} \sqrt{P_{T_1}}\sqrt{P_{T_2}-P_{T_1}} }}
    \label{8 Tev serial}
\end{equation}
with $F(P_T)=ln(P_t)$, $\rho_{non-overlap}=0$, $\rho_{overlap}=1$. That is, we shall consider the correlation matrix shown on the right-hand side of Figure~\ref{Serial Corr Matrix} to be our input correlation matrix. Using $100,000$ iterations we found that $M_{\lambda}= 17$ (i.e. $1/2$ of the $34$ data points in this bin) produced a very good reproduction of this input correlation matrix, in agreement with the assertion in \cite{GAO}. 

\begin{figure}
    \centering
    \includegraphics[width=0.925\linewidth]{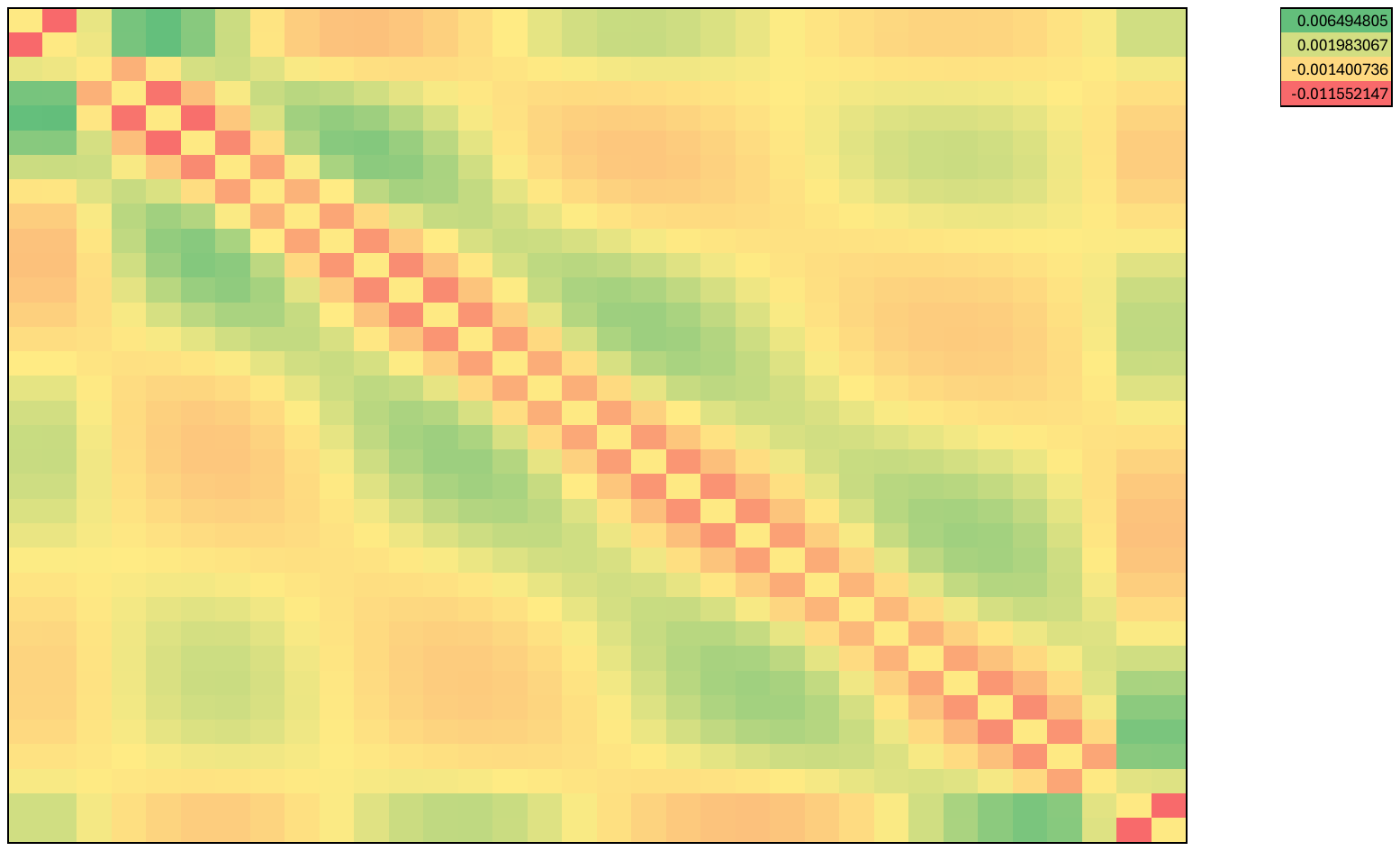}
    \caption{Heat map showing the difference between the true correlation matrix generated using equation (\ref{8 Tev serial}) and the one generated using the CTEQ methodology with $M_{\lambda = 5}$ and $100,000$ simulations.}
    \label{CTEQ missmatch}
\end{figure}

In order to analyse the sensitivity of the correlation matrix reproduction to the value of $M_{\lambda}$ it will be useful to define an error in the correlation matrix mismatch to be:
\begin{equation}
    Error = \sqrt{\sum_{i=1}^{N} \sum_{j=1}^N (Cov_{ij}-C_{{ij}})^2}
    \label{CTEQ Error Calc}
\end{equation}
where $Cov_{ij}$ is the input correlation matrix we are trying to reproduce, and $C_{ij}$ is the reproduction matrix which is a function of $M_{\lambda}$. For this scenario, where $M_\lambda = 17$, we found an error of $0.003$ which is clearly very small. To demonstrate how the methodology works for different values of ${\lambda}$, we show in Table~\ref{Fig for example 3}, the resulting eigenvalues, the average uncorrelated error  
and the associated error in the covariance matrix for values of $M_{\lambda}=17,15,10,8,5,3,2,1$. As can be seen the error remains relatively small for values $M_{\lambda} > 10$. In Figure~\ref{CTEQ missmatch} we show a heat map for the the difference in the input correlation defined by equation (\ref{8 Tev serial}) when we used $M_\lambda = 5$ since this gave a significant error of $0.09$, as defined by equation (\ref{CTEQ Error Calc}).

\begin{table}[ht]
\centering
{\fontsize{7}{10}\selectfont
\begin{tabular}{c|ccccccccc}
$M_\lambda$
& 17 & 15 &   10   & 8    & 5   & 3 & 2 & 1 \\ \hline
& 31.39 & 31.39 &   31.38 &  31.38   & 31.38    & 31.37 & 31.36 & 31.32 \\
& 1.43 & 1.43 &   1.42 &  1.42   & 1.41 &   1.401 & 1.386 & 0 \\
& 0.42 & 0.42 &   0.41 &   0.41 &   0.40 &  0.39 & 0 & 0 \\
& 0.20 & 0.20 &   0.20 &   0.19 &   0.19 &   0 & 0 & 0 \\
& 0.12 & 0.12 &   0.11 &   0.11 &  0.11 &  0 & 0 & 0 \\
& 0.08 & 0.08 &   0.07 &   0.07 &   0 &   0 & 0 & 0 \\
& 0.05 & 0.05 &   0.05 &   0.05 &   0 &   0 & 0 & 0 \\
& 0.04 & 0.04 &   0.03 &   0.03 &   0 &   0 & 0 & 0 \\
& 0.03 & 0.03 &   0.02 &   0 &   0 &   0 & 0 & 0 \\
& 0.02 & 0.02 &   0.02 &   0 &   0 &   0 & 0 & 0 \\
\multirow{8}{*}{Eigenvalues}
& 0.02 & 0.01 &   0 &  0  &   0 &   0 & 0 & 0 \\
& 0.01 & 0.01 &   0 &   0 &   0 &   0 & 0 & 0 \\
& 0.01 & 0.01 &   0 &   0 &   0 &   0 & 0 & 0 \\
& 0.01 & 0.01 &   0 &   0 &   0 &   0 & 0 & 0 \\
& 0.01 & 0.01 &   0 &   0 &   0 &   0 & 0 & 0 \\
& 0.01 & 0 &   0 &   0 & 0 &    0& 0 & 0 \\
& 0.01 & 0 &   0 &   0 &   0 &   0 & 0 & 0 \\
& \multicolumn{8}{c}{$\vdots$} \\
\makecell{\text{Average} \\ \text{uncorrelated error}}
& 0.0049 & 0.0056  & 0.0083  & 0.0098 & 0.0150 & 0.0247  & 0.0370 & 0.0790 \\
\text{Error}
& 0.0032 & 0.0063  & 0.0192  & 0.0328 & 0.0903  & 0.2251 & 0.4427 & 1.422
\end{tabular}}
\caption{The eigenvalues for different numbers of $M_{\lambda}$ as well as the average uncorrelated error across the ${\Sigma_{100,000}}_{ii}$ that are created in each scenario. The error in the procedure, as defined in equation (\ref{CTEQ Error Calc}), of each scenario is shown at the bottom of the column.}
\label{Fig for example 3}
\end{table}

As can be seen this method of nuisance parameter reduction seems to be very effective, and so we shall investigate later in section~\ref{13 Tev Jet } how this impacts the results of the $\chi^2$.

\section{Results}\label{sec:results}
We shall now explore the outcome of using the different techniques discussed in this paper to analyse real data. Firstly we shall explore how the error-on-error methodology discussed in Section~\ref{Error on Error Chapter} affects data that is already included in the MSHT20 PDF fits. The data we shall analyse show inconsistencies with other data in the fits and so we shall look to investigate if the error on error technique can mitigate these inconsistencies. Whilst we select the ATLAS $7$TeV $W$, $Z$~\cite{ATLAS:2016nqi}, NuSea~\cite{NuSea:2001idv} and Seaquest~\cite{SeaQuest:2021zxb,FNALE906:2022xdu} fixed-target Drell-Yan, and ATLAS 7~TeV inclusive jet data~\cite{ATLAS:2014riz} as examples here (in the latter case applying the standard MSHT20 decorrelation), we note that several other datasets show tensions in the global fit, including the HERA data, recently analysed in \cite{Canonero:2026dsc}. Secondly, we shall use all the techniques discussed in this paper, i.e. both the error-on-error and decorrelation methodologies discussed in Sections~\ref{Error on Error Chapter} and \ref{De-Correlation Chapter} respectively, to investigate their impact on the latest 13 TeV jet data from the LHC. We further investigate how this new data would impact the latest PDF fits if they were included using these new techniques via profiling.

\subsection{Analysis of Real Data using the Error on Error Model}
\label{Analysis of real data}

In this subsection we will apply the error-on-error methodology presented in Section~\ref{Error on Error Chapter}, 
to four datasets that enter global PDF fits, where certain issues relating to the fit quality arise. In all cases, we use theory predictions calculated at NNLO and using the MSHT20 NNLO PDF set~\cite{Bailey:2020ooq}.

\subsubsection{ATLAS $W$,$Z$ Data}
\label{ATLASWZData}

We first consider the ATLAS high precision measurement of $W,Z$ production at 7 TeV~\cite{ATLAS:2016nqi}. While this can provide a rather strong constraint on the quark flavour structure, and the strangeness in particular, the fit quality is found to be relatively poor in PDF fits \cite{Bailey:2020ooq,Hou_2021,Thorne:2019mpt,Ball_2017,Aad_2022,Jing:2023isu}. Indeed, for  reasons related to this CT18 chose not to include this dataset in their default fit~\cite{Hou_2021}. The relatively poor fit quality is in part (though not completely) connected to an observed tension with NuTeV and CCFR data on dimuon production~\cite{55}. As such, it is interesting to examine whether including errors--on--errors may improve the situation.

First, we will apply equation %(\ref{chi2_1 ru and rj t-dist no constant})
(\ref{chi2_1 ru and rj t-Dist 1}) to obtain the $\chi^2$ for this data using different relative error parameters, $r_{\chi^2}$.  This is shown in Figure~\ref{W,Z Data}. Note that here for demonstration we are agnostic to the different systematic uncertainty sources and so apply the error-on-error uniformly, in practice one would hope to identify the error sources most likely to be affected and apply only to that subset. We do this later in the case of the ATLAS and CMS 13~TeV inclusive jet data, see Sections~\ref{sec:ATLASJetData} and \ref{CMSJetData}. We can see that this has a moderate impact on $\chi^2$ as we vary the relative error parameter in the $\chi^2$ calculation, which  drops by up to 5\% for larger values of $r_{\chi^2} \sim 0.3$. It is in particular worth recalling that if the uncertainties are genuinely distributed in a Gaussian manner evaluating $\chi^2$ assuming a non-zero $r$ value can raise the value rather than lower it (as seen previously in Figure~\ref{Expectation Fig2 }).

The next analysis we wanted to carry out for this data set was to determine if there was anything we could say about the potential magnitude of the relative error, $r_{dist}$, of the data uncertainties, if present.
To do this, we generate pseudodata corresponding to the ATLAS measurement, according to 
\begin{equation}
    d_i = t_i + \sigma_{statistical} \times N(0,1) + \sigma_{uncorr} \times t(0,\nu)  
    + \sum_{i=1}^{N}\sigma_{i_{corr}} \times t(0,\nu)
\end{equation} 
where $d_i$ is the generated pseudodata point, $t_i$ is the unshifted $i^{th}$ pseudodata point, and the statistical, uncorrelated and correlated errors, $\sigma$, are as indicated. The statistical uncertainty is shifted according to a Gaussian distribution, $N(0,1)$, with mean 0 and standard deviation of unity, and the uncorrelated and correlated uncertainties are shifted according to the $t$--distribution, $t(0,\nu)$, with mean 0 and degree of freedom equal to $\nu = 1/2r_{dist}^2$. 

For a given $\nu=1/2r_{dist}^2$, we generate the pseudodata $d_i$ and use this to calculate the $\chi^2$ using the Gaussian approach above (i.e. setting $r_{\chi^2} \rightarrow 0$). This matches the standard approach, and as we are evaluating the $\chi^2$ using the same MSHT20 input set used to generate the pseudodata,  we find a $\chi^2$ per point of unity. The standard deviation on this expectation is evaluated by taking an ensemble of repeated pseudodata generations in the usual way. 
This process is repeated for various different values of $\nu=1/2r_{dist}^2$, with results shown in  Figure \ref{pseudo data 1}. 

We can see that as we increase $r_{dist}$ in our simulated systematic errors the $\chi^2$ expectation reaches a value of $120$ (the fit quality obtained in the default MSHT20 NNLO fit, as seen with in Figure~\ref{W,Z Data}) at a value of $r \approx 0.4$. This, therefore, implies that if the relative error was the only cause of the inflated $\chi^2$ for this data set, then the relative error of the systematic errors would need to be about $0.4$. 
Given the rather large size of this relative error, it is therefore unlikely that this would in practice be present in the data, at least in the form we have modeled here.

\begin{figure}
\centering
\includegraphics[scale=.45]{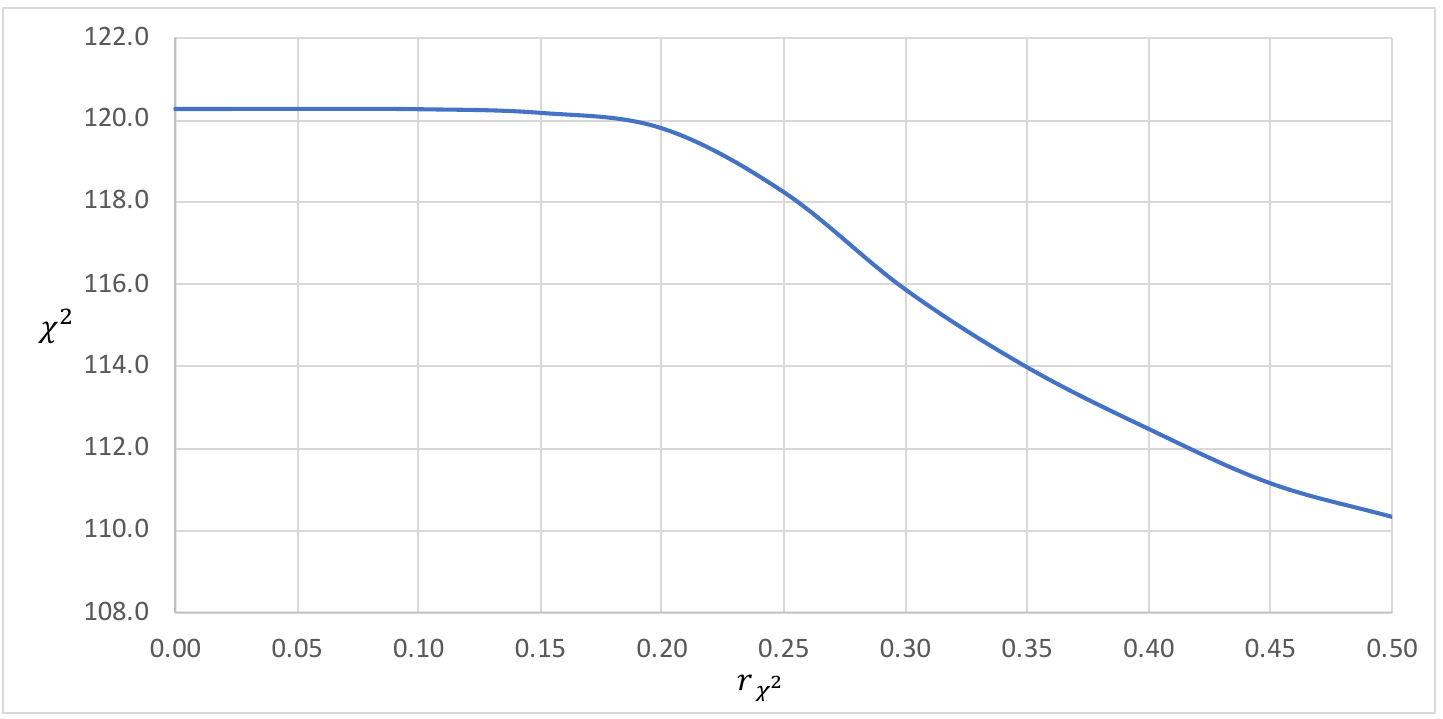}     
\caption{Graph shows the $\chi^2$ as a function of relative error, $r_{\chi^2}$, for the ATLAS 7 TeV W,Z data.}\vspace{-0.5cm}
\label{W,Z Data}
\end{figure}

In Figure~\ref{pseudo data 2} we show the same analysis but for the cases where we only apply $r_{dist}$ to the uncorrelated systematic errors and leave all the other errors Gaussian,  where we only apply $r_{dist}$ to the correlated errors and leave all the other errors Gaussian, and lastly where we only apply $r_{dist}$ to the largest systematic error, the luminosity error, and leave all the other errors Gaussian. As can be seen the effect of the uncorrelated systematic errors being treated as t-distributed has a slightly larger impact than the effect due solely to the correlated systematic errors. The effect  for both these cases is much larger than the effect of the luminosity being treated on its own in this way.
In the same figure, for comparison,  we also show the impact of treating all the errors as t-distributed. As can be seen including all the errors results in $E[\chi^2]$ having the largest sensitivity to $r_{dist}$. 

\begin{figure}
\centering
\hspace{0cm}
\vspace{0cm}
\includegraphics[scale=0.5]{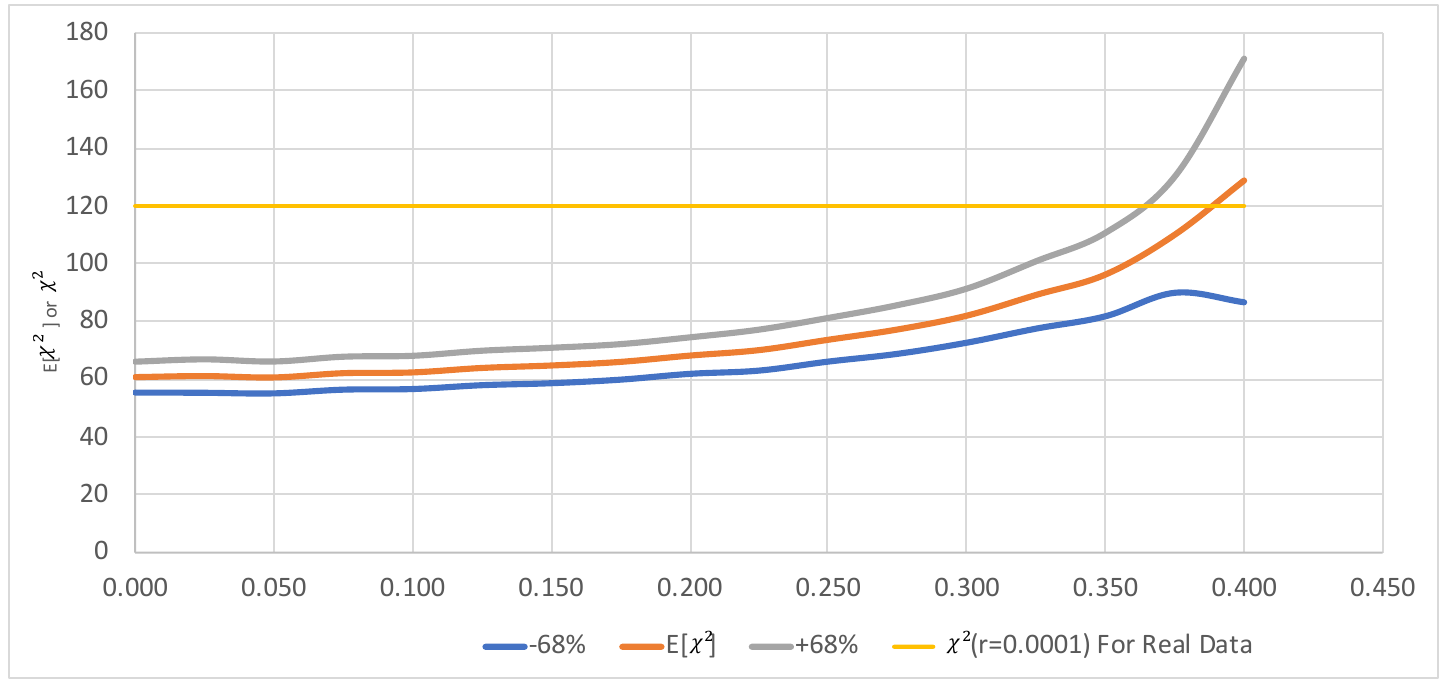}
\vspace{0cm}
\caption{Graph shows the Expectation of $E[\chi^2]$, calculated using $r=0.001$, as a function of relative error, $r_{Dist}$ of the simulated underlying systematic errors, for the ATLAS 7 TeV W,Z data.}\vspace{-0.5cm}
\label{pseudo data 1}
\end{figure}

\begin{figure}
\centering
\hspace{0cm}
\vspace{0cm}
\includegraphics[scale=0.54]{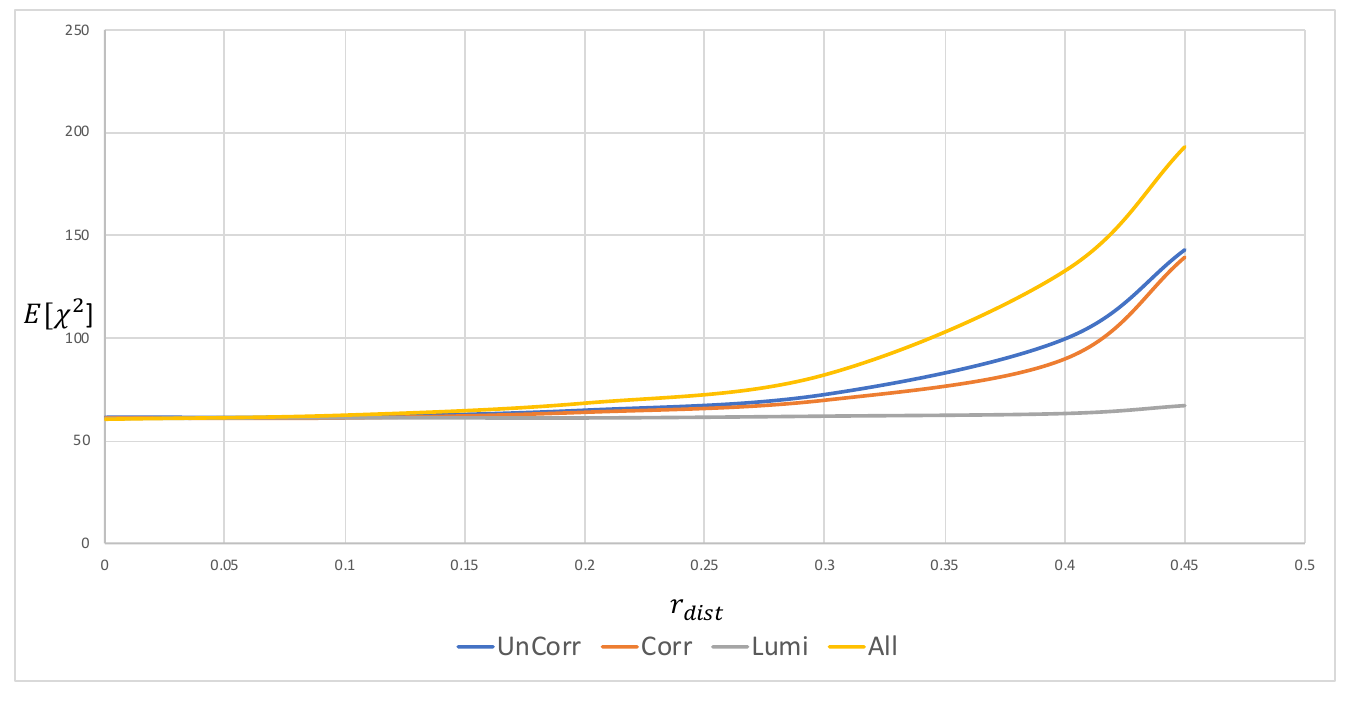}
\vspace{0cm}
\caption{We show how the $E[\chi^2]$ varies as a Function of $r_{\chi^2}$ for the scenarios where $r_{\chi^2}$ is applied to only the uncorrelated systematic errors (labeled UnCorr), only the correlated systematic errors (labeled Corr), only the luminosity error (labeled Lumi), and all the systematic errors (labeled All).}\vspace{-0.5cm}
\label{pseudo data 2}
\end{figure}

\subsubsection{NuSea and SeaQuest Data}

The NuSea~\cite{NuSea:2001idv} and SeaQuest~\cite{SeaQuest:2021zxb,FNALE906:2022xdu} fixed-target Drell-Yan measurements are sensitive to the quark flavour structure, and in particular the $\bar{d}/\bar{u}$ ratio, in the proton. However, it has been observed by several groups \cite{harlandlang2025reassessmentrolehighx,Jing:2023isu,Ball:2021tpx,Hou_2022,Hou_2023,Cocuzza_2021,park2021cj15globalpdfanalysis,Accardi_2023,Alekhin:2023uqx} that these datasets exhibit some degree of tension. It is therefore interesting to examine if this is alleviated by the inclusion of errors--on--errors in the corresponding datasets.

The NuSea data analysed is the cross-section ratio $\sigma^{pd}/2\sigma^{pp}$ shown in Table XI of reference \cite{NuSea:2001idv}. The data composes of 15 data points, each with an uncorrelated statistical error. 
The $\chi^2$ for this NuSea data, calculated in the Gaussian limit, is $\chi^2=20.26$ when using MSHT20 PDFs fitted to data including both the NuSea and the SeaQuest data, $9.48$ when the MSHT20 PDF set is just fitted to data excluding the SeaQuest data, which is the default in the MSHT20 fit, and $130.07$ when the MSHT20 PDF is fitted with the Seaquest but not the NuSea data set.

In the Table X of \cite{NuSea:2001idv} there is a reference to a systematic error of $0.9\%$ of the data point, which, for historical reasons, has been ignored in the MSHT20 $\chi^2$ calculation. The sources of the uncertainty are broken down into rate dependence, target length, beam intensity, attenuation/acceptance and deuterium composition. However, it is not clear whether these are correlated or uncorrelated systematic errors. For instance, the rate-dependence error is likely to be uncorrelated, whereas the deuterium composition element is likely to be correlated.
In Table~\ref{tab:NuSea_SeaQuest_new} we therefore present the impact on the fit quality of the NuSea data (first column) of including this $0.9\%$ systematic error as correlated (``NuSea Data (1)''), or uncorrelated (``NuSea Data (2)''), both as a function of the error-on-error utilised to evaluate the $\chi^2$, $r_{\chi^2}$.
 
As can be seen in the upper part of Table~\ref{tab:NuSea_SeaQuest_new}, the inclusion of this 
$0.9\%$ error as correlated reduces the NuSea $\chi^2$ by around one unit of $\chi^2$ relative to the previous MSHT values.  
However, if we, instead, include an uncorrelated systematic error equal to $0.9\%$ of each data point, then we obtain the output shown in the central part of the same Table~\ref{tab:NuSea_SeaQuest_new} with a further reduction in the $\chi^2$ by around half a unit. Moreover, there is only a very small sensitivity to $r_\chi^2$ when the NuSea data is used to obtain the MSHT20 PDFs. 

A similarly small impact is seen when both NuSea and SeaQuest data (second column) is used to obtain the MSHT20 PDFs, with both the impact of the $0.9\%$ additional uncertainty and of the sensitivity to $r_{\chi^2}$ again being small. However, a much larger sensitivity to the error-on-the error is observed if  
the SeaQuest data is solely used to obtain the PDFs, shown in the last column of Table~\ref{tab:NuSea_SeaQuest_new}. Furtheremore, there is now a much larger impact on the NuSea data $\chi^2$ of treating the $0.9\%$ error in the NuSea data as a correlated or uncorrelated systematic error, with the former resulting in a $\chi^2$ a factor of two better than the latter, and a factor of three better than not including this uncertainty at all ($\chi^2 = 130.07$ in the previous default MSHT20 treatment, as reported earlier). This suggests that the effect of this 0.9\% systematic (and whether it is correlated or not) can be fit away when the NuSea data is included in the fit, but otherwise can have a significant impact on the fit quality.

Turning now to the SeaQuest data, we consider the cross-section ratio $\sigma_{D}/2\sigma_{H}$ from Table 1 of reference \cite{SeaQuest:2021zxb}. We treat the experimental uncertainties as in~\cite{harlandlang2025reassessmentrolehighx}.

In order to include these errors into our $\chi^2$, we write:
\begin{equation}
    \chi^2 = (d - t - \beta r')^T \Sigma_d^{-1} (d - t - \beta r') + (1+\nu)\sum_{i=1}^2 \log(1+r'^2/\nu)
\end{equation}
where $r'$ is solved to minimise the $\chi^2$. 
In the lower part of Table~\ref{tab:NuSea_SeaQuest_new}, we investigate how this data behaves as a function of $\nu = 1/2r_{\chi^2}^2$ for the case where the theory is obtained using the MSHT20 fit obtained using both the NuSea and SeaQuest data, and also obtained using only the SeaQuest data\footnote{Note that as we are using real data, $\nu$ here corresponds always to $r_{\chi^2}$ as $r_{\rm Dist}$ is unknown and set in the data.}.
As we saw for the NuSea data, for the Seaquest data the impact of $r_{\chi^2} > 0$ is relatively small, and the tension between the two data sets does not seem to be alleviated by varying $r_{\chi^2}$. However, if we treat the errors in the extreme cases as correlated or uncorrelated (as shown for the NuSea 0.9\% systematic uncertainty in Table~\ref{tab:NuSea_SeaQuest_new}), then we do observe more impact on this tension.

\begin{table}[!htbp]
    \centering
    \begin{tabular}{|c|c|c|c|}
\hline
$r_{\chi^2}$ & NuSea Only & NuSea + SeaQuest & Sequest Only\\
\hline
\hline
NuSea Data (1)& & &\\
\hline
0.0001 & 8.27 & 19.23 & 46.09 \\
0.1 & 8.27 & 19.23 & 44.38\\
0.2 & 8.29 & 19.24 & 41.01\\
0.3 & 8.30 & 19.25 & 38.29\\
0.4 & 8.33 & 19.28 & 36.54\\
\hline
NuSea Data (2)&&&\\
\hline
0.0001 & 7.85 & 18.69 & 92.66\\
0.10 & 7.87 & 18.71 & 92.30\\
0.20 & 7.93 & 18.76 & 91.05\\
0.30 & 8.01 & 18.85 & 88.71\\
0.40 & 8.12 & 18.95 & 89.45\\
\hline
SeaQuest Data&&&\\
\hline
0.0001 & 82.43 & 9.90 & 7.69 \\
0.1 & 82.44 & 9.91 & 7.70\\
0.2 & 82.48 & 9.94 & 7.73\\
0.3 & 82.54 & 9.97 & 7.78\\
0.4 & 82.57 & 10.02 & 7.84\\
\hline
    \end{tabular}
    \caption{Table showing how the $\chi^2$ varies as a function of $r_{\chi^2}$ for the NuSea and SeaQuest data. The theory for each fit has been calculated from the MSHT20 NNLO fits using either the NuSea data only, or both the NuSea and SeaQuest data, or just the SeaQuest data only. NuSea (1) refers to treating Table X from the NuSea paper as correlated systematic errors, whilst NuSea (2) refers to treating Table X as uncorrelated systematic errors.}
    \label{tab:NuSea_SeaQuest_new} \vspace{-0.5cm}
\end{table}

\subsubsection{ATLAS 7~TeV Jet Data}
\label{ATLAS 7TeV Jet Data}

We next consider the ATLAS measurement of inclusive jet production at 7 TeV~\cite{ATLAS:2014riz}. The data is provided for $R=0.6$ and the scale used is the transverse momentum of the jet, $p_T^j$.
The inclusion of this jet data in the MSHT20 global fit and the issues related to this are discussed in detail in \cite{Harland-Lang:2017ytb}, with further analysis in the subsequent ATLAS 8~TeV inclusive jet paper~\cite{ATLAS:2017kux}. In particular, this includes the need to decorrelate several sources of systematic uncertainty 
with respect to the transverse momentum and the rapidity. 

In the first column of Table~\ref{ATLAS JET data} we show the $\chi^2$ calculated for the 140 data points using equation (\ref{chi2_1 ru and rj t-Dist no constant}) as a function of $r_\chi^2$ used to calculate the $\chi^2$. The behaviour as a function of $r_{\chi^2}$ with no systematic uncertainties decorrelated (first column) is similar to what we saw with the ATLAS $W$, $Z$ data set.
However, $3$ of the correlated systematic errors are based on the difference between alternative Monte Carlo treatments. Therefore, as explained in \cite{Bailey:2020ooq}, it makes sense to decorrelate these systematic errors using, for example, the technique described in \cite{Bailey:2020ooq} section 4.4 (and outlined earlier in Section~\ref{sec:DecorrMSHT}) where each of the $3$ correlated systematic uncertainties are decorrelated into $4$ nuisance parameters. We therefore decorrelate the multi–jet balance asymmetry, the jet flavour response and the multi–jet fragmentation %jes$18$, sys, jes$21$, jes$64$ 
using methodology described by equations (\ref{MSHTdecorra}-\ref{MSHT20decorr equn}). 
The resulting output using these decorrelated systematic errors is shown in the second column of Table~\ref{ATLAS JET data}. 

The last additional error correction that we need to make is the addition of the uncertainty in the hadronic correction calculation. These are treated as correlated systematic errors as they impact all the theoretical points in a similar way. 
In column 3 of Table~\ref{ATLAS JET data} we show the $\chi^2$ as a function of $r_{\chi^2}$ when the error in the hadronic correction (after symmetrisation) is added. 
In addition, the hadronic corrections are evaluated using one Monte Carlo generator and the systematic uncertainties are calculated using an envelope of all corrections obtained using seven alternative generators. Given this method of error calculation, and the fact we would expect some correlation dependency on the kinematic inputs, it is appropriate to use the same decorrelation procedure we have used for the other $3$ decorrelated systematic errors. 
The results of including the decorrelation and the error in the hadronic correction are shown in Table~\ref{ATLAS JET data}. As can be seen there is not a huge impact in the overall $\chi^2$ for this data set, when we vary the value of the relative error, $r_{\chi^2}$. However, there is clearly a significant impact from relaxing the perfectly correlated assumption.

\begin{table}[!htbp]
    \centering
    \begin{tabular}{|c|c|c|c|c|}
    \hline
        $r_{\chi^2}$ & No Decorr & 3 Syst Decorr & Incl. Hadronic& Decorr Hadronic\\
        \hline
0.0001&284.86&243.43&239.73&233.89\\

0.1&284.18&243.02&239.4&233.69\\

0.2&282.04&241.83&238.42&233.06\\

0.3&276.7&240.3&237.15&232.2\\

0.4&269.63&238.31&236.07&230.87\\

\hline
    \end{tabular}
    \caption{Table showing how the $\chi^2$ for 140 data points varies as a function of the relative error, $r_\chi^2$, applied to all the correlated systematic errors for the ATLAS 7 TeV inclusive Jet data. Column 1 shows the $\chi^2$ for the raw data. Column 2 shows the $\chi^2$ when the 3 systematic errors discussed in the text are decorrelated. Column 3 shows the addition of the fully $100\%$ correlated hadronic error to the decorrelated scenario and in column 4 we show what happens when the hadronic error and the other 3 systematic errors are decorrelated.}
    \label{ATLAS JET data}
\end{table}

\subsection{13 TeV Jet Data Analysis using the Error on Error and Decorrelation Procedures}
\label{13 Tev Jet }

In this subsection we carry out a thorough analysis of the $13$ TeV jet data provided recently by the ATLAS \cite{ATLAS2018}, and CMS collaborations \cite{CMS:2021yzl}, \cite{CMS2025}. The three datasets are currently not included in the MSHT20 Global PDF fits and so we shall investigate not only how the data looks using the current MSHT20 PDF sets but also how the inclusion of this data will impact the resulting PDF sets via PDF profiling. In particular, we shall discuss fully the impact of the error on error and the decorrelation methodologies discussed in the previous sections. We do not consider here other sources of theoretical uncertainty such as the scale choice or variation\footnote{Analyses of the scale uncertainties and the potential issues with the choice of certain scales have been performed, demonstrating both the greater variation one obtains for different scale choices in dijet processes in PDF fits~\cite{Ablat:2024muy,Ablat:2024uvg} and pointing out potential issues with the dijet invariant mass, $m_{jj}$, as a scale choice for dijet processes~\cite{Andersen:2026oge}.}. We  leave to a future analysis both a study of these effects and the impact of the inclusion of these data directly into the full global fit~\cite{CridgeLHC13jetsdijetsMSHT}.

\subsubsection{ATLAS 13~TeV Inclusive Jet and Dijet Data}\label{sec:ATLASJetData}

In this section we consider the ATLAS measurements~\cite{ATLAS2018} of inclusive jet and dijet production at 13 TeV. The inclusive jet data are presented double-differentially as a function of the jet transverse momentum, $p_T$, and absolute jet rapidity, $|y|$, while the dijet data are presented as a function of the invariant mass of the dijet system, $m_{jj}$, and as a function of half the absolute rapidity separation between the two highest-$p_T$ jets, denoted $y^*$. Jets are reconstructed using the anti-$k_t$ jet clustering algorithm~\cite{Cacciari_2008} with a radius parameter value of $R = 0.4$. The measurements cover the kinematic region of 100 GeV $< p_T < 3.5$ TeV and $|y| < 3$ for the inclusive jet cross-section, and of 300 GeV $< m_{jj} < 9$ TeV and $y^* < 3$ for the dijet cross-section.

For both the jet and dijet data, there is one statistical error and $335$ correlated systematic errors, with no additional uncorrelated systematic error. The systematic errors relate principally to uncertainties relating to the Jet Energy Scale (JES) and  Jet Energy Resolution (JER), as well as a small additional number of uncertainties relating to e.g. the beam luminosity.

In \cite{ATLAS2018} certain two point uncertainties are highlighted, that are based on  comparisons between two options, generally relating to the Monte Carlo generators or models used in the specific aspect of the measurement. This includes the in situ multijet balance uncertainties which arise from different fragmentation models. The largest sources of two-point experimental uncertainties are the JES flavour response,
the JES multijet $p_T$-balance fragmentation, the pile-up energy density in jets and the non-perturbative/hadronic errors.

\subsubsubsection{Theoretical Inputs}
\label{smoothing}

\begin{figure}
    \centering
    \includegraphics[scale=0.35]{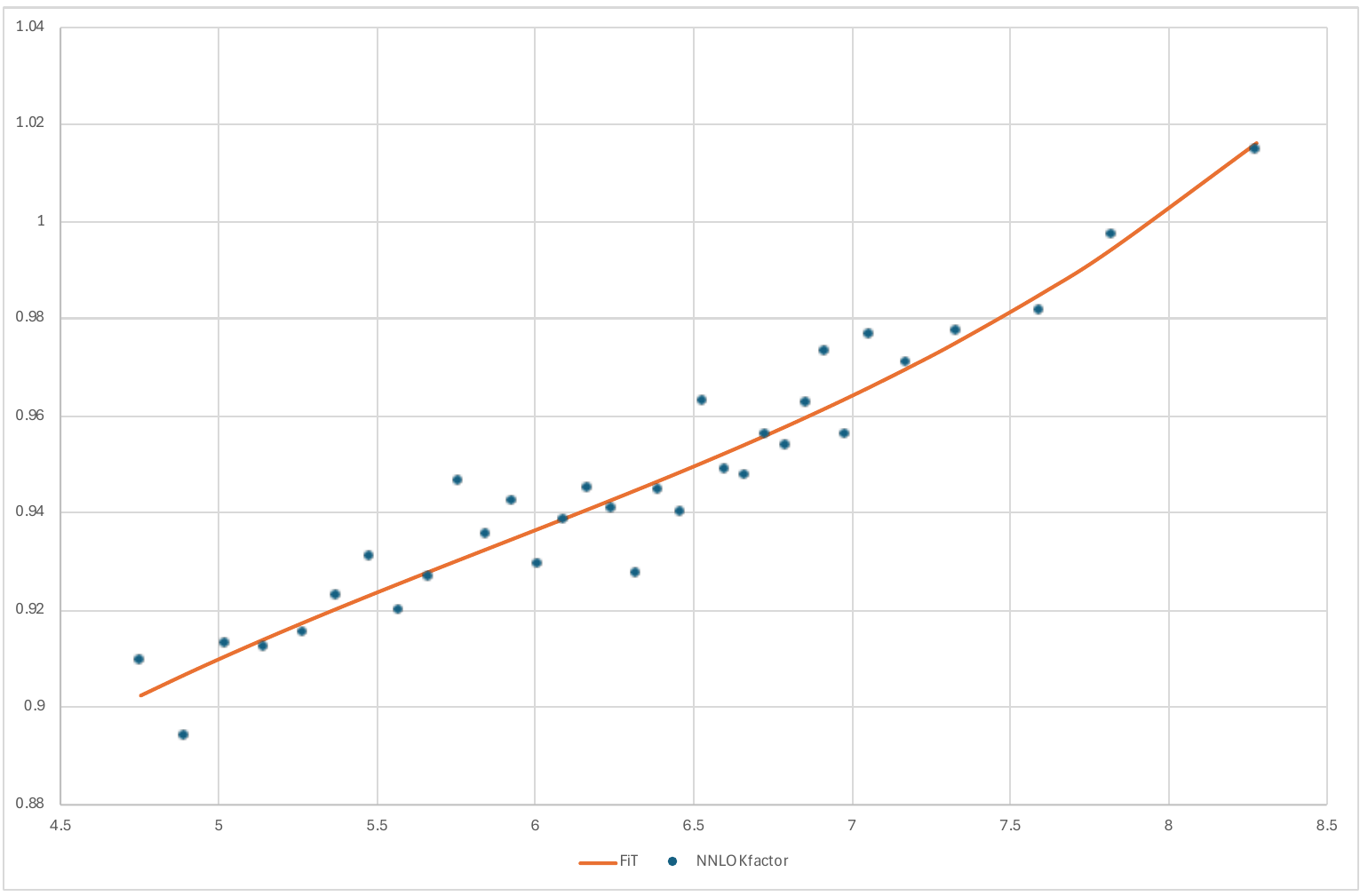}
    \caption{The fitted $K$ factors compared to the NNLO point-wise $K$ factors provided for the $1^{st}$ $y$ bin for the inclusive jet data as a function of $Ln(P_T)$.} 
    \label{ATLAS k factor comparison}
\end{figure}

The theoretical predictions are calculated at NNLO using the MSHT20 NNLO PDF sets, and produced with \texttt{APPLfast} grids~\cite{Poughshare}, which are derived from the  calculations of~\cite{Currie:2016bfm}, \cite{Currie:2017eqf,NNLOJET:2025rno,Gehrmann-DeRidder:2019ibf,Chen:2022tpk}, using full colour corrections. The scale used for the inclusive jet data is $p_T^j$, whilst for the dijet data the scale used is the invariant mass of the dijet system, $m_{jj}$. To overcome issues relating to the Monte Carlo scatter present in these grid results, we as in \cite{PolynomialFit},  derive a polynomial fit for to the NNLO K factors. For each rapidity bin $y$ we in particular fit each $K_{NNLO_i}$ using the following expression:
\begin{equation}
    K_{NNLO_i} = A_i + b_i ln(x_i) + c_i (ln(x_i))^2+ d_i (ln(x_i))^3
    \label{kfactor smoothing}
\end{equation}
where for the inclusive jet data $x=p_T$ and for the dijet data $x=m_{jj}$. As an example you can see the fitted NNLO K-factor versus the NNLO K-factor points for the first rapidity bin for the inclusive jets in Figure~\ref{ATLAS k factor comparison}. A detailed comparison of the effects of different treatments of the K-factor Monte Carlo uncertainty was presented in~\cite{Ablat:2024uvg}.

We in addition include the EW and hadronic corrections provided by the ATLAS collaboration, where in the latter case a corresponding correlated systematic uncertainty is provided and accounted for.

\subsubsubsection{Fit quality}

We begin by considering the impact of potential errors--on--errors, and decorrelations of systematic uncertainties, on the fit quality, $\chi^2$. We recall that this is given by
\begin{equation}
    \chi^2 = \sum_{i=1}^N \left[\frac{(d_{i} - t_i - \sum_{j=1}^M {\beta}_{ij} r'_j)^2}{\sigma_i^2} \right] + \sum_{j=1}^M (1+\nu_j)Ln \left(1 + \frac{{r_j'}^2}{\nu_j} \right)
\end{equation}
such that $r'_j$ are solved so that they minimise $\chi^2$ as discussed in Section~\ref{Error on Error Chapter}.

We first show in tables~\ref{rdep_inclusiveATLAS} and~\ref{rdep_dijATLAS} the $\chi^2$ which is given as a function of the relative error in the systematic error, $r$, where we begin by being agnostic and assuming that all the systematic errors are governed by the same relative error (i.e. $r_i=r$ for $i=1$ to $M=336$) and without decorrelating any systematic uncertainties. As can be seen in the first column of tables~\ref{rdep_inclusiveATLAS} and~\ref{rdep_dijATLAS}, the $\chi^2$ for both the inclusive jet and the dijet datasets is a decreasing function of $r$, with the inclusive jet data being a much stronger function of $r$.

\begin{table}[]
    \centering
    \begin{tabular}{|c|c|c|c|c|}
    \hline
         $r$& No Decorr.& MSHT & Serial & Serial  \\
                 &&& $\rho_{non-overlap} =0$ & $\rho_{non-overlap} =0.95$ \\
         \hline
0.00001&575.9&568.0&402.4&528.2\\
0.1&542.9&536.0&387.9&502.6\\
0.2&451.9&446.4&352.3&432.0\\
0.3&383.1&378.6&319.8&371.3\\
0.4&351.3&347.4&295.2&338.9\\
\hline         
    \end{tabular}
    \caption{The $\chi^2$ for the ATLAS 13~TeV inclusive jet data (with 177 data points), for different values of the relative error $r$ applied to all of the systematic errors, and for different correlations scenarios, as indicated.} 
    \label{rdep_inclusiveATLAS}
\end{table}

\begin{table}[]
    \centering
    \begin{tabular}{|c|c|c|c|}
    \hline
         $r$&  Decorrelated errors & 7 largest errors& Decorrelated + 7 largest errors\\

         \hline
0.00001&402.4&402.4&402.4\\
0.1&401.8&402.1&401.5\\
0.2&399.1&401.2&397.8\\
0.3&386.8&399.7&386.3\\
0.4&369.6&398.2&369.0\\
\hline         
    \end{tabular}
    \caption{As in Table~\ref{rdep_inclusiveATLAS}, but where the relative error, $r$, is only applied to the corresponding $4$ systematic uncertainties that are decorrelated (column 2), only applied to the $7$ largest errors that are not decorrelated (column 3), and only  applied to these  errors and the $4$ errors that are being decorrelated (column 4), as indicated in the table labels. Decorrelation is performed in the $\rho_{overlap}=1$ and $\rho_{non-overlap}=0$ scenario.}
    \label{rdep_inclusiveATLASrdep}
\end{table}

\begin{table}[]
    \centering
    \begin{tabular}{|c|c|c|c|c|}
    \hline
         $r$& No Decorr.& MSHT & Serial & Serial  \\
         &&& $\rho_{non-overlap} =0$ & $\rho_{non-overlap} =0.95$  \\
         \hline
0.00001&266.2&220.4&164.1&240.53\\
0.1&265.2&219.9&164.4&239.9\\
0.2&261.6&218.0&165.4&237.2\\
0.3&244.3&214.8&166.6&224.5\\
0.4&229.5&200.9&167.3&210.6\\
\hline         
    \end{tabular}
    \caption{As in Table~\ref{rdep_inclusiveATLAS} but for the ATLAS 13~TeV dijets data (with 136 data points).}
    \label{rdep_dijATLAS}
\end{table}

\begin{table}[]
    \centering
    \begin{tabular}{|c|c|c|c|}
    \hline
         $r$&   Decorrelated errors & 7 largest errors& Decorrelated + 7 largest errors\\
         \hline
0.00001&164.1&164.1&164.1\\
0.1&164.4&163.9&164.3\\
0.2&165.4&163.3&164.5\\
0.3&166.6&161.5&163.9\\
0.4&167.3&159.4&162.5\\
\hline         
    \end{tabular}
    \caption{As in Table~\ref{rdep_inclusiveATLASrdep}, but for the ATLAS 13~TeV dijets data (with 136 data points).}
    \label{rdep_dijATLASrdep}
\end{table}

We next consider the impact of decorrelating certain systematic errors in the data. In this analysis we  focus on  the $3$ most relevant correlated systematic errors that correspond to 2-point errors, as described in \cite{ATLAS2018}, and the hadronic correction which also of this form. 

Here, we consider two approaches to achieving this. 
First, we use the MSHT20 decorrelation procedure described in~\cite{Bailey:2020ooq}, results for the $\chi^2$ as a function of the relative error, $r$, are shown in Tables~\ref{rdep_inclusiveATLAS} and~\ref{rdep_dijATLAS} in the second column. We observe that the inclusive jet data are less impacted by this method of decorrelation than the dijet data. The inclusive jet data also maintain their stronger dependence on $r$, even after this decorrelation.

Second, we have looked at decorrelating these same 4 systematic errors instead using the serial correlation approach of Section~\ref{De-Correlation Chapter}. Our first assumption is that when using equation (\ref{Decorr}), we have made the choice that:
\begin{equation*}
    F(y_2) = max(y_1,y_2) \hspace{1cm} F(y_1) = min(y_1,y_2) 
\end{equation*}
\begin{equation*}
    F(P_{t_2}) = max((ln[P_{t_1}]),(Ln[P_{t_2}]) \hspace{1cm} F(P_{t_1}) = min((ln[P_{t_1}]),(Ln[P_{t_2}])
\end{equation*}
Clearly, in this methodology we have the flexibility to make a vast number of correlation assumptions and so for simplicity we have chosen two such scenarios. Namely, whilst we take $\rho_{overlap}= 1$ in both cases, we consider two choices of $\rho_{non-overlap}$, 0, yielding the correlation structure we would obtain under the simple Brownian motion assumption, and 0.95, representing a relatively highly correlated scenario.  
Results for the fit qualities are again shown in tables~\ref{rdep_inclusiveATLAS} and~\ref{rdep_dijATLAS} in columns three and four respectively.
We see in both cases a larger fall in $\chi^2$ than we observed using the standard MSHT20 approach. With $\rho_{non-overlap} = 0.95$ the minimum correlation that we produce in our inclusive jet decorrelation grid is $0.96$, demonstrating how limited the actual decorrelation in the MSHT20 procedure is and how sensitive the results are to the shape and magnitude of the decorrelation matrix used. It is also interesting to observe that in all cases where decorrelation is applied, the behaviour of both the inclusive and dijet data with $r$ seems to be quite similar, which means the decorrelation processes is not increasing the sensitivity to the relative error, $r$, as expected.

Finally, we consider the case where the relative error, $r_i$, is applied to just a subset of systematic uncertainties. This is shown for the inclusive jet and dijet data in Tables~\ref{rdep_inclusiveATLASrdep} and \ref{rdep_dijATLASrdep} respectively. These will therefore represent experimentally more reasonable results. We begin by applying the error-on-the-error only to the four sysytematic uncertainties that we chose to decorrelate. Given these are arguably the most uncertain, this is a reasonable, and more conservative, approach\footnote{We note that in~\cite{Canonero:2026dsc}, the authors have taken a slightly different approach for the HERA data, in one case scanning through the different errors to find those with the largest impact, and in another attempting to classify all of the error sources into classes, to which different values of the ``error-on-error'' are applied.}. Results for this, in the serial decorrelation approach and with $\rho_{non-overlap}=0$, are also shown in the first column. 
The effect of the relative error is more muted than before, but is still relatively significant in the inclusive jet case, as may be expected from the fact that these systematic errors are relatively large relative to the other $100 \%$ correlated errors. On the other hand, for the dijet case the effect is small as before, with the $\chi^2$ again increasing very slightly with $r$. 

Also shown in Tables~\ref{rdep_inclusiveATLASrdep} and~\ref{rdep_dijATLASrdep} is the impact of applying a non zero $r$ to just the 7 largest systematic uncertainties (second column) or to the combination of these 7 errors and the 4 decorrelated errors (third column).
We can see that when we apply the non-zero $r$ to only the $7$ largest errors that are not decorrelated the sensitivity of the $\chi^2$  to $r$ is rather small in the inclusive jet case, whilst in the dijet case the behaviour is altered, with the $\chi^2$ again becoming a decreasing function of $r$. However, if we include all $11$ errors then the impact is not significantly different to only including the decorrelated errors, which is still significantly different from applying $r$ to all the systematic errors. This effect was reproduced when we change the $\rho_{non-overlap}$ to $0.95$ and $1$, the latter representing no decorrelation. Therefore, it is clear that even though the remaining errors are relatively small their impact on the behaviour of the overall $\chi^2$ is very significant. Therefore we find that adding an error on the error only to the experimentally most motivated cases of the four systematic uncertainties determined from two-point comparisons and decorrelated, can notably improve the fit quality in the inclusive jet case relative to only decorrelating them (which in turn substantially improved the fit quality relative to the no decorrelation case). On the other hand, for the dijet data there is little improvement beyond that already achieved via the decorrelation of these uncertainties.

\subsubsubsection{MSHT20 PDF Eigenvector and Profiling Analysis}
\label{sec:ATLAS13PDFprof}

The MSHT20 NNLO PDF set provides a set of 32 eigenvectors, each with an up and down eigenvector. We can use these eigenvectors to analyse what impact this ATLAS 13~TeV jet data, if included in the full PDF fit, would have on the resulting PDFs. 

\begin{center}
\begin{figure}
\centering
\hspace{0cm}
\includegraphics[scale = 0.57,trim=0cm 0cm 0cm 0cm,clip]{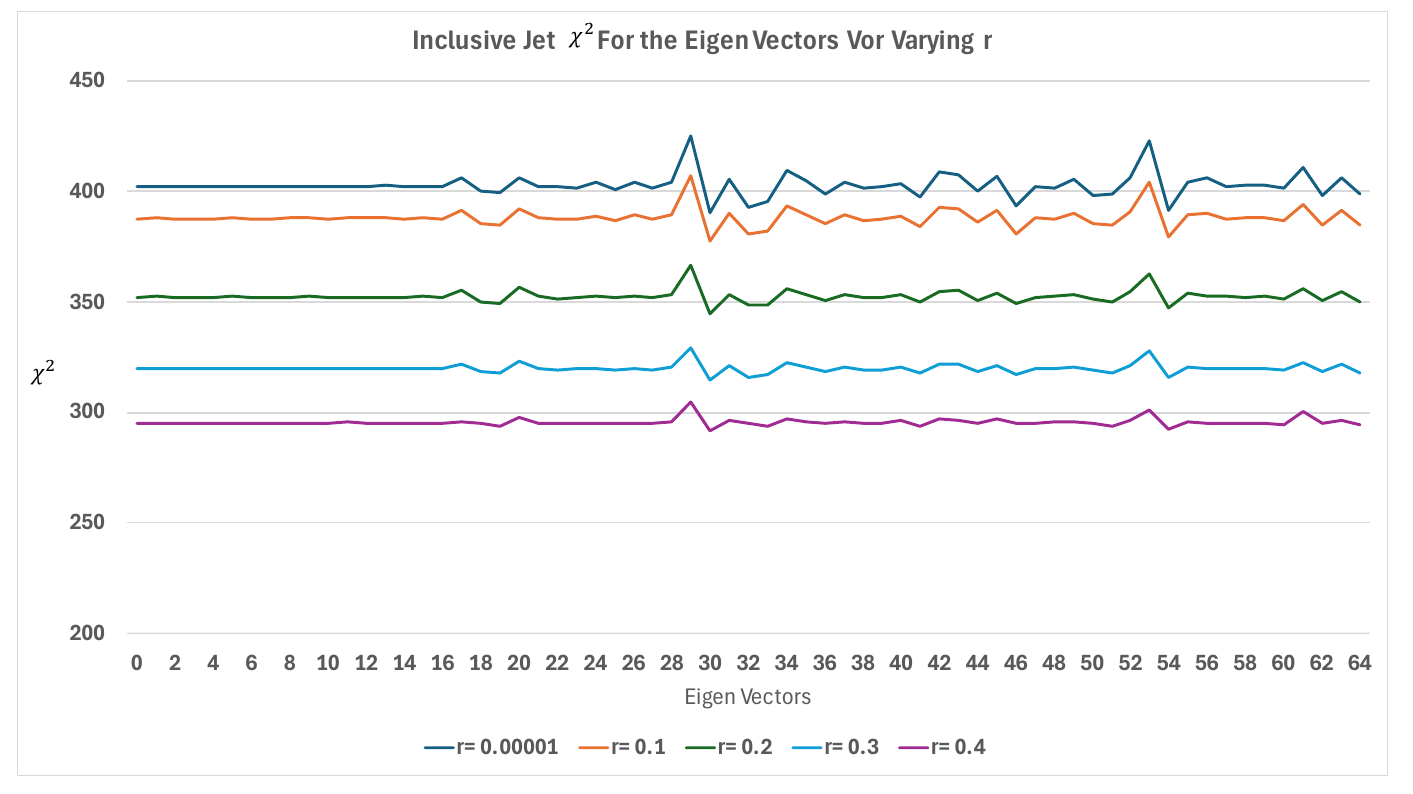}
\includegraphics[scale = 0.57]{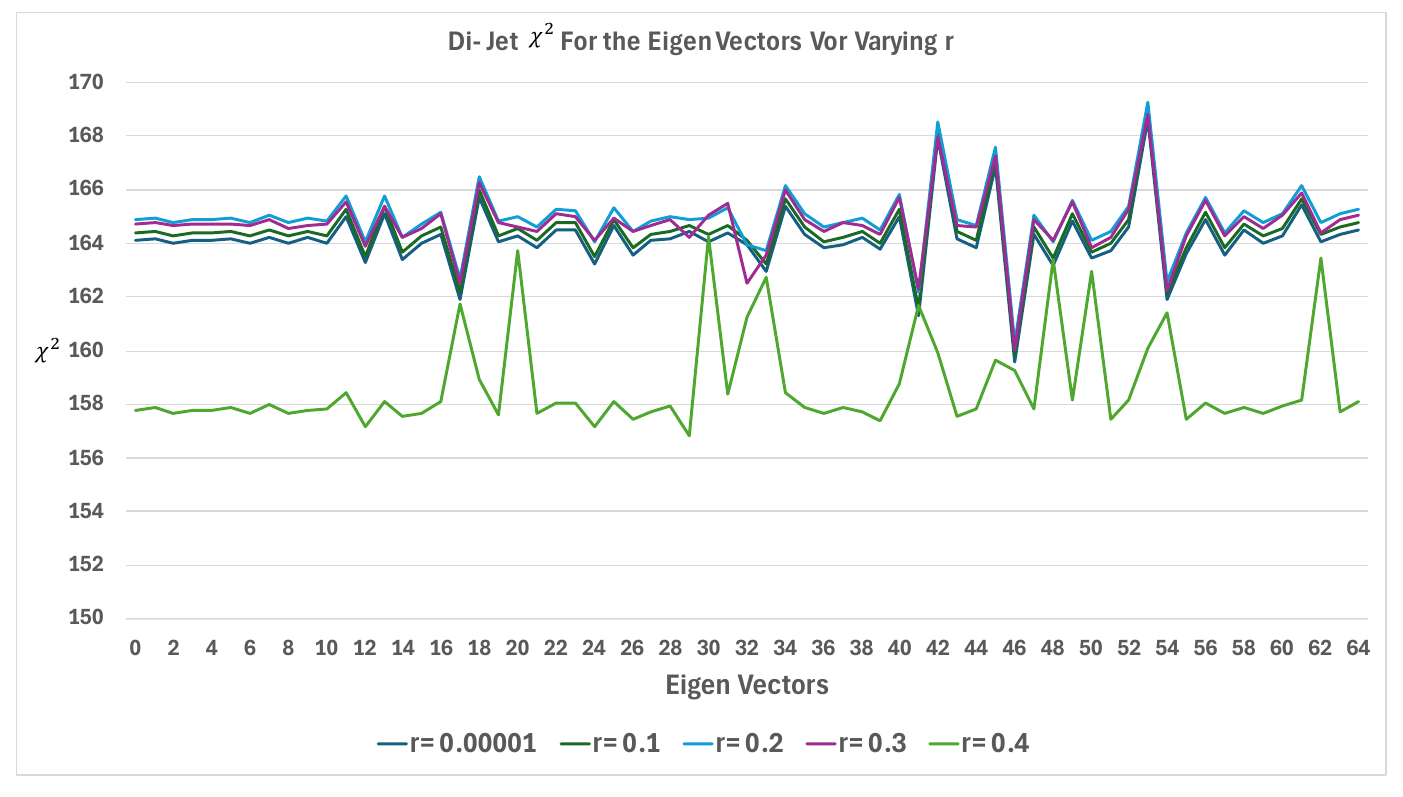}
\caption{Graph to show the values of $\chi^2$ for the different eigenvectors as a function of the relative error, $r$, when applied to all the systematic errors. This graph is for the case of either (upper) the inclusive jet data, or (lower) the dijet jet data, with the 4 systematic errors discussed in the text decorrelated using the serial correlation procedure with $\rho_{overlap}=1$ and $\rho_{non-overlap}=0$.} 
\label{ATLAS 13 Fig}
\end{figure}
\end{center}

First, using these different eigenvectors we can produce 64 different theory vectors for both the inclusive jet data and the dijet data. For each of these theory vectors we  
investigated the behaviour of the $\chi^2$ for varying values of the relative error, $r$, applied to all the systematic errors, and where we have decorrelated the same 4 systematic errors as in the last section using the serial correlation procedure with $\rho_{overlap}=1$ and $\rho_{non-overlap}=0$. As can be seen in Figure \ref{ATLAS 13 Fig}, the inclusive jet data (upper) were most impacted by the eigenvectors 29 and 30, 31 and 32, 33 and 34, 45 and 46, and 53 and 54, where as the dijet data (lower) were most impacted by the pairs 17 and 18, 33 and 34, 41 and 42, 45 and 46, 47 and 48, and 53 and 54.
If we compare these eigenvectors pairs to Table~11 of \cite{Bailey:2020ooq}, we observe that these eigenvectors are most impacted by the gluon and $u_V$ PDFs, leading us to deduce that these two PDFs should be affected by the inclusion of this data. However, 
for the dijet data there is also some impact due to the $\bar{d}-\bar{u}$ PDF via the MSHT20 eigenvector 24 (i.e. pair 47, 48). 

In order to further analyse the impact of these new datasets on the PDFs, we can perform a PDF profiling exercise. In this way we can assess the pulls and constraints placed on the PDF eigenvectors by these new 13~TeV ATLAS inclusive jet and dijet datasets. However, we note that profiling in this manner relies on the validity of the description of the PDF parameter space by the eigenvectors of the input PDF. These approximations therefore fail when the pulls or constraints on the PDFs are large, in which case a full new global fit including these data must be performed. Whilst we leave this exercise to future work~\cite{CridgeLHC13jetsdijetsMSHT}, one should be aware of these caveats when interpreting profiling studies.

In the standard method of Hessian Reweighting \cite{Paukkunen:2014zia} by profiling, the technique depends on the fact that the covariance matrix is constant. However, in the ATLAS 13 TeV data we have two systematic errors, the hadronic errors and the luminosity, which are both functions of the theoretical value. Therefore, in order to be precise, as we solve for the weights we need to also recalculate the covariance matrix.
This means that we are required to iterate, as opposed to using a close form equation as is the case in the standard Hessian approach.
We also know that for the case where $r>0.00001$, the standard hessian approach described in \cite{Paukkunen:2014zia} may not be best suited, as any expansion in $\chi^2$ should be a function of a non-zero $r$.
Therefore, we potentially require a different approach. 
 
For the theoretical values produced by the MSHT20 fitting procedure, we have a minimum in our $\chi^2$. Approximately speaking, the MSHT20 $\chi^2$ should follow a quadratic function as we move away from the minimum in the direction of each eigenvector. However, this quadratic function is different for a shift in the positive eigenvector direction to any shift in the negative direction. Therefore, if we shift the central PDF theoretical prediction, $t(S_0)$, to $t(S_0)+w_k(t(S_k^{\pm})-t(S_0))$, where $w_k$ is some weight and $t(S_k^{\pm})$ is the theoretical value for the $k^{th}$ positive (up) or negative (down) eigenvector, the change in $\chi^2$ will be given by:
\begin{equation}
    \chi^2_{NEW} = \chi^2(S_0) + \sum_{k=1}^{N=32} w_k^2 \left[H(w_k) (T^+_k)^2 +(1-H(w_k))(T^-_k)^2 \right]
    \label{Base Data chi2}
\end{equation}
where $H(x)$ is the Heaviside function and is equal to $1$ if $x \geq 0$ and is equal to $0$ if $x<0$. $T^\pm_k$ are the up and down changes (i.e. tolerances) in $\chi^2$ of the MSHT20 for a move to the up or down PDF eigenvector. The values of $T^\pm_k$ are provided in Table~10 of \cite{Bailey:2020ooq}.

For any data not in the input fit MSHT20 PDFs, or new data added to it via profiling (or refit), we can approximate the $\chi^2$ behaviour as a parabola plus a linear in these weights, where the linear piece accounts for the fact most data do not sit at the overall minimum due to the competing dataset constraints:
\begin{equation}
    \chi^2_{New Data}(S_k) = A_kw_k^2 + B_kw_k + C
    \label{Quadratic for New data}
\end{equation}
where $A_k$ and $B_k$ and $C$ are 
\begin{equation*}
    A_k = \frac{\chi^2[S_k^+] +\chi^2[S_k^-]-2\chi^2[S_0]}{2} \hspace{0.5cm} B_k = \frac{\chi^2[S_k^+] -\chi^2[S_k^-]}{2} 
  \end{equation*}
\begin{equation}
C = \chi^2[S_0]
  \label{a_k and B_k Hera}    
\end{equation}

Then by minimising the joint $\chi^2$ of the MSHT20 and new datasets we can obtain the approximate new weights and new tolerances within the limitations of profiling:
\begin{equation}
    \chi^2_{MSHT20}(\mathbf{w})  + \chi^2_{New Data}(S_k),
    \label{chi^2 quadratic MSHT20 jets}
\end{equation}
where $w_{min}$ is given by:
\begin{equation}
    w_{{min}_k} = \frac{-B_{NewData_k}}{2 A_{NewData_k} + 2((T_k^+)^2H(w_{min_k})+(T_k^-)^2(1-H(w_{min_k})))}
    \label{w_min quadratic newdata + assymetric msht20 Atlas}
\end{equation}
and the new tolerances for the combined data are given by, for $w_{min} \geq 0$:
\begin{equation*}
    \hat{T}_k^+ = [(1+w_{min_k})^2 A_{ND_k}+(1+w_{min_k})B_{ND_k} - ((w_{min_k})^2 A_{ND_k}+(w_{min_k})B_{ND_k}) 
\end{equation*}    
\begin{equation*}
    + (T_k^+)^2 (1+w_{min_k})^2 - (T_k^+)^2 (w_{min_k})^2]^\frac{1}{2}
\end{equation*}    
\begin{equation*}
    \hat{T}_k^- =  [(-1+w_{min_k})^2 A_{ND_k}+(-1+w_{min_k})B_{ND_k} - ((w_{min_k})^2 A_{ND_k}+(w_{min_k})B_{ND_k}) 
\end{equation*}
\begin{equation}
    + (T_k^-)^2 (1+w_{min_k})^2 - (T_k^+)^2 (w_{min_k})^2]^\frac{1}{2}
    \label{hat t_k+ quadratic newdata asymmetric msht20 Atlas}
\end{equation}
where we have abbreviated $NewData$ to $ND$, and for $w_{min} < 0 $, 
\begin{equation*}
\hat{T}_k^+ = [(1+w_{min_k})^2 A_{ND_k}+(1+w_{min_k})B_{ND_k} - ((w_{min_k})^2 A_{ND_k}+(w_{min_k})B_{ND_k}) 
\end{equation*}
\begin{equation*}
    + (T_k^+)^2 (1+w_{min_k})^2 - (T_k^-)^2 (w_{min_k})^2]^{\frac{1}{2}}
\end{equation*}
\begin{equation*}
    \hat{T}_k^- =  (-1+w_{min_k})^2 A_{ND_k}+(-1+w_{min_k})B_{ND_k} - ((w_{min_k})^2 A_{ND_k}+(w_{min_k})B_{ND_k}) 
\end{equation*}
\begin{equation}
    + (T_k^-)^2 (-1+w_{min_k})^2 - (T_k^-)^2 (w_{min_k})^2]^\frac{1}{2}
    \label{hat t_k- quadratic newdata asymmetric msht20 Atlas}
\end{equation}

\begin{center}
\begin{figure}
\centering

\includegraphics[scale = 0.8]{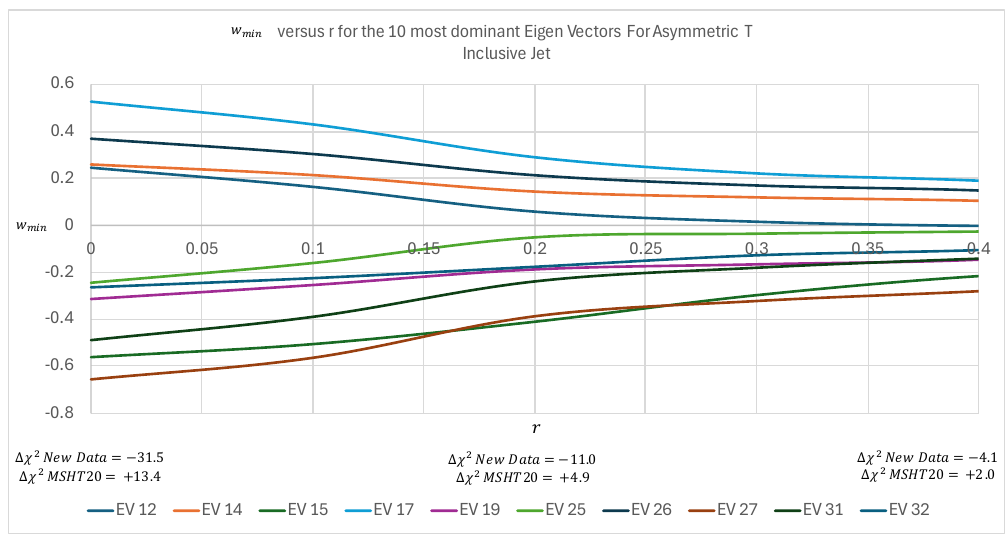}
\includegraphics[scale = 0.8]{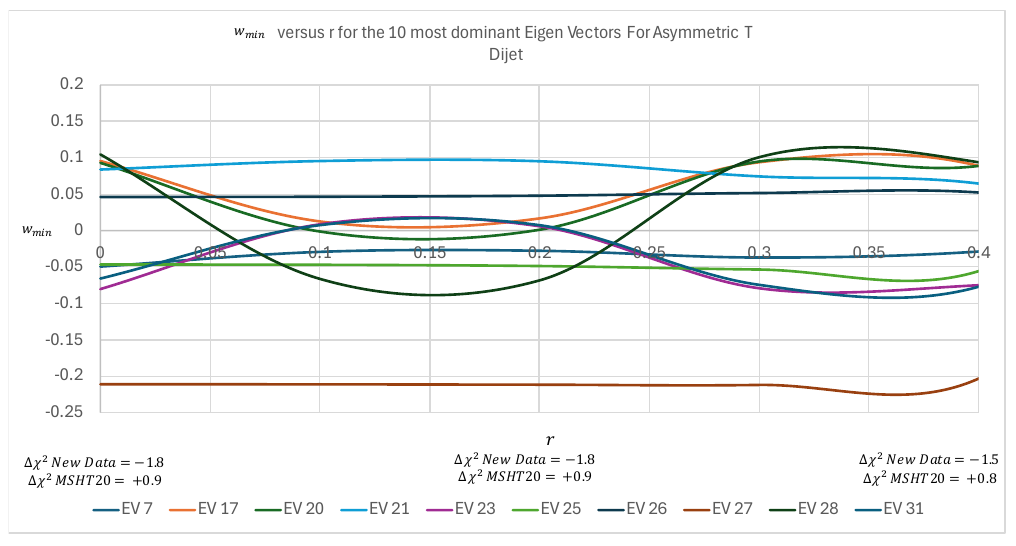}

\caption{A graph to show how the values of $w_{min_k}$ calculated for the inclusive jet (upper) and dijet (lower) scenarios varies as a function of the relative uncertainty, $r$, in the correlated systematic errors for the 10 largest eigenvectors. This is calculated using the asymmetric tolerances and theory values, using equation~(\ref{w_min quadratic newdata + assymetric msht20 Atlas}). We also show the change ($\Delta$) in $\chi^2$ for the New Data, the original MSHT20 data. The relative error, $r$, is applied to all the correlated systematic errors. 
} 
\label{ATLAS w_min quadratic new data + assymetric msht20 - 10EV}
\end{figure}
\end{center}

In Figure~\ref{ATLAS w_min quadratic new data + assymetric msht20 - 10EV} (upper) we show graphically how the $w_{min_k}$ for the inclusive jet data behaves with the relative uncertainty $r$ of the correlated systematic errors for the eigenvector pairs with the $10$ largest values of $w_{min_k}$, several of which correspond to those which demonstrated the largest change in $\chi^2$ upon scanning along the eigenvectors in Figure~\ref{ATLAS 13 Fig}~(upper). In the lower part of the same Figure~\ref{ATLAS w_min quadratic new data + assymetric msht20 - 10EV} we then show the corresponding behaviour of the eigenvectors with the 10 largest $w_{min_k}$ for the dijet data and how they vary with $r$. 
As can be seen, the $w_{min}$ are in general significantly larger for the inclusive jet data than the dijet data, implying that the inclusive dataset would have a significantly larger impact on the MSHT20 PDF set if it was included. Also we observe that the $w_{min,k}$ decrease as a function $r$ for the inclusive jet data, demonstrating that this data impacts less on the central MSHT20 PDF set as we increase $r$. 

The penalty term that measures the deterioration that fitting the new data would have on a global fit is \cite{Paukkunen:2014zia}:
\begin{equation}
P \equiv \sum_{k=1}^{N_{eig}} \left[ \left( \frac{T_k^+ + T_k^-}{2}\right) w_{{min}_k} \right]^2.
\label{P def ATLAS}
\end{equation}
In Figure~\ref{ATLAS w_min quadratic new data + assymetric msht20 - 10EV} we also provide the values for the change in $\chi^2$ for the new data and the original MSHT20 data for $r=0.00001$, $r=0.2$, and $r=0.4$ for both the inclusive jets and the dijets for the case of asymmetric theoretical values using the asymmetric MSHT20 tolerances. The penalty term, as defined in equation~(\ref{P def ATLAS}), for the inclusive jet data is $P=17.2,7.0,2.7$\footnote{Note these penalty values are different to the $\Delta\chi^2 MSHT20$ values given in Figure~\ref{ATLAS w_min quadratic new data + assymetric msht20 - 10EV} as the penalty term is symmetrised, unlike the changes in the MSHT20 fit quality.} and for the dijet data is $P=0.9,0.9,0.8$ for $r_{\chi^2} = 0.0001,0.2,0.4$ respectively. 
As can be seen in all the cases the inclusive jet is the most impactful data by far, but interestingly its impact decreases from very impactful for small $r$, to not impactful at large $r$, showing that if the assumptions about the knowledge of the uncertainties are underestimated the impact of a new dat set is naively overestimated and/or the degree of tension between data sets overestimated.  

\begin{center}
\begin{figure}
\hspace{0cm}
\centering
\includegraphics[width=13cm, height=16cm]{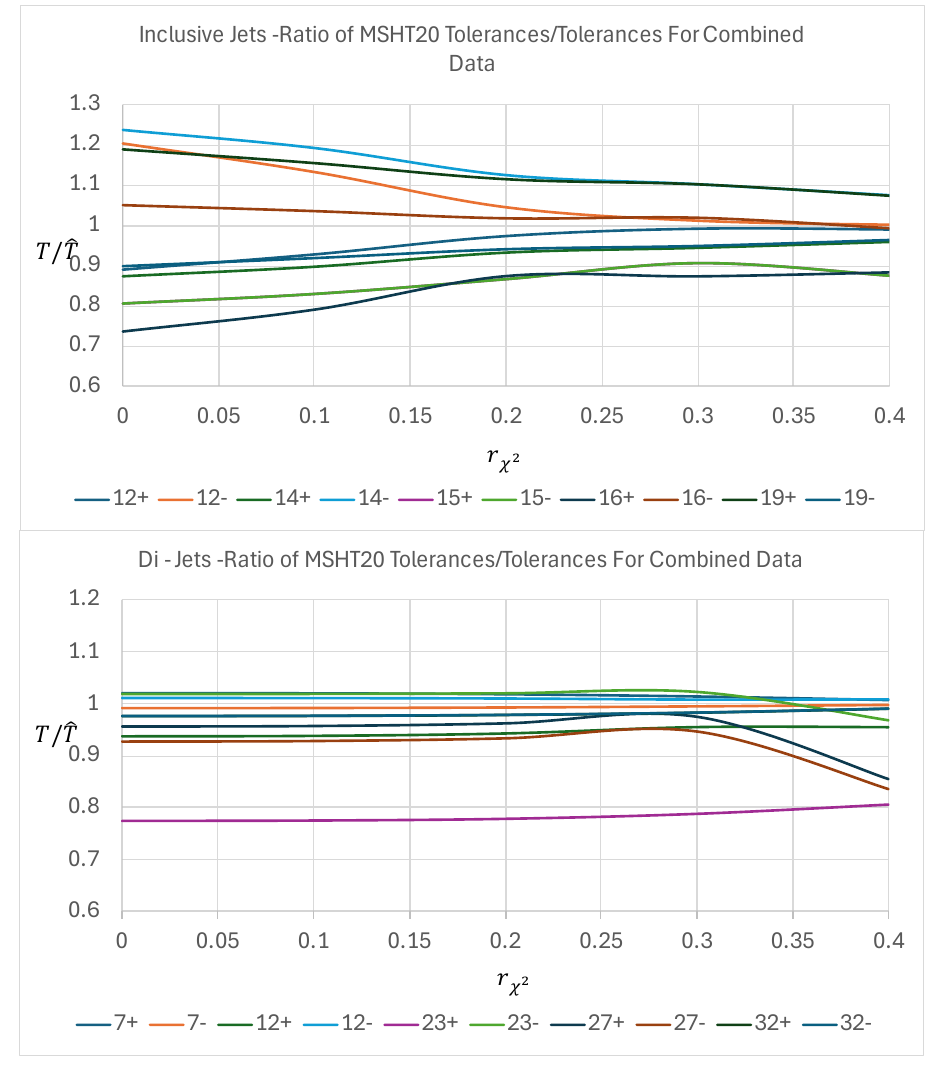}

\caption{The figure show how the ratio $T^\pm_k/\hat{T}_k^\pm$ calculated for the inclusive jet (upper) and dijet (lower) scenarios varies as a function of the relative uncertainty, $r$, in the correlated systematic errors for the 10 largest eigenvectors. This is calculated using asymmetric tolerances and theory values, therefore $\hat{T}_k+$ uses equation (\ref{hat t_k+ quadratic newdata asymmetric msht20 Atlas}) and $\hat{T}_k-$ uses equation (\ref{hat t_k- quadratic newdata asymmetric msht20 Atlas}). The relative error, $r$, is applied to all the correlated systematic errors.}
\label{ATLAS tk+ quadratic new data + assymetric msht20}
\end{figure}
\end{center}

 In Figure~\ref{ATLAS tk+ quadratic new data + assymetric msht20} 
 we show the $\hat{T}^{\pm}_k$ calculated using the equations~(\ref{hat t_k+ quadratic newdata asymmetric msht20 Atlas}) and (\ref{hat t_k- quadratic newdata asymmetric msht20 Atlas}) for $\hat{T}^\pm_k$ for the most impacted eigenvectors (12, 14, 15, 16, and 19)  
 for the inclusive jet case. The impact on the tolerances for the dijet data are much more limited as you would expect given the smaller $w_{min,k}$. The exception to this is eigenvector 23 where we see a large change. This is due to the combination that the MSHT20 PDFs have very asymmetric tolerances ($T_k^+=1.84$ and $T_k^-=4.96$) and the MSHT20 PDFs are quite far from the minimum for the new ATLAS 13~TeV dijet data, therefore the changes in the $\Delta\chi^2$ for the new data are also large.

%\TC{Removed symmetric tolerances, asymmetric theory case and rewritten}

\begin{center}
\begin{figure}
\centering
\hspace{0cm}
\includegraphics[scale = 0.8]{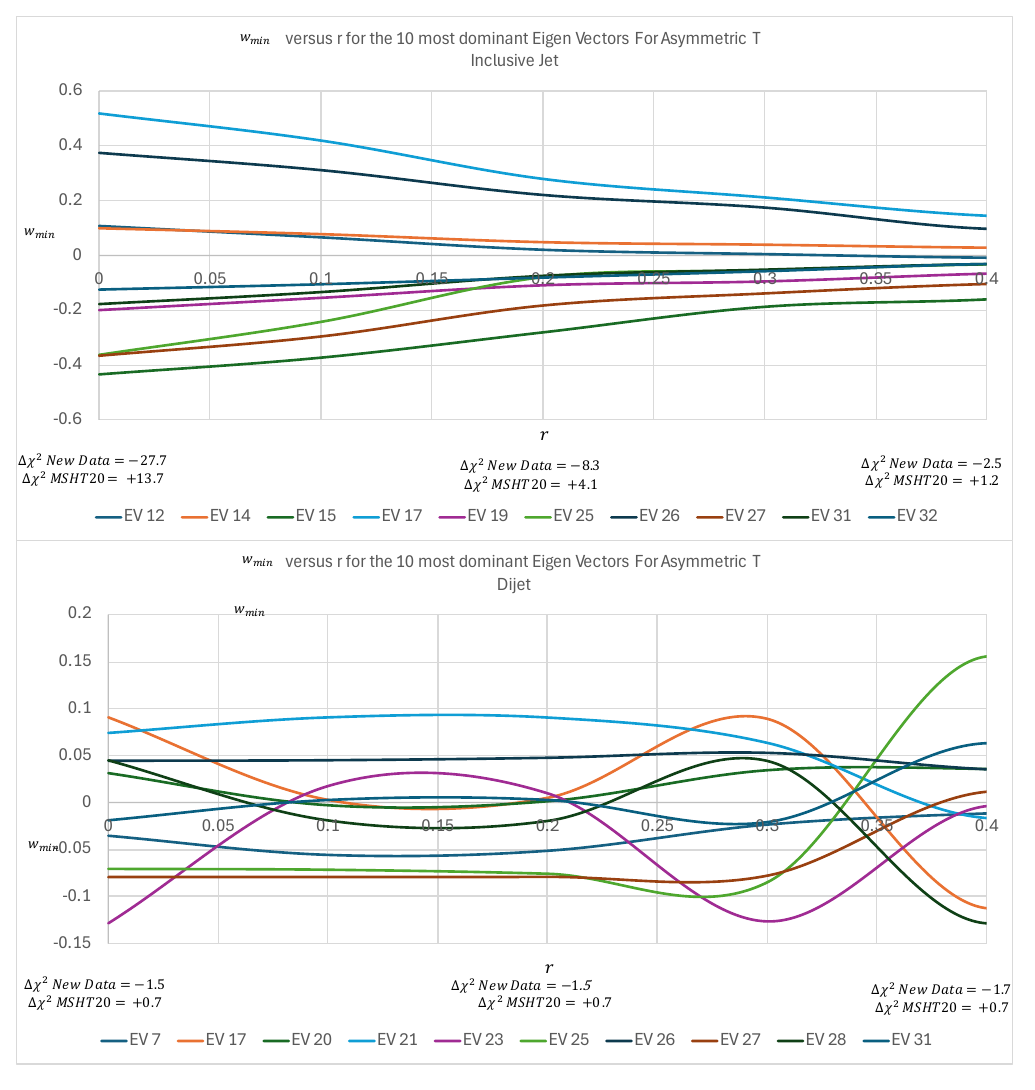}
\caption{A graph to show how the values of $w_{min_k}$ calculated for the inclusive jet (upper) and dijet (lower) scenarios varies as a function of the relative uncertainty, $r$, in the correlated systematic errors for the 10 largest eigenvectors. This is calculated using the symmetric tolerances and theory values, using equation~(\ref{w_min sym theory and MSHT20 ATLAS}). We also show the change ($\Delta$) in $\chi^2$ for the New Data, the original MSHT20 data. The relative error, $r$, is applied to all the correlated systematic errors.}
\label{ATLAS w_min quadratic symmetric theory + symetric msht20}
\end{figure}
\end{center}

\begin{figure}
    \centering
    \includegraphics[scale = 0.75]{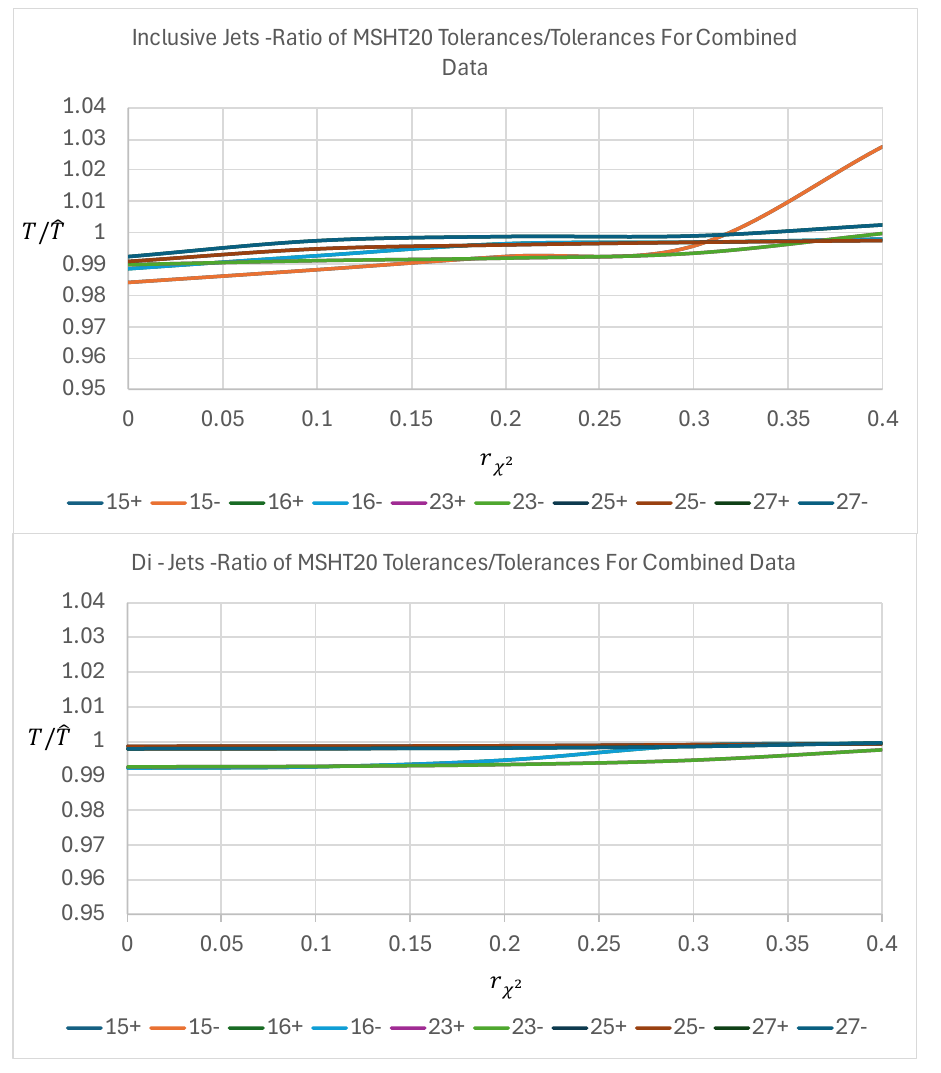}
    \caption{
    The figure shows how the ratio $T^\pm_k/\hat{T}_k^\pm$ calculated for the inclusive jet (upper) and dijet (lower) scenarios varies as a function of the relative uncertainty, $r$, in the correlated systematic errors for the 10 largest eigenvectors. This is calculated using symmetric tolerances and theory values, therefore $T_k^\pm/\hat{T}_k\pm$ is calculated using equations~(\ref{tk- sym theory and MSHT20 Atlas}) and (\ref{tk+ sym theory and MSHT20 Atlas}).The relative error, $r$, is applied to all the correlated systematic errors.}
    \label{ATLAS tk+ quadratic symmetric theory + symetric msht20}
\end{figure}

\subsubsubsection{Symmetrising The Theory}
\label{Alternative Approach to Hessian RE-weighting 2}
We can also look at the same analysis but in the fully symmetrised case, where the $\chi^2(S_k^\pm)$ have been calculated using symmetrised theory numbers and the tolerances are symmetrised. That is, we define the theory numbers used for the calculation of the different $\chi^2$ using:
\begin{equation}
    \tilde{t}(S_k^\pm) = t(S_0) \pm \frac{t(S_k^+) - t(S_k^-)}{2}
\end{equation}
This results in $w_{min_k}$:
\begin{equation}
    w_{{min}_k} = \frac{-B_{NewData_k}}{2 A_{NewData_k} + 2\left(\frac{T_k^-+T_k^+}{2}\right)^2}
    \label{w_min sym theory and MSHT20 ATLAS}
\end{equation}
and in $\hat{T}_k^\pm$:
\begin{align}
    \hat{T}_k^- = & \bigg(\left(\frac{T_k^-+T_k^+}{2}\right)^2 [(-1+w_{min})^2 - (w_{min})^2]+ A_k (-1+w_{min})^2 \notag \\ 
    & +B_k(-1+w_{min}) - (A_k (w_{min})^2+B_k(w_{min}))\bigg)^\frac{1}{2}
    \label{tk- sym theory and MSHT20 Atlas}
\end{align}
\begin{align}
    \hat{T}_k^+ = & \bigg(\left(\frac{T_k^-+T_k^+}{2}\right)^2[(1+w_{min})^2 -(w_{min})^2]+ A_k (1+w_{min})^2 \notag \\ 
    & +B_k(1+w_{min}) - (A_k (w_{min})^2+B_k(w_{min}))\bigg)^\frac{1}{2}
    \label{tk+ sym theory and MSHT20 Atlas}
\end{align}
In Figure~\ref{ATLAS w_min quadratic symmetric theory + symetric msht20} we show $w_{min_k}$, and in Figure~\ref{ATLAS tk+ quadratic symmetric theory + symetric msht20} 
we show $\hat{T}_k^{\pm}$ using this symmetrised approach. We notice that the resulting $w_{min}$ for both the inclusive jet and dijet are very similar to the asymmetric results, verifying that the inclusive jet data will have by far the bigger impact on the MSHT20 PDFs if this data is included in the global fit. However, we observe symmetrising the theory and the MSHT20 tolerances reduces the change in the new tolerances significantly, implying that the change in the resulting errors will be reduced if we treat the theoretical values in this manner. 

As we did for the asymmetric Hessian analysis, in Figure~\ref{ATLAS w_min quadratic symmetric theory + symetric msht20} we show the values of change in $\chi^2$ for the new data and the the original MSHT20 data set for both the inclusive jets and the dijets, using the symmetrical theory method for the values $r=0.0001$, $0.2$ and $0.4$. Given the symmetrisation of the Tolerances for the MSHT20, we observe that the penalty term is equal to the change in $\chi^2$ for the original MSHT20 data. Again we observe that the inclusive jet is the most impactful, and this impact on the global fit decreases from very impactful for small $r$, to not impactful at large $r$. Furthermore, in Figure~\ref{ATLAS tk+ quadratic symmetric theory + symetric msht20} we show the impact on the tolerances relative to those in the input MSHT20 PDFs and see very limited impacts for both the inclusive jet and dijet data.

\begin{center}
\begin{figure}
\centering
\includegraphics[scale = 0.8]{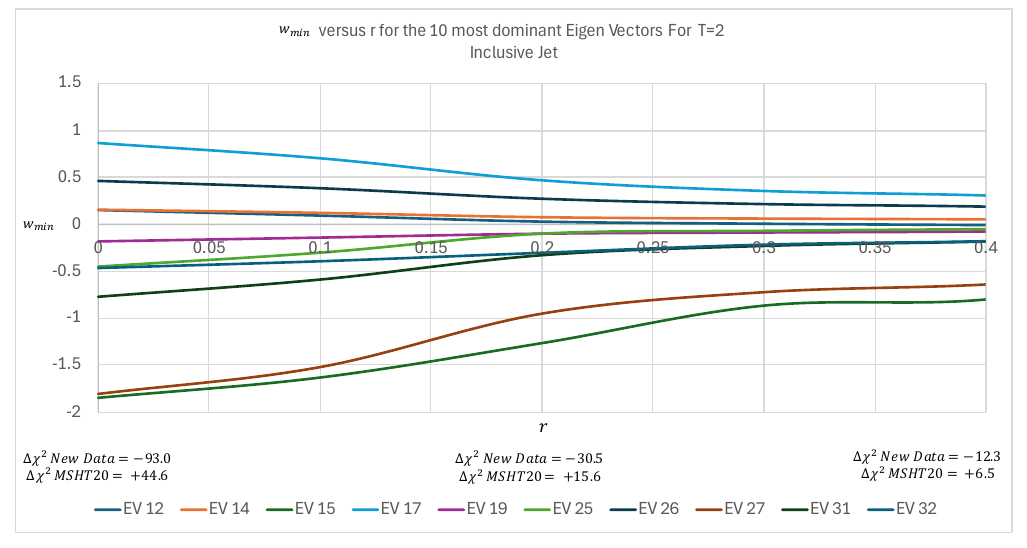}
\includegraphics[scale =0.8]{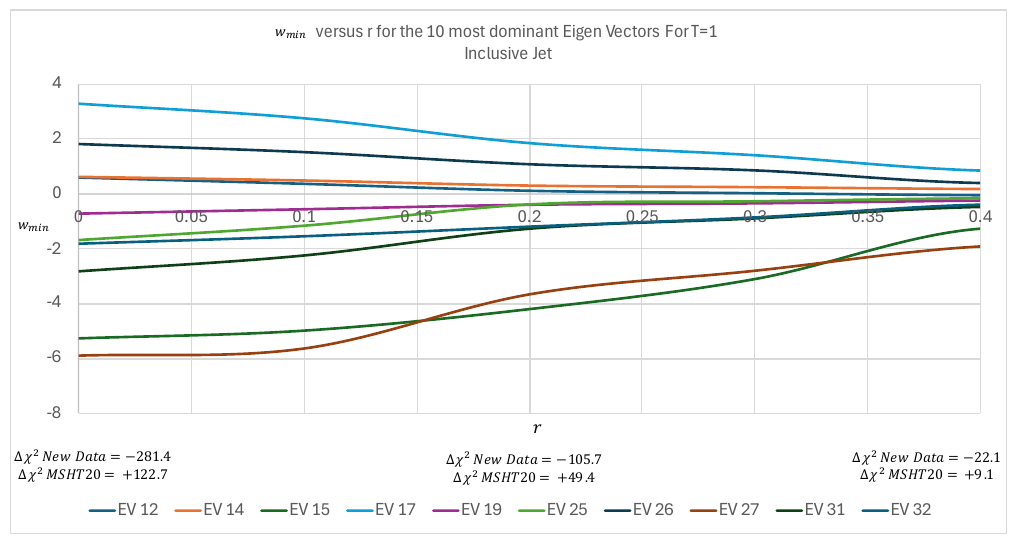}
\caption{
A graph to show how the values of $w_{min_k}$ calculated for the inclusive jet data varies as a function of the relative uncertainty, $r$, in the correlated systematic errors for the 10 largest eigenvectors. This is calculated using the symmetric tolerances and theory values, using equation~(\ref{w_min sym theory and MSHT20 ATLAS}). However, now we assume that the MSHT20 tolerances are instead a constant $T^+=T^-=2$ (upper) or $T^+=T^-=1$ (lower). We also show the change ($\Delta$) in $\chi^2$ for the New Data, the original MSHT20 data. The relative error, $r$, is applied to all the correlated systematic errors.
} 
\label{ATLAS w_min quadratic new data assymetric msht20 10EV T=2}
\end{figure}
\end{center}

For completeness, we also show in Figure~\ref{ATLAS w_min quadratic new data assymetric msht20 10EV T=2} 
what happens to the Inclusive jet $w_{min_k}$ for the 10 most important eigenvectors if we were to set the  MSTH20 tolerances to $T^+=T^-=2$ (upper) and $T^+=T^-=1$ (lower) respectively. As can be seen as we do this the size of $w_{min_k}$ becomes much larger as we reduce the size of $T^\pm$. This effect is caused by the relatively increased weighting of the new data in the global fit. Interestingly, for this data set approximately the same results are obtained for our default tolerance and $r=0$ as for a choice of $T^{\pm}=2$ if $r=0.25-0.3$. Hence, if the genuine value of $r$ is about $0.25-0.3$ then a tolerance of about $T\approx 2$ would be more appropriate than the default value which averages to $T\approx 3$. 

\vspace{-1.5cm}

\subsubsubsection{$w_{min}$ for different decorrelation matrices}

\begin{figure}
    \centering
    \includegraphics[width=0.9\linewidth]{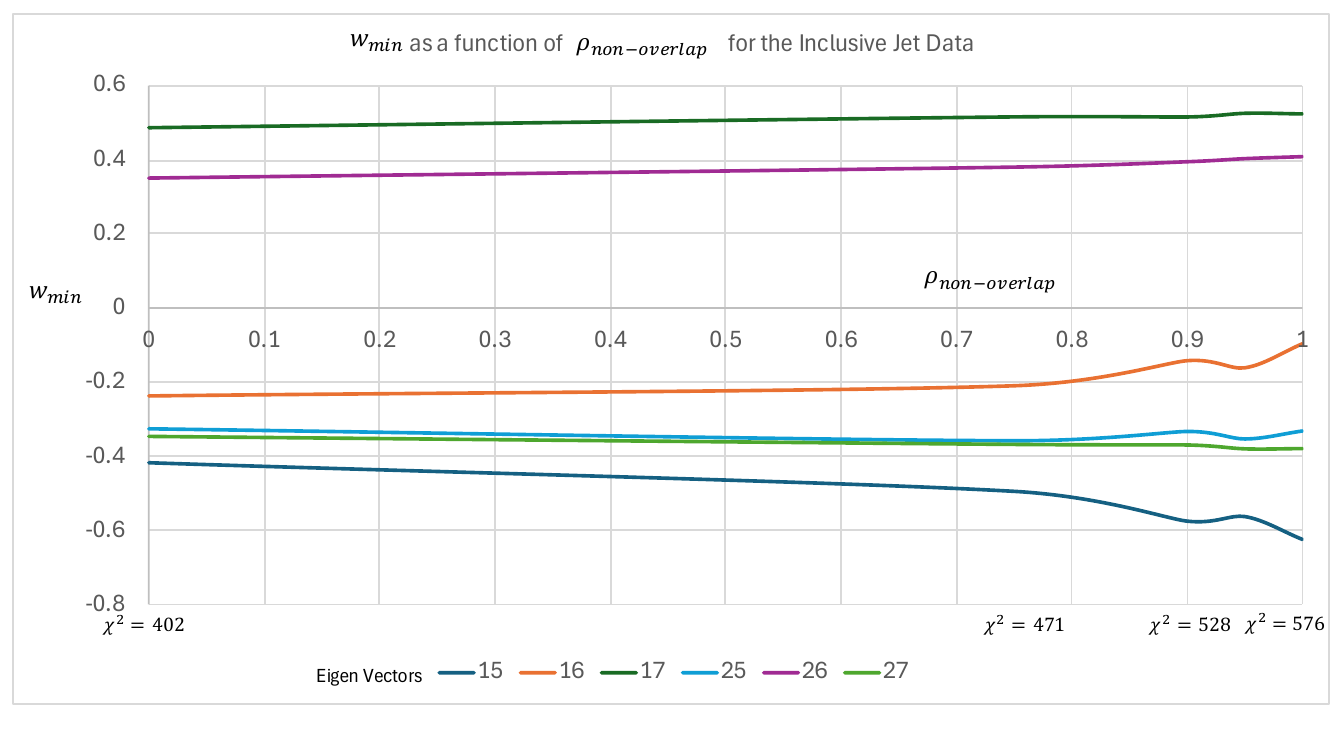}
    \includegraphics[width=0.9\linewidth]{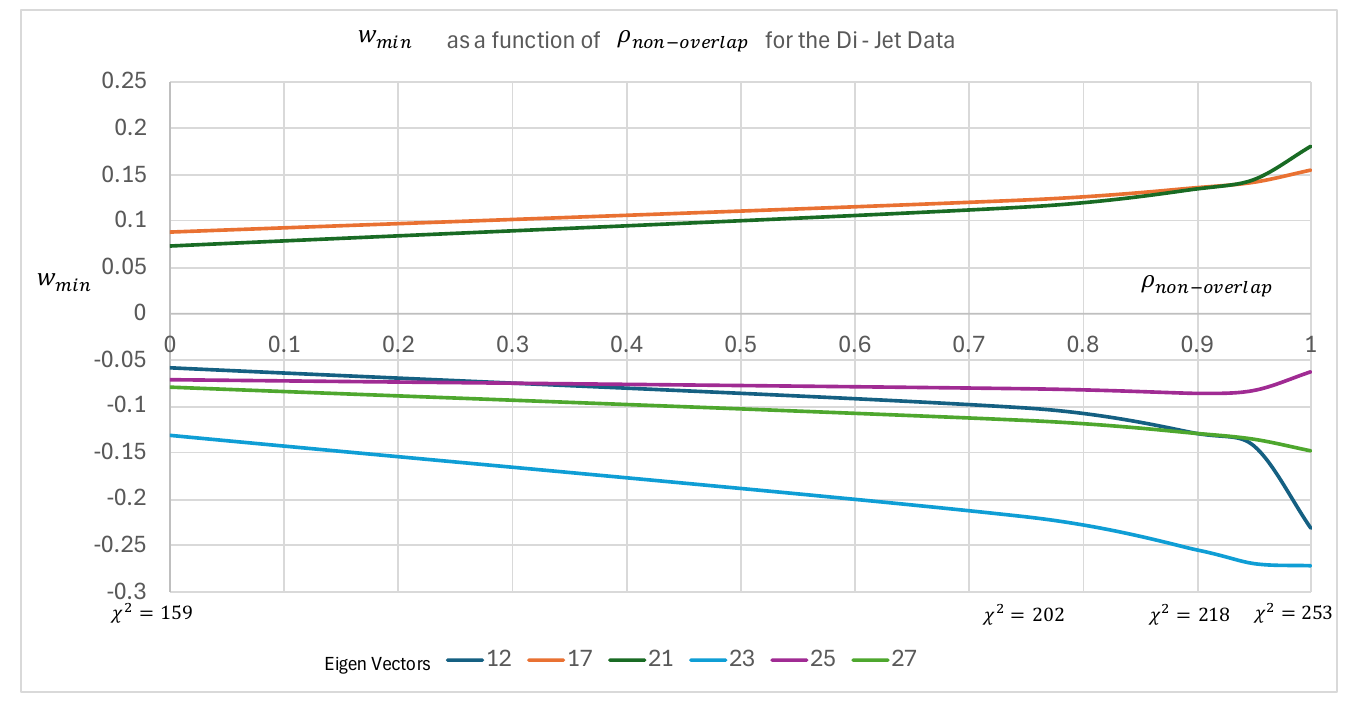}
    \caption{The behaviour of $w_{min}$ for the (upper) inclusive jet data or (lower) dijet data, with the 4 systematic errors decorrelated as a function of $\rho_{non-overlap}$. 
    The $\chi^2$ that was minimised to obtain these solutions was calculated using a relative error of $r=0.00001$ (i.e. in the Gaussian limit). 
   }
    \label{inclusive or dijet nonoverlap}
\end{figure}

In order to understand the impact of the decorrelation matrices, we have solved for $w_{min}$ (using a numerical solver) for different $\rho_{non-overlap}$ values in the Gaussian limit (i.e. when the relative error $r=0.0001$). In the Gaussian limit the calculation of $\chi^2$ for the new data set is extremely efficient, since it is just a matter of matrix algebra, and so can be easily recalculated for any variation in $w$. In Figure~\ref{inclusive or dijet nonoverlap} we show how the values of $w_{min}$ vary for $\rho_{non-overlap}=0 $, $0.75$, $0.9$, $0.95$, and $1.00$ for the inclusive jet data (upper) and the dijet data (lower) respectively. We also include the $\chi^2$ values using the central MSHT20 theory values when we use these values of $w_{min}$. Note that in both cases, the symmetrised polynomial theory points have been used\footnote{These $w_{min}$ will slightly differ to those produced before for the $\rho_{non-overlap} = 0$ as we are using a solver to minimise the Gaussian calculation of the combined $\chi^2$, as opposed to the analytic approach.}. 
We observe that $w_{{min}_k}$ increases as the correlation increases. This is expected since increasing the correlation increases the $\chi^2$ for the new data which then has a greater impact.  
Again, this shows that overestimating the degree of correlation in systematic uncertainties can lead to an overestimate of the impact of a new data set and/or potentially overestimate the degree of tension between data sets.

\subsubsubsection{PDF Impact}
\label{PDF graphs ATLAS}

%\TC{Start by making clear what procedure is used - i.e. symmetrised theory and tolerances, including now also off-diagonals as looking at PDF impact, whereas only diagonal needed previously for wmin and Tol plots}
%\TC{Added sentences} 
In order to ascertain the impacts on the PDFs, we now use the full matrix of second derivatives of the new data $\chi^2$ with respect to the shifts in order to construct the shifted PDFs, see for example Section 3 of \cite{Paukkunen:2014zia} for details. We do this in the symmetric tolerances and symmetric theory case. This is therefore most similar to the case described in Section~\ref{Alternative Approach to Hessian RE-weighting 2}, however in that case as we were looking at individual eigenvector pulls and constraints, we only needed the diagonal elements of the Hessian. 
 In this section we will investigate the resulting change in the  PDFs once we have added this new ATLAS 13 TeV inclusive jet data~\cite{ATLAS2018} to the MSHT20NNLO baseline~\cite{Bailey:2020ooq} via profiling. We do not provide corresponding PDF plots for the ATLAS 13~TeV dijet data as the impact is very small, as indicated by the $w_{min_k}$ and $T/\hat{T}$ shown in Figures~\ref{ATLAS w_min quadratic new data + assymetric msht20 - 10EV}~(lower) and \ref{ATLAS tk+ quadratic new data + assymetric msht20}~(lower) (or strictly in the symmetrised case, Figures~\ref{ATLAS w_min quadratic symmetric theory + symetric msht20}~(lower) and \ref{ATLAS tk+ quadratic symmetric theory + symetric msht20}~(lower)).

\begin{figure}
    \centering
    \hspace{0cm}
    \includegraphics[scale =0.78,trim = 0cm 0cm 0cm 0.5cm,clip]{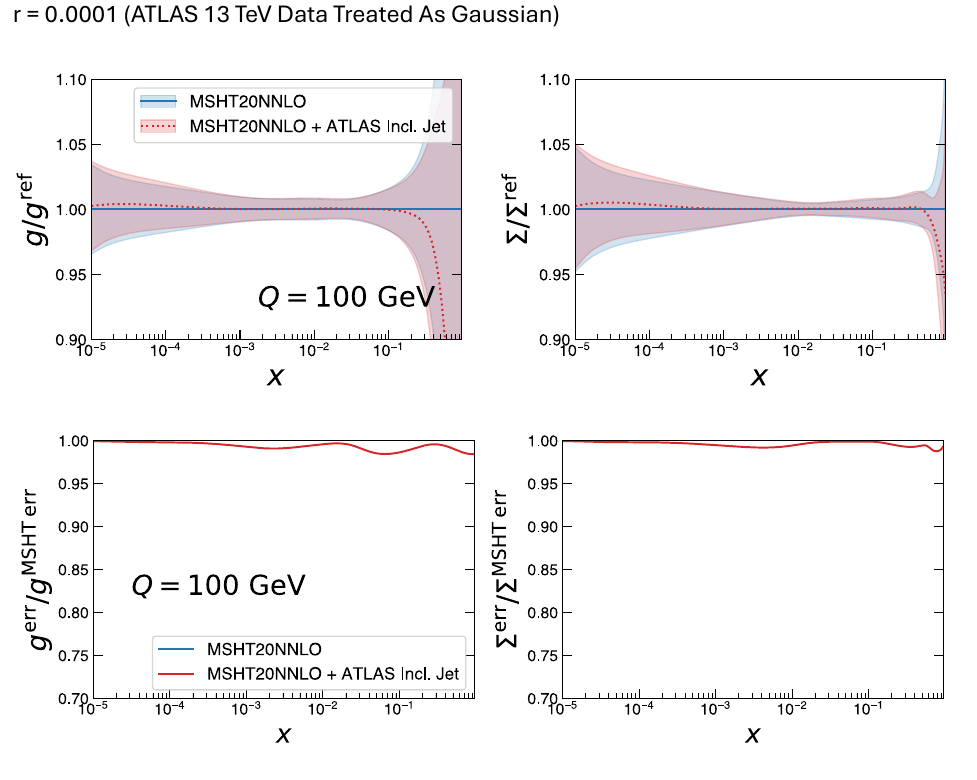}
    \vspace{0cm}
    \caption{Graphs showing the change in the central value and the fractional change in the error for the gluon and singlet PDFs at $Q=100$ GeV, assuming the new ATLAS 13~TeV inclusive jet data are described by a Gaussian ($r = 0.0001)$.}
    \label{ATLAS PDF plot}
\end{figure}

 In Figure~\ref{ATLAS PDF plot} we show the impact on the gluon and singlet PDFs of adding the ATLAS 13~TeV inclusive jet data, assuming it is modeled using a relative error for the correlated systematic errors of $r\rightarrow 0$.
 We observe that the central values remain largely unchanged, with only a change in the very high $x$ region. Similarly, the errors are only very marginally changed in the higher $x$ region.

\begin{figure}
    \centering
    \hspace{0cm}
    \includegraphics[scale = .78]{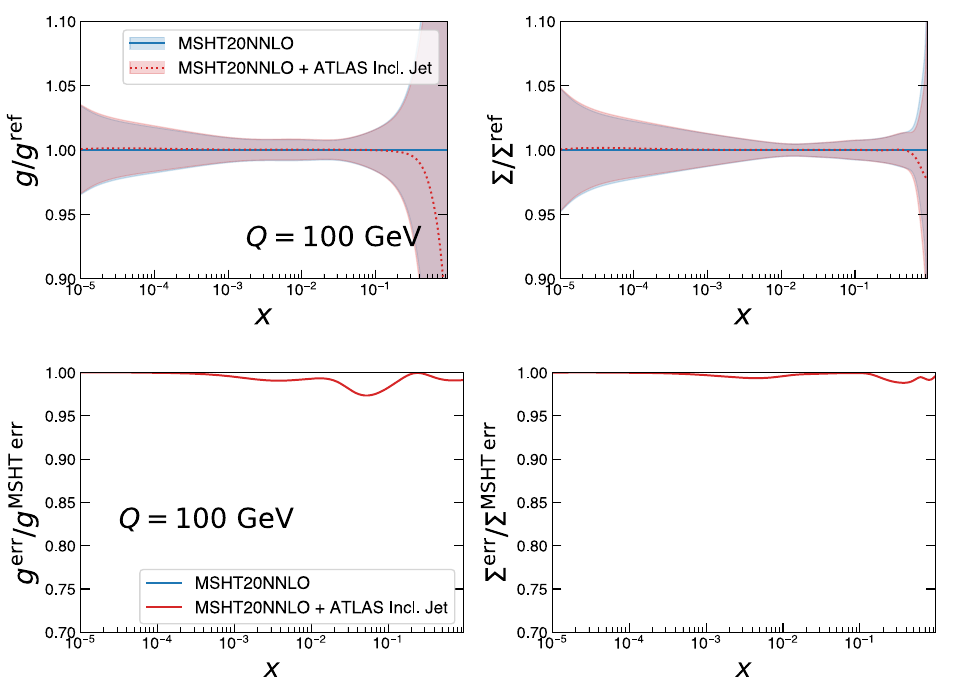}
    \vspace{0cm}
    \caption{Graphs showing the change in the central value and the fractional change in the error for the gluon and singlet PDFs at $Q=100$ GeV, assuming the systematic errors in new ATLAS 13~TeV inclusive jet data are described as t-distributed with a relative error of $r=0.3$ and the Tolerances for the MSHT20 data are set to $T_k^+=T_k^-=2$. }
    \label{ATLAS PDF plot2 T=2 r=0.3}
\end{figure}

The tolerances for the MSHT20 PDF set are on average around $3$. Therefore, if we reduce the tolerance to a flat $2$ for the MSHT20 PDF set and model the new data using a relative error of $r=0.3$ we can reanalyse the impact on the PDFs, this is shown in Figure~\ref{ATLAS PDF plot2 T=2 r=0.3}. 
As can be seen the impact 
remains relatively small under this assumption, and is quite similar to using the correct tolerances ($T=3$) and relative error in the systematic errors of $r=0.0001$. Essentially,  
the weights $w_{min}$ reduce sufficiently 
as we increase $r$ to $r=0.3$, that the effect is completely offset by reducing the tolerances to $2$. However, this is a relatively specific result for this particular data set, as we shall see later.

\begin{figure}
    \centering
    \hspace{0cm}
    \includegraphics[scale = .78]{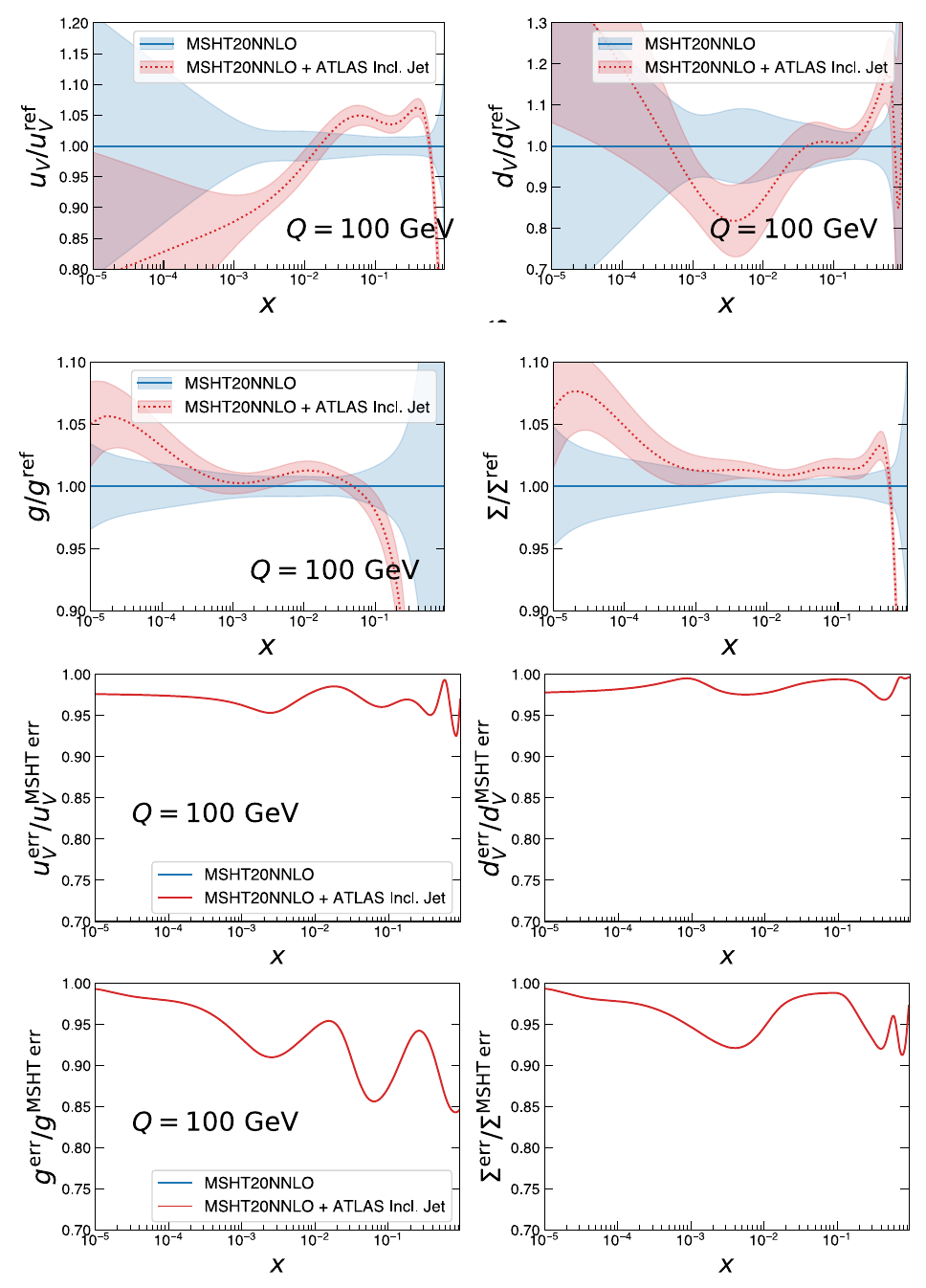}
    \vspace{0cm}
    \caption{Graphs showing the change in the central value and the fractional change in the error for the $u_V$ PDF, $d_V$ PDF, gluon and singlet PDFs at $Q=100$ GeV, assuming the systematic errors in new ATLAS 13~TeV inclusive jet data are described by a Gaussian, and the Tolerances for the MSHT20 data are set to $T_k^+=T_k^-=1$.}
    \label{ATLAS PDF plot2 T=1}
\end{figure}

Often in experimental analysis the tolerances are ignored and instead a flat value of $1$ is assumed. This has an erroneous and dramatic impact on the new  PDFs and their errors, as can be seen in Figure~\ref{ATLAS PDF plot2 T=1}, and would lead to the wrong conclusion regarding the significance of the new data to the global PDF fit. As a result, in Figure~\ref{ATLAS PDF plot2 T=1} we also show the $u_V$ and $d_V$ as they are also impacted, whereas previously these were not included (in Figures~\ref{ATLAS PDF plot} and~\ref{ATLAS PDF plot2 T=2 r=0.3}) as the impact on them was minimal.

\subsubsection{CMS 13 TeV Inclusive Jet Data}

\label{CMSJetData}

 We now consider the CMS 13 TeV inclusive jet data \cite{CMS:2021yzl}, which presents the inclusive jet production cross-section as a function of the jet transverse momentum, $p_T$, measured in four $|y|$ bins for jets clustered using the anti-$k_T$ algorithm, as implemented in the FASTJET package \cite{FastJet}. Both $R=0.4$ and the $R=0.7$ jet radii are presented and there are four $|y|$ bins; $|y|<0.5$, $0.5<|y|<1$, $1<|y|<1.5$, and $1.5<|y|<2$, and they have $78$ data points. The uncertainties can be divided into a total uncorrelated component (including $0.2\%$ for trigger efficiency), statistical uncertainties (with a correlation matrix), the luminosity uncertainty ($1.2\%$) and bin-to-bin fully correlated uncertainties from numerous sources~\cite{CMS:2021yzl}. Similar uncertainties are present as for the ATLAS data in Section~\ref{sec:ATLASJetData}. The JES (jet energy scale) uncertainties are the dominant uncertainties. Systematic effects related to the JER (jet energy resolution) and to the pileup are also relevant. 
We apply the electroweak and hadronic corrections provided by CMS.  
Again we will smooth k-factors for the NNLO theory as in section \ref{smoothing}. The scale chosen in the grids used is the jet transverse momentum, $p_T^j$. 

 We shall investigate both the cases of $R=0.4$ and $R=0.7$. In the MSHT20 PDF fits we normally use the larger jet radii data sets if provided, which has some pros and cons. Firstly, larger $R$ tend to have smaller perturbative corrections from the $\log R$ terms that are larger at small $R$~\cite{Generet:2025vth,Generet:2026sgs}. This can be understood as the wider jets being more inclusive to gluon radiation. In addition, hadronisation corrections are smaller as the wider jet is less sensitive to the effects of radiation crossing the jet boundary. However, underlying event effects grow as the jet encompasses more soft physics. To be more precise, the hadronisation effects typically behave approximately as $1/R$ whilst the underlying event effects go as approximately $R^2$. For these reasons, choosing an $R$ value is a balance of these effects ~\cite{Dasgupta_2008,Olness:2009qd}.

\subsubsubsection{Data Analysis}

 Firstly, for simplicity we begin by investigating the data without decorrelating any of the correlated systematic uncertainties. We incorporate a relative uncertainty, $r$, for all of the correlated systematics, so our $\chi^2$ formulation is:
\begin{equation}
\chi^2 = \sum_{i=1}^N \sum_{j=1}^N \left(d_i - t_i - \sum_{k=1}^M \beta_{ik} r'_k\right) COV^{-1}_{ij} \left(d_j - t_j - \sum_{k=1}^M \beta_{jk}r'_k\right) +\sum_{k=1}^M (1+\nu) Ln\left(1+\frac{{r'}^2_k}{\nu} \right)   
\end{equation}
where $\nu=1/2r^2$, 
and $\beta_{ij}$ are the fully correlated systematic errors. $COV^{-1}$ is the inverse of the statistical covariance matrix given.

We first investigate the effect of including the same relative error $r$, to all correlated systematic errors (including the hadronic error), we therefore present the $\chi^2$ (using the MSHT20 NNLO PDFs~\cite{Bailey:2020ooq}) as a function of $r$ in Table~\ref{CMSTable2}, for both jet radii. In the second and fourth columns we show the results for the scenario where no statistical correlation matrix has been incorporated, whereas in the third and fifth columns we show the results using the statistical error correlation matrix, which worsens the fit quality as expected. From this point on we will always include the statistical covariance matrix.  As can be seen the data does seem to be a relatively strong function of the relative error, $r,$ used in the $\chi^2$ calculation.

\begin{table}[]
    \centering

    \begin{tabular}{|c|c|c|c|c|c|}
        \hline
           $r$ & $\chi^2$ $R=0.4$ & $\chi^2$ $R=0.4$ && $\chi^2$ $R=0.7$& $\chi^2$ $R=0.7$\\
            
           \hline          
0.00001&238.85&354.45&&134.91&161.37\\

0.1&237.42&350.23&&134.51&158.51\\

0.2&233.26&329.39&&132.8&149.25\\

0.3&214.22&249.29&&127.87&137.45\\
0.4&193.28&215.39&&122.1&128.43\\

         \hline
    \end{tabular}
    \caption{Table to show how $\chi^2$ varies as a function of the relative uncertainty, $r$ in the correlated systematic errors for the two scenarios $R=0.4$ and $R=0.7$. For each scenario in the first column the statistical covariance matrix is not included, whereas in the second column this is included.}
    \label{CMSTable2}
\end{table}

\subsubsubsection{Pseudodata Analysis}
We now perform a Monte Carlo analysis, generating pseudodata with different $r$ values ($r_{\rm Dist}$) and then calculating the $\chi^2$ in the Gaussian limit ($r_{\chi^2} \rightarrow 0$) in order to determine what approximate value of $r$ would reproduce the results observed for $r=0.00001$ in Table~\ref{CMSTable2}. This is the same analysis we performed previously for the $W$, $Z$ data in Section~\ref{ATLASWZData}.

Incorporating the statistical covariance matrix we generated the results in Table~\ref{Table 5}. 
We find that the value for $r$ that gives the results observed for $r=0.00001$ in Table~\ref{CMSTable2}, i.e. the value for $r$, when applied to all the systematic errors, that gives $\chi^2 \approx 354$ for $R=0.4$, is between $0.5<r<0.6$ and the value for $r$ that gives $\chi^2 \approx 161$ for $R=0.7$ is between $0.45<r<0.5$, but with significant uncertainty as the expectation value of the $\chi^2$ increases rapidly once $r$ becomes large. 
We can therefore conclude that in the unlikely scenario that the only driver of the larger $\chi^2$ for this data was the relative error in the correlated systematic errors then the relative error for this data would reside in the range $0.45<r<0.6$.
As discussed earlier, a relative error larger than $0.5$ produces a large variance that is a strong function of $r$. Therefore, a relative error of this magnitude is indicative that there will be other contributions, including the need to decorrelate some of the systematic uncertainties, which we discuss in the next section.
%\MR{Is this an ok replacement: } 
%In practice however there will be other contributions, including the need to decorrelate some of the systematic uncertainties, which we discuss in the next section. 
%\TC{Comment here on the divergence as for $r=0.5$ given earlier comments?} \MR{If agree then delete last senstence also}

\begin{table}[]
    \centering
    \begin{tabular}{|c|c|c|c|c|c|}
    \hline
    &$R=0.4$&&&$R=0.7$&\\
    \hline
$r$& $E[\chi^2]$ & $\sigma_{\chi^2}$ && $E[\chi^2]$ & $\sigma_{\chi^2}$\\
\hline
\hline
0.00001&77.85&12.39&&78.44&12.58\\

0.1&78.56&12.55&&78.8&12.69\\

0.2&80.39&13.28&&80.6&13.39\\

0.3&84.8&15.98&&85.46&16.94\\

0.4&98.74&50.42&&100.41&65.72\\

0.5&280.16&10029.82&&228.93&2451.15\\

         \hline
    \end{tabular}
    \caption{Table showing the results of the average, $E[\chi^2]$, and the standard deviation, $\sigma_{\chi^2}$, of the Gaussian $\chi^2$ calculated for the pseudodata generated using the uncorrelated errors assumed to be normally distributed with a standard deviation of $\sigma_i$ and the correlated systematic errors sampled from a t-distribution with degree of freedom of $\nu=1/2r^2$ and size $\beta_{ij}$. In this table both the pseudodata and $\chi^2$ calculation, incorporate the statistical covariance matrix.}
    \label{Table 5}
\end{table}

\subsubsubsection{Decorrelation}
We now additionally implement the decorrelation, and do this in two ways. The first is to use the MSHT20 methodology to create an additional 3 nuisance parameters per error we decorrelate. The second approach is to use the method of serial correlation described in Section~\ref{De-Correlation Chapter}. We decorrelate the two-point systematic errors labeled ``model'' and ``PileUpDataMC'' and the hadronic correction. Decorrelating these systematic errors using the MSHT20 procedure yields the results in the first two columns of Table~\ref{CMS Table 9,10,11}. On the other hand, using the serial decorrelation approach (using the same implementation as for the ATLAS jet data in Section~\ref{sec:ATLASJetData}), and with $\rho_{overlap}=1$ and $\rho_{non-overlap}=0$ yields the ``Serial 1'' column results in Table~\ref{CMS Table 9,10,11}, whilst $\rho_{overlap}=1$ and $\rho_{non-overlap}=0.5$ yields the ``Serial 2'' column. As can be seen the former scenario agrees relatively closely with the MSHT20 method for $R=0.7$, where as the latter scenario agrees more closely for $R=0.4$, and both behave quite similarly as a function of $r$.

\begin{table}[]
    \centering

    \begin{tabular}{|c|c|c||c|c||c|c|}
        \hline
           Decorr Procedure& \multicolumn{2}{c||}{MSHT20} & \multicolumn{2}{c||}{Serial 1} & \multicolumn{2}{c|}{Serial 2} \\ \hline
           $r$ & $R=0.4$ & $R=0.7$ & $R=0.4$& $R=0.7$&  $R=0.4$& $R=0.7$\\
            
           \hline          
0.00001&216.21&104.34&135.76&102.88&194.75&123.33\\

0.1&213.28&103.73&135.11&102.86&192.55&122.82\\

0.2&207.13&102.24&132.91&102.6&181.58&120.03\\

0.3&193.7&100.39&128.79&100.74&163.9&114.13\\
0.4&77.55&98.27&122.97&96.9&147.08&108.92\\

         \hline
    \end{tabular}
    \caption{Table to show how $\chi^2$ varies as a function of the relative uncertainty, $r$ in the correlated systematic errors for the two scenarios $R=0.4$ and $R=0.7$. For each scenario the Hadronic corrections and the two point systematic errors have been decorrelated using the MSHT20 procedure (MSHT20), serial correlation using $\rho_{overlap}= 1$ and $\rho_{non-overlap}=0$ (Serial 1) and serial correlation using $\rho_{overlap}= 1$ and $\rho_{non-overlap}=0.5$ (Serial 2). ($N_{pts}=78$ for all cases). In all cases the statistical correlation matrix has been applied. The relative error, $r$, is applied to all the correlated systematic errors.}
    \label{CMS Table 9,10,11}
\end{table}

\subsubsubsection{What is the impact of using a relative error for fewer systematic errors?}
In the previous section, our analysis has been done assuming that the same relative error $r$ is applied to all of the correlated systematic errors. However, in general this would not be the case and so at this point we should investigate the results if we were to apply a relative error to a subset of errors. As in the case of the ATLAS 13~TeV jet data, we are most uncertain about the errors we are decorrelating, so here we will now only apply the relative error, $r$, to the two corresponding systematic errors and the hadronic error. All other errors will be assumed to be perfectly Gaussian (i.e. $r_i \rightarrow 0$). When we do this using the serial correlation approach, assuming $\rho_{overlap} = 1$ and either $\rho_{non-overlap}=0$ or $0.5$ to decorrelate these three errors, we obtain the results shown in Table~\ref{variable r_i CMS}. 
These results should be compared to Table~\ref{CMS Table 9,10,11}, %\TC{Added half-sentence} 
where a relative error was applied to all correlated systematics.

\begin{table}[]
    \centering

    \begin{tabular}{|c|c|c||c|c|}
    \hline

& Serial 1 & Serial 2 & Serial 1 & Serial 2\\
    \hline
          $r$& $R=0.4$ & $R=0.4$ & $R=0.7$ & $R=0.7$\\
         \hline
0.00001&135.76&194.75&102.88&123.33\\

0.1&135.03&192.59&103.01&123.57\\

0.2&132.59&181.62&103.24&124.25\\

0.3&128.2&166.93&102.15&125.3\\
0.4&122.93&156.72&99.43&118.5\\

         \hline
    \end{tabular}
    \caption{Table showing the effect on $\chi^2$ when the relative error, $r_i$, is only applied to the errors that are being decorrelated for both $R=0.4$ and $R=0.7$.  This has been done assuming we decorrelated using serial correlation with $\rho_{overlap}=1$ and $\rho_{non-overlap} = 0$ (Serial 1) and $\rho_{non-overlap} = 0.5$ (Serial 2). In all cases the statistical correlation matrix has been used.}
    \label{variable r_i CMS}
\end{table}

As can be seen and as is expected, the effect of the relative error is reduced, but is still significant, because these systematic errors are relatively large relative to the other $100 \%$ correlated errors. 
The hadronic error is of order $4\%$, in contrast to the other two errors we are decorrelating which are of order $0.5\%$, dominating these 3 errors. However, within the dataset there are a further 7 errors (Errors 1, 4, 6, 16, 22, 27, and 28) that are larger than $1\%$ and the total is similar in magnitude to the hadronic error if added in quadrature. Therefore, we shall now explore the effect of using different groups of correlated systematic errors and subjecting them to a relative error of $r=0.4$. In Table~\ref{error sim CMS} we show some results. In the table we have allowed the following correlated errors to be subject to $r$ with all others equal to $r=0.0001$ (i.e. Gaussian): no errors, the hadronic error only, the 3 errors we have decorrelated, the 7 largest errors (Errors 1, 4, 6, 16, 22, 27, and 28) excluding the hadronic error, the same 7 largest errors plus the hadronic error, the 3 decorrelated errors (including the hadronic error) plus the 7 largest errors, and lastly all the errors. The $\chi^2$ have been calculated assuming that the 3 errors are decorrelated using serial correlation with $\rho_{non-overlap}=0$, even if they are not subject to $r$, and assuming that the statistical correlation matrix has been applied. As can be seen, the hadronic error has by far the largest impact on the $\chi^2$ for both the $R=0.4$ and the $R=0.7$ datasets. For the $R=0.4$ dataset it appears that the decorrelated 3 errors contain the majority of the dataset's total $r$ sensitivity, whereas for the $R=0.7$ dataset the $r$ sensitivity of the decorrelated hadronic error dominates the sensitivity of the other decorrelated errors. In the case of the $R=0.4$ dataset the rest of the error matrix away from the decorrelated systematic errors is adding only a small sensitivity to $r$, in contrast to the $R=0.7$ dataset where all the errors appear to be important.

Given that the $7$ errors, when added in quadrature, are at least as large as the hadronic error it is surprising how the resulting sensitivity to $r$ is dominated by the hadronic error, especially in the $R=0.4$ case. One observation that we can make is that the hadronic errors are mostly only positive meaning that they are all $100\%$ positively correlated. However, the other $7$ errors exhibit a significant number of sign changes, implying a negative $100\%$ correlation with  errors of the opposite sign. This highlights that it is not just the magnitude of the error that is driving the change in $\chi^2$ as a function of $r$, but also the structure of the implied correlation matrix has an important role. This latter effect potentially also explains why the $r$ sensitivity to the other errors, even though they are relatively small, has an impact for the $R=0.7$ dataset, which is comparable to the observation we made regarding the ATLAS data.

\begin{table}[]
    \centering
    \begin{tabular}{|c|c|c|}
    \hline
         Errors Included&  R=0.4 $\chi^2(r=0.4)$&R=0.7 $\chi^2(r=0.4)$\\
         \hline
         No Errors &135.76&102.88\\
         Hadronic Error only& 128.01&99.23\\
         Decor. Error Only &122.93&99.43\\
         7 Largest Excl. Hadronic & 135.12&102.17\\
         7 Largest Plus Hadronic & 127.42 & 98.82\\
         Decor. Error Plus 7 Largest &122.93&99.43\\
         All Errors & 122.97 & 96.88\\
         \hline
    \end{tabular}
    \caption{Table showing how the $\chi^2$ calculated using an $r=0.4$ depends on the number of errors that are subject to $r$ (all other errors are treated as Gaussian). The data assumes the serial correlation with $\rho_{non-overlap}=0$, the $\chi^2$ are calculated using the statistical correlation matrix. }
    \label{error sim CMS}
\end{table}

\subsubsubsection{Applying The CTEQ Nuisance Parameter reduction technique}
\label{CTEQ CMS}
We can again look to reduce the number of nuisance parameters added in our serial correlation approach using the CTEQ \cite{Hou_2021} process, as in Section~\ref{sec:reduceNPs}. For simplicity, we investigate applying the CTEQ Nuisance parameter reduction technique if we only decorrelated the hadronic correction using the serial correlation technique with $\rho_{overlap} = 1$ and $\rho_{non-overlap} = 0$ and calculated the $\chi^2$ in the Gaussian limit (i.e. $r = 0.00001$), where we decompose the hadronic correction into $N=78$ nuisance parameters (though we note as before this is simply a feature of converting a covariance matrix into a nuisance parameter representation rather than a measure of the true effective number of degrees of freedom). In Table~\ref{CMS Table 12} we show the results when we incrementally reduce the number of nuisance parameters from $78$ to $15$. As can be seen, for an accurate representation of the $\chi^2$ we require at least 40 nuisance parameters. This is a roughly $50\%$ reduction in the nuisance parameters but is still a significant number of parameters. However, the results are generally still quite comparable with as few as 20 nuisance parameters.

\begin{table}
    \centering
    \begin{tabular}{|c|c|c|}
        \hline
           $\#$ Nuis Param & $\chi^2$ $R=0.4$ & $\chi^2$ $R=0.7$\\
            
           \hline          
15&161.55&116.47\\
20&149.6&113.36\\
25&150.42&113.43\\
30&147.82&113.04\\
40&147.1&113.13\\
50&146.48&113.09\\
60&146.47&113.09\\
78&146.47&113.09\\
         \hline
    \end{tabular}
    \caption{Table to show how $\chi^2$ varies as a function of the number of nuisance parameters that are used once the CTEQ nuisance paramater reduction technique has been applied for the two scenarios $R=0.4$ and $R=0.7$. Note both Electroweak and hadronic corrections are included. In this case only the Hadronic corrections have been decorrelated using the serial correlation procedure with $\rho_{overlap}= 1$ and $\rho_{non-overlap}=0$.}
    \label{CMS Table 12}
\end{table}

\begin{center}
\begin{figure}[!htbp]
\centering
\hspace{-0cm}
\includegraphics[scale = 0.55]{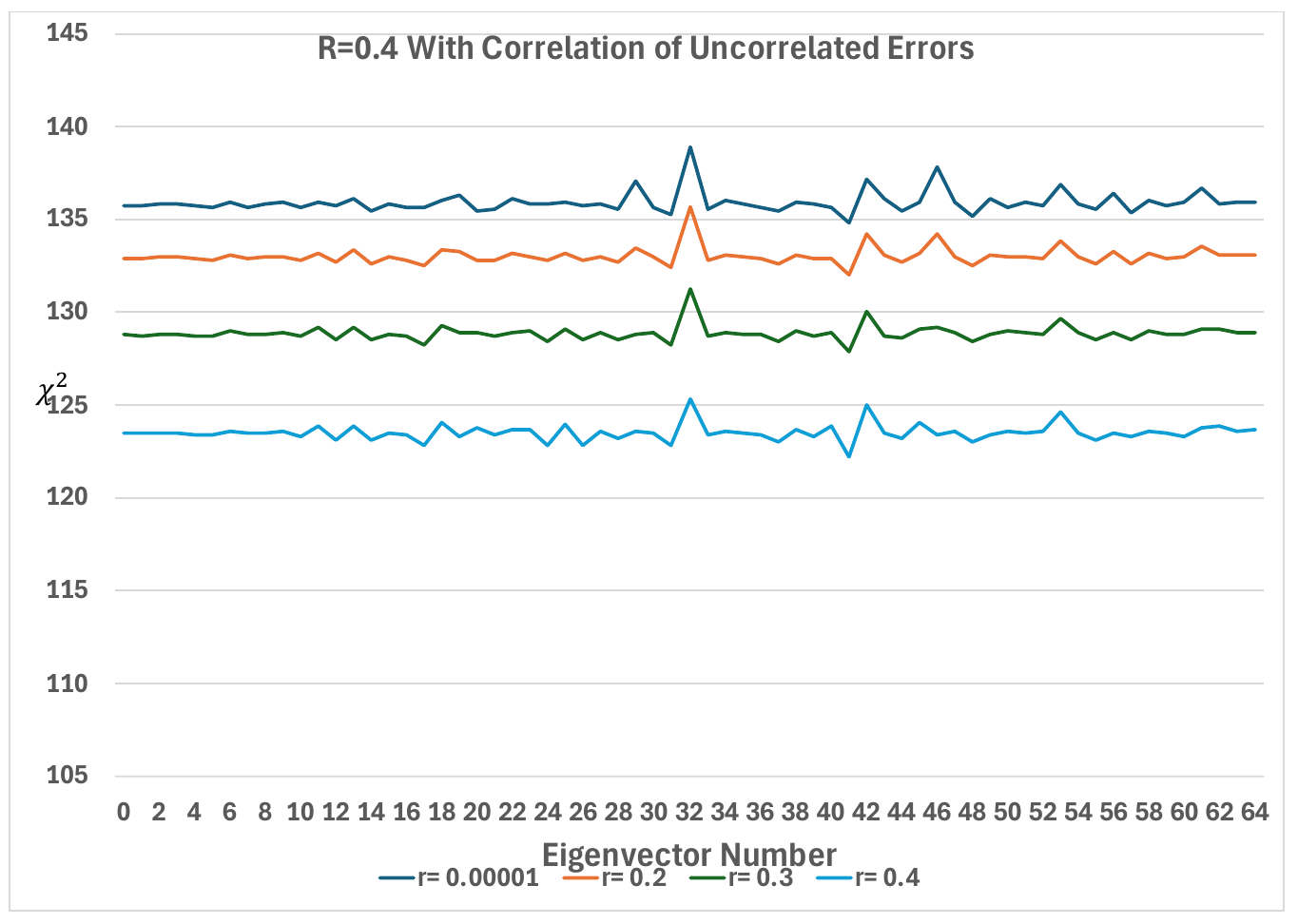}
\caption{Graph to show the values of $\chi^2$ for the different eigenvectors as a function of the relative error, $r$ for the case of $R=0.4$ and with statistical correlation matrix included. However, the 3 correlated systematic errors: ``Hadronic'' and the other two point errors have been decorrelated using the Serial Correlation procedure with $\rho_{overlap}=1$ and $\rho_{non-overlap} = 0$.} 
\label{Fig 6}
\end{figure}
\end{center}

\begin{center}
\begin{figure}[!htbp]
\centering
\hspace{-0cm}
\includegraphics[scale = 0.55]{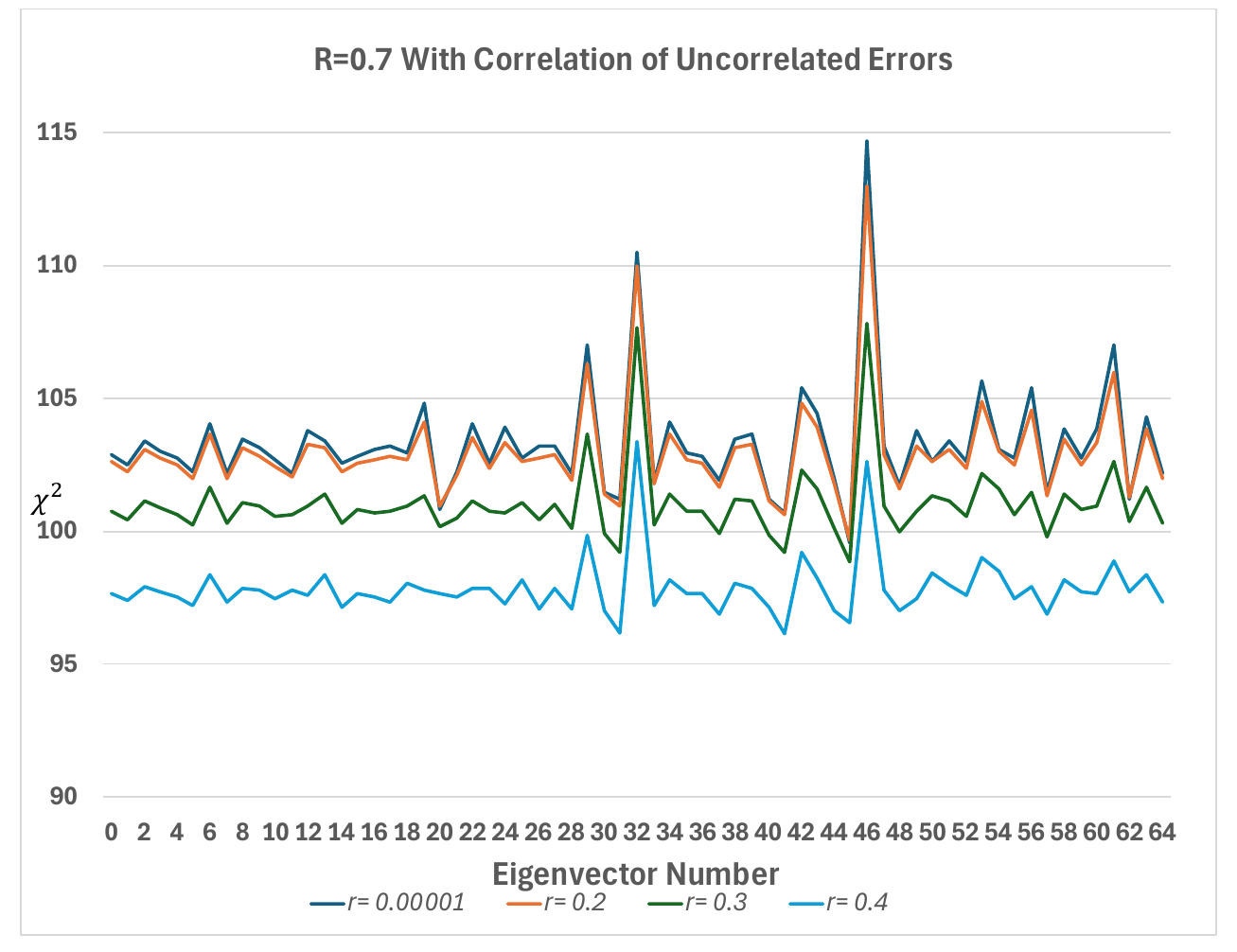}
\caption{Graph to show the values of $\chi^2$ for the different eigenvectors as a function of the relative error, $r$ for the case of $R=0.7$ and with statistical correlation matrix included. However, the 3 correlated systematic errors: ``Hadronic'' and the other two point errors have been decorrelated using the Serial Correlation procedure with $\rho_{overlap}=1$ and $\rho_{non-overlap} = 0$.} 
\label{Fig 8}
\end{figure}
\end{center}

\subsubsubsection{MSHT20 PDF Eigenvector and Profiling Analysis} 
\label{CMSjetprof}
We again repeat our analysis of the MSHT20 NNLO eigenvectors to reveal the impact this data, if included, may have on the PDFs. 
We investigated the behaviour of the $\chi^2$ along the 64 different eigenvector directions for both $R=0.4$ and $R=0.7$, varying also values of the relative error, $r$, for all the correlated systematic errors. In this analysis we decorrelate the ``Hadronic'' and the other two point errors using the serial decorrelation procedure using $\rho_{overlap} = 1$ and $\rho_{non-overlap}=0$. The results are shown in Figures~
\ref{Fig 6},  
and \ref{Fig 8}. 

As can be seen from Figure~\ref{Fig 6}, for $R=0.4$ eigenvectors 31 and 32 have the most impact on the $\chi^2$, whereas for $R=0.7$ in Figure~$\ref{Fig 8}$ eigenvector pairs 29 and 30, 31 and 32, and 45 and 46 have the most impact on the $\chi^2$. If we consider the composition of these eigenvectors pairs, as summarised in Table~11 of the MSHT20 paper~\cite{Bailey:2020ooq}, we see that eigenvector 16 (i.e. the 31, 32 pair) is mostly effected by the high $x$ gluon, eigenvector 15 (i.e. the 29, 30 pair) is mostly effected by the high $x$ gluon and the valence up quark, the eigenvector 23 (i.e. pair 45, 46) is mostly impacted by the medium $x$ and high $x$ gluon distributions. Therefore, it is fair to assume that this data will have the highest impact on the medium to high $x$ gluon distributions in any fit.

\begin{figure}
    \centering
    \includegraphics[width=0.9\linewidth]{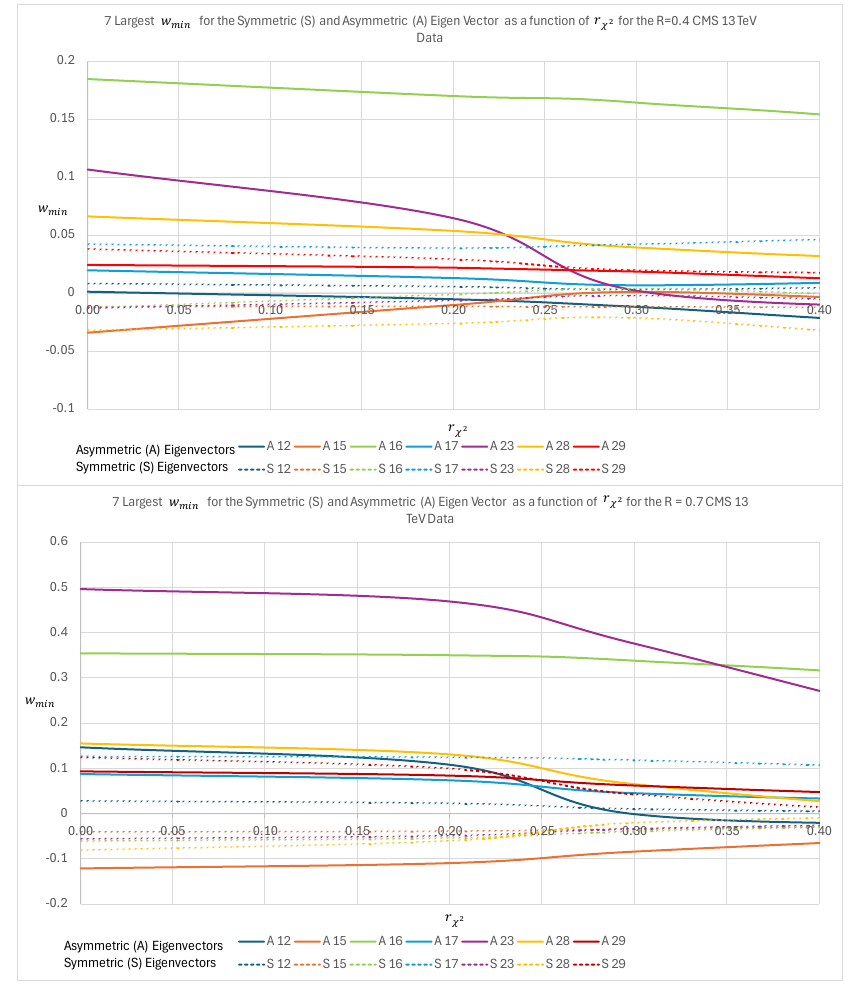}
    \caption{The top plot shows the values of $w_{min_k}$ for the most impactful eigenvectors calculated for the R=0.4 using the asymmetric theory model (equations \ref{w_min quadratic newdata + assymetric msht20 Atlas}) and the symmetric theory model (equations \ref{w_min sym theory and MSHT20 ATLAS}) for the $r=0.4$ dataset. The bottom graph shows the same analysis but for the $R=0.7$ dataset.}
    \label{fig:CMS w_min quadratic new data}
\end{figure}

\begin{figure}
    \centering
    \includegraphics[width=0.9\linewidth]{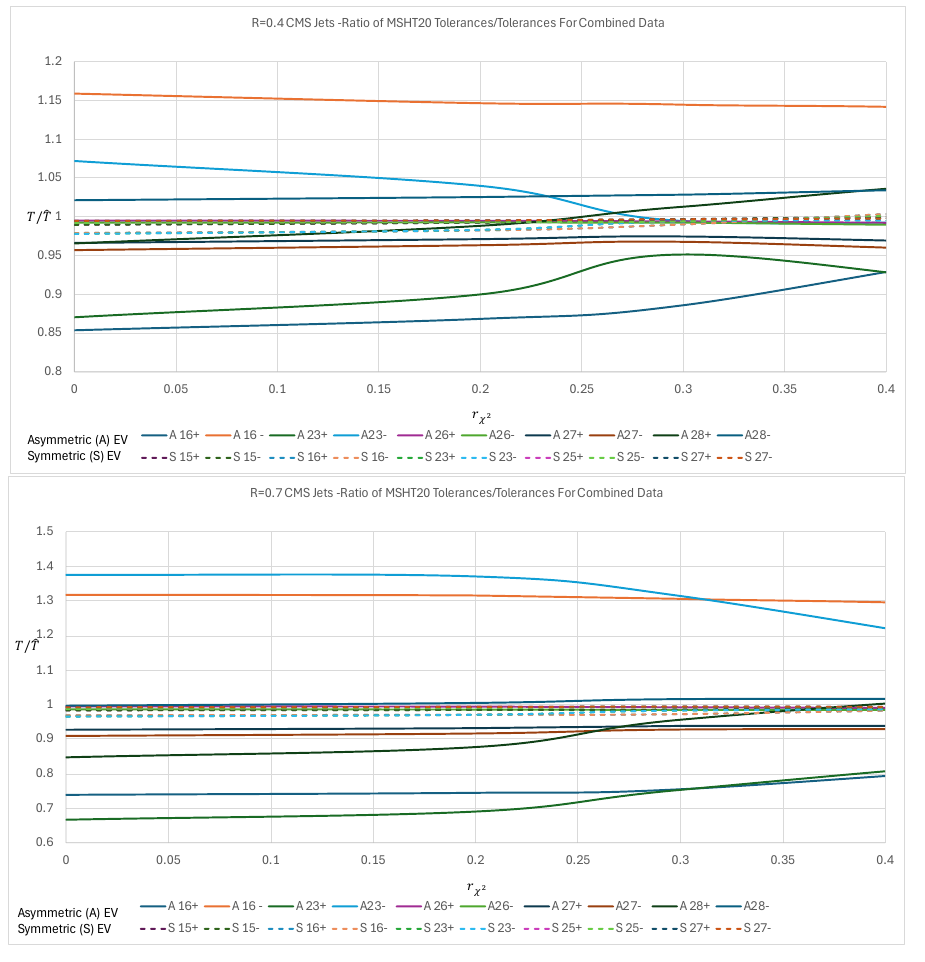}
    \caption{The plots shows the ratios of $T_k/\hat{T}_k$ calculated for the R=0.4 and R=0.7 for the most impactful eigenvectors using either the asymmetric treatment or the symmetric treatment.  The "+" and "-" labels highlight moving in the different directions along each eigenvector.}
    \label{fig:CMS tk+ quadratic new data}
\end{figure}

\vspace{-2.1cm}
We now consider the impact of this data, were it to be added to the MSHT20 global fit, through Hessian profiling, as in section~\ref{sec:ATLAS13PDFprof}. %\TC{Showing only asymmetric case, removed symmetrised} \MR{to-do, check I've done this correctly in text and figures}\MR{Seems ok to me}. 
For the most dominant eigenvectors, in Figure~\ref{fig:CMS w_min quadratic new data} we show the $w_{min_k}$, with the asymmetric case calculated using equation (\ref{w_min quadratic newdata + assymetric msht20 Atlas}) shown in solid lines and the symmetric case using equation (\ref{w_min sym theory and MSHT20 ATLAS}) in dashed lines. In Figure~\ref{fig:CMS tk+ quadratic new data} 
 we show the $\hat{T}^{\pm}_k$ calculated for the asymmetric case (solid lines) using equations (\ref{hat t_k+ quadratic newdata asymmetric msht20 Atlas}) and (\ref{hat t_k- quadratic newdata asymmetric msht20 Atlas}) and the symmetric case using equations (\ref{tk- sym theory and MSHT20 Atlas}) and (\ref{tk+ sym theory and MSHT20 Atlas}) in dashed lines.

 For a $r_{\chi^2}=0.0001,0.2,0.4$ the penalty term $P$ (see equation (\ref{P def ATLAS})) is $0.7,0.5,0.4$ for the $R=0.4$ and $6.0,5.3,2.5$ for $R=0.7$ data sets respectively using the asymmetric theoretical values with asymmetric MSHT20 tolerances.  As can be seen, the penalty $\chi^2$ values for the $R=0.4$ data are quite small, implying a relatively small impact on the MSHT20 PDF set if these data were included, whilst the penalty $\chi^2$ values for the $R=0.7$ data are larger, implying some impact on the MSHT20 PDF set if these data were included. Nonetheless, in both cases the impact of this data drops off significantly if we increase the relative uncertainty of the systematic errors. We observe a similar behaviour but even smaller impacts if we consider the penalties in the symmetrised case, we obtain $P=0.10,0.07,0.07$ for $r_{\chi^2}=0.0001,0.2,0.4$ respectively for the $R=0.4$ data and $P=2.07,1.61,0.65$ for $r_{\chi^2}=0.0001,0.2,0.4$ respectively for the $R=0.7$ data. 
 This is consistent with the $w_{min}$ values for both the $R=0.4$ and the $R=0.7$ scenarios being quite small, particularly compared to the ATLAS 13 TeV data we discussed earlier in section~\ref{sec:ATLASJetData}. We would therefore expect that this data would have a very limited impact on the PDFs in the MSHT20 data set if it was included in the fit. Similar to the ATLAS 13 TeV data, the new tolerances, $\hat{T}_k^\pm$, in Figure~\ref{fig:CMS tk+ quadratic new data}, are also very similar to the MSHT20 tolerances. However, there appears to be significant outliers (e.g. eigenvectors 16 and 23). Again this is driven by the extreme asymmetry in the MSHT20 tolerances for these eigenvector. This can be seen when you compare to the dashed lines representing using the symmetrised theory data and the symmetrised MSHT20 tolerances in Figures~\ref{fig:CMS w_min quadratic new data} and \ref{fig:CMS tk+ quadratic new data}, 
where we can see much more limited changes in tolerances.

Overall therefore, we expect only small impacts on the PDFs from the CMS 13~TeV inclusive jet data and so do not provide PDF impact plots here. We leave to the future a full study of the impact of these data within the global PDF fit~\cite{CridgeLHC13jetsdijetsMSHT}. 

\subsubsection{CMS 13~TeV Dijet Data}
\label{CMSDijet}

In this section, we shall investigate the impact on the MSHT20 PDF set of the inclusion of the recent 13~TeV dijet production data collected by CMS~\cite{CMS2025}. The entire dataset was collected from data with an integrated luminosity of up to $36.3 \rm{fb}^{-1}$. The subset of data that we shall analyse are those that were reconstructed with an anti-$k_T$ algorithm of $R=0.8$. We use a scale choice of $m_{jj}$ in this analysis.

For the double differential data, these were measured as a function of the largest absolute rapidity $|y|_{max}$ of the two jets with the highest transverse momenta $p_T$ and their invariant mass $m_{jj}$. These data have $92$ data points and $29$ fully correlated systematic errors, with the non-perturbative and electroweak corrections also provided. The measurement is performed in five rapidity bins of equal size within $0 < |y|_{max} < 2.5$ and covers an invariant mass range of $249 < m_{jj} < 10050 \rm{GeV}$.

For the triple differential data, these were measured as a function of the rapidity separation $y^* = \frac{1}{2} |y_1-y_2|$\footnote{Here and throughout this section, $1$ and $2$ refer to the $p_T$-leading and $p_T$-subleading jet respectively.}, the total boost $y_b = \frac{1}{2} |y_1+y_2|$ and either $m_{jj}$ or the average $p_T$ of the dijet system. We consider here the case of $y^*$, $y_b$, and the invariant mass $m_{jj}$. These data have $164$ data points and $28$ correlated systematic errors, again with electroweak and hadronic corrections provided. Fifteen rapidity regions are investigated, covering the range from $0$ to $2.5$ in each observable. Different invariant mass and average transverse momentum regions are measured depending on the rapidity region, covering a range of $306 < m_{jj} < 6094 \rm{GeV}$. 

\begin{figure}
    \centering
    \includegraphics[scale=0.7,trim=0.5cm 0.5cm 0.75cm 2.2cm,clip]{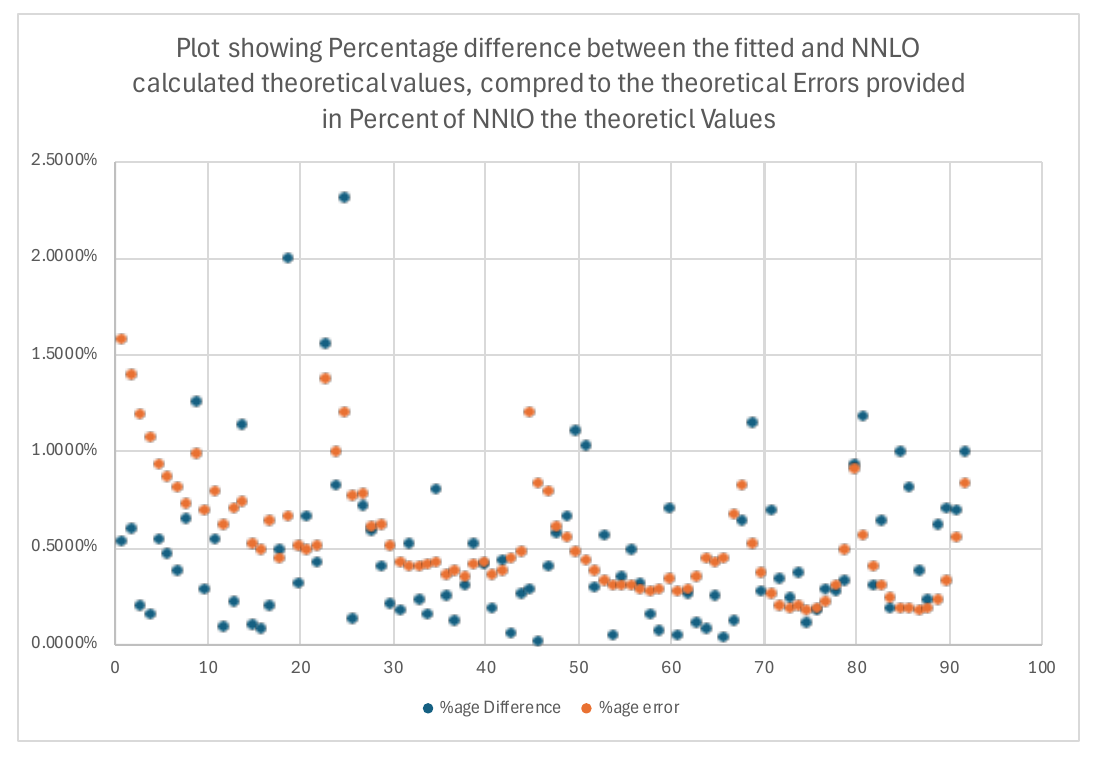}
    \caption{The percentage difference between the polynomial smoothed and raw theory predictions, compared to the theoretical errors (in percent) provided for the double differential data.}
    \label{D2 Fig}
\end{figure}

Theory predictions are produced using the MSHT20 NNLO PDF set using \texttt{APPLfast} grids~\cite{Poughshare} provided by the CMS collaboration \cite{Poughshare} which use the NNLO jet calculations in \cite{Currie:2016bfm, Currie:2017eqf,NNLOJET:2025rno,Gehrmann-DeRidder:2019ibf,Chen:2022tpk}, using full colour corrections. 
However, again these theoretical predictions exhibit significant fluctuations. CMS also published errors along with the \texttt{APPLfast} grids that account for this random noise. We can either use these uncertainties as additional uncorrelated systematics, or fit to obtain smooth polynomials, as before. For the double differential data this smoothing was feasible across all bins, however for the triple differential data some of the data bins are quite small in number, precluding such a smoothing procedure for some bins. Therefore, whilst we analysed both approaches for the double differential data, when performing analyses of the triple differential jet data here we will not use the smoothing approach. In Figure~\ref{D2 Fig} we show these theoretical errors as a percentage of the NNLO theoretical value for the double differential case. 
Again we incorporate the published hadronic and electroweak corrections, with the former providing also an additional fully correlated systematic error. The luminosity error of $1.2\%$ is also incorporated. This results in 30 and 29 fully correlated systematic errors for the double differential and triple differential data respectively\footnote{In the CMS data file a correlation matrix is provided for the statistical errors. However, this matrix only covered a subset of the full data matrix and so the other correlations (except the diagonal which was 1) were deemed to be zero.}.

We consider two scenarios, in the first we use the polynomial smoothed corrections to the theory\footnote{One could add additional correlated systematics from the uncertainty in the smooth fit, as is usually done within MSHT, though its effect is typically very small and so we have not done this here.}, in the second we apply instead the raw bin-by-bin corrections with an associated uncorrelated systematic error. We can then treat the uncorrelated systematic errors either as Gaussian or as $t$-distributed, in the same way as for the correlated systematics, but with a different relative error: 
\begin{equation*}
\chi^2 = \sum_{i=1}^N \sum_{j=1}^N \left(d_i - t_i - \sigma_{T_i}r_i - \sum_{k=1}^M \beta_{i_k} r'_k\right) COV^{-1}_{ij} \left(d_j - t_j - \sum_{k=1}^M - \sigma_{T_i}r_i -\beta_{j_k}r'_k\right)    
\end{equation*}
\begin{equation}
   + \sum_{k=1}^N (1+\nu_1) Ln\left(1+\frac{{r}^2_k}{\nu_1} \right) +\sum_{k=1}^M (1+\nu_2) Ln\left(1+\frac{{r'}^2_k}{\nu_2} \right)
   \label{uncorr and corr chi^2}
\end{equation}
where $\sigma_{T_i}$ is the error (after correcting for the hadronic and electroweak effects) in the theoretical value provided by CMS, $\nu_{1,2}=1/2r_{1,2}^2$, where $r_{1,2}$ is the relative uncertainty in the uncorrelated ($\sigma_{T_i}$) and correlated systematic errors respectively, and $COV$ is the statistical covariance matrix. 
However, for larger values of $r$ for the uncorrelated systematic errors the equation can be slow to converge when we minimise with respect to $r_i$ and $r_i'$. To circumvent this numerical issue, we can instead absorb the uncorrelated errors into an enlarged $\beta$ matrix such that it has dimension of $N \times (M+N)$, where the first $N \times N$ of the matrix is just a diagonal matrix populated by the uncorrelated systematic errors, and the second $N \times M$ piece is just the standard $\beta$ matrix. This method gives an identical result to using equation (\ref{uncorr and corr chi^2}), but given our iterative method of minimising the nuisance parameters, converges far more efficiently.

\subsubsubsection{Decorrelation}

CMS highlight three two point errors that are provided as perfectly correlated, but in fact, could be decorrelated. These errors are the hadronic error, ``PileUpDataMC'' and the ``Unfolding Model'' Error, which in the double differential data is called simply ``model''. In the analysis that follows we shall again use the serial approach to decorrelation discussed earlier in Section~\ref{sec:serialcorr}. For the triple differential data we propose using the following construction (with $j>i$):
\begin{align}
    \rho_{ij} = & \frac{\rho_{overlap} \left(\sqrt{F({m_{jj}}_1)} + (\sqrt{F({m_{jj}}_2)-F({m_{jj}}_1)}) \rho_{non-overlap}\right)}{\sqrt{   F({m_{jj}}_2) + 2 \rho_2  \sqrt{F({m_{jj}}_1)} \sqrt{F({m_{jj}}_2)-F({m_{jj}}_1)})}} \\ \notag & \times  
  \frac{\rho_{overlap} \left(\sqrt{F(y^*_1)} + (\sqrt{F(y^*_2)-F(y^*_1)}) \rho_{non-overlap}\right)}{\sqrt{   F(y^*_2) + 2 \rho_2  \sqrt{F(y^*_1)} \sqrt{F(y^*_2)-F(y^*_1)})}} \\ \notag & \times
  \frac{\rho_{overlap} \left(\sqrt{F({y_b}_1)} + (\sqrt{F({y_b}_2)-F({y_b}_1)}) \rho_{non-overlap}\right)}{\sqrt{   F({y_b}_2) + 2 \rho_2  \sqrt{F({y_b}_1)} \sqrt{F({y_b}_2)-F({y_b}_1)})}}    \label{Decorr2}
\end{align}
where:
\begin{equation*}
    F(y^*_2) = max(y^*_i,y^*_j) \hspace{1cm} F(y^*_1) = min(y^*_i,y^*_j) 
\end{equation*}
\begin{equation*}
    F(y_{b_2}) = max({y_b}_i,{y_b}_j) \hspace{1cm} F({y_b}_1) = min({y_b}_i,{y_b}_j) 
\end{equation*}
\begin{equation*}
    F({m_{jj}}_2) = max(ln[m_{{1,2}_1}]),Ln[m_{{1,2}_j}]) 
\end{equation*}
\begin{equation}
        F({m_{jj}}_1) = min(ln[m_{{1,2}_i}],Ln[m_{{1,2}_j}])
\end{equation}
For the double differential data we shall use the same construction but assume that the second term, which is a function of $y^*_{1,2}$, is equal to 1.

\subsubsubsection{Results for the Double Differential Data}
We shall firstly consider the $92$ double differential data points in the case where the smoothed fitted polynomial is used for the K-factors. In the column of Table~\ref{D2- all decorr} entitled ``None'' we show the $\chi^2$ produced, using the statistical correlation matrix, as a function of the relative error, $r$, for the case where we do not decorrelate any of the errors. As can be seen the $\chi^2$ is a decreasing function of the relative error $r$. In the next column of Table~\ref{D2- all decorr} we show $\chi^2$ produced as a function of the relative error $r$ for the case where we decorrelated the hadronic correlation using $\rho_{overlap}=1$, and $\rho_{non-overlap}=0$. We observe that this decorrelation approach reduces the overall $\chi^2$, but preserves the previously observed behaviours. The collaboration in \cite{ahmadova2025precisedeterminationstrongcoupling} reference the fact that they use a decorrelation of a flat $0.5$ for the hadronic correction, i.e. of 0.5 in all non-diagonal elements of the correlation matrix. If we also follow this approach, then we obtain the results shown in the fourth column of Table~\ref{D2- all decorr}, we observe that this  has a significantly larger impact on the fit quality than the serial correlation approach.  
Lastly we investigated what would happen if we decorrelated the 2 two point systematic errors plus the  hadronic errors using $\rho_{overlap}=1$, and $\rho_{non-overlap}=0$. This is shown in last column of Table~\ref{D2- all decorr}. This extra decorrelation reduces the $\chi^2$ further, but the overall impact is still more conservative than using the flat decorrelation even for just the hadronic errors. 

Next we considered the case where we take directly the uncorrelated systematic errors provided for the K-factors (rather than smooth them) and repeat the same analysis. 
In Table~\ref{D2-all decorr 2} we show the impact on $\chi^2$, calculated using the statistical correlation matrix, of applying the relative error only to the correlated systematic errors, or applying the relative error to both the correlated and uncorrelated theoretical systematic errors.
 The first observation that we note is that using the point-wise theoretical errors to acknowledge the noise in their calculation, as opposed to smoothly fitting the K-factors to eradicate the noise, reduces the $\chi^2$ significantly, but the overall behavior as a function of $r$, and the impact of decorrelating the different systematic errors remains very similar. The second observation is that the inclusion of a non-Gaussian uncorrelated systematic error changes only marginally the sensitivity of the $\chi^2$ to the relative error.

\begin{table}[]
    \centering
    \begin{tabular}{|c|c|c|c|c|}
    \hline

Decorr Errors & None &Hadronic &Hadronic & All 2 Pt.\\
Decorr Type& N/A &Serial & Flat 0.5 & Serial \\

$r$&$\chi^2$&$\chi^2$&$\chi^2$&$\chi^2$\\
\hline
0.0001&282.32&200.51&131.77&150.05\\

0.1&277.58&199.78&131.25&149.84\\

0.2&266.12&197.43&129.48&148.98\\

0.3&255.11&191.74&125.2&147.32\\
0.4&244.82&181.33&119.59&145.34\\

\hline
    \end{tabular}
    \caption{This table shows how $\chi^2$ varies as a function of the relative error, $r$, when applied to all the correlated systematic errors, for the double differential data where polynomial fitted theory predictions have been used. In the first column no errors have been decorrelated. In the second and third columns only the hadronic error has been decorrelated using either the serial correlation procedure with $\rho_{overlap}=1$, and $\rho_{non-overlap}=0$ or just a flat correlation of $0.5$. In the last column all the 2 point errors (including the hadronic correction) have been decorrelated using the serial correlation procedure. ($N_{pts}=92$). 
    }
    \label{D2- all decorr}
\end{table}

\begin{table}[]
    \centering
    \begin{tabular}{|c|c|c|}
    \hline

Uncorr. Theory Error t-dist.&No&Yes\\
\hline
r&$\chi^2$&$\chi^2$\\
\hline
0.0001&138.82&138.83\\

0.1&138.92&138.93\\

0.2&139.09&139.09\\

0.3&139.09&138.97\\
0.4&138.74&138.59\\

\hline
    \end{tabular}
    \caption{$\chi^2$ for the double differential data ($N_{pts}=92$) as a function of the relative error, $r$, when applied to all the correlated systematic errors and using the NNLO predictions produced by applgrid and incorporating the associated theoretical errors produced by CMS as uncorrelated systematic errors. In the second column the correlated and uncorrelated theoretical systematic errors are both treated as dependent on the relative uncertainty in the error, $r$, whereas in the first a column the $\chi^2$ is calculated assuming that only the correlated systematic errors are only dependent on $r$ and so the uncorrelated theoretical errors are treated as Gaussian. The data in this table has been generated assuming all the 2 point systematic errors have been decorrelated using $\rho_{overlap}=1$, and $\rho_{non-overlap}=0$.}
    \label{D2-all decorr 2}
\end{table}

\subsubsubsection{Results for the Triple differential Data}
 We shall next consider the $164$ triple differential data points. Given that some of the rapidity bins contain only a handful of data points for this data set we employ a different approach and in order that all the bins can be treated identically we have carried out the following analysis by including the uncorrelated errors $\sigma_{T_i}$ and the raw theory values rather than applying the smoothing procedure.

Firstly, we apply the relative error only to the correlated systematic errors, with the uncorrelated theoretical errors being treated as Gaussian.  The results using this treatment of the systematic errors are shown in Table~\ref{D3- all decorr} for different decorrelation assumptions. In particular we show the scenarios where no decorrelation is applied, serial decorrelation (again with $\rho_{overlap}=1$ and $\rho_{non-overlap}=0$) is applied to only the hadronic correction, a flat correlation of $0.5$ is applied to the hadronic correction, and where the three two point systematic errors (including the hadronic correction) are decorrelated using the serial correlation approach. Once again, we  observe that the $\chi^2$ is a decreasing function of $r$. 

In the next analysis, we additionally incorporate the relative error for the uncorrelated theoretical errors, so that both the theoretical and correlated systematic errors are t-distributed with each error having the same degree of freedom equal to $1/2r^2$. The results are shown in  Table \ref{D3-all decorr 2} for the case where we decorrelate the three two point systematic errors using the serial correlation approach\footnote{Both Table \ref{D3- all decorr} and Table~\ref{D3-all decorr 2} for the triple differential data utilise the Monte Carlo errors on the K-factors, therefore the last column of Table \ref{D3- all decorr} and the first column of Table~\ref{D3-all decorr 2} are identical. This was not the case for the double differential treatment as there Table~\ref{D2- all decorr} utilised the polynomial fit to the K-factors, whereas  Table \ref{D2-all decorr 2} utilised the Monte Carlo errors.}. We find that when we do this the $\chi^2$ is a slightly weaker function of $r$. % once we model the theory errors as uncorrelated t-distributed systematic errors. 

\begin{table}[]
    \centering
    \begin{tabular}{|c|c|c|c|c|}
    \hline

Decorr Errors & None &Hadronic &Hadronic & All 2 Pt.\\
Decorr Type& N/A &Serial & Flat 0.5 & Serial \\

$r$&$\chi^2$&$\chi^2$&$\chi^2$&$\chi^2$\\
\hline
0.0001&499.37&329.04&374.04&289.46\\

0.1&497.72&327.69&368.36&288.00\\

0.2&493.85&324.74&338.17&285.23\\

0.3&488.47&321.52&318.29&282.99\\
0.4&481.37&317.50&305.87&280.41\\

\hline
    \end{tabular}
    \caption{This table shows how $\chi^2$ varies as a function of the relative error, $r$ for the triple differential data ($N_{pts}=164$) using the NNLO predictions produced by applgrid and incorporating the associated theoretical errors produced by CMS as uncorrelated systematic errors. All the correlated systematic errors are treated as functions of the relative error, $r$, whereas the theoretical errors have been treated as Gaussian and so are unaffected by the relative error, $r$. In the first column no errors have been decorrelated. In the second and third columns only the hadronic error has been decorrelated using either the serial correlation procedure with $\rho_{overlap}=1$, and $\rho_{non-overlap}=0$ or just a flat correlation of $0.5$. In the last column all the 2 point errors (including the hadronic correction) have been decorrelated using the serial correlation procedure. 
    }
    \label{D3- all decorr}
\end{table}

\begin{table}[]
    \centering
    \begin{tabular}{|c|c|c|}
    \hline

Uncorr. Theory Error t-dist.&No&Yes\\
\hline
r&$\chi^2$&$\chi^2$\\
\hline
0.0001&289.46&289.47\\

0.1&288.00&288.36\\

0.2&285.23&286.60\\

0.3&282.99&285.91\\
0.4&280.41&285.25\\
\hline
    \end{tabular}
    \caption{$\chi^2$ for the triple differential data ($N_{pts}=164$) as a function of the relative error, $r$, when applied to all the correlated systematic errors and using the NNLO predictions produced by applgrid and incorporating the associated theoretical errors produced by CMS as uncorrelated systematic errors. In the second column the correlated and uncorrelated theoretical systematic errors are both treated as dependent on the relative uncertainty in the error, $r$, whereas in the first a column the $\chi^2$ is calculated assuming that only the correlated systematic errors are only dependent on $r$ and so the uncorrelated theoretical errors are treated as Gaussian. The data in this table has been generated assuming all the 2 point systematic errors have been decorrelated using $\rho_{overlap}=1$, and $\rho_{non-overlap}=0$.}
    \label{D3-all decorr 2}
\end{table}

\subsubsubsection{MSHT20 PDF Eigenvector and Profiling Analysis}

\begin{figure}
    \centering
    \includegraphics[scale = 0.5]{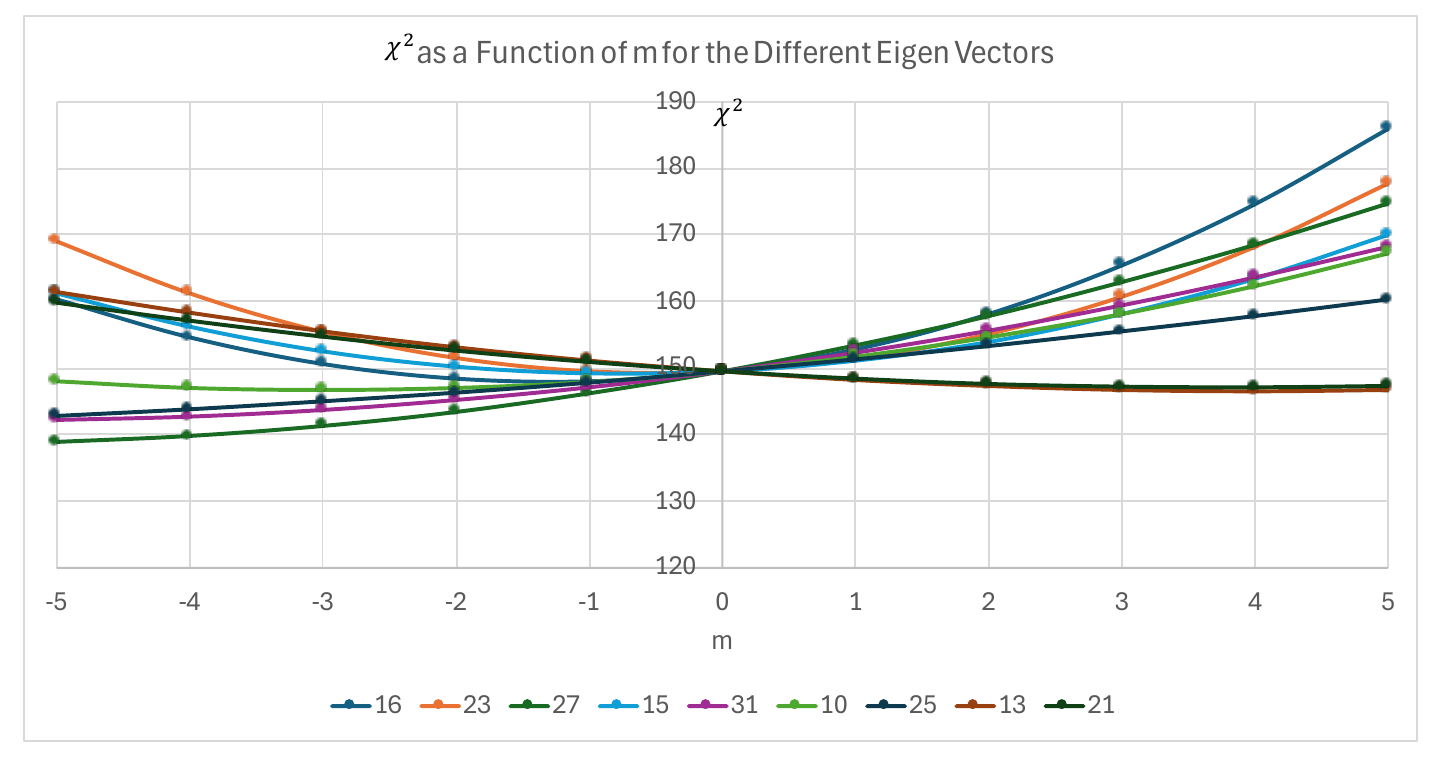}
    \caption{Graph to show how $\chi^2$, in the Gaussian limit (i.e. $r \rightarrow 0$), varies as a function of $m$, the number of standard deviations we move along the relevant eigenvector direction, for the most impactful eigenvectors for the double differential data set ($N_{pts}=92$). Note both Electroweak and Hadronic corrections are included. In this case we decorrelate the ``Hadronic'' and two point systematic errors using $\rho_{overlap} = 1$ and $\rho_{non-overlap}=0$. Note in all cases we are incorporating the statistical correlation matrix provided by CMS, and have symmetrised the polynomial fitted theoretical values. The eigenvectors in the caption are ordered in terms of size of change in $\chi^2$.}
    \label{D2 EV Analysis}
\end{figure}

\begin{figure}
    \centering
    \includegraphics[scale = 0.5]{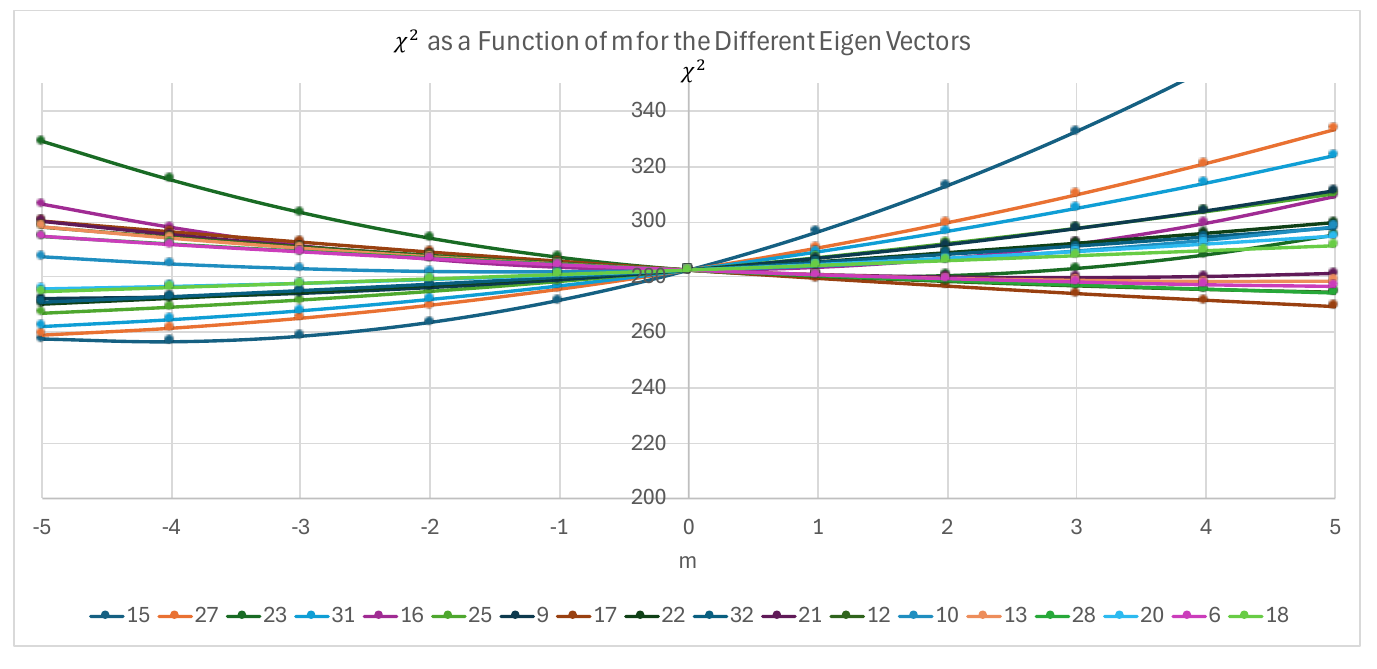}
    \caption{Graph to show how $\chi^2$, in the Gaussian limit (i.e. $r \rightarrow 0$), varies as a function of $m$, the number of standard deviations we move along the relevant eigenvector direction, for the most impactful eigenvectors for the triple differential data set ($N_{pts}=164$). Note both Electroweak and Hadronic corrections are included. In this case we decorrelate the ``Hadronic'' and two point systematic errors using $\rho_{overlap} = 1$ and $\rho_{non-overlap}=0$. Note in all cases we are using the statistical correlation matrix provided by CMS, and have symmetrised the NNLO theoretical values obtained using the MSHT20 PDFs. Instead of smoothly fitting a polynomial to the theory, we have used the point-by-point theoretical errors as uncorrelated systematic errors. The eigenvectors in the caption are ordered in terms of size of change in $\chi^2$.}
    \label{D3 EV Analysis}
\end{figure}

We now investigate the sensitivity of the $\chi^2$ along different eigenvectors to ascertain which are most impacted by the inclusion of this data, or equivalently, to which PDF combinations the data are most sensitive. For this analysis we have symmetrised the theoretical values for the eigenvector pairs, so that a move in the positive eigenvector direction is identical in magnitude to a negative eigenvector move. The output of this analysis for the most dominant eigenvectors is shown in Figure~\ref{D2 EV Analysis} for double differential data and Figure~\ref{D3 EV Analysis} for the triple differential data. $m$ here represents the number of standard deviations as we scan along the eigenvector direction. The $\chi^2$ have been calculated including the statistical covariance matrix and the ``Hadronic'' plus the two point systematic errors have been decorrelated using the serial correlation approach with $\rho_{overlap} = 1$ and $\rho_{non-overlap}=0$. 

For the double differential data we can see that in some cases as we move away from the central MSHT20 PDF values as a function of $m$, the number of
standard deviations we move along the relevant eigenvector direction, the $\chi^2$ increases in both directions implying that the central PDF set provides a minimum for this data in these eigenvector directions. However, for eigenvectors 13, 21, 25, 27, and 31 we observe a decrease either in the positive or negative direction. As before, from Table 11 in \cite{Bailey:2020ooq} we find that the gluon PDF seems to be the dominant contributor to these eigenvectors, though there is sensitivity to $u_V$ and $d_V$ in eigenvector 25.

For the triple differential data we observe that eigenvector moves that reduce the $\chi^2$ most dramatically are 15, 25, 27, and 31, indicating significant overlap with the double differential data, as hoped. The obvious exception is eigenvector 15 which for the triple differential case has the largest impact. This eigenvector is dominated by the $u_V$ and gluon PDF sensitivity, indicating that this data set, in a similar manner to the double differential data, would mostly impact the gluon and $u_V$ PDFs if it were included in the global fit.

As before in subsections \ref{sec:ATLAS13PDFprof} and \ref{Alternative Approach to Hessian RE-weighting 2}, we can now profile the data to obtain the MSHT20 eigenvector weightings required to minimise the overall $\chi^2$ if either the double or triple differential data is included. We can then assess whether the data has any significant impact on the central values of the PDFs and deduce what the new tolerances would be for a new global PDF set if these data were included in the current global PDf fit.

\begin{figure}
    \centering
    \includegraphics[scale=0.65]{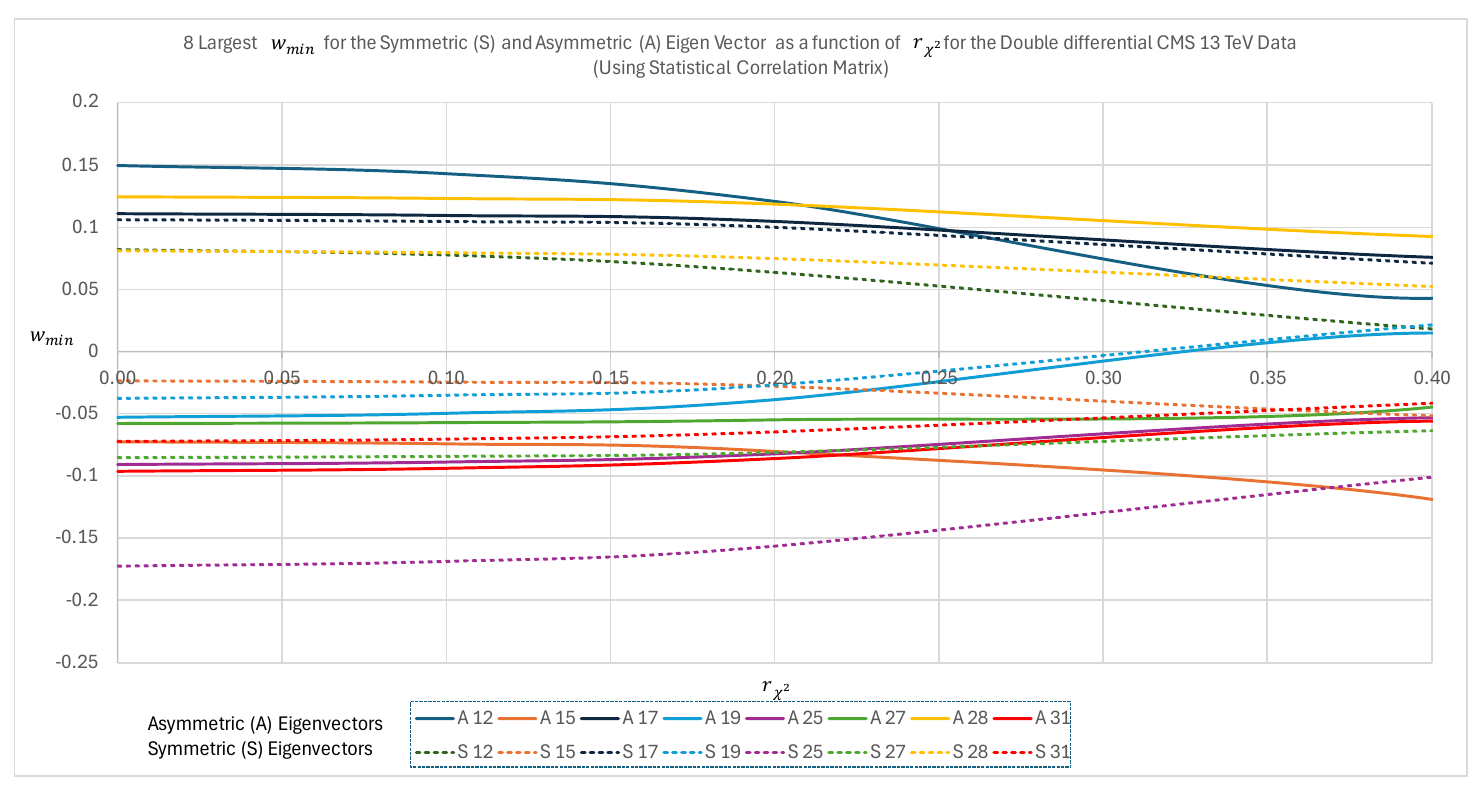}
    \caption{$w_{min}$ for the Double differential data. The theoretical values, obtained using the NNLO MSHT20 PDF set, have been smoothed by fitting using a polynomial. In this table we also include the change in $\chi^2$ due to the inclusion of this data using these weights. Using the asymmetric tolerances or symmetrising are shown in the solid and dashed lines respectively.
    }
    \label{fig:D2 w_min}
\end{figure}

\begin{figure}
    \centering
    \includegraphics[scale=0.8]{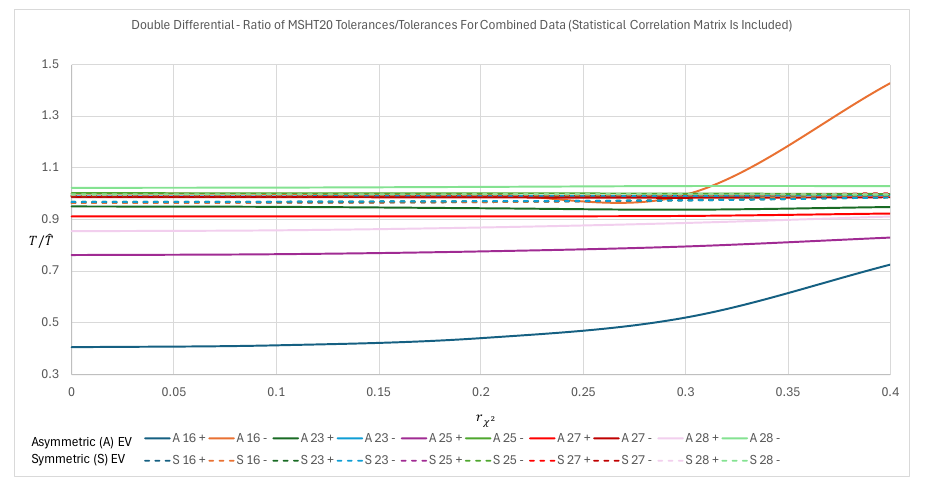}
    \caption{$T_{k_{MSHT20}}^\pm/\hat{T}_k^\pm$ and for the Double differential data. The theoretical values, obtained using the NNLO MSHT20 PDF set, have been fitted using a polynomial. The asymmetric case is shown in solid lines and the symmetrised case in dashed lines.}
    \label{fig:D2 tk+}
\end{figure}

We start with the double differential data. In Figure~\ref{fig:D2 w_min} 
we show the weights required to minimise the overall $\chi^2$ if these data were included, with the solid lines representing the asymmetric case and the dashed the symmetrised case. 
As can be seen the weights are not large, even in the Gaussian limit when $r$ is small, with the resulting penalty term (as defined in equation (\ref{P def ATLAS})) being relatively small in all cases ($P=0.9$ for $r=0.0001$, and $P=1.8$ for $r=0.4$), implying that the data would have a very small impact on the global fit. In Figure~\ref{fig:D2 tk+} 
we further show the new tolerances when this data is included using the asymmetric values (solid lines) for the MSHT20 tolerances for each eigenvector. The tolerances for the combined data are not significantly different to the original MSHT20 tolerances, suggesting again that the inclusion of this  data is not particularly impactful. However, there is one exception in that there seems to be significant impacts to the asymmetric $T_k^+$ in the case of eigenvector 16 and 25, but this seems to disappear if we symmetrise (dashed lines). 
If we treat the theory in this way we observe that the impact of the data is much smaller on both the weights and the tolerances compared to case where the asymmetric MSHT20 tolerances were used. This reflects similar differences also seen previously for eigenvectors 16 and 23 of the CMS 13~TeV inclusive jet data in Section~\ref{CMSjetprof}.

\begin{figure}
    \centering
    \includegraphics[scale=0.6]{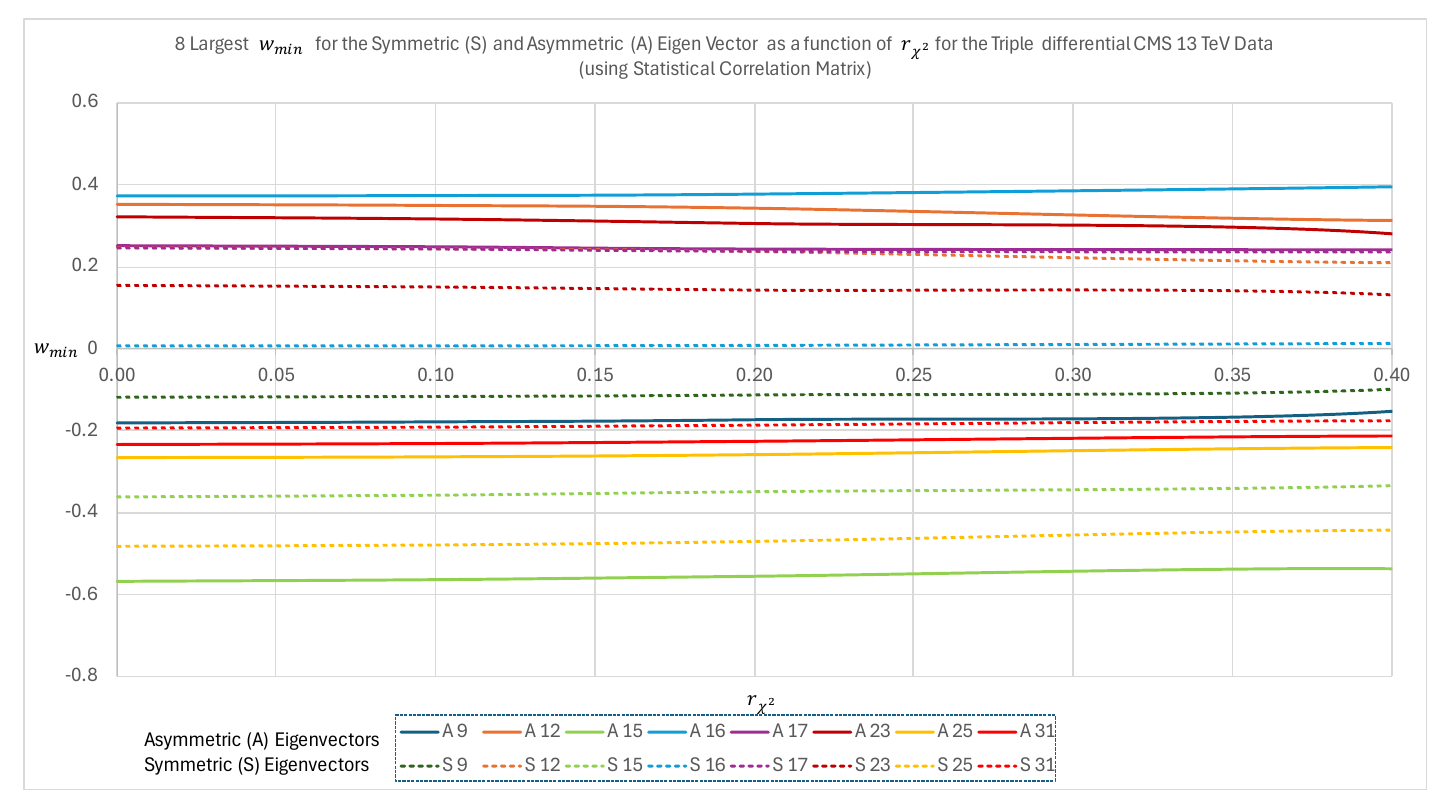}
    \caption{$w_{min}$ for the triple differential data. The theoretical values, obtained using the NNLO MSHT20 PDF set, have not been polynomial fitted and the theory errors provided by CMS have been included and treated as uncorrelated systematic errors. The asymmetric case is shown by the solid lines and symmetrised by the dashed lines.  }
    \label{fig:D3 w_min}
\end{figure}

\begin{figure}
    \centering
    \includegraphics[scale=0.9]{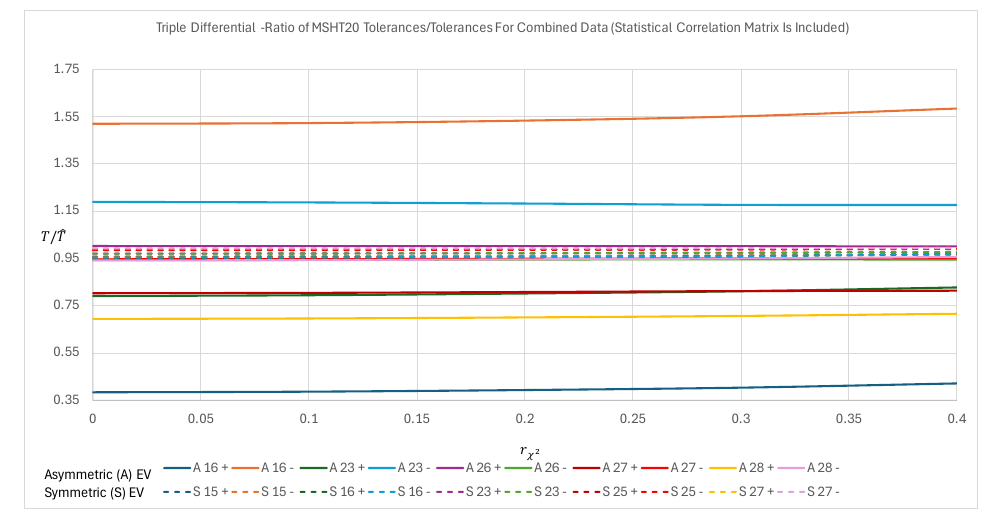}
    \caption{$T_{k_{MSHT20}}^\pm/\hat{T}_k^\pm$ for the triple differential data. The theoretical values, obtained using the NNLO MSHT20 PDF set, have not been polynomial fitted and the theory errors provided by CMS have been included and treated as uncorrelated systematic errors. The asymmetric case is shown in the solid lines and the symmetric in the dashed lines.  }
    \label{fig:D3 tk+}
\end{figure}

Moving on to the triple differential data and repeating this analysis, in Figure~\ref{fig:D3 w_min} 
we show the weights which minimise the overall $\chi^2$ if this data is added to the global fits via profiling. 
In Figure~\ref{fig:D3 tk+} 
we show the new tolerances when this data is included using the asymmetric values (solid lines) or symmetrised values (dashed lines) for the MSHT20 tolerances for each eigenvector. The triple differential data is clearly more impactful than the double differential data, particularly for eigenvectors 15 and 16. The penalty term was found to be $P=14.2$ for $r=0.0001$ and $P=12.6$ for $r=0.4$. This is much more significant than for the double differential data in all cases, suggesting some impact should be observed once this data is included.

\begin{center}
\begin{figure}
\centering
\includegraphics[scale = 0.65]{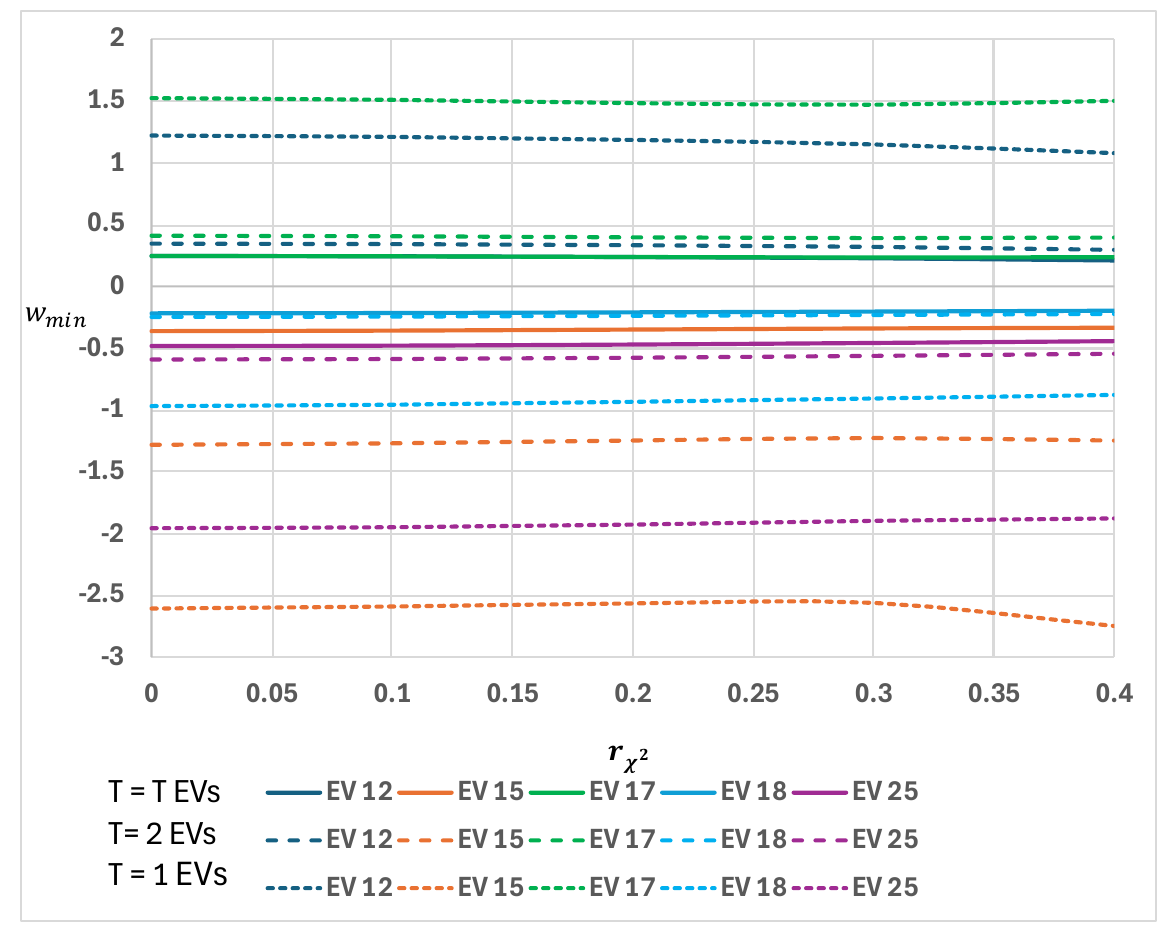}

\caption{A graph to show how the values of $w_{min_k}$ calculated for the triple differential varies as a function of the relative uncertainty, $r$, in the correlated systematic errors for the 10 largest eigenvectors, where we are assuming that the MSHT20 tolerances are a constant $T^+=T^-=T$ (solid), $T^+=T^-=2$ (dotted) or $T^+=T^-=1$ (dashed).}
\label{fig:D3 w_min quadratic new data + assymetric msht20 - 10EV different T}
\end{figure}
\end{center}

We also show, for interest, the behaviour of the $w_{min}$ as a function of $r$ for the $5$ largest $w_{min,k}$, where $k$ is the associated eigenvector, for the Triple Differential data, as the value of $T_k$ used is changed. Figure~\ref{fig:D3 w_min quadratic new data + assymetric msht20 - 10EV different T} shows the behaviour for the cases of $T_k = (T_k^+ + T_k^-)/2=T$(solid), $T_k=2$ (dotted) and $T_k=1$ (dashed).  
As can be seen  $w_{min}$ is very sensitive to the value of the tolerance used, but in this case is relatively insensitive to the relative error, $r$, in all the scenarios, decreasing slowly with increasing $r$, or not at all. This is especially when compared to the ATLAS 13~TeV inclusive jet data in Section~\ref{sec:ATLAS13PDFprof}, which exhibited a much stronger dependence on $r$.

\begin{figure}
    \centering
    \includegraphics[width=1\linewidth,trim = 0cm 5cm 0cm 0cm,clip]{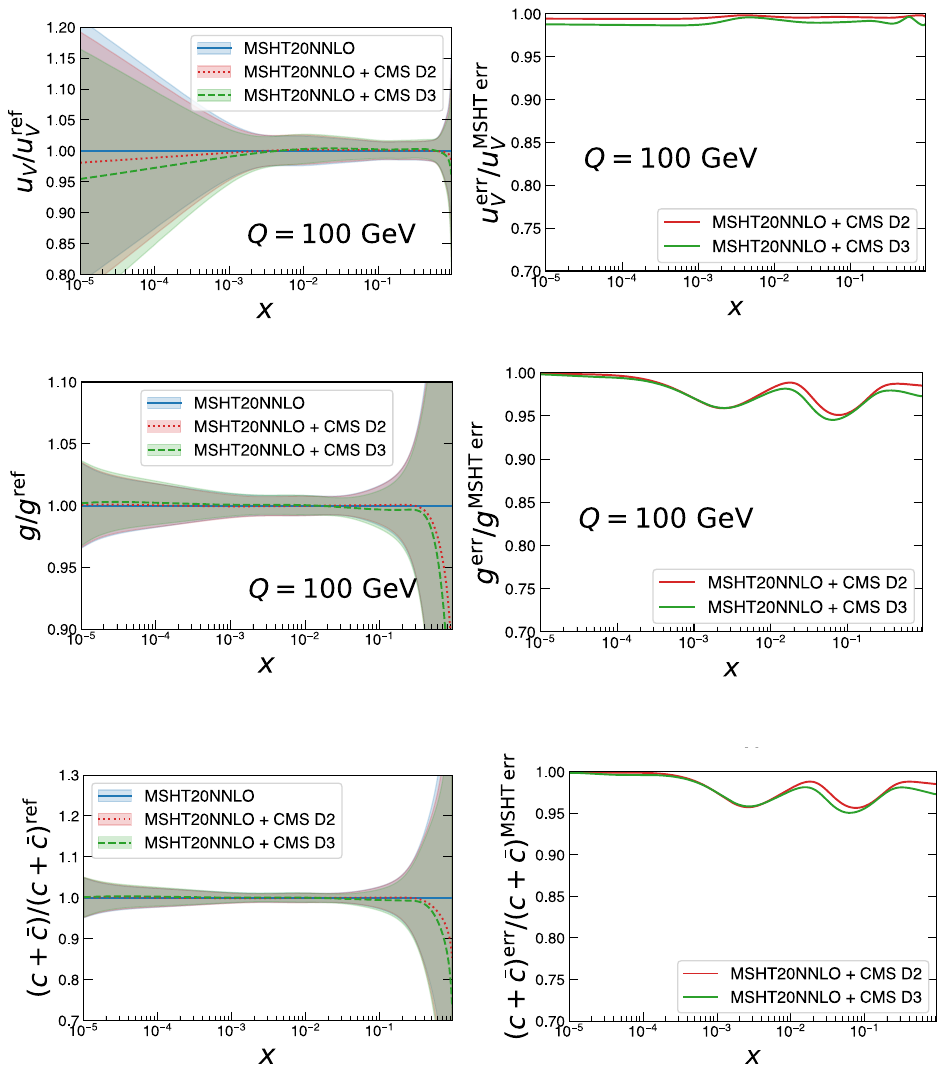}
    \vspace{-3cm}
    \caption{On the left hand side of this figure we show the how the central values and errors are impacted by the addition of the double differential (D2) and the triple differential (D3) data, assumed to be Gaussian ($r \rightarrow 0$), to the global MSHT20 fit for the most impacted PDFs. On the right hand side we show the ratio of the error for the combined data divided by that of the MSHT20 error as a function of $x$ for the same PDFs. This is done for 100 GeV.}
    \label{CMS Errors 1}
\end{figure}

\subsubsubsection{PDF Impact}
As was carried out in the analysis of the ATLAS 13~TeV inclusive jet data in section \ref{PDF graphs ATLAS}, we can use the symmetric Hessian weights shown in Figures~\ref{fig:D2 w_min} and \ref{fig:D3 w_min} and the second derivatives of the $\chi^2$ along eigenvector directions, $\partial ^2 \chi^2/ \partial w_1 \partial w_2$, which are utilised for the new tolerances in Figures~\ref{fig:D2 tk+} and \ref{fig:D3 tk+}, to obtain plots of the profiled MSHT20 PDFs and their associated errors. 
On the left hand side of Figure~\ref{CMS Errors 1} we show the central values and the associated error bands for both the double and triple differential data, assuming the new data is treated as Gaussian, for the most impacted PDFs ($u_V$, $(c+\bar{c})$ and $g$) at $Q=100$ GeV as a function of $x$. On the right hand side of  Figure~\ref{CMS Errors 1} we show the ratio of the errors. As can be seen the central values for the $u_V$ are impacted by the inclusion of the data at lower $x$ with an associated very small decrease in the error bars, with the triple differential data being marginally more impactful on both the central values and the error reduction. The central value of the gluon is affected noticably only at very high $x$, but the uncertainty is reduced near both $x=0.1$ and $x=0.003$, the latter likely reflecting the momentum sum rule constraints. 

\begin{figure}
    \centering

    \includegraphics[width=1\linewidth,trim = 0cm 5cm 0cm 0cm,clip]{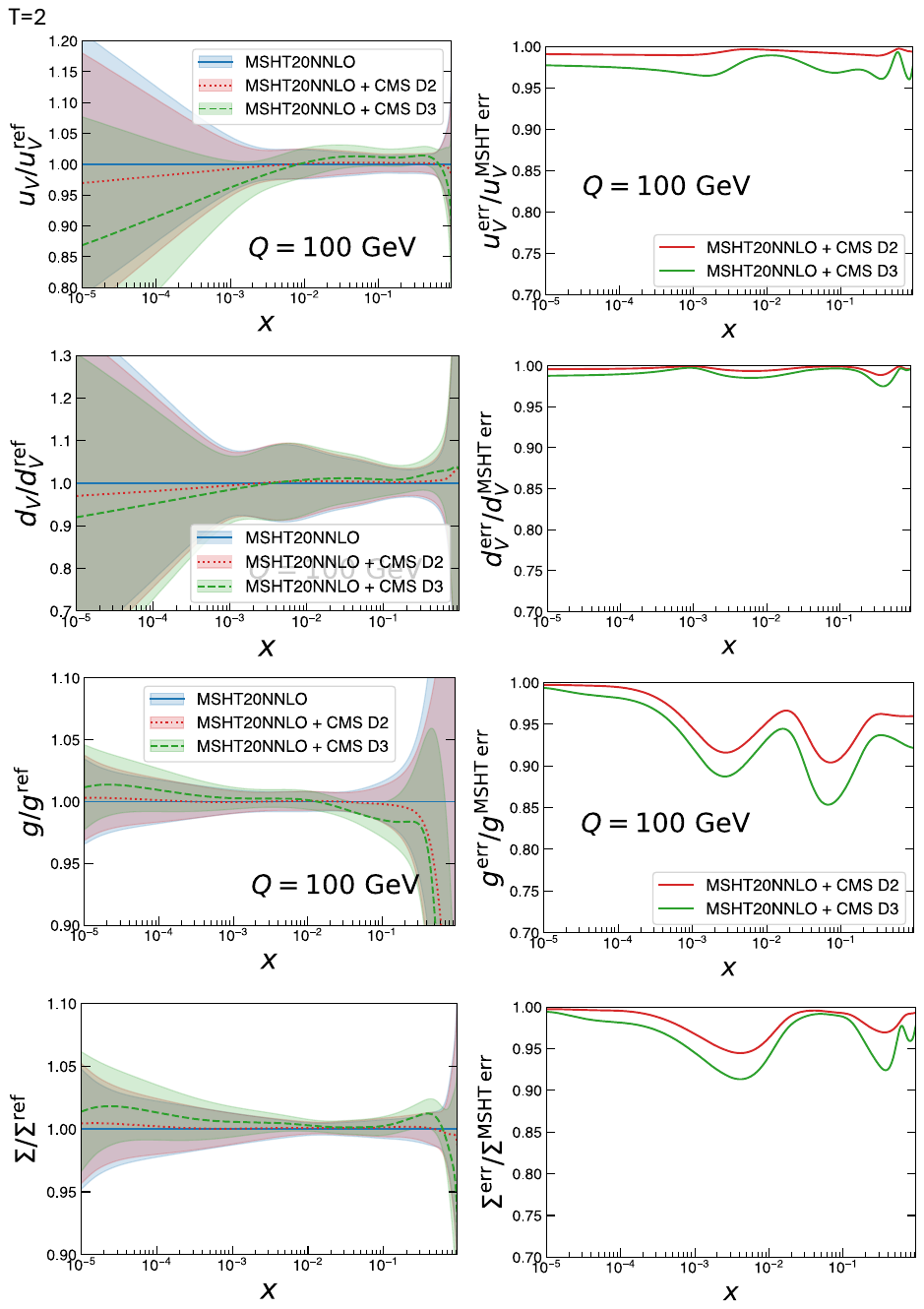}
     \vspace{-0.5cm}
    \caption{On the left hand side of this figure we show how the central values and errors are impacted by the addition of the double differential (D2) and the triple differential (D3) data, assumed to be modeled with $r=0.3$, compared to the global MSHT20 fit. On the right hand side we show the ratio of the errors for the most impacted PDFs. The analysis has been done assuming the MSHT20 tolerances were inconsistently set equal to a constant value of $T=2$. This analysis was done at $100$ GeV.}
    \label{CMs r=0.3}
\end{figure}

In Figure~\ref{CMs r=0.3} we show the PDF and error changes for the case when the new data is instead added with a relative error of $r=0.3$ and the MSHT20 tolerances are set equal to $2$. 
As can be seen, in contrast to the observation we made about the ATLAS 13~TeV inclusive jet data, where adding the new data with $r=0.3$ seemed to be offset by using a tolerance of $2$ for the global $\chi^2$, the impact of using a tolerance of $2$ has a more significant impact on the PDFs and the ratio of the errors on the double and triple differential data when added at $r=0.3$. This is not surprising given that the change in the $w_{min}$ for an $r=0.3$ is relatively small for this data compared to the ATLAS 13~TeV inclusive jet data, and so the change in the PDFs and their errors are going to be dominated by the change in tolerance. Nonetheless, the precise impacts the use of a non-zero relative error, $r$, would have if it were to be included in the global PDF fit directly (rather than via profiling, as in this analysis), are difficult to ascertain. Adding this relative error in a full fit may reduce a tension with another dataset in a manner not revealed under the assumptions of profiling. In addition, it may be that the other dataset or datasets constraining the PDFs in similar regions (and hence which are potentially in tension) would also require a relative error to be added.

\begin{figure}
    \centering
    \hspace{-2cm}
    \includegraphics[width=1\linewidth,trim = 0cm 1cm 0cm 0cm,clip]{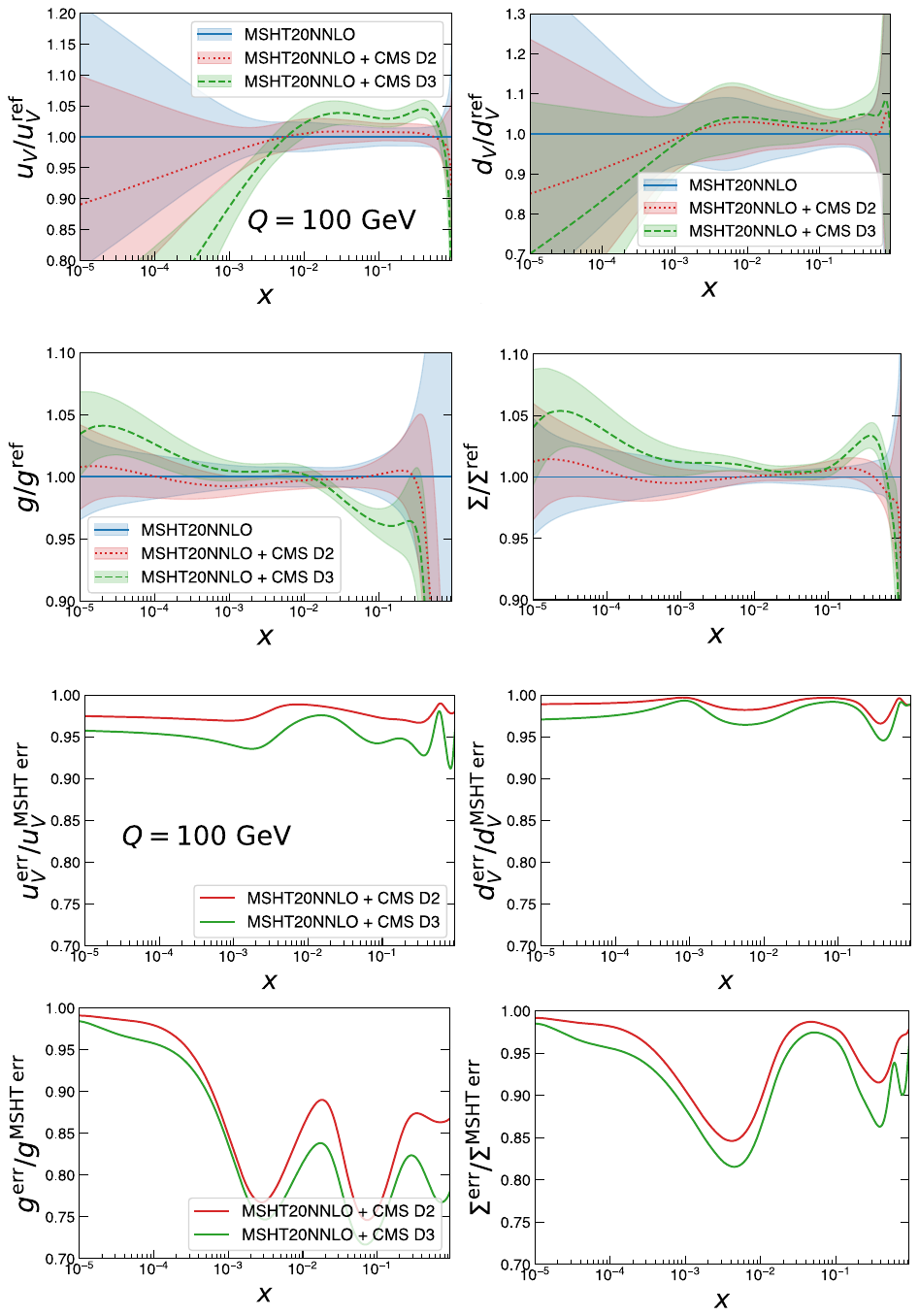}
    \vspace{-3cm}
    \caption{On the left hand side of this figure we show how the central values and errors are impacted by the addition of the double differential (D2) and the triple differential (D3) data, assumed to be modeled with $r=0.00001$, compared to the global MSHT20 fit. On the right hand side we show the ratio of the errors for the most impacted PDFs. The analysis has been done assuming the MSHT20 tolerances were erroneosuly set equal to a constant value of $T=1$. This analysis was done at $100$ GeV.}
    \label{CMs T=1 r=0.0001}
\end{figure}

We also show in Figure~\ref{CMs T=1 r=0.0001} how the  PDFs and their errors would be impacted if we had done the analysis using an erroneous flat tolerance of $T=1$. As can be seen, this would suggest that both the double and triple differential data, when modeled still using a relative error of $r=0.0001$, would wrongly have a very large impact on the resulting PDFs and associated errors if added to the global fit. This reaffirms the well-known need for the tolerance to be included when profiling the PDFs~\cite{harlandlang2025reassessmentrolehighx}.

\subsubsection{13TeV Inclusive Jets and Dijets Results Summary}
In this section we have used all the tools that we have developed to analyse in detail five datasets that currently are not included in the MSHT20 PDF global fits. We have found in general that all the data had a relatively poor $\chi^2$ per point, as can be seen in Table~\ref{Summary Table}, varying from as high as 3.25 for the ATLAS Inclusive jet data to a minimum of 1.96 for the ATLAS dijet data.%2.06 for the CMS R=0.7 data
%\TC{The ATLAS Dijet is lower at 1.96?}\MR{Correct -changed}. 
When using the error on error description for all of the correlated systematic uncertainties, we observed that for the 13 TeV ATLAS inclusive jet data there was a significant decrease in $\chi^2$ for large $r$. In contrast, for the other datasets studied we discovered that using the error on error description for all the uncertainties, including the uncorrelated theoretical errors for the CMS Dijet triple differential data, did not alter the large $\chi^2$ situation as significantly, and in some cases fairly minimally. 
However, we observed that decorrelation had a consistently meaningful impact on the $\chi^2$, and the impact we observed was very dependent on the exact decorrelation procedure implemented. In particular, we proposed and demonstrated the use of the serial correlation approach as a physical and controllable alternative to previous decorrelation procedures. 
However, when we used $\rho_{overlap}=1$ and $\rho_{non-overlap}=0$, even though there was always a significant decrease in the total $\chi^2$ for each data set, the 
$\chi^2$ per data point remains notably above $1$ for all the data sets. The ATLAS dijet data and the CMS inclusive jet data with $R=0.7$ do come closest to one for $\chi^2/N_{\rm dat}$, demonstrating comparatively good consistency with the current PDF sets for these two data sets. However, for the other three datasets there still seemed to be either a significant inconsistency with the current MSHT20 global fits, or a difficulty is obtaining a good fit for the data set. The precise details may be altered in a full global fit due to the need to balance potential tensions between the data. Nonetheless, this suggests that whilst the error on error and serial decorrelation methodologies can explain some of the poor fit quality, there are likely other issues also to be understood. 

We also studied the impact of applying the error on error methodology only to the 2 point errors that we are decorrelating, as these are naturally less certain.  
In the second column of Table~\ref{Summary Table2} we show a summary of the results assuming that only this subset of errors are subject to a relative error of $r=0.4$. As was discussed, these results demonstrated that in all but the ATLAS 13 TeV inclusive data, the main driver in the impact of using this methodology appeared to be driven by this subset of errors. However, for the ATLAS 13 TeV inclusive jet data treating only the 2 point systematic errors in this way, whilst a large impact, had a smaller effect when compared to treating all the systematic errors using this methodology. 

We also found via a profiling analysis, that out of the five data sets only two, namely the ATLAS inclusive jet data and the CMS triple differential dijet data, appear to have any significant, although still small, impact on the MSHT20 global fits in terms of PDF central values, tolerances and PDF errors. We leave to the future a study of their direct inclusion into the global PDFs~\cite{CridgeLHC13jetsdijetsMSHT}. 

\begin{table}[]
    \centering
    \begin{tabular}{|c|c|c|c|}
    \hline
    &No Decorr & Serial Decorr  & Serial Decorr \\
    && r=0.0001& r=0.3\\
    \hline
        ATLAS Incl.  & 575.94 (3.25)& 402.41 (2.27)& 319.81 (1.81) \\
        ATLAS Dijet & 266.17 (1.96) & 164.11 (1.21) & 164.71(1.21)\\
%        CMS Incl. $R=0.4$ & 354.45 (4.54) & 135.76 (1.74) & 128.79 (1.65)\\
        CMS Incl. $R=0.7$ & 161.37 (2.06)& 102.88 (1.32)& 100.74 (1.29) \\
        CMS Dijet D2 & 282.32 (3.06) & 150.05 (1.63) & 147.32 (1.60) \\ 
        CMS Dijet D3 & 499.37 (3.04) & 289.47 (1.77) & 285.91 (1.74) \\
        \hline
    \end{tabular}
    \caption{Table to show the $\chi^2$ generated using no decorrelation, serial decorrelation with $\rho_{overlap}=1$ and $\rho_{non-overlap}=0$ for both the $r=0.0001$ or $r=0.3$ cases, for all 5 data sets analysed (ATLAS Inclusive and Dijet data, CMS $R=0.7$ Inclusive jet data, and the CMS double (D2) and triple (D3) Dijet differential data). For each data set the $r$ is applied to all the correlated systematic errors including the theoretical uncorrelated errors in the case of the CMS dijet triple differential data. In brackets is the $\chi^2$ divided by the number of data points in each sample.} 
    \label{Summary Table}
\end{table}

\begin{table}[]
    \centering
    \begin{tabular}{|c|c|c|}
    \hline
    &  Serial Decorr  & Serial Decorr \\
    & r=0.0001& r=0.4 2 Pt. Error\\
    \hline
        ATLAS Incl.  & 402.41 (2.27)& 369.6 (2.09) \\
        ATLAS Dijet  &164.11 (1.21) & 167.31(1.39)\\
%        CMS Incl. $R=0.4$ & 354.45 (4.54) & 135.76 (1.74) & 128.79 (1.65)\\
        CMS Incl. $R=0.7$ & 102.88 (1.32)& 99.43 (1.28) \\
        CMS Dijet D2  & 150.05 (1.63) & 145.05 (1.58) \\ 
        CMS Dijet D3  & 289.47 (1.77) & 280.4 (1.71) \\
        \hline
    \end{tabular}
    \caption{Table to show the $\chi^2$ generated assuming that only the 2 point errors, which are also decorrelated, are subject to an error on error of $r=0.4$. All other errors are treated as Gaussian. The 2 point errors have been decorrelated using serial decorrelation with $\rho_{overlap}=1$ and $\rho_{non-overlap}=0$ for both the $r=0.0001$ or $r=0.4$ scenarios.  In brackets is the $\chi^2$ divided by the number of data points in each sample. } 
    \label{Summary Table2}
\end{table}

\section{Conclusion}\label{sec:Conclusion}

In this article we have presented significant potential improvements to the current methodologies for incorporating systematic errors into global PDF fits. We have introduced a different approach to modeling systematic errors, first considered in \cite{Cowan:2018lhq}, and significantly extended it to incorporate and examine both correlated and uncorrelated systematic errors, so that when fitting PDFs to data with a variety of error sources the uncertainty in each error can be included more generally. This approach, although not in closed analytic form, in general, converges very efficiently, when calculated numerically, enabling it, in principle, to be incorporated into a PDF fitting algorithm. We have subsequently investigated the behaviour of the fitted variable and its associated errors under this new framework. We note that if the data uncertainties are distributed in a manner consistent with a non-zero error on the error then both the best-fit $\chi^2$ and the uncertainty are larger than would be obtained using the standard assumptions of $\chi^2/(data\,\, points) =1$ and $\Delta \chi^2=1$,
particularly if the appropriately modified $\chi^2$ definition is not used. This would automatically result in the standard estimation of the PDF needing to be inflated using some ``tolerance'' factor, though the implications are that it would not explain the whole $T\approx3$ normally used in PDF fits. 

We have also introduced an alternative method of decorrelating fully correlated systematic errors that is not only intuitive but also enables us to have full control of the decorrelation process. Due to the richness of the correlation matrix produced in this decorrelation procedure, the number of nuisance parameters is significantly increased if it is used in conjunction with a nuisance parameter approach, such as the error on error framework. However, we have shown how the number parameters can be reduced significantly, without any negative impact. We have also introduced multiple approaches to modeling asymmetric errors and investigated the impact of doing this on published data that exhibit significant error asymmetry. 

We have subsequently used these approaches to investigate different data sets to understand in detail what these approaches tell us about the data. We first demonstrated this by considering as examples data which are already in the MSHT20 PDF fits, including the ATLAS 7~TeV $W$, $Z$ data, the NuSea and Seaquest fixed target Drell-Yan data from Fermilab, and the ATLAS 7~TeV inclusive jet data. We then examined in more detail the impact of including LHC 13~TeV jet data from ATLAS and CMS, that are currently not part of the MSHT20 global fits. As has been observed for the 7 and 8~TeV equivalent data, we find generally poor fit qualities to these data. This, as well as the complexity of the correlated systematic uncertainties affecting LHC jet data, and the presence of two-point systematics, make these interesting applications of this work. We find their fit qualities are particularly sensitive to the precise decorrelation approach taken. On the other hand, the impact of treating the two-point correlated systematics as t-distributed generally had a smaller impact on the fit qualities, with the ATLAS 13~TeV inclusive jet data (which had the worst initial fit quality) the only dataset showing a notable further improvement in the fit quality. Overall the combination of incorporating these correlated systematics as t-distributed with the serial decorrelation approach is able to reduce the fit qualities to $1.0 \lesssim \chi^2/N_{\rm dat} \lesssim 2.0$. Given the full kinematic coverage of the data already incorporated in the global fit, we found that in general these particular new data sets did relatively little to impact the central PDF sets, but they did contribute to reducing the errors in the PDFs, albeit often marginally. Overall our results demonstrate the further need to understand the correlated systematic uncertainties for LHC datasets better, otherwise they will remain a fundamental limitation to both the qualities of the fits of these data in the PDFs and ultimately to the reduction in the PDF uncertainties.

It will now be an aim to incorporate the effects of the different approaches to error treatment presented in this article into a global PDF fit, in as accurate, but also as practical a manner as possible. We certainly need to take account of their impact on the parton distribution functions that are subsequently produced. The effect is potentially significant, especially for the decorrelation procedure and the different error on error treatment. However, inputting detailed information, e.g. different relative uncertainties $r$ in the systematic errors, will be challenging and may require experimental input. Nevertheless, calibration could be achieved by looking at Monte Carlo simulations at different values of $r$ and comparing this to the values obtained for $\chi^2$ using the data. Unfortunately, as seen in examples in this article, the resulting values for $r$ are likely to be larger than the true values of $r$ for the data since the variation in the data away from the true Standard Model prediction will come from many other factors, not only the contribution of the uncertainty in the errors. However, at the very least, this approach can be used to form a bound which can be applied to the error analysis. An analysis using the asymmetric error approach would also be of interest, but is unlikely make a significant impact as the asymmetry in the errors is already dealt with to some degree of consistency in the standard fitting methodology. However, at a minimum, it will demonstrate the model dependence of the current approach. 
As we aim for increased precision in PDF fits in the future, and as 
the precision of data becomes better, but more dominated by systematic rather than statistical sources, a more detailed and robust treatment of systematic/correlated uncertainties in experimental data and in global PDF fits will be vital for us to have full confidence in our results.

\section*{Acknowledgements}

T.C. acknowledges that this work has been supported by funding from the Royal Society through Grant URF$\backslash$R1$\backslash$251540.  L. H.-L. and R. S. T. thank the Science and Technology Facilities Council (STFC) for support
via grant awards ST/T000856/1 and ST/X000516/1.

\appendix

\section{Demonstration that the Normal - Reciprocal Gamma Mixture is Equivalent to the t-Distribution}
\label{Kendall proof}
Let $x$ be be normally distributed with a mean of $\mu$ and a variance of $\sigma^2$, which is Gamma distributed with shape parameter $\alpha$ and scale parameter $\beta$. The resulting  distribution, called the normal-reciprocal Gamma Mixture distribution, can be written in the following way (\cite{Stuart&Ord}):
\begin{equation}
    f(x) = \int_0^{\infty} \frac{1}{\sigma \sqrt{2 \pi} }\exp \bigg[-\frac{(x-\mu)^2}{2 \sigma^2} \bigg] \frac{1}{\Gamma(\alpha)}\sigma^{-2(\alpha-1)}\beta^\alpha e^{-\alpha/\sigma^2} d (\sigma^{-2})
\end{equation}
If we define $v=\sigma^{-2}$, we can rewrite this equation as:
\begin{equation*}
    f(x) = \int_0^{\infty} \frac{\sqrt{v}}{ \sqrt{2 \pi} }\exp \bigg[-\frac{v(x-\mu)^2}{2 } \bigg] \frac{1}{\Gamma(\alpha)}v^{(\alpha-1)}\beta^\alpha e^{-\alpha v} dv
\end{equation*}
\begin{equation}
    = \int_0^{\infty} \frac{\beta^\alpha}{\Gamma(\alpha) \sqrt{2 \pi} }e^{ -\left(\frac{(x-\mu)^2}{2 }+\alpha \right)v } v^{(\alpha-\frac{1}{2})}  dv
\end{equation}
Using the fact that:
\begin{equation}
    \int_{0}^\infty x^k e^{-bx}dx = \frac{\Gamma(k+1)}{b^{k+1}}
\end{equation}
we can write that:
\begin{equation*}
    f(x) = \frac{\Gamma(\alpha+\frac{1}{2)}}{\Gamma(\alpha) \sqrt{2 \pi} } \frac{\beta^\alpha}{\left(\beta + \frac{1}{2}(x-\mu)^2\right)^{\alpha+\frac{1}{2}}}
\end{equation*}
\begin{equation}
            f(x) = \frac{\Gamma(\alpha+\frac{1}{2})}{\Gamma(\alpha) \sqrt{2 \pi} } \frac{\beta^\alpha}{\beta^{\alpha+\frac{1}{2}}\left(1 + \frac{1}{2 \beta}(x-\mu)^2\right)^{\alpha+\frac{1}{2}}}
\end{equation}
We know that $\alpha = \nu/2$ and so we can write that:
\begin{equation}
f(x) = \frac{\Gamma(\frac{\nu+1}{2})}{\Gamma(\nu/2) \sqrt{2 \pi} } \beta^{-\frac{1}{2}}\frac{1}{\left(1 + \frac{1}{2 \beta}(x-\mu)^2\right)^{\frac{\nu+1}{2}}}
\end{equation}
If we now define $\beta \equiv v \alpha = v \nu/2$, then we have that:
\begin{equation}
    f(x) = \frac{\Gamma(\frac{\nu+1}{2})}{\Gamma(\nu/2) \sqrt{ \pi \nu} } v^{-\frac{1}{2}}\left(1 + \frac{(x-\mu)^2}{v \nu}\right)^{-\frac{\nu+1}{2}}
\end{equation}
Defining $t\equiv(x-\mu)/\sqrt{v}$ allows us to write:
\begin{equation}
    f(x) = \frac{\Gamma(\frac{\nu+1}{2})}{\Gamma(\nu/2) \sqrt{ \pi \nu} } v^{-\frac{1}{2}}\left(1 + \frac{t^2}{ \nu}\right)^{-\frac{\nu+1}{2}}
\end{equation}
This is the unstandardised t-distribution with a location of $\mu$ and a scale parameter of $\sqrt{v}$, and $\nu$ is the degree of freedom. 

If we now take $-2ln$ of this function we obtain, once we remove the constants:
\begin{equation}
    -2ln [f(x)] =  (\nu+1) ln\left[1 +  \frac{(x-\mu)^2}{v \nu}\right]
\end{equation}
Using the fact that $\nu =1/2r^2$ gives us that:
\begin{equation}
    -2ln [f(x)] =  \left(1+\frac{1}{2r^2}\right) ln\left[1 + 2r^2 \frac{(x-\mu)^2}{v}\right]
\end{equation}
as hoped.

\section{Using the LogNormal Model Instead of the Gamma Model}
\label{lognormal section}
In Chapter 4 we introduced a model put forward in \cite{Cowan:2018lhq} to model uncorrelated systematic uncertainties. To do this we used the Gamma model to model the variances of our systematic errors. However, the only constraint to modeling the variances of the systematic errors is that they cannot be negative. A commonly used model in other fields which has this same property is the LogNormal distribution.
So what would happen if we used this model instead?

The LogNormal distribution function is described by the following Probability Density Function:
\begin{equation}
    f(x) = \frac{1}{x\sigma \sqrt{2 \pi}}Exp\left( -\frac{(ln(x)-\mu)^2}{2 \sigma^2}\right)
    \label{LogNorm PDF}
\end{equation}
As we did in Section \ref{Error on Error Chapter}, we define the data, $y_i$, to have a statistical error, $\sigma_{y_i}$. Each error also has an uncorrelated systematic error described by the nuisance parameter, $u_i$, and a standard deviation of $\sigma_{u_i}$. The nuisance parameters $u_i$ have an expectation of $\theta_i$ meaning that the expected mean of our data points is given by:
\begin{equation}
    E[y_i] = \varphi_i + \theta_i
\end{equation}
However, the standard deviation in our nuisance parameter (i.e our error) is uncertain, and can be described by the relative error, $r_i$. We can therefore model the variance, $v_i$, of our error, $\sigma_{u_i}$, as Lognormal. However, given this is a LogNormal model we need to define $\mu$ and $\sigma$ in equation (\ref{LogNorm PDF}). We shall define the standard deviation, $\sigma_{u_i}$, of the $v_i$ in the same way as it is defined in Section \ref{Error on Error Chapter} and \cite{Cowan:2018lhq}:
\begin{equation}
    \sigma_{v_i} = 2r_i\sigma_{u_i}^2
\end{equation}
For a LogNormal model we know that the mean and the variance are given by
\begin{equation}
    Mean = Exp\left(\mu + \frac{\sigma^2}{2}\right) \hspace{0.5cm} Var = (Mean)^2 \times (e^{\sigma^2}-1) 
\end{equation}
We require that $mean=\sigma_u^2$, since this is the expectation of $v$, and that $Var = \sigma_{v_i}^2 = 4r_i^2 \sigma_{u_i}^4$. Therefore, from this we can solve for $\mu$ and $\sigma$. Firstly, using the equation for $Var$, we can write:
\begin{equation}
    4r_i^2 \sigma_{u_i}^4 = \sigma_{u_i}^4 (e^{\sigma^2}-1)
\implies
    \sigma^2 = Ln(1+4r_i^2)
\end{equation}
Using the equation for the $mean$ we obtain:
\begin{equation*}
    \sigma_{u_i}^2 = e^{\mu + \frac{Ln(1+4r_i^2)}{2}} \implies Ln(\sigma_{u_i}^2) = \mu + \frac{1}{2}Ln(1+4r_i^2) 
    \end{equation*}
\begin{equation}
    \implies \mu = Ln\left(\frac{\sigma_{u_i}^2}{\sqrt{1+4r_i^2}}\right)
\end{equation}

Therefore, if we model the $\sigma_{u_i}^2$ as LogNormal distributed instead of Gamma distributed the full likelihood function becomes:
\begin{equation*}
L = \frac{1}{\sqrt{2\pi}\sigma_{u_i}}Exp\left(\frac{-(u_i-\theta_i)^2}{2\sigma_{u_i}^2}\right)\frac{1}{\sqrt{2\pi ln(1+4r_i^2)}v_i}
\end{equation*}
\begin{equation}
\times Exp\left(\frac{\left[Ln(v_i)-Ln\left(\frac{\sigma_{u_i}^2}{\sqrt{1+4r_i^2}}\right)\right]^2}{2Ln(1+4r_i^2)}\right)\frac{1}{\sqrt{2\pi}\sigma_{y_i}}Exp\left(\frac{-(y_i-\varphi_i-\theta_i)^2}{2\sigma_{y_i}^2}\right)
\hspace{1cm}
\label{logmodel}
\end{equation}

\noindent
where the underlying $u_i$ are normally distributed with mean $\theta_i$, the variances of the $u_i's$ are distributed in a LogNormal manner with a mean of $Ln\left(\frac{\sigma_{u_i}^2}{\sqrt{1+4r_i^2}}\right)$ and Variance of $Ln(1+4r_i^2)$, and the underlying $y_i's$ are distributed normally with a mean of $\varphi+\theta_i$ and a variance of $\sigma^2_{y_i}$. In order to obtain the $\chi^2$ we then need to minimise $-2lnL$, with $L$ given by equation (\ref{logmodel}), with respect to both $\theta$ and $\sigma_{u_i}^2$ simultaneously. Unlike the Gamma model, which has an analytic cubic result when we do this minimization, the lognormal model requires that this has to be done numerically, which of course is much less time efficient.

In table \ref{LogNormal Gamma Compare} we show the effect on the fitted mean, $\varphi$, and the error, as defined by change of one in the $-2LnL$, where $L$ is described by equation \ref{logmodel} compared to the model described in \cite{Cowan:2018lhq}, for 5 input data points for various values of $r$. As can be seen from the data the behaviour of this alternative model is different to that of the Gamma model. However, utilising this more complex model, which is more time consuming to solve than the Gamma model, has limited benefit in PDF fitting.

\begin{table}[]
\begin{center}
\begin{tabular}{||c |c |c|c |c||} 
 \hline
 & & &LogNormal &  Gamma\\
Input Data $y_i$ & $r_i$& Simple Mean & Fitted  $\varphi$ $\pm$ Error &Fitted  $\varphi$ $\pm$ Error \\ [0.5ex] 
 \hline
 8,9,20,11,12 & 0.001& 12  & 12 $\pm$ 0.632 &12 $\pm$ 0.632 \\ 
  8,9,20,11,12 & 0.1& 12  & 11.773 $\pm$ 0.676 & 11.717 $\pm$ 0.686\\ 
  8,9,20,11,12 & 0.2& 12  & 10.211 $\pm$ 0.747 &10.748 $\pm$ 0.750\\ 
  8,9,20,11,12 & 0.3& 12  & 10.841 $\pm$ 0.747 &10.373 $\pm$ 0.752\\ 
  8,9,20,11,12 & 0.5& 12 &  10.577 $\pm$ 0.783 &10.198 $\pm$ 0.812\\ 
  \hline
\end{tabular}
\caption{Comparison between using the LogNormal and the Gamma Model to describe 5 data points each with a mean of 12 and standard deviations of 1. The error is defined by a change of one in the $-2LnL$ where $L$ is described by equation \ref{logmodel}.}
\label{LogNormal Gamma Compare}
\end{center}
\end{table}

\section{Asymmetric Errors}
\label{Asymmetric Errors Appendix}
\subsection{The Two Gaussian Distribution}
\label{Two Gaussian Appendix}
Let us assume that we have a data point $d_i$ with an associated up error of $\sigma_{+_i}$ and a down error of $\sigma_{-_i}$. We wish to find the combination of two Gaussians that would have an up standard deviation of $\sigma_{+_i}$ and a down standard deviation of $\sigma_{-_i}$ with a mode (i.e. most probable value of $d_i$). 

\begin{figure}
    \centering
    \includegraphics[width=1\linewidth]{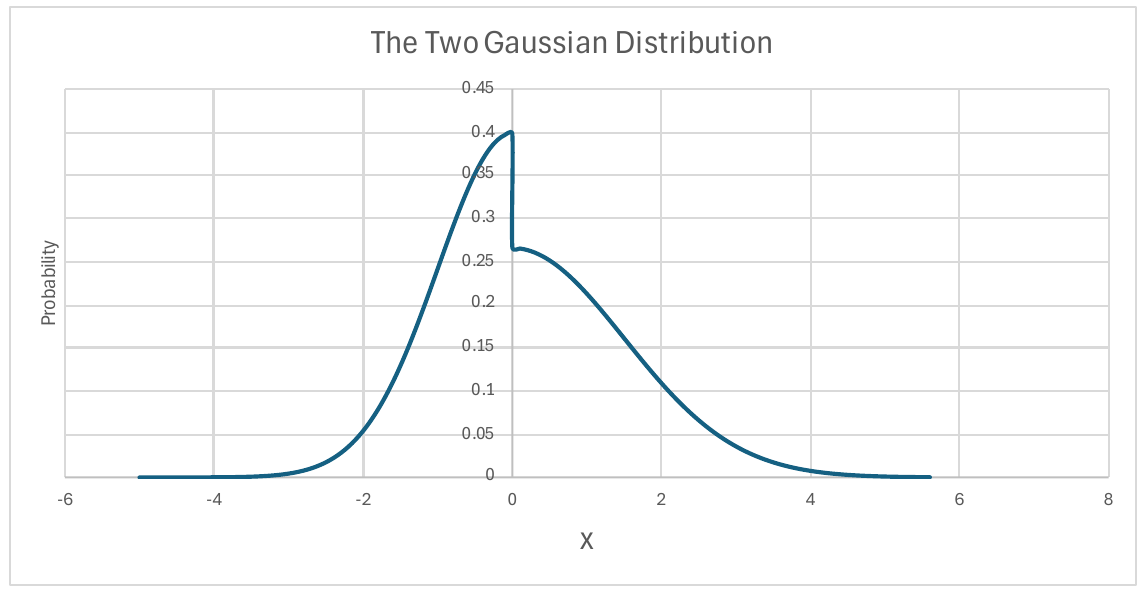}
    \caption{The Probability Distribution of a Two Gaussian Distribution with a $\sigma_+=2$ and $\sigma_-=1$}.
    \label{2 Gauss}
\end{figure}

The most straight forward way to do this is to construct a probability distribution that is made up two halves of two Gaussian distributions each with different standard deviations. So our distribution would be:
\begin{equation*}
    PDF_i = \frac{1}{\sqrt{2 \pi}\sigma_{-_i}} exp [-(x-d_i)^2 / 2\sigma_{-_i}^2] \hspace {1cm}for\hspace {0.25cm} x < d_i
\end{equation*}
\begin{equation}
    = \frac{1}{\sqrt{2 \pi}\sigma_{+_i}} exp [-(x-d_i)^2 / 2\sigma_{+_i}^2] \hspace {1cm} for \hspace {0.25cm}x \geq d_i
\end{equation}
This distribution, by definition, has a mode equal to the data point, $d_i$ and has a lower and an upper standard deviation that are equal to $\sigma_{-_i}$ and $\sigma_{+_i}$ respectively. However, the distribution that we have created will not be a smooth function (it will have a step at $x=d_i$), and the expectation of $x$ will not equal $d_i$ if $\sigma_{+_i} \neq \sigma_{-_i}$. In figure \ref{2 Gauss} we show the two Gaussian distribution for the case of $\sigma_+=2$ and $\sigma_- = 1$.

In order to calculate a $\chi^2$ we need to take the loglikelihood of this function. Let's assume that we have a statistical error plus $M$ correlated systematic errors. We shall assume that each systematic error $\beta_{ij}$ can be asymmetric and has an up error of $\beta_{+_{ij}}$ and a down error $\beta_{-_{ij}}$. If we do this then we can write:
\begin{equation}
    d_i = t_i+errors = t_i + \sigma_i r_i + \sum_{j=1}^M (\beta_{+_{ij}} H(r'_j) +\beta_{-_{ij}}  (1-H(r'_j)) r'_j
\end{equation}
where $r$ and $r'$ are sampled from a standard Gaussian distribution:
\begin{equation}
    p(r) = \frac{e^{-r^2/2}}{\sqrt{2 \pi}} \hspace{1cm} p(r') = \frac{e^{-r'^2/2}}{\sqrt{2 \pi}}
\end{equation}
and $H(r'_j)$ is the Heavyside function:
\begin{equation*}
    H(r'_j) = 1 \hspace{0.5cm} \text{if} \hspace{0.25cm} r'_j \geq 0
\end{equation*}
\begin{equation}
    H(r'_j) = 0 \hspace{0.5cm} \text{if} \hspace{0.25cm} r'_j < 0
\end{equation}

Given our distribution is just two Gaussians it is relatively easy to calculate the expectation:

\begin{equation}
  E[d_i]  = t_i + \frac{1}{ \sqrt{2\pi}} (\sigma_{+_i} - \sigma_{-_i}).
\end{equation}
Similarly, for completeness, the variance can be written down:
\begin{equation}
    Var[x] = \sigma_i^2 + \left(\frac{\sigma_{+_i}^2}{2} +  \frac{\sigma_{-_i}^2}{2}  \right) - \left(\frac{1}{ \sqrt{2\pi}} (\sigma_{+_i} - \sigma_{-_i})\right)^2
\end{equation}

In this model, we have that:
\begin{equation}
    E[\sum_{j=1}^M r'_j(\beta_{-_{ij}}  +(\beta_{+{ij}}-\beta_{-{ij}})  H(r'_j))]  = \sum_{j=1}^M \frac{1}{\sqrt{2\pi}}(\beta_{+{ij}}-\beta_{-{ij}}) 
\end{equation}

So we can now re-interpret the $2$ Gaussian model as a shifted Gaussian with mean $E[d_i]$, and so simply write down the $\chi^2$, remembering that we add the mean adjustment to the data points,  as:
\begin{equation}
    \chi^2 = \sum_{i=1}^N \frac{(d_i+ \frac{1}{\sqrt{2 \pi}}\sum_{j=1}^M (\beta_{+ij}-\beta_{-ij})- t_i -\sum_{j=1}^M \tilde{\beta}_{ij} r'_j)^2}{\sigma_i^2} + \sum_{j=1}^M {r'_j}^2
    \label{chi2 shifted Gaussian 2}
\end{equation}
where as before:
\begin{equation}
 \tilde{\beta}_{ij}= \sqrt{\frac{\beta_{+ij}^2}{2} + \frac{\beta_{-ij}^2}{2} -\frac{1}{2 \pi} (\beta_{+ij}-\beta_{-ij})^2}
\end{equation}
It should be noted that in some scenarios we have negative $\beta_{+ij}$ with a corresponding positive $\beta_{-ij}$. To preserve this negative correlation we need to rewrite, more precisely, our equation for $\tilde{\beta}_{ij}$
\begin{equation}
 \tilde{\beta}_{ij}= sgn(\beta_{+ij})\sqrt{\frac{\beta_{+ij}^2}{2} + \frac{\beta_{-ij}^2}{2} -\frac{1}{2 \pi} (\beta_{+ij}-\beta_{-ij})^2}
\end{equation}
where $sgn(x) = -1 $ if $x < 0$ and $sgn(x) = +1 $ if $x \geq 0$.

\subsection{Skew Normal Distribution}
\label{Skew Normal Appendix}
\begin{figure}
    \centering
    \includegraphics[width=0.8\linewidth]{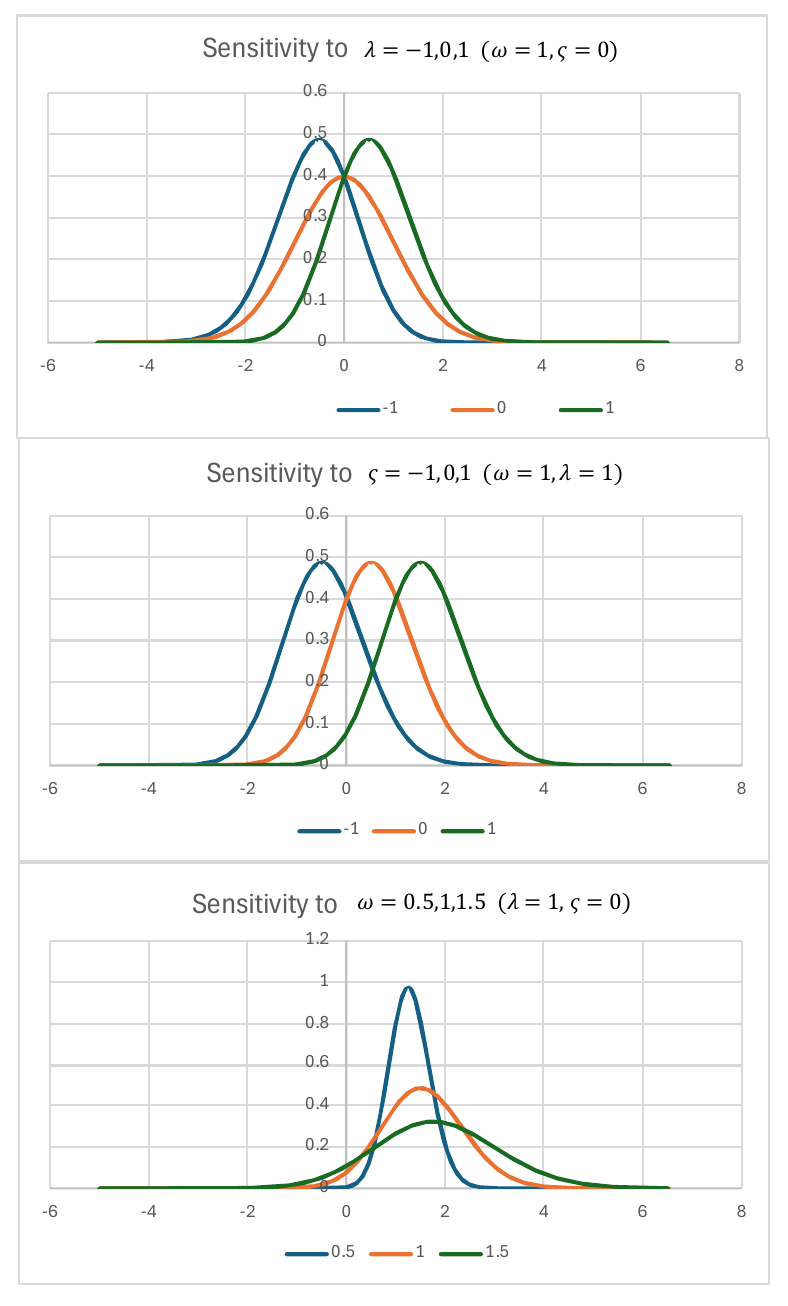}
    \caption{In this figure we show the sensitivity of the skewed normal distribution to the location parameter, $\zeta$, the scale parameter, $\omega$, and the shape parameter, $\lambda$. In the top graph we vary $\lambda$, whilst keeping $\omega$ and $\zeta$ constant. In the middle graph we vary $\zeta$, whilst keeping $\lambda$ and $\omega$ constant, and in the bottom graph we vary $\omega$, whilst keeping $\zeta$ and $\lambda$ constant.}
    \label{skew dist examples}
\end{figure}

Another example of asymmetric distributions is the Skewed Normal distribution defined as:
\begin{equation*}
    PDF(r'_j) = \frac{2}{\omega_j \sqrt{2 \pi}} e^{-{\frac{(r'_j-\zeta_j)^2}{2\omega_j^2}}} \int_{-\infty}^{\lambda_j \frac{(r'_j-\zeta_j)}{\omega_j}} \frac{1}{\sqrt{2 \pi}} e^{- \frac{t^2}{2}}dt
    \end{equation*}
\begin{equation}
    = \frac{2}{\omega_j}\phi\left(\frac{r_j'-\zeta_j}{\omega_j}\right) \Phi\left(\lambda_j\frac{r_j'-\zeta_j}{\omega_j}\right)
    \label{skewed Gaussian2}
\end{equation}
where $\zeta$ is the location (real), $\omega$ is the scale parameter (real, positive), and $\lambda$ is the shape parameter (real). In figure \ref{skew dist examples}, we show examples of the skewed distribution using different values of $\lambda$, $\omega$ and $\zeta$.
If we define $\delta_j$ in the following way:
\begin{equation}
     \delta_j = \frac{\lambda_j}{\sqrt{1 + \lambda_j^2}}
\end{equation}
then the variance, $Var[r'_j]$, the mean, $mean[r'_j]$, and the mode, $mode[r'_j]$, of this distribution are given by:
\begin{equation*}
    Var[r'_j]= \omega_j^2\left(1-\frac{2\delta_j^2}{\pi}\right) 
\end{equation*}
\begin{equation}
     mean[r'_j] = \zeta_j + \omega_j \delta_j \sqrt{\frac{2}{\pi}}\hspace{0.55cm} mode[r'_j] = \zeta_j+m_0 \omega_j    
\end{equation}
where 
\begin{equation}
      m_0 \approx \sqrt{\frac{2}{\pi}}\delta_j - \left(1-\frac{\pi}{4}\right)  \frac{\left(\sqrt{\frac{2}{\pi}}\delta_j \right)^3}{1-\frac{2}{\pi}\delta_j^2} - \frac{\text{sgn}(\lambda_j)} {2} e^{- \frac{2\pi}{|\lambda_j|}} 
\end{equation}

Let us assume that we have a data distribution, $m_i$, that is selected from a distribution where the mode is the measured data point, the statistical errors, $\sigma_i$ are normally distributed, the $100\%$ correlated systematic errors are distributed by a skewed normal distribution governed by  $\tilde{\beta}_{ij}$. That is, we have:
\begin{equation}
    m_i = d_i + \sigma_i z_i + \sum_{j=1}^M \tilde{\beta}_{ij} r'_j.
    \label{base equation}
\end{equation}
where 
\begin{equation}
    p(z_i) = \frac{1}{\sqrt{2 \pi}} e^{-\frac{z_i^2}{2}}
\end{equation}
and $p(r'_j)$ is given by equation (\ref{skewed Gaussian2}). Since we require the data point to be the mode of the distribution, we require that the mode of $p(r'_j)$ to be zero. We shall also make the condition that $r'_j$ is a standardised variable and so has a variance of
$p(r'_j)=1$. By invoking this we can reduce our parameterization such that it only depends on $\lambda_j$:
\begin{equation}
     \omega_j = \sqrt{\frac{1}{1-\frac{2\delta_j^2}{\pi}}} \hspace{0.5cm} \zeta_j = -m_0 \omega_j
\end{equation}
We define the $\tilde{\beta}_{ij}$ to be such that:
\begin{equation}
    \tilde{\beta}_{ij} = (|\beta^+_{ij}|+|\beta^-_{ij}|)/2 \times sgn(\beta_{ij}^+).
\end{equation}

The expectation of the $m_i$ defined in this way is:
\begin{equation}
    E[m_i] = d_i + \sum_{j=1}^M \tilde{\beta}_{ij} \left(\frac{-m_0 + \delta_{j}\sqrt{2/\pi}}{\sqrt{1-\frac{2}{\pi}\delta_j^2}}\right).
\end{equation}
With some work, the details of which can be found in \cite{MattThesis} it can be found that
\begin{equation*}
    \chi^2 = \sum_{i=1}^N\frac{\left(d_i + \sum_{j=1}^M \tilde{\beta}_{ij} \left(\frac{-m_0 + \delta_{j}\sqrt{2/\pi}}{\sqrt{1-\frac{2}{\pi}\delta_j^2}}\right) - t_i-\sum_{j=1}^M \tilde{\beta}_{ij} \tilde{r}'_j\right)^2 }{\sigma_i^2} 
\end{equation*}

\begin{equation}
+ \sum_{j=1}^M \left({\frac{(\tilde{r}'_j-\tilde{\zeta_j})^2}{\omega_j^2}} - 2ln\left[\int_{-\infty}^{\lambda_j \frac{\tilde{r}'_j-\tilde{\zeta_j}}{\omega_j}}  \frac{2}{\omega_j\sqrt{2 \pi}} e^{- \frac{t^2}{2}} dt\right]\right)
\label{Skew Norm chi2}
\end{equation}
where $t_i$ is the theoretical value we are fitting for.
In this formula we are assuming that the skew Normal that defines the second term in (\ref{Skew Norm chi2}) is a standard distribution with variance of $1$ and mean of $0$, and so we have defined $\omega_j$ and $\zeta_j$:
\begin{equation}
      \omega_j = \sqrt{\frac{1}{1-\frac{2\delta_j^2}{\pi}}} \hspace{0.5cm} \tilde{\zeta_j} = - \omega_j  \delta_j\sqrt{\frac{2}{\pi}}
\end{equation}
We have also removed a $2ln(2 \pi)$ from equation (\ref{Skew Norm chi2}) as this is just an additive factor.

\printbibliography{}
\end{document}